%% file: arXivV1.tex
\documentclass[11pt]{article}
\usepackage[mathscr]{eucal}
\usepackage{epsfig,amsfonts}
\usepackage{amsmath}
\usepackage{amsthm,amssymb}
\usepackage{bm}
\usepackage{graphicx}
\usepackage{relsize}
\usepackage{hhline}
\usepackage{comment}
\usepackage{cite}
\usepackage{diagbox}
\usepackage{psfrag}
\usepackage{mathrsfs} 
\usepackage{hyperref}
\usepackage{bm}
\usepackage{array}
\usepackage{tikz}
\usepackage{enumerate}
\usepackage{textcomp}
\usepackage{hyperref}
\usepackage{mathrsfs} 
\usepackage{slashed}
\usepackage{placeins}
\usepackage{booktabs,longtable,array}

\usepackage{lettrine}

\usepackage{amsmath,amssymb,bm}
\usepackage{booktabs}
\usepackage{microtype}
\usepackage{xcolor}
\allowdisplaybreaks

\usepackage{esint}
\usepackage{tikz}
\usetikzlibrary{arrows.meta,patterns.meta}
\newcommand{\mapwidth}{0.8\textwidth}   
\definecolor{gzero1}{HTML}{d62728}
\definecolor{gzero3}{HTML}{f5c400}
\definecolor{labelgold}{HTML}{8a6d00}

\usepackage{multirow}
\DeclareMathAlphabet{\mathpzc}{OT1}{pzc}{m}{it}
\DeclareMathAlphabet\mathbfcal{OMS}{cmsy}{b}{n} 
\makeatletter
\@addtoreset{equation}{section}
\makeatother

\def\bea{\begin{eqnarray}}
\def\eea{\end{eqnarray}}
\def\be{\begin{equation}}
\def\ee{\end{equation}}

\def\be{\begin{equation}}
\def\ee{\end{equation}}
\def\bdm{\begin{displaymath}}
\def\edm{\end{displaymath}}
\def\bea{\begin{eqnarray}}
\def\eea{\end{eqnarray}}

\def\ri{{\rm i}}

\def\XXint#1#2#3{{\setbox0=\hbox{$#1{#2#3}{\int}$}
    \vcenter{\hbox{$#2#3$}}\kern-.5\wd0}}

\newcommand{\rd}{\mbox{d}}
\newcommand{\re}{\mbox{e}}

\newcommand{\leng}{{N}}
\newcommand{\Hb}{\mathbb H}
\newcommand{\Kh}{\hat{\mathcal K}}
\newcommand{\M}{\mathsf M}

\newcommand{\Om}{\Omega}
\newcommand{\I}{\hat{\mathbf 1}}

\newcommand{\Kb}{\mathbb K}
\newcommand{\Hh}{\hat{\mathsf H}}
\newcommand{\Sh}{\hat{\mathsf S}}
\newcommand{\Jh}{\hat{\mathsf J}}
\newcommand{\Rc}{\check{\bm R}}
\newcommand{\Ht}[1]{\widetilde{\Hb}^{(#1)}}

\newcommand{\Et}[1]{\widetilde{\mathcal E}^{(#1)}}
\newcommand{\Q}{\mathbb Q}
\newcommand{\rmi}{\mathrm i}
\newcommand{\rme}{\mathrm e}

\DeclareMathAlphabet{\mathpzc}{OT1}{pzc}{m}{it}
\DeclareMathOperator*{\slim}{slim}

\usetikzlibrary{shapes.misc,decorations.pathmorphing,calc}
\tikzset{
  branch cut/.style={
    decorate,decoration=snake,
    to path={
      (\tikztostart) -- (\tikztotarget) \tikztonodes
    }
  }
}

\begin{document}
	
\tikzset{
    partial ellipse/.style args={#1:#2:#3}{
        insert path={+ (#1:#3) arc (#1:#2:#3)}
    }
}

\tikzset{
  mycross/.style={
    cross out,
    draw,
    inner sep=1.3pt,
    line width=0.6pt
  }
}

\begin{titlepage}
$\phantom{I}$
\vspace{2.8cm}

\begin{center}
\begin{LARGE}
{\bf  Inhomogeneous XXZ spin-$\frac{1}{2}$ chain with
the spontaneously broken ${\cal Z}_5$  symmetry}

\end{LARGE}

\vspace{1.3cm}
\begin{large}

{\bf 

Gleb A. Kotousov$^{1}$, 
Sergei L. Lukyanov$^{2}$ and
Ananda Roy$^{2}$
}

\end{large}

\vspace{1.cm}
${}^{1}$Institut f$\ddot{{\rm u}}$r Theoretische Physik, 
Leibniz Universit$\ddot{{\rm a}}$t Hannover\\
Appelstra\ss e 2, 30167 Hannover, Germany\\
\vspace{.4cm}
${}^{2}$Department of Physics and Astronomy, 
     Rutgers University\\
     Piscataway, NJ 08855-0849, USA\\
\vspace{1.0cm}

\end{center}

\begin{center}

\parbox{13cm}{%
\centerline{\bf Abstract} \vspace{.8cm}
This work concerns the  
${\cal Z}_r$-invariant spin chain, which belongs to the integrability class of Baxter's inhomogeneous six-vertex model.
As in  the critical Heisenberg XXZ spin-$\frac{1}{2}$ chain, corresponding to the case $r=1$, the lattice system depends on the anisotropy parameter $\gamma\in(0,\pi)$.
Evidence is presented that the spin chain exhibits a rich phase diagram with phases  of  spontaneously broken and unbroken cyclic symmetry.
For  $r=5$ and
$\gamma\in(\frac{\pi}{5},\frac{2\pi}{5})$,  the  symmetry is spontaneously broken, yet the spin chain turns out to be critical.
Motivated by such an intriguing property, we explore the low-lying spectrum of the model in this regime  by means of the Bethe Ansatz approach.}
\end{center}

\vfill

\end{titlepage}

\setcounter{page}{2}

\tableofcontents
\newpage

\section{Introduction}
The concept of spontaneous symmetry breaking underlies the understanding of many important phenomena in
Quantum Field Theory and Statistical Mechanics. 
In the case of one-dimensional quantum spin chains,  common physical intuition suggests that the spontaneous breaking of a discrete symmetry is accompanied by a 
gap in the spectrum/a finite correlation length. 
A textbook illustration  
is provided by the integrable quantum Ising spin chain \cite{Baxter:1982zz,Sachdev}, whose Hamiltonian 
\begin{equation}
\mathbb{H}_{\rm Ising}=-\sum_i\big(\sigma_i^z \sigma_{i+1}^z+\lambda\, \sigma_i^x\big) 
\end{equation}
 is invariant under the transformation
\begin{equation}
\sigma_i^{x}\to\sigma_i^x\, ,
\qquad
\sigma_i^{y}\to-\sigma_i^y\,,
\qquad
\sigma_i^{z}\to-\sigma_i^z\ .
\end{equation}
For
$|\lambda|<1$,
the symmetry is spontaneously broken, and the vacuum states are distinguished by the nonvanishing expectation values
$
\langle \sigma_i^z\rangle=\pm (1-\lambda^2)^{\frac{1}{8}}$.
At the same time, there is a gap in the spectrum and 
 the correlation length,  $\xi=-\frac{1}{\log|\lambda|}$, is finite.
It diverges 
as  $|\lambda|\to1$,
where the system becomes gapless and the magnetization  vanishes.

\medskip
Another paradigmatic model that illustrates the same phenomenon is the frustrated antiferromagnetic  spin chain:
\bea\label{auasusaas}
\mathbb{H}_{\rm FAF}=\sum_i \big({\vec \sigma}_i\cdot {\vec \sigma}_{i+1}+\alpha\,  {\vec \sigma}_i\cdot {\vec \sigma}_{i+2}\big)\ .
\eea
Unlike   the Ising spin chain, this model is not integrable for $\alpha\not=0$. Much of the physical intuition was 
gained from the special case $\alpha=\frac{1}{2}$, where, as was observed by C. Majumdar and D. Ghosh \cite{Majumdar}, the Hamiltonian with periodic boundary conditions and an even number of sites $N$ possesses a two-fold degenerate ground state.
The vacuum eigenstates can be chosen as ${\boldsymbol \psi}^{(0)}_0=[1,2]\otimes [3,4]\otimes\ldots\otimes [N-1,N]$ and $ {\boldsymbol \psi}^{(1)}_0=[2,3]\otimes[4,5]\otimes\ldots\otimes[N,1]$, where $[i,j]$ stands 
for the singlet built from the two spin-$\frac{1}{2}$ states located at the $i^{\rm th}$ and $j^{\rm th}$ sites. For such states,
\bea\label{sussy}
 \hat{\cal K}\ {\boldsymbol \psi}_0^{(m)} = {\boldsymbol \psi}^{(m+1)}_0\ \ \ \ \ \  (m\sim m+2)\ ,
\eea
where ${\cal K}$ denotes  the  one-site translation 
\bea
 {\cal K}\ :\ \ \vec{\sigma}_i\to \vec{\sigma}_{i+1}\,.
\eea
As a result, although the Hamiltonian is invariant with respect to  ${\cal K}$, this  symmetry is spontaneously broken. 
Namely, the  $N\to\infty$ limits  of the vacua   $ {\boldsymbol \psi}_0^{(m)} $  satisfy the same equation as  \eqref{sussy} and
are distinguished by the expectation value of the local lattice operator
$\sigma_i^+\sigma_{i+1}^--\sigma_{i-1}^+\sigma_i^-$, which can be identified with the order parameter\ \cite{Haldane}.
In ref.\cite{Affleck}, it was rigorously proven that the 
Hamiltonian \eqref{auasusaas} with $\alpha=\frac{1}{2}$ has a gap and exponentially (or faster) decaying correlation functions.
At the same time, for $\alpha=0$,  the model is integrable, and it is well known  \cite{Baxter:1982zz} that the vacuum state for the spin chain with an even number of sites is non-degenerate, 
while the spectrum of low-energy excitations is gapless in the thermodynamic limit.
Numerical investigations show that the phase transition between the massless and gapped phases 
occurs at a certain value $\alpha_c\approx 0.2411$ \cite{Okamoto}.

\bigskip
In this work, we consider an integrable system some of whose properties resemble those of the frustrated antiferromagnetic  spin chain.
It shares the same integrable structure as the inhomogeneous six-vertex model, introduced 
by Baxter in ref.\cite{Baxter:1971}, with the parameters  specialized in a certain way.  The distinguishing feature of the 
specialization is that 
the two-dimensional classical statistical system and the associated
one-dimensional integrable quantum spin chain possess a global ${\cal Z}_r$ symmetry. 
For a given positive integer $r$, the spin chain Hamiltonian ${\mathbb H}$ depends only on a single parameter $\gamma$. 
It reduces to
that of the  Heisenberg XXZ spin-$\frac{1}{2}$ chain when $r=1$:
\bea\label{hasasat}
{\mathbb H}\,|_{r=1}=-\frac{1}{2\sin(\gamma)}\ \sum_{i}\big(\sigma_i^x\sigma_{i+1}^x+\sigma_i^y\sigma_{i+1}^y
+\cos(\gamma)\ (\sigma_i^z\sigma_{i+1}^z-{\hat{\mathsf{1}}})\big)\ .
\eea
In the general case,  the Hamiltonian is rather cumbersome, but
using the one-site translation operator,  it can be written in the form
\be\label{M1A}
{\mathbb{H}}= \sum_i \hat{\cal K}^i\,{\hat {\mathsf{M}}}^{(1)}\, \hat{\cal K}^{-i}
\ee
with ${\hat {\mathsf{M}}}^{(1)}$ being built from the local spin operators $\vec{\sigma}_i$ acting on sites
$i=1,2,\ldots,r+1$  of the lattice.
We will refer to this  model as the ${\cal Z}_r$-invariant inhomogeneous XXZ spin-$\frac{1}{2}$ chain  and to $\gamma$
as the anisotropy parameter. An important difference of the system for $r>1$ as compared to the case $r=1$ is that 
the Hamiltonian ${\mathbb H}$ turns out to be non-Hermitian with respect to the usual matrix Hermitian conjugation. 
Nevertheless, the operator remains diagonalizable for generic values of $\gamma$ with no non-trivial Jordan blocks appearing in its Jordan decomposition.
The ${\cal Z}_r$-invariant inhomogeneous XXZ spin-$\frac{1}{2}$ chain also
shares the same global symmetries as the Heisenberg XXZ spin-$\frac{1}{2}$ chain, 
including the continuous ${\rm U}(1)$ and lattice translational invariances, time-reversal symmetry, as well as charge and parity conjugations (in the case of periodic boundary conditions).

\medskip

For $r=2$, the ${\cal Z}_r$-invariant inhomogeneous XXZ spin-$\frac{1}{2}$ chain with the anisotropy parameter $\gamma\in(0,\pi)$
 was studied in 
refs.\cite{Jacobsen:2005xz,Ikhlef:2008zz,IJS2,Ikhlef:2011ay,Candu:2013fva,Frahm:2013cma,Bazhanov:2019xvy,Bazhanov:2019xvyA,Robertson:2020imc,Frahm:2021ohj,Frahm:2023ery,Kluemper}. For generic $r$, the regimes
with $\gamma$ close to the upper and lower endpoints of the interval $(0,\pi)$ 
were explored in refs. \cite{Kotousov:2021vih} and \cite{Kotousov:2023zps}, respectively.
The case of odd $r$ and $\gamma$ in the vicinity of the so-called free fermion point ($\gamma=\frac{\pi}{2}$)
was recently discussed in ref.\cite{Kotousov:2025stk}. In all these domains 
there is a non-degenerate ground state and a gapless spectrum for the infinitely large system, though the
spectra of the low-energy excitations  are essentially different.

\medskip
This paper is motivated by the surprising observation that 
the ground-state energy of the ${\cal Z}_r$-invariant inhomogeneous XXZ spin-$\frac{1}{2}$  chain 
for $r\ge 3 $ and with the anisotropy parameter  belonging to certain subdomains of  $(0,\pi)$ 
is $r$-fold degenerate.\footnote{%
The  finding was made in collaboration with Sascha Gehrmann at the initial stages of the project.}
 The corresponding eigenstates can be chosen in the form
\be
{\boldsymbol \psi}_0^{(m)}=\hat{\cal K}^m\,{\boldsymbol \psi}_0\qquad {\rm with}\qquad m=0,\ldots, r-1\, .
\ee
Much like in the Majumdar--Ghosh model (i.e., \eqref{auasusaas} with $\alpha=\frac{1}{2}$), the states ${\boldsymbol \psi}_0^{(m)}$ 
remain exactly degenerate for finite chain lengths and are cyclically permuted by the generator of the ${\cal Z}_r$ symmetry:
\bea
 \hat{\cal D}\, {\boldsymbol \psi}_0^{(m)} \propto  {\boldsymbol \psi}^{(m-1)}_0\ \ \ \ \ \  (m\sim m+r)\ .
\eea
Moreover, 
substantial evidence has been accumulated suggesting that
both the ${\cal Z}_r$ and one-site translation symmetries are spontaneously broken, at least for certain
values of $r$ and $\gamma$. This means 
there exist local lattice operators ${\widetilde{\mathsf{M}}}^{(a)}$ which transform 
non-trivially under the action of the cyclic group    and whose expectation values  serve as  the order parameter distinguishing the vacua in the thermodynamic limit. They are  built through the local density ${\hat {{\mathsf{M}}}}^{(1)}$
of the Hamiltonian of the model as
\be\label{M1B}
{\widetilde{\mathsf{M}}}^{(a)}=\sum_{\ell=1}^r\re^{\frac{2\pi\ri}{r}a\ell}\, {\hat {\cal K}}^{\ell-1} \,{\hat {{\mathsf{M}}}}^{(1)}\, {\hat {\cal K}}^{1-\ell}\qquad\qquad\qquad (a=1,2,\ldots,r-1)
\ee
and  act  only on $2r$ consecutive sites.

\medskip
The occurrence
 of spontaneous symmetry breaking raises the question of the existence of a gap in the spectrum of the ${\cal Z}_r$-invariant inhomogeneous XXZ spin-$\frac{1}{2}$ chain. 
This is quite unexpected in view of what was known about the Heisenberg XXZ spin-$\frac{1}{2}$ chain \eqref{hasasat} and the model with $r\ge 2$.
Previous studies 
led to the belief  that the quantum spin chain is critical throughout the whole domain $\gamma\in (0,\pi)$ of the anisotropy parameter, and 
the different types of  universal behaviour it exhibits are described within the framework of conformal field theory.

\medskip

In this paper,  we map out the regimes of the  ${\cal Z}_r$-invariant inhomogeneous XXZ spin-$\frac{1}{2}$ chain
with $r=3,4,\ldots,8$, where the ground state is
$r$-fold degenerate.  For the  case with 
\bea\label{aisaisisia}
r=5\,,\qquad\qquad \frac{\pi}{5}<\gamma<\frac{2\pi}{5}\, ,
\eea
it is argued that the cyclic symmetry is spontaneously broken, and the low-lying spectrum of the model is explored.
\medskip

The paper is organized as follows.
The second section serves to introduce the model and describe its integrable structure, as well as the global symmetries.
This material  is mostly not original and contains a summary  of relevant known facts that are collected in ref.\cite{Bazhanov:2020new}. 
In Sec.\,\ref{sec3},  we present the results of the numerical study of the ground-state sector of the ${\cal Z}_r$-invariant inhomogeneous XXZ spin-$\frac{1}{2}$ chain
 with a finite number of lattice sites
and periodic boundary conditions imposed. The data suggests that the model possesses multiple phases where the cyclic  symmetry
is spontaneously broken. We claim  this is indeed the case for the regime \eqref{aisaisisia}.
The arguments rely on the results of the numerical calculation
of the order parameter. These  are already shown  in Fig.\,\ref{fufig}, though the details
of the computation are discussed in the following section.
\medskip

The main technical  tool  which enables a numerical analysis of the lattice model at a large number of  sites
is the Bethe Ansatz equations. 
For the  ${\cal Z}_r$-invariant inhomogeneous XXZ spin-$\frac{1}{2}$ chain, 
they are formally a minor modification of the  famous ones
for the Heisenberg 
XXZ spin-$\frac{1}{2}$ chain. However, it turns out that even for the ground state   in the regime
\eqref{aisaisisia},
the  Bethe root configuration is not of the form of the usual string solutions \cite{Takahashi,Takahashibook}. 
As a result, determining the ground-state Bethe roots via an analysis of the Bethe Ansatz equations becomes problematic, especially
for large system sizes. The procedure for addressing 
the  obstacle is explained in Sec.\,\ref{sec4}.
\medskip

The low-lying spectrum of the 
${\cal Z}_5$-invariant inhomogeneous XXZ spin-$\frac{1}{2}$ chain with $\gamma\in(\frac{\pi}{5},\frac{2\pi}{5})$ is explored in sections 5 through 7.
Sec.\,\ref{sec5} is devoted to a  class of gapless states, which are constructed 
within the Bethe Ansatz approach. The lattice system also possesses  gapped modes that
 are described in Sec.\,\ref{sec6}. The results of a spectroscopy of the low-lying energy states
of the chain for twenty  sites are reported in Sec.\,\ref{sec71}. They  reveal  the presence of an additional 
class of states which, though  among the low-lying ones for twenty sites, are shown
 to leave the low-lying spectrum when the system size becomes large. 
Our findings regarding the scaling limit of the spin chain are summarized in Sec.\,\ref{sec72}.
\medskip

In Sec.\,\ref{sec8}, the ODE/IQFT correspondence in the context 
of the  spin chain in the regime \eqref{aisaisisia} is explored.
The paper concludes with a short  discussion of the main results. Technical 
details have been relegated to four appendices. Of note is the explicit form of the Hamiltonian density
 $\hat{\mathsf{M}}^{(1)}$ from  eqs.\,\eqref{M1A} and \eqref{M1B}, which can be found in Appendix \ref{AppA}.

\section{Definition and global symmetries of the model\label{sec2}}

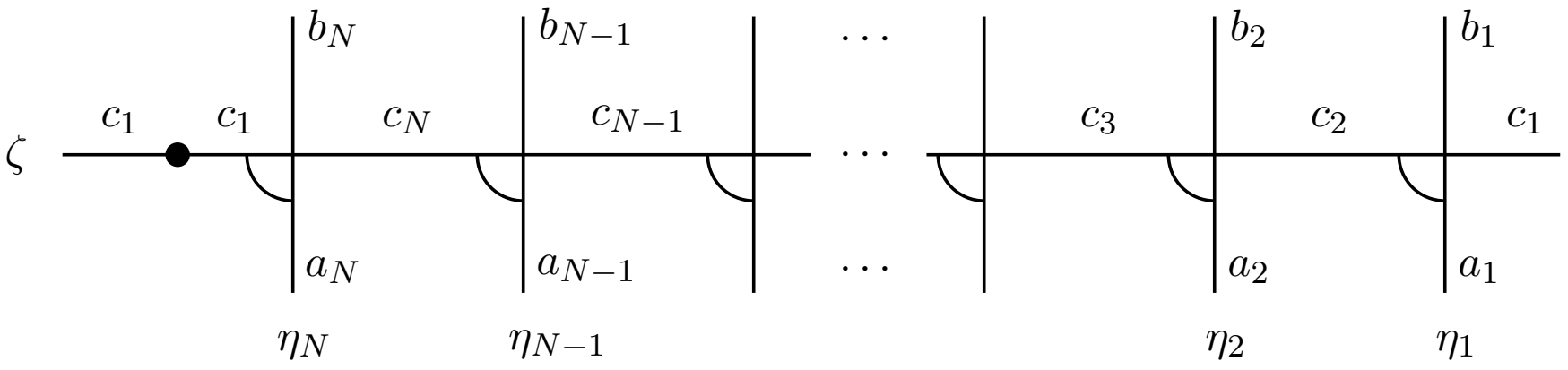
\begin{figure}
\centering
\scalebox{0.85}{
\begin{tikzpicture}
\draw[thick] (0,-1.5) -- (6.5,-1.5);
\draw[thick]  (7.5,-1.5) -- (13,-1.5);
\draw[thick] (2,-0.3) -- (2,-2.7);
\draw[thick] (4,-0.3) -- (4,-2.7);
\draw[thick] (6,-0.3) -- (6,-2.7);
\draw[thick] (8,-0.3) -- (8,-2.7);
\draw[thick] (10,-0.3) -- (10,-2.7);
\draw[thick] (12,-0.3) -- (12,-2.7);
\draw[fill = black] (1,-1.5) circle (.6ex);
\draw [thick] ([shift=(-180:0.4cm)]2,-1.5) arc (-180:-90:0.4cm);
\draw [thick] ([shift=(-180:0.4cm)]4,-1.5) arc (-180:-90:0.4cm);
\draw [thick] ([shift=(-180:0.4cm)]6,-1.5) arc (-180:-90:0.4cm);
\draw [thick] ([shift=(-180:0.4cm)]8,-1.5) arc (-180:-90:0.4cm);
\draw [thick] ([shift=(-180:0.4cm)]10,-1.5) arc (-180:-90:0.4cm);
\draw [thick] ([shift=(-180:0.4cm)]12,-1.5) arc (-180:-90:0.4cm);
\node at (-0.4,-1.5) {$\zeta$};
\node at (2.35,-2.5) {$a_N$};
\node at (2.1,-3.15) {$\eta_N$};
\node at (4.55,-2.5) {$a_{N-1}$};
\node at (4.3,-3.15) {$\eta_{N-1}$};
\node at (10.30,-2.5) {$a_{2}$};
\node at (10.1,-3.15) {$\eta_{2}$};
\node at (12.30,-2.5) {$a_1$};
\node at (12.1,-3.15) {$ \eta_1$};
\node at (2.35,-0.4) {$b_N$};
\node at (4.55,-0.4) {$b_{N-1}$};
\node at (10.30,-0.4) {$b_{2}$};
\node at (12.30,-0.4) {$b_1$};
\node at (3,-1.2) {$ c_N$};
\node at (5,-1.2) {$c_{N-1}$};
\node at (9,-1.2) {$c_{3}$};
\node at (11,-1.2) {$c_2$};
\node at (12.7,-1.2) {$c_1$};
\node at (0.5,-1.2) {$c_1$};
\node at (1.5,-1.2) {$c_1$};
\node at (7,-0.5) {$\cdots$};
\node at (7,-1.5) {$\cdots$};
\node at (7,-2.5) {$\cdots$};
\end{tikzpicture}
}
\caption{\small A graphical representation of the one-row transfer-matrix 
$\big(\mathbb{T}\big(\zeta\big)\big)^{b_N b_{N-1}\ldots b_1}_{a_N a_{N-1}\ldots a_1}$ defined in \eqref{iaisauys}. 
The black dot corresponds to the boundary twist $\omega^{c_1}$. 
Summation over the spin indices assigned to internal edges is assumed.
\label{pic2}}
\end{figure}

Within the framework of Yang-Baxter integrability, the construction of an integrable system starts with 
a certain solution of the Yang-Baxter equation, usually referred to as the $R$-matrix. 
For the model of interest, we take the latter to be the $4\times 4$ matrix
$R^{b_1 b_2}_{a_1 a_2}$ with $a_i,b_i=\pm$, whose non-vanishing entries
are given by
\be\label{rmat}
\arraycolsep=0.7cm
\begin{array}{ll}
R(\zeta)^{++}_{++}=R(\zeta)^{--}_{--}=q+q^{-1}\,\zeta\,,&
R(\zeta)^{-+}_{+-}=-(q-q^{-1})\,\zeta\,\,,\\[0.2cm]
R(\zeta)^{+-}_{+-}=R(\zeta)^{-+}_{-+}=1+\zeta \,,&
R(\zeta)^{+-}_{-+}=q-q^{-1}\ .
\end{array}
\ee
While the $R$-matrix depends on two parameters $\zeta$ and $q$, in the above notation only the dependence
on the spectral parameter $\zeta$ is indicated explicitly.
 The $2^N\times 2^N$ matrix, whose entries are defined as 
\bea\label{iaisauys}
\big(
{\mathbb T}\big(\zeta\big)%
\big)
_{a_{N} a_{N-1}\ldots
  a_1}^{b_{N}b_{N-1}\ldots b_1}&=& q^{-\frac{N}{2}}\  \,
\sum_{c_1c_2\ldots c_{N}=\pm}\,\omega^{c_1}
R\big(q\zeta/\eta_N\big)_{c_{1}\,a_{N}}^{c_{N}b_{N}}\,
R\big(q\zeta/\eta_{N-1}\big)_{c_{N}\ \  a_{N-1}}^{c_{N-1}
  b_{N-1}}\cdots\nonumber\\[.1cm] 
&&\qquad \qquad
\cdots\ \,R\big(q\zeta/\eta_{2}
\big)_{c_{3} a_{2}}^{c_{2} b_{2}}\,
R\big(q\zeta/\eta_1\big)_{c_{2}a_{1}}^{c_{1} b_{1}}
\eea
will be called the (one-row) transfer-matrix.
Here we have imposed twisted boundary conditions depending on the 
parameter $\omega$ \cite{Barber}, while
$\eta_1,\eta_2,\ldots,\eta_\leng$ are arbitrary parameters, which are referred to as the ``inhomogeneities''.
It should be pointed out that the form of the $R$-matrix \eqref{rmat} and the
one-row transfer-matrix \eqref{iaisauys}, including the presence of the overall factor $q^{-\frac{N}{2}}$  and
the multiplicative shift in the argument for  $R$ therein, have been chosen in order to be consistent with
the conventions of the work \cite{Bazhanov:2020new}.
With the  graphical representation 
\be
\scalebox{0.85}{
\begin{tikzpicture}[baseline=(current bounding box.center)]
\node at (0,0) { \large $R_{12}(q\zeta/\eta)^{b_1 b_2}_{a_1 a_2}\ = \ $};
\draw[line width=0.04cm] (2.3,0) -- (4.7,0);
\draw[line width=0.04cm] (3.5,1.2) -- (3.5,-1.2);
\node at (3.8,1) {$b_2$}; 
\node at (3.8,-1.0) {$a_2$}; 
\node at (2.6,-0.35) {$a_1$}; 
\node at (4.7,-0.30) {$b_1$}; 
\draw [thick] ([shift=(-180:0.4cm)]3.5,0) arc (-180:-90:0.4cm);
\node at (2.0,-0.) {$\zeta$};
\node at (3.5,-1.6) {$\eta$};
\node at (5.2,0) {,};
\end{tikzpicture}
}
\ee
the transfer-matrix is depicted in  Fig.\,\ref{pic2}. 
\medskip

The  transfer-matrix is an operator acting in the
``quantum space'', which is formed through the tensor product of $N$ two-dimensional
 spaces
\be\label{vec1}
{\mathscr V}_N=\mathbb{C}^2_N\otimes
 \mathbb{C}^2_{N-1}\otimes\cdots\otimes\mathbb{C}^2_1\ .
\ee
The Yang-Baxter equation implies that $\mathbb{T}(\zeta)$ 
commutes with itself for different values of the spectral parameter,
\be
[\mathbb{T}(\zeta),\mathbb{T}(\zeta')]=0\, ,
\ee
provided the inhomogeneities and anisotropy parameter are kept fixed.
 Thus it generates a multiparametric family of mutually commuting operators.\footnote{%
The commuting family contains the operators $\mathbb{T}_j(\zeta)$ with $j=\frac{1}{2},1,\frac{3}{2},\ldots$
and $\mathbb{T}_{\frac{1}{2}}(\zeta)\equiv\mathbb{T}(\zeta)$. They are all given by a  formula similar
 to \eqref{iaisauys}, but with the $4\times 4$ matrices
$R(\zeta)\equiv R_{\frac{1}{2}\frac{1}{2}}(\zeta)$  replaced  by
$R_{j\frac{1}{2}}(\zeta)$ acting in the space $\mathbb{C}^{2j+1}\otimes \mathbb{C}^2$.
The matrix $\mathbb{T}_1(\zeta)$ briefly appears in the discussion from Sec.\,\ref{sec43}, 
see the fusion relation \eqref{askdn1b2m3nb123}.\label{ft2}}

 \bigskip
 
 For any values of the parameters $\zeta$, $q$, $\omega$ and $\eta_1,\ldots,\eta_N$ the
 transfer-matrix commutes with the $z$-projection of the total spin operator
 \be\label{soaiiassia}
 \mathbb{S}^z=\frac{1}{2}\,\sum_{i=1}^N\sigma^z_i\, : \ \ \ \ \ \ \ \ \ \ \big[\mathbb{S}^z,\mathbb{T}(\zeta)\big]=0\, .
 \ee
 However, it should be kept in mind that  $\mathbb{T}(\zeta)$ does not commute with the one-site translation operator.
 The matrix elements of the latter are given by
 \be\label{aiosd901221}
\big(\hat{{\mathcal K}}\big)_{a_{N} a_{N-1}\ldots
  a_1}^{b_{N}b_{N-1}\ldots b_1}=\omega^{a_1}\,\delta_{a_1}^{b_N}\,\delta_{a_N}^{b_{N-1}}\,\ldots\,
\delta^{b_1}_{a_2}\ : \qquad\qquad \hat{\cal K}^N=\omega^{2\mathbb{S}^z}\,,
\ee
where   the twisted boundary conditions have been taken into account so that
\bea\label{Kdef1b}
\arraycolsep=0.5cm
\begin{array}{l}
\hat{\mathcal K}\, \sigma_i^{\scriptscriptstyle A}\, 
\hat{\mathcal K}^{-1}= \sigma^{\scriptscriptstyle A}_{i+1}
\\[0.3cm]
\hat{\mathcal K}\, \sigma_{\scriptscriptstyle N}^{{\scriptscriptstyle A}}\, 
\hat{\mathcal K}^{-1}= \omega^{\sigma_1^z}\  \sigma^{{\scriptscriptstyle A}}_{1}\ \omega^{-\sigma_1^z}
\end{array}\qquad\qquad
 (\,A=x,y,z\,;\quad i=1,\ldots, N-1\,) \ .
\eea
 The adjoint action of $\hat{\cal K}$ on the transfer-matrix 
results in 
a cyclic permutation of the inhomogeneities:
\be\label{Kact1a}
\hat{\mathcal K}\,\,
{\mathbb T}(\,\zeta\,|\,\eta_N,\eta_{N-1},\,\ldots,\eta_1\,)\,\,\hat{\mathcal
  K}^{-1}\ =\ 
{\mathbb T}(\,\zeta\,|\,\eta_{N-1},\eta_{N-2},\,\ldots,\eta_N\,)\ .
\ee
In order to incorporate the translational invariance into the system
we assume that 
the 
number of sites $N$ is divisible by 
an integer $r$ and  impose the $r$-site periodicity condition on
the inhomogeneities:
 \bea\label{kjash3ghgds}
\eta_{i+r}=\eta_{i}\  \ \ \ \ \ \   \qquad \qquad \qquad (\,i=1,2,\ldots,N\,; \ \ N=0\ \, {\rm mod}\ r)\, .
\eea
Then the $r$-site translation operator,
\be
\mathbb{K}=\hat{{\cal K}}^r\,,
\ee
will commute with the one-row transfer-matrix:
\be
\big[\mathbb{K},\mathbb{T}(\zeta)\big]=0\ .
\ee
\medskip

\begin{figure}
\centering
\scalebox{0.75}{
\begin{tikzpicture}

\draw[dashed] (-3.55,1.5) -- (3.5,1.5);
\draw[thick] (-4.25,1.35) -- (3.5,1.35);
\draw[thick] (-4.1,-1.5) -- (3.75,-1.5);
\draw[thick] (-4.35,-1.05) -- (3.3,-1.05);
\draw[thick] (-4.45,-0.4) -- (3.25,-0.4);
\draw[thick] (-4.48,0.3) -- (3.25,0.3);
\draw[thick] (-4.35,1) -- (3.35,1);
\draw[dashed,black] (3.5,0) [partial ellipse =270:450:0.5cm and 1.5cm];
\draw[thick,black] (3.5,0) [partial ellipse =90:270:0.5cm and 1.5cm];
\draw[dashed,black] (2.5,0) [partial ellipse =270:450:0.5cm and 1.5cm];
\draw[thick,black] (2.5,0) [partial ellipse =90:270:0.5cm and 1.5cm];
\draw[dashed,black] (1.5,0) [partial ellipse =270:450:0.5cm and 1.5cm];
\draw[thick,black] (1.5,0) [partial ellipse =90:270:0.5cm and 1.5cm];
\draw[dashed,black] (0.5,0) [partial ellipse =270:450:0.5cm and 1.5cm];
\draw[thick,black] (0.5,0) [partial ellipse =90:270:0.5cm and 1.5cm];
\draw[dashed,black] (-0.5,0) [partial ellipse =270:450:0.5cm and 1.5cm];
\draw[thick,black] (-0.5,0) [partial ellipse =90:270:0.5cm and 1.5cm];
\draw[dashed,black] (-1.5,0) [partial ellipse =270:450:0.5cm and 1.5cm];
\draw[thick,black] (-1.5,0) [partial ellipse =90:270:0.5cm and 1.5cm];
\draw[dashed,black] (-2.5,0) [partial ellipse =270:450:0.5cm and 1.5cm];
\draw[thick,black] (-2.5,0) [partial ellipse =90:270:0.5cm and 1.5cm];
\draw[dashed,black] (-3.5,0) [partial ellipse =270:450:0.5cm and 1.5cm];
\draw[thick,black] (-3.5,0) [partial ellipse =90:270:0.5cm and 1.5cm];

\draw[fill=white] (0.45,1.5) circle (2.5pt);

\draw[fill=white](1.45,1.5) circle (2.5pt);

\draw[fill=white](2.45,1.5) circle (2.5pt);

\draw[fill=white] (3.45,1.5) circle (2.5pt);

 \draw[fill=white](-0.55,1.5) circle (2.5pt);

\draw[fill=white](-1.55,1.5) circle (2.5pt);

\draw[fill=white] (-2.55,1.5) circle (2.5pt);
\fill[black] (-3.85,-1.5) circle (2.5pt);
\fill[black] (-4.03,-1.05) circle (2.5pt);
\fill[black] (-4.19,-0.4) circle (2.5pt);
\fill[black] (-4.21,0.3) circle (2.5pt);
\fill[black] (-4.11,1) circle (2.5pt);
\fill[black] (-4.0,1.35) circle (2.5pt);
\draw[fill=white] (-3.55,1.5) circle (2.5pt);

\draw[->,thick] (-3.5,-2.3) -> (-3.5,-1.8);
\draw[->,thick] (-2.5,-2.3) -> (-2.5,-1.8);
\draw[->,thick] (3.5,-2.3) -> (3.5,-1.8);
\draw[->,thick] (2.5,-2.3) -> (2.5,-1.8);
\node at (-3.8,-2.3) {$\textcolor{black}{\eta_r}$};
\node at (-2.95,-2.3) {$\textcolor{black}{\eta_{r-1}}$};
\node at (3.2,-2.3) {$\textcolor{black}{\eta_1}$};
\node at (2.2,-2.3) {$\textcolor{black}{\eta_2}$};
\node at (0,-2.05) {\large$\ldots$};
\draw[->,thick]  (-5.3,1.4) -> (-4.8,1.4);
\draw[->,thick]  (-5.3,1.0) -> (-4.8,1.0);
\node at (-5.7,1.4) {$\zeta\eta_1$};
\node at (-5.7,1.00) {$\zeta \eta_2 $};
\node at (-4.7,0.03) {\large $\vdots$};
\end{tikzpicture}
}
\caption{\small A graphical representation of the partition function  of the
inhomogeneous six-vertex model \eqref{askjdhk2jh31}. The $r$-site periodicity condition \eqref{kjash3ghgds} was taken into account
so that $\eta_N=\eta_r$ and $\eta_{N-1}=\eta_{r-1}$. The left and right edges of the cylinder should be glued together. The  black bullets represent the boundary twist 
$\omega$ \eqref{iaisauys}, while the white  circles correspond to the twist $\tilde{\omega}$.
\label{pic3}}
\end{figure}
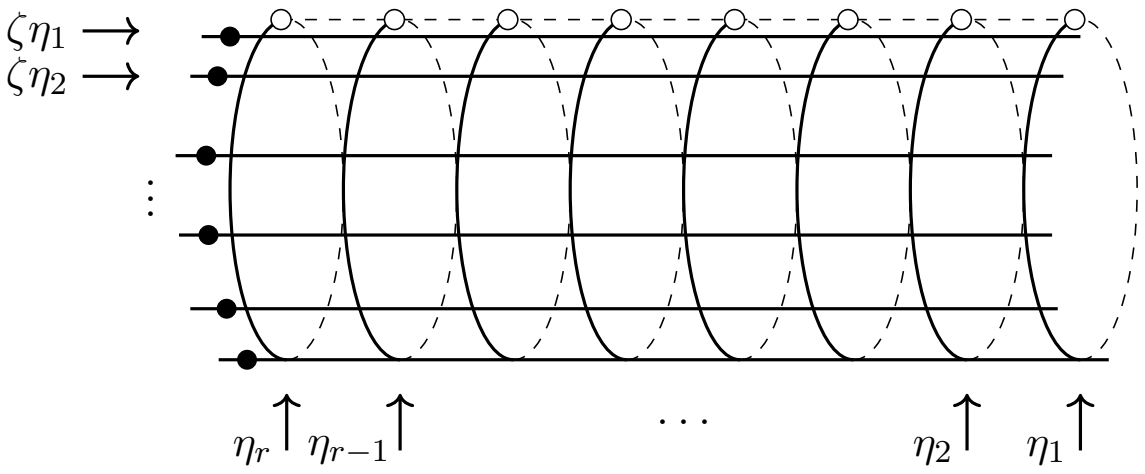

The $r$-row transfer-matrix,
\be\label{rrowaosdfh18792}
\mathbb{T}^{{\scriptscriptstyle(r{\textrm -}{\rm row})}}(\zeta)=\prod_{\ell =1}^r\mathbb{T}(\zeta\eta_\ell)\,,
\ee
serves as the transfer-matrix of the inhomogeneous six-vertex model. The partition function 
of this multiparametric, integrable two-dimensional classical statistical system, defined on the $N\times M$ square lattice with both $N$ and $M$ divisible by $r$, 
is expressed through a trace over the space \eqref{vec1},
\be\label{askjdhk2jh31}
Z_{\omega,\tilde{\omega}}\big(\zeta,q,\{\eta_\ell\}_{\ell=1}^r\big)={\rm Tr}_{\mathscr{V}_N}\Big[\,
\big(\mathbb{T}^{{\scriptscriptstyle(r{\textrm -}{\rm row})}}\big)^{\frac{M}{r}}\,\tilde{\omega}^{2\mathbb{S}^z}\,\Big]\,.
\ee
Here it is assumed that the quasi-periodic  boundary conditions are being imposed both along the horizontal and vertical directions of the lattice. A graphical representation of $Z_{\omega,\tilde{\omega}}$ is shown in Fig.\,\ref{pic3}.
Note that the partition function only depends on the ratios of the inhomogeneities and, without loss of generality, one may set
\be\label{jksa891hj32}
\prod_{\ell=1}^r\eta_\ell=1\, .
\ee
 \medskip
 
Recall that for the homogeneous model the transfer-matrix can be used to construct the Hamiltonian
of an integrable quantum spin chain, which is the Heisenberg XXZ spin-$\frac{1}{2}$ chain.
The procedure admits a generalization to the case when $\eta_i$ are different provided the $r$-site periodicity condition
\eqref{kjash3ghgds} is imposed.
Namely, the $r$ operators defined through the logarithmic derivative of the one-row transfer-matrix as
\be\label{Helldef1}
\mathbb{H}^{(\ell)}=
2\ri\,\zeta\partial_\zeta\log\Big(\mathbb{T}(-q^{-1}\zeta)\Big)\big|_{\zeta=\eta_\ell} \
-\bigg(\frac{2\ri  N}{r}\ \sum_{\ell'=1}^r\big(1-q^2\eta_{\ell'}/\eta_{\ell}\big)^{-1}\bigg)\ \hat{\mathsf{1}}
\,\qquad \quad (\,\ell=1,2,\ldots,r\,)
\ee
with $\ri\equiv\sqrt{-1}$, are given by the sum
\be\label{Helldef2}
\mathbb{H}^{(\ell)}=
\sum_{m=0}^{\frac{N}{r}-1}\ \mathbb{K}^m\, \hat{{\mathsf{M}}}^{(\ell)}\, \mathbb{K}^{-m}\  .
\ee
Here  ${\hat {\mathsf M}}^{(\ell)}\in{\rm End}\big(\mathscr{V}_N\big)$   are   built
from the  spin operators $\sigma^{\scriptscriptstyle A}_i$\  
with $i=\ell,\ell+1,\ldots,\ell+r$ subject to the quasi-periodic boundary conditions
 \be\label{asnb123bnv12idfs}
\sigma^\pm_{i+N}=\omega^{\pm2}\, \sigma^\pm_i\,,
\qquad \qquad \sigma_{i+N}^z=\sigma^z_i \,,
\ee
where
$
\sigma^\pm=\frac{1}{2}\,\big(\sigma^x\pm\ri\,\sigma^y\big)\ .
$
One may also define the Hamiltonian associated with the transfer-matrix of the inhomogeneous six-vertex model
\be\label{Helldef1A}
\mathbb{H}=
2\ri\,\zeta\partial_\zeta\log\Big(\mathbb{T}^{{\scriptscriptstyle(r{\textrm -}{\rm row})}}(-q^{-1}\zeta)\Big)\Big|_{\zeta=1} \
-\bigg(\frac{2\ri  N}{r}\ \sum_{\ell,\ell'=1}^r\big(1-q^2\eta_{\ell'}/\eta_{\ell}\big)^{-1}\bigg)\ \hat{\mathsf{1}}
\ee
or, equivalently,
\be\label{kasj89h21}
\mathbb{H}=\sum_{\ell=1}^r\mathbb{H}^{(\ell)}\ .
\ee
 The presence of the additive constant proportional to the identity operator in  formulae \eqref{Helldef1} and \eqref{Helldef1A}
 is, of course, a matter of convention.
Note that in the case when $r=1$, i.e., all $\eta_i$ are the same, the Hamiltonian
 $\mathbb{H}=\mathbb{H}^{(1)}$ coincides with the one defined in eq.\,\eqref{hasasat} upon the identification
 \be\label{i87yuhg12}
 q=\re^{\ri\gamma}\, .
 \ee
 \smallskip
 
The  operators $\mathbb{H}^{(\ell)}$ possess both the ${\rm U}(1)$ symmetry and $r$-site translational invariance 
 inherited from the transfer-matrix,
\be
\big[\mathbb{S}^z,\mathbb{H}^{(\ell)}\big]=\big[\mathbb{K},\mathbb{H}^{(\ell)}\big]=0\,.
\ee
 By imposing additional constraints on the parameters  $\omega$, $q$ and $\{\eta_\ell\}_{\ell=1}^r$   one can arrange for extra global symmetries to emerge.
It will be assumed that $q$, $\eta_\ell$ as well as the twist parameter $\omega$ are unimodular numbers, i.e.,
\be\label{askj8912}
q^*=q^{-1}\,,\qquad\qquad \eta_\ell^*=\eta_\ell^{-1}\,,\qquad\qquad \omega^*=\omega^{-1}\,,
\ee
where the asterisk stands for complex conjugation.
For $q$, we will use the parameterization  \eqref{i87yuhg12} with real $\gamma$.
Similarly,  the twist parameter $\omega$ will be traded for ${\tt k}$ such that
 \be\label{mnbcxbbvsadasd}
 \omega=\re^{\ri\pi{\tt k}}\qquad{\rm with}\qquad {\tt k}\in\big(-\tfrac{1}{2},\tfrac{1}{2}\big]\, .
 \ee
 The operators $\mathbb{H}^{(\ell)}$ and the Hamiltonian $\mathbb{H}$,  when the restrictions \eqref{askj8912} are imposed, 
 are all invariant with respect to the time-reversal symmetry:
 \be\label{kashg3hg98jh}
 \hat{\cal T}\,\mathbb{H}^{(\ell)}\,\hat{\cal T}=\mathbb{H}^{(\ell)}\,,\qquad \qquad
 \hat{\cal T}\,\mathbb{H}\,\hat{\cal T}=\mathbb{H}\,. 
 \ee
 Here the anti-unitary operator $\hat{\cal T}$ acts on a state $\bm{\psi}\in\mathscr{V}_N$ as
 \bea\label{Tdef}
\hat{\cal T}\,{\boldsymbol \psi}=\bigg(\prod_{i=1}^N\,\sigma^x_i\bigg)\,{\boldsymbol \psi}^*\ .
\eea
The relations \eqref{kashg3hg98jh} follow from the definition of the operators $\mathbb{H}^{(\ell)}$ \eqref{Helldef1} combined with
\be\label{kjsa8723uhjuioq}
\hat{{\cal T}}\,\mathbb{T}(\zeta)\,\hat{\cal T}=(\zeta^*)^N\,\mathbb{T}\big((\zeta^*)^{-1}\big)\ .
\ee
For  details  regarding the derivation of this formula as well as eq.\,\eqref{n23iu21jhbnbvasqw}, below, see Sec.\,4 of ref.\cite{Bazhanov:2020new}.
 \medskip
 
 The implementation of the ${\cal P}$ conjugation 
 requires an additional constraint to be imposed on the inhomogeneities:
 \be\label{9823ij1298}
 \eta_{r+1-\ell}=(\eta_\ell)^{-1}\qquad\qquad(\ell=1,2,\ldots,r)\ .
 \ee
 Then the matrix elements of the generator $\hat{\cal P}$ are given by
  \be\label{jkas981jhbdf}
 (\hat{\cal P})^{b_Nb_{N-1}\ldots b_1}_{a_Na_{N-1}\ldots a_1}=
\delta_{a_N}^{b_1}\,\delta_{a_{N-1}}^{b_2}\ldots \delta_{a_1}^{b_N}\  \prod_{i=1}^N\eta_i^{\frac{1}{2} a_i}
 \ee
 and its adjoint action on the local spin operators  is described as
 \be\label{Pdef1a}
\hat{{\cal P}}\,\sigma^{{{\scriptscriptstyle A}}}_i\,
\hat{{\cal P}}=\big(\eta_{\leng+1-i}\big)^{+\frac{1}{2}\sigma_{\leng+1-i}^z}\,\sigma^{{{\scriptscriptstyle A}}}_{\leng+1-i}\,
\big(\eta_{\leng+1-i}\big)^{-\frac{1}{2}\sigma_{\leng+1-i}^z}\,\ 
\ \  (\,A=x,y,z\,;\quad i=1,\ldots, \leng\,)\ .
\ee
In turn, the operator
 for the ${\cal C}$ conjugation, such that
 \be\label{Cact}
{\hat {\cal C}}\, \sigma_i^\pm\,{\hat {\cal C}}= \eta_i^{\mp 1}\,\sigma_i^\mp\ ,\qquad\qquad
 {\hat {\cal C}}\, \sigma_i^z\,{\hat {\cal C}} =-\sigma_i^z\qquad\qquad   (\,i=1,\ldots, \leng\,)\,,
 \ee 
 is defined to be 
  \be\label{jkas981jhbdfB}
  \hat{{\cal C}}=
\prod_{i=1}^N\,(\eta_i)^{\frac{1}{2}\sigma^z_i}\ \sigma^x_i\ .
 \ee
Thus introduced,  $\hat{\cal C}$ and $\hat{\cal P}$ are involutions and it  is possible to show  that 
 \be\label{n23iu21jhbnbvasqw}
 {\hat {\cal C}} \,{\mathbb T}(\zeta\,|\,\omega)\, {\hat {\cal C}}
={\mathbb T}(\zeta\,|\,\omega^{-1})\,,\qquad\qquad\qquad
{\hat {\cal P}}\,{{\mathbb T}}(\zeta\,|\,{\omega})\, {\hat {\cal P}}=\zeta^N\ 
{{\mathbb T}}(\zeta^{-1}\,|\,{\omega^{-1}})\, .
 \ee
This implies that the model is invariant with respect to both the ${\cal C}$ and ${\cal P}$ conjugations  
when $\omega^2=1$. For  general quasi-periodic boundary conditions,  only  the ${\cal CP}$ 
transformation is a symmetry of the inhomogeneous six-vertex model and the associated spin chain:
\be\label{ask7asdasd832uhj}
\big[\hat{\cal C}\hat{\cal P},\mathbb{H}\big]=0\, .
\ee
At the same time
 \be
 \hat{{\cal C}}\hat{{\cal P}}\,\mathbb{H}^{(\ell)}\,\hat{{\cal C}}\hat{{\cal P}}\ =\ 
\mathbb{H}^{(r-\ell+1)} \ .
 \ee
Notice that ${\cal \hat{C}\hat{P}}$, as well as $\hat{{\cal T}}$, do not commute with the generator of the ${\rm U}(1)$ transformation
\be\label{kjas8912jh36721}
\hat{{\cal C}}\hat{{\cal P}}\,\mathbb{S}^z\hat{{\cal C}}\hat{{\cal P}}=\hat{{\cal T}}\,\mathbb{S}^z\hat{{\cal T}}=-\mathbb{S}^z\ .
\ee
 \medskip
 
 Finally, we fix the values of the inhomogeneities as
 \be\label{kas98jhsd}
 \eta_j=(-1)^r\,\re^{\frac{\ri\pi}{r}(2j-1)}\qquad\qquad (j=1,2,\ldots,N)\, ,
 \ee
 which is consistent with all previous requirements \eqref{kjash3ghgds},\,\eqref{askj8912},\,\eqref{9823ij1298}
 and also ensures the normalization condition \eqref{jksa891hj32} is  obeyed.
 The corresponding two-dimensional classical statistical system is known as the 
 ${\cal Z}_r$-invariant inhomogeneous six-vertex model, while the associated quantum spin chain
 is the  ${\cal Z}_r$-invariant inhomogeneous XXZ spin-$\frac{1}{2}$ chain. 
These names reflect the presence of an additional global ${\cal Z}_r$ symmetry.
The generator of this symmetry,
\bea
\hat{{\cal D}}\, : \ \ \ \ \ \ \hat{\cal D}^r={\hat{\mathsf{1}}}\,,
\eea
acts on the one-row transfer-matrix and Hamiltonians as
\be\label{kjas7821ghgh32}
\hat{{\cal D}}\ 
{{\mathbb T}}(\zeta)\ \hat{{\cal D}}^{-1}=
{{\mathbb T}}\big( \re^{-\frac{2\pi\ri}{r}}\zeta\big)\,,\qquad\qquad
\hat{{\cal D}}\,\mathbb{H}^{(\ell)}\,\hat{{\cal D}}^{-1}=\mathbb{H}^{(\ell-1)}\qquad \qquad(\ell\sim\ell+r)
\ee
and hence, as  follows from the definitions \eqref{rrowaosdfh18792} and \eqref{kasj89h21},
\be
\big[\hat{\cal D},\mathbb{T}^{{\scriptscriptstyle(r{\textrm -}{\rm row})}}(\zeta)\big]=\big[\hat{\cal D},\mathbb{H}\big]=0\, .
\ee
 The adjoint action of $\hat{\cal D}$ on the local spin operators $\sigma^{\scriptscriptstyle A}_i$ is highly non-trivial.
 For the case $r=2$, the explicit formula is presented in ref.\cite{Bazhanov:2020new}, see eq.\,(8.5) and below therein,
 while the matrix $\hat{\cal D}\in{\rm End}(\mathscr{V}_N)$ for general values of the integer $r$ is given in  eq.\,(7.2) in that paper.
 \medskip
 
For the model with ${\cal Z}_r$ symmetry  there is an important interplay between the ${\cal Z}_r$
 transformation and the one-site translation. 
 Namely, with the inhomogeneities as in \eqref{kas98jhsd}, formula \eqref{Kact1a}, describing
 the adjoint action of the one-site translation operator on the one-row transfer-matrix, simplifies and it is easy to see that
 \be\label{kjas89jh32aaa}
 \hat{{\cal K}}\ 
{{\mathbb T}}(\zeta)\ \hat{{\cal K}}^{-1}=
{{\mathbb T}}\big( \re^{+\frac{2\pi\ri}{r}}\zeta\big)\,, \qquad \qquad  \hat{\cal K}\,\mathbb{H}^{(\ell)}\,\hat{\cal K}^{-1}=\mathbb{H}^{(\ell+1)}\qquad \qquad(\ell\sim\ell+r)
 \ee
 (to be compared with eq.\,\eqref{kjas7821ghgh32}). In turn,
\be\label{nsdjhhsagh67hg32}
 \big[\hat{\cal K},\mathbb{T}^{{\scriptscriptstyle(r{\textrm -}{\rm row})}}(\zeta)\big]=0\,,\qquad\qquad  \big[\hat{\cal K},\mathbb{H}\big]=0\,.
\ee
This way, the one-site translation is a  symmetry of 
 the ${\cal Z}_r$-invariant classical statistical system/quantum spin chain.
 As an immediate consequence, 
  the so-called quasi-shift operators,
 \be
 \mathbb{K}^{(\ell)}=\hat{\cal K}^\ell\,\hat{\cal D}\,\hat{\cal K}^{1-\ell}\qquad\qquad (\ell=1,2,\ldots,r)\,,
 \ee
belong to the commuting family 
 \be\label{kjasjhgh2389786712}
 \big[ \mathbb{K}^{(\ell)},\mathbb{T}(\zeta)\big]=0\ .
 \ee
 \medskip
 
 The interplay between  the ${\cal Z}_r$ transformation and the one-site translation with the other global symmetries is described by the following relations
 \bea\label{zsym2}
\begin{array}{lcllcc}
\hat{{\cal C}}\hat{{\cal P}}\,\hat{{\cal D}}\,
\hat{{\cal C}}\hat{{\cal P}}&=&\hat{{\cal D}}^{-1}\ ,\qquad\qquad\qquad
&
\hat{{\cal T}}\,\hat{{\cal D}}\,\hat{{\cal T}}&=&\hat{{\cal D}}\\[0.2cm]
\hat{{\cal C}}\hat{{\cal P}}\,\hat{{\cal K}}\,
\hat{{\cal C}}\hat{{\cal P}}&=&\hat{{\cal K}}^{-1}\ ,
&
\hat{{\cal T}}\,\hat{{\cal K}}\,\hat{{\cal T}}&=&\hat{{\cal K}}
\end{array}
\eea
and
\be
\big[\,\hat{{\cal D}}\,,\,\mathbb{S}^z\,\big]=\big[\,\hat{{\cal K}}\,,\,\mathbb{S}^z\,\big]=0\,.
\ee
 \medskip
 
In the presence of  ${\cal Z}_r$
 invariance, instead of the operators $\mathbb{H}^{(\ell)}$ it is convenient to focus on their discrete Fourier transform
defined by
\bea\label{2389hjdsghjksal}
{\widetilde {\mathbb H}}^{(a)}=\sum_{\ell=1}^r\re^{\frac{2\pi\ri}{r}a\ell}\,{\mathbb  H}^{(\ell)}\qquad\qquad (a=1,2,\ldots,r-1)
\eea
and
\be\label{kjas78hghds}
\widetilde{\mathbb{H}}^{(0)}=\widetilde{\mathbb{H}}^{(r)}=\mathbb{H}\ .
\ee
The symmetry transformations act on ${\widetilde {\mathbb H}}^{(a)}$ as
\begin{subequations}\label{nbbnvchjs732hjdAAA}
\bea\label{nbbnvchjs732hjd}
&&\hat{{\cal C}}\hat{{\cal P}}\,{\widetilde{\mathbb{H}}}^{(a)}\,
\hat{{\cal C}}\hat{{\cal P}}=\re^{\frac{2\pi\ri }{r}a}\ {\widetilde {\mathbb{H}}}^{(r-a)}\,,\qquad\qquad\hat{{\cal T}}\,{\widetilde{\mathbb{H}}}^{(a)}\,
\hat{{\cal T}}={\widetilde {\mathbb{H}}}^{(r-a)}\\[0.2cm]\label{nbbnvchjs732hjdA}
&&\hat{{\cal D}}\,{\widetilde {\mathbb{H}}}^{(a)}\,\hat{{\cal D}}^{-1}=\re^{\frac{2\pi\ri}{r}a}\ {\widetilde {\mathbb{H}}}^{(a)}\,,\qquad\qquad\ \, 
\hat{{\cal K}}\,{\widetilde {\mathbb{H}}}^{(a)}\,\hat{{\cal K}}^{-1}=\re^{-\frac{2\pi\ri}{r}a}\ {\widetilde {\mathbb{H}}}^{(a)}\ .\label{nbbnvchjs732hjdB}
\eea
\end{subequations}
It follows from formula \eqref{Helldef2} that all of the operators  $\widetilde{\mathbb{H}}^{(a)}$ can be written in the form
\be\label{Helldef3}
\widetilde{\mathbb{H}}^{(a)}=
\sum_{m=0}^{\frac{N}{r}-1}\ \mathbb{K}^m\,{\widetilde{\mathsf{M}}}^{(a)}\, \mathbb{K}^{-m}
\ee
with
\be\label{iisusau}
{\widetilde{\mathsf{M}}}^{(a)}=\sum_{\ell=1}^r\re^{\frac{2\pi\ri}{r}a\ell}\, {\hat {\cal K}}^{\ell-1} \,{\hat {{\mathsf{M}}}}^{(1)}\, {\hat {\cal K}}^{1-\ell}\,.
\ee
Here  we used   ${\hat {\mathsf{M}}}^{(\ell)}=\hat{\cal K}^{\ell-1}\,{\hat {\mathsf{M}}}^{(1)}\,\hat{\cal K}^{1-\ell}$ -- a simple consequence of the relation \eqref{kjas89jh32aaa}.
Since    ${\hat {\mathsf{M}}^{(1)}}$
 acts non-trivially
on sites $1,2,\ldots,r+1$ of the lattice,
$\big\{{\widetilde{\mathsf{M}}}^{(a)}\big\}_{a=0}^{r-1}$ are also  local lattice operators  but acting on $2r$ adjacent sites. 
For the Hamiltonian   of the ${\cal Z}_r$-invariant inhomogeneous XXZ spin-$\frac{1}{2}$ chain,
 setting 
$a=0$ in formula \eqref{Helldef3} and combining it with  \eqref{iisusau}  yields
\be\label{sakj32ughfd}
{\mathbb{H}}= \sum_{i=0}^{N-1} \hat{\cal K}^i\,{\hat {\mathsf{M}}}^{(1)}\, \hat{\cal K}^{-i}\ .
\ee
This  makes manifest the invariance of $\mathbb{H}$  with respect to the one-site translations, see eq.\,\eqref{nsdjhhsagh67hg32}.

\medskip
It should be pointed out that the density ${\hat \M}^{(1)}$ entering formula \eqref{Helldef2} is not unique: it can be modified by
adding ``total differences'',
\begin{equation}
{\hat \M}^{(1)}\ \mapsto\ {\hat \M}^{(1)}+{\hat \Om}-{\mathbb K}\,{\hat \Om}\,{\mathbb K}^{-1}\,,
\end{equation}
which leave $\Hb^{(1)}$, and hence the operators $\widetilde{\Hb}^{(a)}$ \eqref{Helldef3}  unchanged. Notice that the above
transformation involves the $r$-site translation operator ${\mathbb K}\equiv \hat{\cal K}^r$. Adding a one-site difference,
${\hat \M}^{(1)}\mapsto {\hat \M}^{(1)}+ {\hat \Om}-\Kh\,{\hat \Om}\,\Kh^{-1}$, would not affect  the  Hamiltonian of the 
${\cal Z}_r$-invariant spin chain \eqref{sakj32ughfd}, but it changes $\Hb^{(1)}$. 
There is a canonical choice
for the density ${\hat \M}^{(1)}$. Namely, one expands the operator $\Hb^{(1)}$ \eqref{Helldef2}  in monomials in $\{\I,\sigma^z_i,\sigma^\pm_i\}$, translates each monomial by a
multiple of $r$ sites so that its leftmost non-trivial site is one of $\{1,2,\dots,r\}$, adds them all up and
divides the result by $N/r$ (every monomial of ${\hat \M}^{(1)}$ occurs $N/r$ times in $\Hb^{(1)}$). The density obtained in
this way acts  non-trivially on the sites $1,\dots,r+1$ and is uniquely determined by $\Hb^{(1)}$. 
It is convenient to perform a similarity transformation with
the matrix
\be\label{jauaua}
\hat{\mathsf{V}}=\prod_{m=1}^N\re^{-\frac{\ri\pi}{2r}\,m\sigma^z_m}\ ,
\ee
which leads to a simpler expression   for ${\hat \M}^{(1)}$.
It turns out that
\be\label{askj23b}
\hat{\mathsf{V}}\, {\hat {\mathsf{M}}}^{(1)}\, \hat{\mathsf{V}}^{-1}=
\frac{r}{2}\cot(r\gamma)\,{\hat{\mathsf{1}}} +
\frac{r\sin(\gamma)}{\sin^2 (r\gamma)}\ 
\sum_{\mathcal O}x_{\mathcal O}\,\Big(\mathcal O+(-1)^{n_z(\mathcal O)}{\mathcal O}^{\rm T}\Big)\,.
\ee
Here the sum is performed over the real matrices  $({\cal O}={\cal O}^*)$, which are  monomials in the  real
 matrices $\sigma^\pm_i$ and $\sigma_i^z$ with $i=1,\ldots,r+1$. Matrix transposition has been denoted by 
 ``${\scriptstyle{\rm T}}$''.
The integer
$n_z({\cal O})$ stands for the number of $\sigma^z$ Pauli matrices appearing in the monomial ${\cal O}$. 
The general structure \eqref{askj23b} holds true for  any $r=1,2,\ldots$ and is a manifestation of  
${\cal C}$-invariance of the periodic spin chain (such boundary conditions can be assumed, without loss of generality, for the calculation of ${\hat {\mathsf{M}}}^{(1)}$).
Due to the ${\cal T}$-invariance, all the coefficients $x_{\mathcal O}$  are real-valued functions of the anisotropy parameter.
Furthermore, they are  entire, $2\pi$-periodic in  $\gamma$, and are of  the general form
\begin{equation}\label{ksajjh23jbd}
x_{\mathcal O}(\gamma)=x\ s^{j}c^{m}\, \prod_{k=1}^{[\frac{r-1}{2}]} (d_k)^{n_k}\, , 
\end{equation}
where
\begin{equation}\label{23j87hnjjksa}
s=\sin(\gamma),\qquad c=\cos(\gamma)\,,
\qquad  d_k=
-4 \sin\big(\gamma +\tfrac{k\pi }{r}\big) \sin\big(\gamma -\tfrac{k\pi }{r}\big)
\end{equation}
and $j\in\{0,\dots,r+1\}$, $m\in\{0,\dots,r-1\}$, $n_k\in\{ 0,1,2\}$. 
The $\gamma$-independent 
number $x$  belongs to   the field  ${\mathbb Q}\big(\!\cos(\frac{2\pi}{L})\big)$ with $L$ being  
the  least common multiple of $2r$ and $4$. Also, the integers $j$ in \eqref{ksajjh23jbd} and $n_z({\cal O})$ from \eqref{askj23b}
have the same parity, i.e.,
\be\label{hsaysat}
j=n_z({\cal O})\qquad {\rm mod}\ 2\, .
\ee
As a result,
\be
\big(\mathbb{H}\,|_{\gamma}\big)^\dag=-\mathbb{H}\,|_{\gamma\to-\gamma} \, ,
\ee
where the dagger stands for the usual matrix Hermitian conjugation.
Keeping only  a few  of the simplest terms in the sum in \eqref{askj23b} gives
\be
\hat{\mathsf{V}}\, {\hat {\mathsf{M}}}^{(1)}\, \hat{\mathsf{V}}^{-1}=
\frac{r}{2}\cot(r\gamma)\,{\hat{\mathsf{1}}} \\[0.1in]
+\,\frac{r\sin(\gamma)}{\sin^2 (r\gamma)}\ \bigg( r\cos^{r-1}(\gamma) \big(\sigma^+_1\sigma^-_{r+1}+\sigma^-_1\sigma^+_{r+1}\big)-\frac{r}{2}\ \cos(\gamma)\ \sigma^z_1\sigma^z_{r+1}+\ldots\bigg)\, .
\ee
Further explanations concerning  formula \eqref{askj23b}, along with 
the explicit form of the coefficients $x_{\mathcal O}$  for $r=5$, can be found in Appendix \ref{AppA}. 
\medskip

One can show that the Hamiltonian density ${\hat {\mathsf M}}^{(1)}$ at $\gamma$ and $\gamma+\pi$ is related by a similarity transformation:
\be
{\hat {\mathsf{M}}}^{(1)}\big|_{\gamma\to\gamma+\pi}
=
\hat{\mathsf{W}}\,{\hat {\mathsf{M}}}^{(1)}\,\hat{\mathsf{W}}^{-1}\ ,
\ee
where
\bea
\hat{\mathsf{W}}=\prod_{m=0}^{[\frac{N-1}{2}]}\re^{\frac{\ri\pi}{2}\sigma^z_{2m+1}}\,.
\eea
Thus, without loss of generality, we can restrict the anisotropy parameter to the interval $\gamma\in(0,\pi)$. Furthermore,
\bea
{\mathbb H}\,|_{\gamma\to\pi-\gamma}
=
-\hat{\mathsf{W}}\hat{\mathsf{X}}\ 
{\mathbb H}\,|_{\gamma}\,
(\hat{\mathsf{W}}\hat{\mathsf{X}})^{-1}\,,
\eea
where the matrix $\hat{\mathsf{X}}$ is defined by formula (6.12) of ref.~\cite{Bazhanov:2020new}. Consequently the energy spectrum at $\pi-\gamma$ is obtained from that at $\gamma$ by reversing the sign of every energy.
Finally, we note that the action of the
 matrix Hermitian conjugation on the Hamiltonian can be described using the  matrix $\hat{\mathsf{X}}=\hat{\mathsf{X}}^{\dagger}$:
\be\label{asmnh2bvs}
\mathbb{H}^\dag=\hat{\mathsf{X}}\,\mathbb{H}\,\hat{\mathsf{X}}^{-1}\ .
\ee

 \section{Ground-state sector of  ${\cal Z}_r$-invariant spin chain\label{sec3}}
 Some general insights concerning
 the energy spectrum for the ${\cal Z}_r$-invariant inhomogeneous XXZ spin-$\frac{1}{2}$ chain subject to the quasi-periodic
 boundary conditions  follow from the global symmetries of the model. First of all, we note that the generators of the ${\cal CP}$ and ${\cal T}$ transformations do not
 commute with the $z$-projection of the total spin operator, see eq.\,\eqref{kjas8912jh36721}. Nevertheless, the sector of the theory where $\mathbb{S}^z$ takes the value zero,
occurring for the spin chain with an even number of lattice sites,
 is both ${\cal C}{\cal P}$ and  ${\cal T}$  invariant and  will be the main focus of our analysis. 
The  discussion presented below is informed by a  numerical study of the spin chain with
$r=3,\ldots,8$  and
  \bea
 N=0 \mod 2r\,.
 \eea
When performing the exact  diagonalization of the spin chain Hamiltonian,  we considered various values of $\gamma\in(0,\pi)$  and  system sizes 
up to $N = 30$, which is the maximal number of lattice sites our computational resources could comfortably handle.
Evidence for spontaneous symmetry breaking is presented only for $r=5$ and $\gamma\in(\frac{\pi}{5},\frac{2\pi}{5})$,
and was obtained by means of the Bethe Ansatz approach as described in Sec.\,\ref{sec4}.

\subsection{Ground-state degeneracy  for periodic chain \label{askjh23jbd}
with  $ N=0 \mod 2r$}

For $r>1$, the Hamiltonian $\mathbb{H}$ \eqref{sakj32ughfd} is
not Hermitian with respect to the standard matrix Hermitian conjugation, see eq.\,\eqref{asmnh2bvs}. 
Nevertheless, it was  observed to be diagonalizable at least for generic $\gamma$, i.e.,
no non-trivial Jordan blocks occur in the Jordan decomposition. Moreover, we
 found that the eigenvalues of $\mathbb{H}$ are either real or form complex conjugate pairs. This is  explained by the presence of
time-reversal symmetry in the system.  The eigenvalues can be ordered according to their real part. 
The states with the lowest real part of the energy in the sector with given value of the $z$-projection of the
total spin operator will be referred to as vacuum states. The lowest vacuum energy  (ground-state energy) occurs in the sector with 
$S^z=0$, and was 
always  found to be real for the spin chain for $N$ divisible by $2r$ and 
 periodic boundary conditions imposed, i.e., $\omega^2=\re^{2\pi\ri{\tt k}}=1$ in eq.\,\eqref{asnb123bnv12idfs}
(for even $r$ and $N$ divisible by $r$ this  does not hold true in general).

\smallskip

\begin{figure}[p]
\scalebox{0.75}{\input{ed_sigmaN_r3_k0.tex}}\par\vspace{0mm}
\scalebox{0.75}{\input{ed_sigmaN_r4_k0.tex}}\par\vspace{-2mm}
\scalebox{0.75}{\input{ed_sigmaN_r5_k0.tex}}\par\vspace{-1mm}
\scalebox{0.75}{\input{ed_sigmaN_r6_k0.tex}}\par
\caption{\small%
Presented is the ground-state degeneracy of the ${\cal Z}_r$-invariant inhomogeneous XXZ spin-$\frac{1}{2}$ chain 
with periodic boundary conditions imposed $({\tt k}=0)$ for $\gamma/\pi\in(0,1)$
and $r=3,4,5,6$ (from top to bottom). Listed alongside is  the
  eigenvalue of the $r$-site
translation operator \eqref{n238712hgvblas} in the  ground-state sector. The superscripts in the notation of the domains  $\Sigma_i$
of the anisotropy parameter  with different ground-state degeneracies 
are explained in the text below eq.\,\eqref{sajhu23asdasdyghdj}. 
\label{difisds}}
\end{figure}
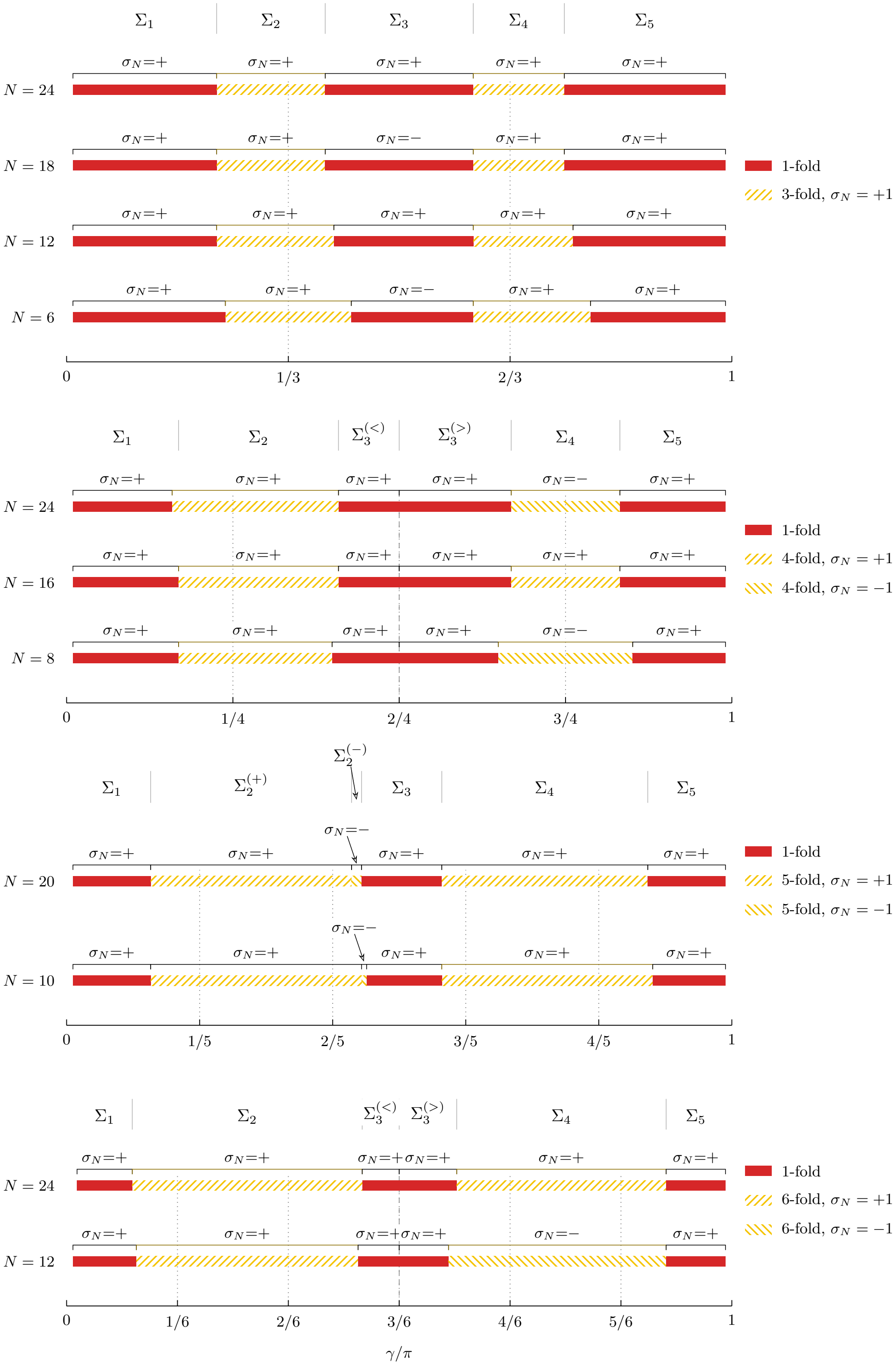

Let $\bm{\psi}_0$ be a ground state, satisfying
\bea
{\boldsymbol \psi}_0\ :\ \ \ \ \ \ {\mathbb S}^z\, {\boldsymbol \psi}_0=0\,,\qquad
{ \mathbb{H}}\, {\boldsymbol \psi}_0={\cal E}_{{\boldsymbol \psi}_0}\, {\boldsymbol \psi}_0\ ,\ \ \ \ \ \ \ \  \  \ \Im m\big({\cal E}_{{\boldsymbol \psi}_0}\big)=0\,.
\eea
It is invariant under translations by $r$ lattice sites:
\be\label{n238712hgvblas}
{\mathbb K}\,{\boldsymbol \psi}_0= \sigma_{\scriptscriptstyle\! N}\, {\boldsymbol \psi}_0\,.
\ee
Since the ground-state sector must be ${\cal CP}$-invariant and $\hat{\cal C}\hat{\cal P}\,\mathbb{K}\,\hat{\cal C}\hat{\cal P}=\mathbb{K}^{-1}$
(see eq.\,\eqref{zsym2}) it follows that 
$\sigma_{\scriptscriptstyle\! N}=\pm1$ is a sign factor that
generally  depends  on $N$.
For the spin chain with periodic boundary conditions,   in all cases that were numerically explored,  the ground-state energy was observed to be
either non-degenerate or $r$-fold degenerate. The ground-state degeneracy depends on the number of lattice sites $N$ and the anisotropy parameter $\gamma$.
The panels of Fig.~\ref{difisds} show the ground-state degeneracy  for $\gamma\in(0,\pi)$, $r=3,\ldots,6$ and different $N$. The corresponding  
eigenvalues of the $r$-site translation operator   $\sigma_{\scriptscriptstyle\! N}=\pm1$  \eqref{n238712hgvblas} are also indicated. 
Some details of the numerical procedure are described in Appendix \ref{app:numerics}.

\smallskip

An inspection of Fig.\,\ref{difisds} reveals that the interval $\gamma\in(0,\pi)$ is split into five segments, 
denoted as $\Sigma_1,\ldots,\Sigma_5$ in order of increasing $\gamma$. The odd numbered segments,
coloured in red,  are the domains  of the anisotropy parameter, where the ground state is a singlet. 
In this case  the sign factor $\sigma_{\scriptscriptstyle\! N}$ can be uniformly described as
\be\label{2n3bv4v32}
\sigma_{\scriptscriptstyle\! N}=(-1)^{\frac{N}{2}A}\qquad\qquad\qquad \big(\gamma\in\Sigma_1\cup\Sigma_3\cup\Sigma_5\big)\ .
\ee
Here and below  the integer part of $\frac{r\gamma}{\pi}$ will be denoted by
\be
A=\Big[\frac{r\gamma}{\pi}\Big]\ .
\ee
If the ground state $\bm{\psi}_0$ is non-degenerate, it must be invariant
with respect to all the global symmetries, in particular, the one-site translation. 
Then
 eqs.\,\eqref{n238712hgvblas},\,\eqref{2n3bv4v32}  can be replaced by the stronger condition
 \be\label{sajhu23asdasdyghdj}
  \hat{\cal  K}\,{\boldsymbol \psi}_0= (-1)^{\frac{N}{2r}A} \,{\boldsymbol \psi}_0\qquad\qquad\qquad \big(\gamma\in\Sigma_1\cup\Sigma_3\cup\Sigma_5\big)\ .
 \ee
For even $r$ and  $\frac{N}{2r}$  an odd integer, 
the eigenvalue of $ \hat{\cal  K}$ switches sign at $\gamma=\frac{\pi}{2}\in\Sigma_3$.
This suggests to split  the interval $\Sigma_3$  into two subintervals
$\Sigma_3^{(<)}$ and $\Sigma_3^{(>)}$ with $\gamma<\frac{\pi}{2}$ and $\gamma>\frac{\pi}{2}$, respectively.
It is  expected that
 the system develops different types of critical behaviour in these two subdomains of $\Sigma_3$, even though the ground state is a singlet in both. 
Such a phenomenon 
was found to occur for the model with $r=2$ \cite{Jacobsen:2005xz,IJS2}. 
In that case the ground state turns out to be a singlet for any $\gamma\in(0,\pi)$ and there are two different  critical regimes
as $\gamma\in(0,\frac{\pi}{2})$ and  $\gamma\in(\frac{\pi}{2},\pi)$.

 \medskip
The values of $\gamma$ separating the domains with distinct ground state degeneracies
  depend  only weakly on the size of the system.  
Though the numerical data is available for small $N$, 
one may expect that none of the  intervals $\Sigma_i$ shrink to zero width as $N\to\infty$.
This scenario would
 impose some restrictions on the applicability of the results presented in refs.~\cite{Kotousov:2021vih,Kotousov:2023zps,Kotousov:2025stk}. In those works, it was claimed that the ground state is a singlet for
 $\gamma\in(0,\frac{\pi}{r})$,
$\gamma \in\big(\pi(1-\frac{1}{r}),\pi\big) $ and $\gamma\in\big(\frac{\pi}{2}(1-\frac{1}{r}),\frac{\pi}{2}(1+\frac{1}{r})\big)$
for odd $r$. To correct the statement, these segments should be replaced by the smaller domains. The latter, for $r=3,\ldots,6$,
are the $N\to\infty$ limit  of $\Sigma_1\subset (0,\frac{\pi}{r})$, $ \Sigma_5\subset \big(\pi(1-\frac{1}{r}),\pi\big) $ and $\Sigma_3\subset \big(\frac{\pi}{2}(1-\frac{1}{r}),\frac{\pi}{2}(1+\frac{1}{r})\big)$ with $r$ odd
in the last case. 
Despite the possible erroneous assertion made in refs.~\cite{Kotousov:2021vih,Kotousov:2023zps,Kotousov:2025stk},
their  results  remain valid throughout the full intervals of length $\frac{\pi}{r}$, provided they are
understood with a certain qualification. Namely, they should be interpreted as describing the scaling limit for a certain class of states 
defined with respect to a reference state, which is
the {non-degenerate} state with the lowest energy.
\medskip

When the ground state is $r$-fold degenerate with $\gamma\in\Sigma_2$ and $3\leq r\leq 6$, 
the eigenvalue of the $r$-site translation operator has  been found to be $\sigma_{\scriptscriptstyle\! N}=+1$.
The only exception occurs for the case $r=5$.
 Then the interval $\Sigma_2$ should be split into two subdomains $\Sigma_2^{(+)}$ and $\Sigma_2^{(-)}$
 in accordance with the value of $\sigma_{\scriptscriptstyle\! N}$. The change in sign signals the occurrence of a level crossing phenomenon
of two different $r$-fold degenerate states. Again, the possibility that the model  exhibits different types of universal behaviour for 
 $\gamma\in\Sigma_2^{(+)}$
and $\gamma\in\Sigma_2^{(-)}$ needs to be taken into account. In this work, we  investigate in detail the domain
 $\gamma\in(\frac{\pi}{5},\frac{2\pi}{5})$, which is fully contained in $\Sigma_2^{(+)}$.
\medskip

The sign factor $\sigma_{\scriptscriptstyle\!N}$ remains the same
 for  $\gamma\in\Sigma_4$   when $r\le 6$.
For odd $r$, one has  $\sigma_{\scriptscriptstyle\!N}=+1$, while if 
$r$ is even it depends on $N$ as
$\sigma_{\scriptscriptstyle\!N}=(-1)^{\frac{N}{2r}}$.
In the latter case the   question arises of whether the vacuum multiplets  obtained through the $N\to\infty$
limit of the spin chain with $\frac{N}{2r}$ even and $\frac{N}{2r}$ odd should be identified or treated as distinct.
\medskip

We  also performed a direct diagonalization of the Hamiltonian for $r=7,8$ 
with the system size $N=2r$.
Most of the properties discussed above remain unchanged:

\begin{enumerate}

\item[$(i)$] The interval 
$(0,\pi)$ for the anisotropy parameter
is   split into five segments distinguished by the degeneracy of the ground state:
\be
(0,\pi)=\bigcup_{i=1}^5\Sigma_i\ \qquad\qquad \big(r\ge 3\big)\ .
\ee

\item[$(ii)$]
The  eigenvalue of the $r$-site translation operator \eqref{n238712hgvblas} is given by $\sigma_{\scriptscriptstyle\!N}=+1$  for $\gamma\in\Sigma_1,\Sigma_5$.

\item [$(iii)$]
For even $r$, the interval $\Sigma_3$ splits at $\gamma=\frac{\pi}{2}$ into two subintervals:
\be
\Sigma_3=\Sigma_3^{(<)}\cup\Sigma_3^{(>)}\qquad\qquad ( r-\text{ even})\,.
\ee
This subdivision is dictated by the eigenvalue of the one-site translation operator \eqref{sajhu23asdasdyghdj}, whereas $\sigma_{\scriptscriptstyle\!N}=+1$ for $\gamma\in\Sigma_3$.
In the case of odd $r$, on the other hand, the eigenvalue of the $r$-site translation operator is 
$\sigma_{\scriptscriptstyle\!N}=(-1)^{\frac{r-1}{2} \frac{N}{2}}$ throughout $\Sigma_3$.

\item[$(iv)$] The segment $\Sigma_2$ for odd $r\ge 5$   breaks up into two subsegments $\Sigma_2^{(+)}$ and $\Sigma_2^{(-)}$, where 
 $\sigma_{\scriptscriptstyle\!N}=+1$ and   $\sigma_{\scriptscriptstyle\!N}=-1$, respectively.
The subdomain $\Sigma_2^{(+)}$   fully
contains the interval $(\frac{\pi}{r},\frac{2\pi}{r})$,
\be
\Sigma_2=\Sigma_2^{(+)}\cup\Sigma_2^{(-)}\,,\qquad\qquad (\tfrac{\pi}{r},\tfrac{2\pi}{r})\subset \Sigma_2^{(+)}\qquad\qquad \big(r\ge 5\,,\ \ r-{\rm odd}\big)\, .
\ee

\item[$(v)$] A new qualitative feature  emerges for $r=7$: in addition to $\Sigma_2$, the domain $\Sigma_4$ is  also split
into two segments  as
\be
\Sigma_4=\Sigma^{(+)}_4\cup\Sigma^{(-)}_4\qquad\qquad \big(r\ge 7\,,\ \ r-{\rm odd}\big)\ .
\ee
\end{enumerate}

\smallskip
Finally, the numerical analysis reveals that the Jordan decomposition of the 
$2^N\times 2^N$ dimensional matrix
 $\sin^2(r\gamma)\,\mathbb{H}$ contains nontrivial Jordan blocks whenever the anisotropy parameter takes one of the values $\gamma=\frac{A}{r} \pi$ with $A=1,2,\ldots,r-1$
and  $N/r=2,3,\ldots\ $.

\subsection{Ground-state sector in the case of $r$-fold degeneracy}
For the $r$-dimensional  ground-state  sector, we introduce the basis which diagonalizes 
all the members  of the commuting family via a condition 
involving the operators ${\widetilde{\mathbb{H}}}^{(a)}$ \eqref{2389hjdsghjksal}. It is worth keeping in mind that such vacua
are not eigenstates of the one-site translation operator  $\hat{\cal K}$, though it commutes with the Hamiltonian. 
Among the basis states we choose a particular vacuum $\bm{\psi}_0$, 
\be\label{9832uy1B}
{\widetilde {\mathbb{H}}}^{(a)}\,  {\boldsymbol \psi}_0={\widetilde {\cal E}}^{({a})}\,  {\boldsymbol \psi}_0\ \qquad\qquad (a=0,1,2,\ldots,r-1)\,,
\ee
which for odd $r$ is specified by the extra requirement of
${\cal CP}$ invariance:
\be\label{jk87932hjjhsd} 
\hat{\cal C}\hat{\cal P}{\boldsymbol \psi}_0=c_{\scriptscriptstyle\! N}\bm{\psi}_0\qquad\qquad (r - {\rm odd})\, .
\ee 
Since $\hat{\cal C}\hat{\cal P}$ is an involution, its eigenvalues are   $\pm1$. 
For even $r$, none of the common eigenstates of the operators
 $\widetilde{\mathbb{H}}^{(a)}$ turn out to be    ${\cal CP}$-invariant 
in all the cases  that were considered. 
Instead of imposing the condition \eqref{jk87932hjjhsd}, $\bm{\psi}_0$ can be introduced as one of the two common eigenstates of 
${\widetilde {\mathbb{H}}}^{(a)}$ \eqref{9832uy1B}  such that
\be\label{k23j54nbfk}
\hat{\cal C}\hat{\cal P}\hat{\cal K}\,{\bm\psi}_0=c_{\scriptscriptstyle\! N}\,{\bm\psi}_0\ \qquad\qquad (r-{\rm even})\ .
\ee
It follows from eq.\,\eqref{zsym2} that the operator $\hat{\cal C}\hat{\cal P}\hat{\cal K}$ is an involution and hence $c_{\scriptscriptstyle\! N}=\pm1$.
Under the replacement $\boldsymbol\psi_0\mapsto\hat{\mathcal K}^{\frac{r}{2}}\,\boldsymbol\psi_0$ the sign factor transforms as
$ c_{\scriptscriptstyle\! N}\mapsto \sigma_{\scriptscriptstyle\! N} \,c_{\scriptscriptstyle\! N} $. Thus for 
 $\sigma_{\scriptscriptstyle\! N}=+1$
the sign  $ c_{\scriptscriptstyle\! N}$  is an intrinsic characteristic of the ground-state sector, playing the role of  the sign factor in \eqref{jk87932hjjhsd}, applicable for odd $r$.
If $ \sigma_{\scriptscriptstyle\! N} =-1$, we will set $ c_{\scriptscriptstyle\! N} =+1$.
With this convention,
we found that  for any $r=3,4,\ldots,8$ and in all of the domains of $\gamma\in(0,\pi)$ for which the ground state  is $r$-fold degenerate,\footnote{%
If the ground state  is non-degenerate,  
the condition \eqref{jk87932hjjhsd} is  satisfied for any $r$ with $c_N=+1$.
Also, it can always be arranged so that \eqref{9832uy1} holds true.}
\be\label{2387hgdgf21yh}
c_{\scriptscriptstyle\! N}=+1\ .
\ee
The ground state $\bm{\psi}_0$ is invariant with respect to the time reversal transformation and can always be chosen to satisfy
\be\label{9832uy1}
\hat{\cal T}\bm{\psi}_0=\bm{\psi}_0\ .
\ee
The above conditions  specify $\bm{\psi}_0$ up to multiplication by an overall real non-vanishing constant in the case of odd $r$ and 
even $r$ with $\sigma_{\scriptscriptstyle\!N}=-1$ (assuming that $c_{\scriptscriptstyle\!N}$ is taken to be $+1$).
For even $r$ and $\sigma_{\scriptscriptstyle\!N}=+1$, there is an extra ambiguity since one can replace
 $\bm{\psi}_0$ by $\hat{\cal K}^{\frac{r}{2}}\bm{\psi}_0$.

\medskip

Starting from the state  $\bm{\psi}_0$, a basis for the $r$-dimensional ground-state sector of $\mathbb{H}$ is obtained as
 \be\label{n23hgccvzcxas}
{\boldsymbol \psi}_0^{(m)}=\hat{\cal K}^{m}\,{\boldsymbol \psi}_0\qquad {\rm with}\qquad m=0,\ldots,r-1\ .
\ee
Since the quasi-shift operator $\mathbb{K}^{(1)}\equiv\hat{\cal K}\hat{\cal D}$ commutes with $\widetilde{\mathbb{H}}^{(a)}$ (see eq.\,\eqref{kjasjhgh2389786712}) an alternative way
of specifying the basis state is ${\hat{\cal D}}^{-m}{\boldsymbol \psi}_0$,  which differs
from ${\boldsymbol \psi}_0^{(m)}$ by an overall factor:
\be
{\boldsymbol \psi}_0^{(m)}\propto\hat{\cal D}^{-m}\,{\boldsymbol \psi}_0\ .
\ee
Thus constructed, the states satisfy
\be\label{askhg1h3gf123}
\mathbb{K}{\boldsymbol \psi}^{(m)}_0=\sigma_{\scriptscriptstyle\! N}\,{\boldsymbol \psi}^{(m)}_0
\ee
and form a common eigenbasis   of the operators ${\widetilde {\mathbb{H}}}^{(a)}$ in the ground-state  sector.
Indeed, as  follows from the commutation relations \eqref{nbbnvchjs732hjdA},
\be\label{jas78hg23gfgJJJ}
{\widetilde {\mathbb{H}}}^{(a)}\,  {\boldsymbol \psi}_0^{(m)}=\re^{\frac{2\pi\ri }{r} ma}\,{\widetilde {\cal E}}^{({a})}\,  {\boldsymbol \psi}_0^{(m)}\ .
\ee
Taking into account \eqref{9832uy1} and that
 $\hat{\cal K}$ commutes with $\hat{\cal T}$,  one may also conclude 
\be\label{aisiasasu}
\hat{\cal T}{\boldsymbol \psi}^{(m)}_0={\boldsymbol \psi}^{(m)}_0\,.
\ee
Finally,  the commutation relations \eqref{zsym2} together with the conditions \eqref{jk87932hjjhsd}-\eqref{2387hgdgf21yh}
imply 
\begin{subequations}\label{ksajdjhjhvasdasdasd1A}
 \be\label{ksajdjhjhv1A}
\hat{\cal C}\hat{\cal P}{\boldsymbol \psi}^{(m)}_0=\sigma_{\scriptscriptstyle\! N}\,{\boldsymbol \psi}^{(r-m)}_0\ \ \ 
\qquad {\rm for}\ \  m=1,\ldots, r-1\ \ {\rm and}\   {\rm odd}\ r\,,
 \ee
while
\bea\label{ksajdjhjhv1B}
&&\hat{\cal C}\hat{\cal P}{\boldsymbol \psi}_0^{(0)}={\boldsymbol \psi}^{(1)}_0\,,\qquad 
\hat{\cal C}\hat{\cal P}{\boldsymbol \psi}_0^{(1)}={\boldsymbol \psi}^{(0)}_0 \\[0.2cm]
&&\hat{\cal C}\hat{\cal P}{\boldsymbol \psi}^{(m)}_0=\sigma_{\scriptscriptstyle\! N}\,{\boldsymbol \psi}^{(r+1-m)}_0\ \ \ \   \qquad {\rm for}
\   \ m=2,3,\ldots, r-1\ \ {\rm and}\   {\rm even}\ r\,.
\nonumber
 \eea
\end{subequations}

\subsection{Evidence of spontaneous symmetry breaking}
The eigenvalues of the operators $\widetilde{\mathbb{H}}^{(a)}$ computed on the ground state $\bm{\psi}_0$ obey the relations
\bea
\big(\widetilde{\mathcal E}^{(a)}\big)^*=\widetilde{\mathcal E}^{(r-a)}
=\widetilde{\mathcal E}^{(a)}\times \begin{cases}
 \re^{-\frac{2\pi\ri }{r}a} & {\rm for} \ \ r-{\rm odd} \\[0.1cm]
 1 & {\rm for} \ \ r-{\rm even} 
\end{cases}\ .
\label{akj290jknsba}
\eea
These  can be easily derived by combining eqs.\,\eqref{jk87932hjjhsd},\,\eqref{k23j54nbfk} and  \eqref{9832uy1}  with  \eqref{nbbnvchjs732hjdAAA}.
In view of the above,  ${\widetilde {\cal E}}^{(a)}$ are expressed in terms of 
$[\frac{r}{2}]+1$ real numbers:
\bea\label{anh23gvbdj}
{\widetilde {\cal E}}^{(a)}= N\, e^{(a)}_{\scriptscriptstyle\! N}
\times \begin{cases}
(-1)^{a}\, \re^{\frac{ \pi \ri }{r} a}  & {\rm for} \ \ r-{\rm odd} \\[0.1cm]
1  & {\rm for} \ \ r-{\rm even} 
\end{cases}
\eea
with
\be\label{ashv23bvcjdf}
e^{(a)}_{\scriptscriptstyle\! N}=e^{(r-a)}_{\scriptscriptstyle\! N}=\big(e_{\scriptscriptstyle\! N}^{(a)}\big)^*\ . 
\ee
The factor $N$ has been included here for the following reason. When $a=0$, 
$\widetilde{\cal E}^{(0)}=N e_{\scriptscriptstyle\! N}^{(0)}$ coincides with the ground-state  energy ${\cal E}_{{\boldsymbol \psi}_0}$ of the ${\cal Z}_r$-invariant inhomogeneous 
XXZ spin-$\frac{1}{2}$ chain. As $N\to\infty$  it is expected that $e_{\scriptscriptstyle\! N}^{(0)}$ admits the non-trivial limit, which
coincides with the specific bulk energy:
\be\label{jdsuyjhqweio}
e_\infty=\lim_{N\to\infty} e^{(0)}_{\scriptscriptstyle\! N}\ .
\ee
Similarly, one can introduce real $e^{(a)}_\infty=e^{(r-a)}_\infty$ for   $a=1,\ldots,r-1$ through the relation
\be\label{jashg87y3bsd}
\lim_{N\to\infty}\  \frac{1}{N}\ {\widetilde {\cal E}}^{({a})}=e^{(a)}_\infty\times \begin{cases}
(-1)^a\, \re^{\frac{ \pi \ri }{r} a}  & {\rm for} \ \ r-{\rm odd} \\[0.1cm]
1  & {\rm for} \ \ r-{\rm even} 
\end{cases}\ .
\ee
Taking into account formula \eqref{jas78hg23gfgJJJ},
 the form of $\widetilde{\mathbb{H}}^{(a)}$ given in eq.\eqref{Helldef3}, and that the ground  states are invariant with respect to 
the $r$-site translations, it is easy to see that
\bea\label{kjas8732hj12}
\lim_{N\to\infty} \frac{\big\langle{\boldsymbol  \psi}^{(m)}_0\,\big|\,
 \frac{1}{r}\, {\widetilde{\mathsf{M}}}^{(a)} \,\big|\,{\boldsymbol \psi}^{(m)}_0\big\rangle}{ \big\langle{\boldsymbol  \psi}^{(m)}_0 \,\big|\,{\boldsymbol \psi}^{(m)}_0\big\rangle}=
 e^{(a)}_\infty
\times \begin{cases}
\re^{\frac{2\pi \ri  }{r} a\,(m-\frac{r-1}{2})}\   & {\rm for} \ \ r-{\rm odd} \\[0.2cm]
\re^{\frac{2\pi\ri  }{r} a m}   & {\rm for} \ \ r-{\rm even} 
\end{cases}
\ .
\eea
Here it is also assumed that the space of states $\mathscr{V}_N$ \eqref{vec1} is equipped with a certain
sesquilinear form. Since the Hamiltonian is non-Hermitian with respect to the usual matrix Hermitian conjugation, 
it is not immediately clear, which Hermitian structure to choose. 
However, the derivation of formula \eqref{kjas8732hj12} only requires that the $r$-site translation operator satisfies the condition
\be
\mathbb{K}^\dag=\mathbb{K}^{-1}\, .
\ee
The above is obeyed for the usual Hermitian conjugation, as it follows from  
the formula \eqref{aiosd901221} for the matrix elements of the one-site translation operator.
\medskip

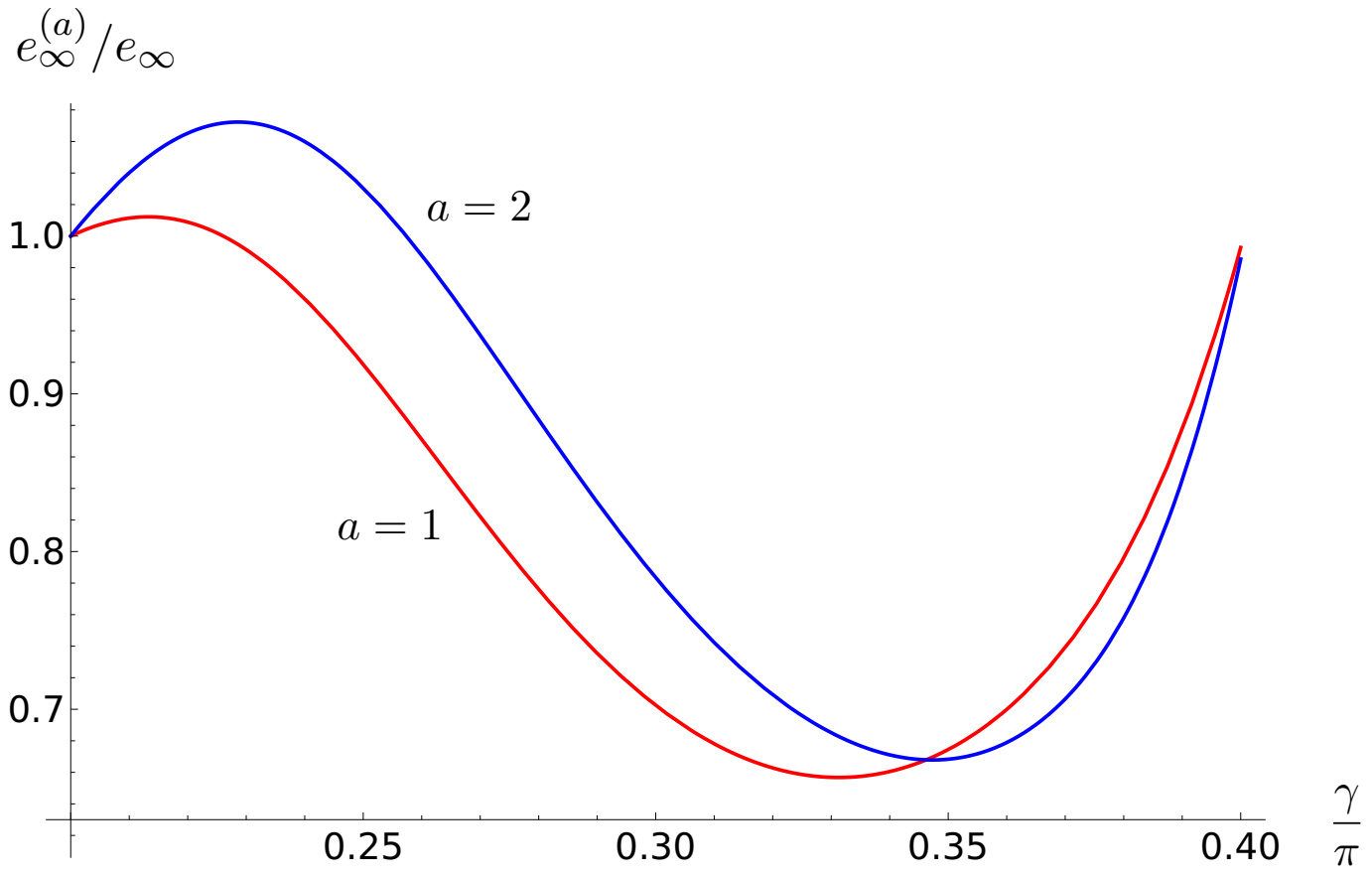
\begin{figure}
\begin{center}
\scalebox{0.85}{
\begin{tikzpicture}
\node at (-4.3,3.5) {$e_{\infty}^{(a)}/e_\infty$};
\node at (5.5,-2.65) {\small $\dfrac{\gamma}{\pi}$};
\node at (0,0) {\includegraphics[width=10cm]{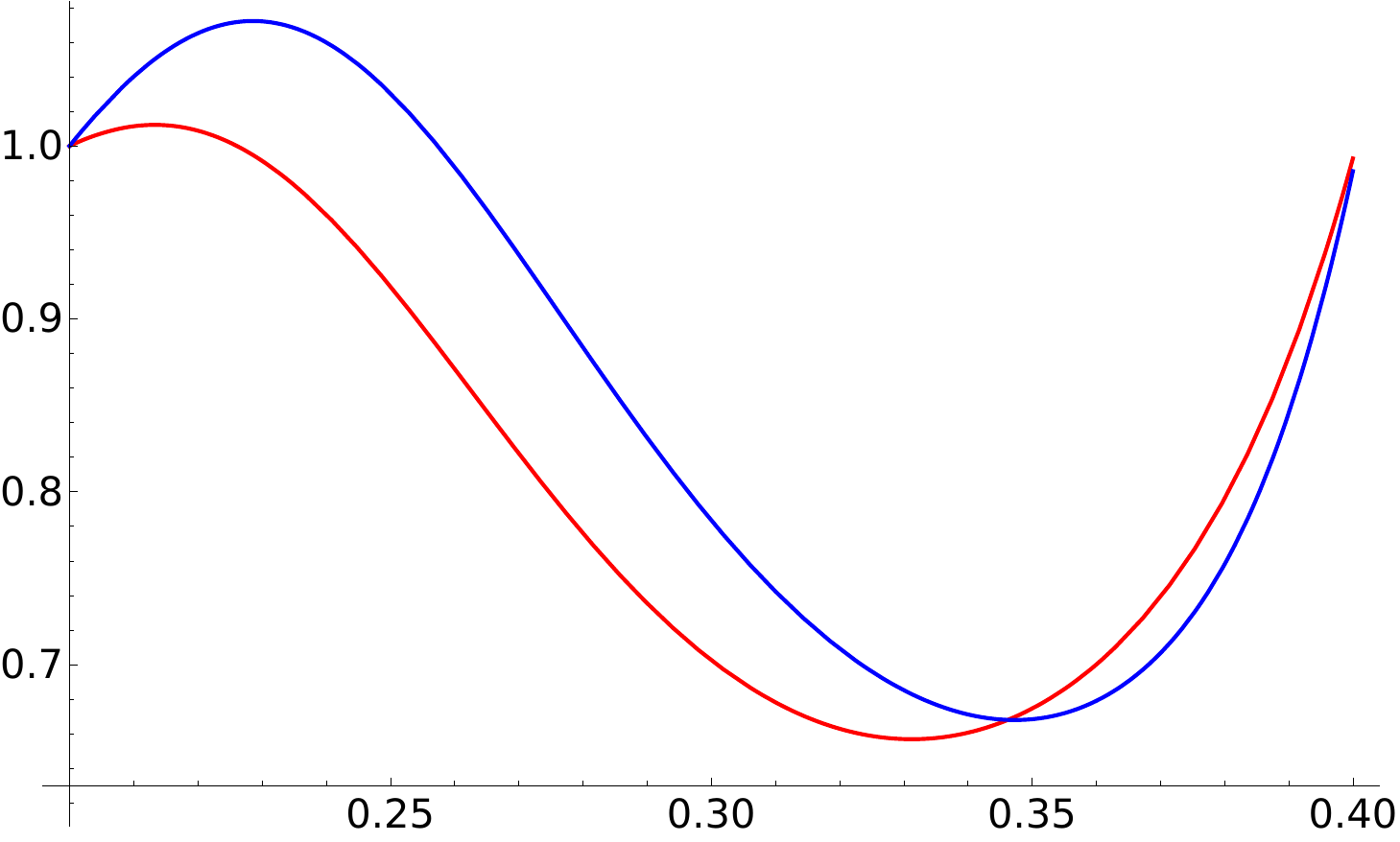}};
\node at (-1.3,2.2) {\small $a=2$};
\node at (-2,-0.3) {\small $a=1$};
\end{tikzpicture}
}
\end{center}
\caption{\small%
Presented  are  numerical data for the ratios  $e_{\infty}^{(a)}/e_\infty$ 
with $a=1$ (red line) and $a=2$ (blue line)
for the ${\cal Z}_5$-invariant  inhomogeneous XXZ spin-$\frac{1}{2}$ chain with $\gamma\in(\frac{\pi}{5},\frac{2\pi}{5})$. 
Here $e_\infty^{(a)}$, defined by \eqref{jashg87y3bsd}, essentially coincide with the expectation 
values of the local operators ${\widetilde{\mathsf{M}}}^{(a)}$ in the $N\to\infty$ limit \eqref{kjas8732hj12}, which serve as the order parameter.
\label{fufig}}
\end{figure}

Recall that  $\widetilde{\mathsf{M}}^{(a)}$ are local lattice operators. Furthermore they serve as densities for $\widetilde{\mathbb{H}}^{(a)}$ that
for $a\ne 0$
carry non-zero ${\cal Z}_r$ charge.\footnote{%
Assuming the existence of a non-trivial scaling limit, the expansion of the local lattice operator $\widetilde{\mathsf{M}}^{(a)}$ in terms of the local 
continuous fields cannot contain the identity operator for $a=1,\ldots,r-1$,
contrary to the case $a=0$.}
This suggests that the left-hand side of \eqref{kjas8732hj12} may play the role of the order parameter,
whose non-vanishing value would signal  the spontaneous breaking of the ${\cal Z}_r$ symmetry, or equivalently,
the invariance with respect to the one-site translation.
The results of our numerical work described in Sec.\,\ref{askjh23jbd} suggest that the ${\cal Z}_r$-invariant inhomogeneous XXZ spin-$\frac{1}{2}$ chain
may possess a rich phase diagram, with different phases of broken and unbroken cyclic symmetry. 
The model with  $\gamma\in(\frac{\pi}{r},\frac{2\pi}{r})$ seems to be a suitable candidate to start 
exploring the phases with the broken  ${\cal Z}_r$  symmetry.  This domain of the anisotropy parameter is fully contained in the segment $\Sigma_2$ for $r=4,6,\ldots$ and $\Sigma_2^{(+)}$ for
$r=5,7,\ldots\ $. In the next section it is explained how $e^{(a)}_{\scriptscriptstyle\! N}$, including the specific bulk energy,  
 can be computed by means of the Bethe Ansatz approach for $N\gg1$ and $r=4,5,\ldots\ $. A detailed numerical analysis was carried out  for the
illustrative case   $r=5$ and $\gamma\in(\frac{\pi}{5},\frac{2\pi}{5})$ only.
The ratios $e^{(a)}_\infty/e_\infty$  for $a=1,2$, obtained through an $N\to\infty$ interpolation of
the data for $e^{(a)}_{\scriptscriptstyle\! N}$,   are  plotted in  Fig.\,\ref{fufig}.
 The plots demonstrate that  $e^{(a)}_\infty$
do not vanish,  and hence the ${\cal Z}_5$ symmetry is spontaneously broken within the domain $\gamma\in(\frac{\pi}{5},\frac{2\pi}{5})$. 
\medskip

\begin{figure}
\begin{center}
\scalebox{0.85}{
\begin{tikzpicture}
\node at (-4.4,3.4) { $  { \sin^2(5\gamma)\,e_\infty}$};
\node at (5.4,2.7) {\small $\dfrac{\gamma}{\pi}$};
\node at (0,0) {\includegraphics[width=10cm]{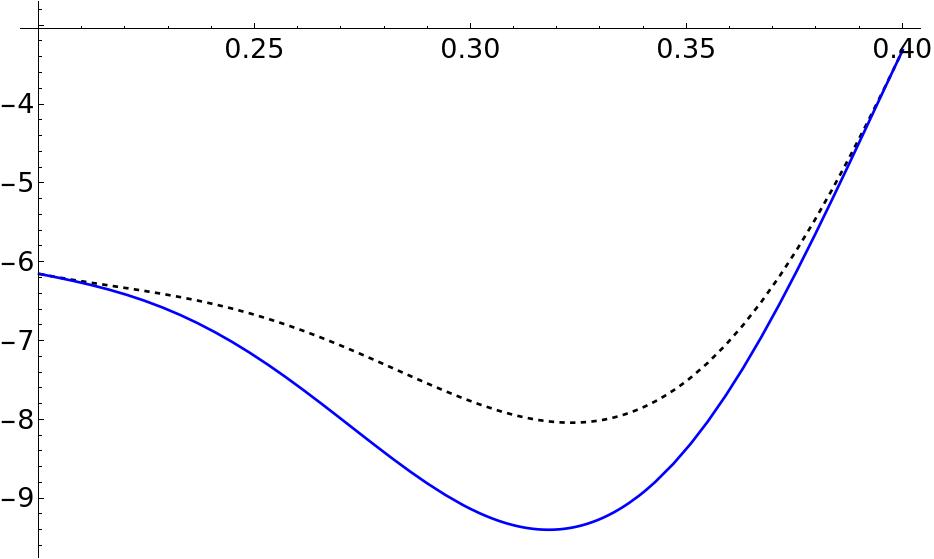}};
\end{tikzpicture}
}
\caption{%
\small%
The solid blue line is a
 plot of $\sin^2(5\gamma)\,e_\infty $, where $e_\infty= \lim_{N\to\infty}{\cal E}_{{\boldsymbol \psi}_0}/N$ stands for the specific bulk energy
of the ${\cal Z}_5$-invariant spin chain,
  as a function of $\gamma/\pi\in(\frac{1}{5},\frac{2}{5})$. The dashed black line represents an
 approximate formula given by the right-hand side of \eqref{masnbnbv21nbv23}, below, with
the correction terms ignored.
\label{vinfty_fig}}
\end{center}
\end{figure}

 Data for the specific bulk energy are shown in Fig.\,\ref{vinfty_fig}.
Rather than $e_\infty$ itself,  results are presented for
 the product $\sin^2(5\gamma)\,e_\infty$. The reason is as follows. 
 The Hamiltonian of the spin chain, as defined by formula \eqref{Helldef1A},
 has  matrix elements, which become singular as $\gamma\to\frac{\pi}{5}$ and $\gamma\to\frac{2\pi}{5}$. 
 This can be seen from   expression \eqref{mn23bbvfdfasd}   for its density   provided in Appendix \ref{AppA}. 
However, rescaling $\mathbb{H}|_{r=5}$ by the positive constant $\sin^2(5\gamma)$ -- which does not affect the physics of the model -- yields an operator whose matrix elements remain finite for any  $\gamma$.
  This is similar to taking $\sin(\gamma)\,{\mathbb H}\,|_{r=1}$ as the Hamiltonian of the Heisenberg XXZ spin-$\frac{1}{2}$ chain, which seems to be more natural than the expression 
 \eqref{hasasat}.


 \begin{figure}[h!]
\scalebox{0.75}{\input{ed_g0map_r3_k0.1.tex}}\par\vspace{0mm}
\scalebox{0.75}{\input{ed_g0map_r4_k0.1.tex}}\par
\caption{%
\small%
Shown is the ground-state degeneracy of the ${\cal Z}_r$-invariant spin chain for $r=3,4$ in the case of twisted boundary conditions
with ${\tt k}=0.1$. Compared to the similar diagrams presented in Fig.\,\ref{difisds}, for $r=3$ 
 there is an extra domain appearing with  $\gamma$  close to zero. In this domain there are six states with the lowest real part of the energy made up of
two triplets having complex conjugate energies. In the case of $r=4$ there are two additional domains with $\gamma$
near the points $0$ and $\frac{\pi}{2}$,
where the ground state is two-fold degenerate.
\label{figakmnb}}
\end{figure}
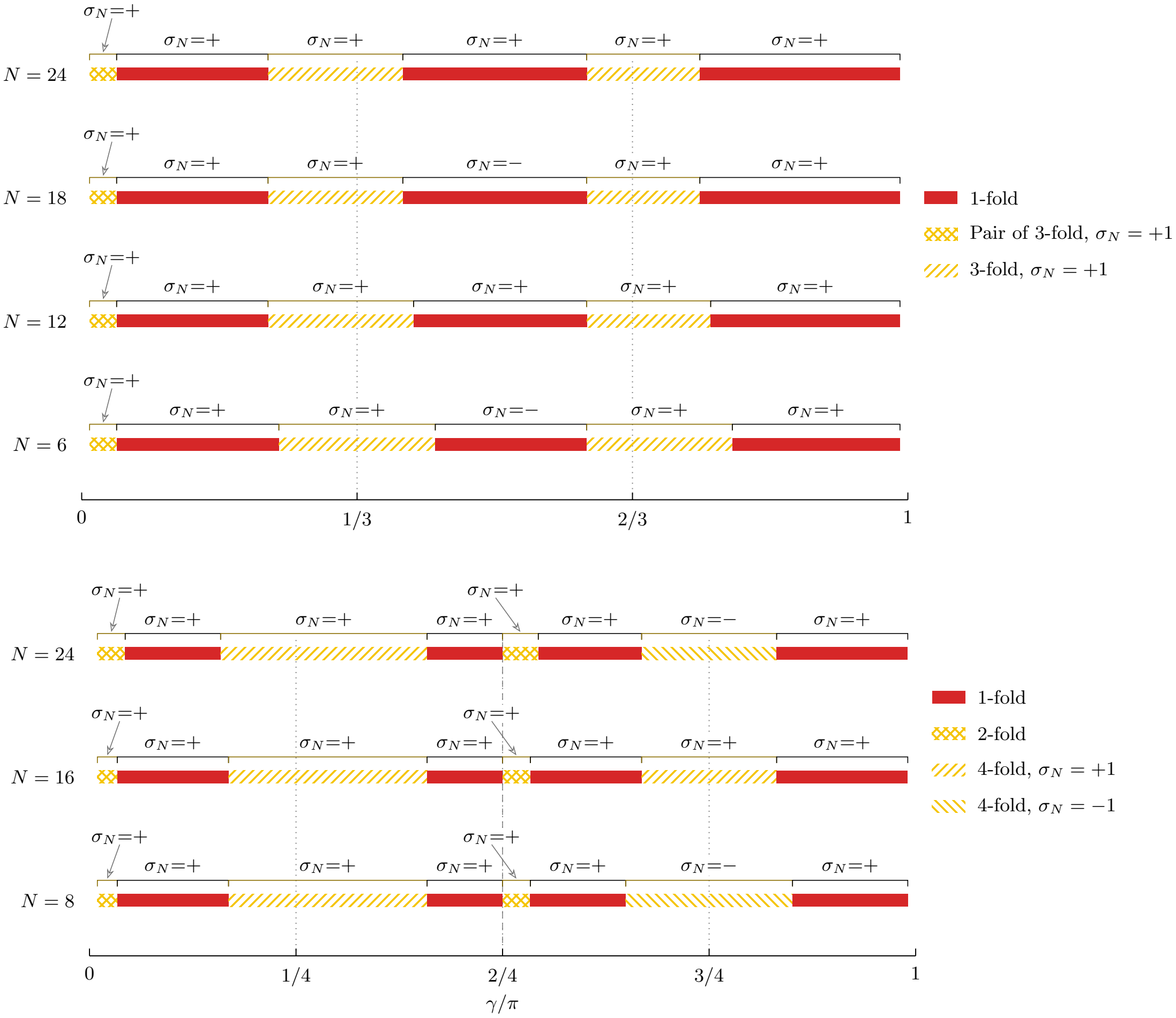
\medskip

The above discussion concerns the spin chain  subject to periodic boundary conditions. An immediate question arises 
of how the picture would change for the quasi-periodic  case with ${\tt k}\in\big(\!-\frac{1}{2},\frac{1}{2}\big]$.
Simple minded physical intuition suggests that the specific bulk energy for the infinite chain 
 and hence the phase diagram   should not depend on ${\tt k}$. This expectation was verified for
$r=5$ and $\gamma\in(\frac{\pi}{5},\frac{2\pi}{5})$.
However,
the study of the ground-state degeneracies of the spin chain for finite $N$ 
with $r\le 8$  and non-vanishing ${\tt k}$ reveals   some features, which may seem  surprising. In Fig.\,\ref{figakmnb} 
 the diagrams are presented showing the degeneracy of the ground state for $r=3,4$ and ${\tt k}=0.1$.
As $r=3$, the interval $(0,\pi)$ is now split into six segments, with an extra segment appearing near $\gamma=0$.
In this case there are six states, which have the same lowest real part of the energy. They form two triplets
with complex conjugated energies. Since the states are not ${\cal T}$-invariant,  the relations  \eqref{ashv23bvcjdf} do not  hold true.
Nevertheless, the formula for the order parameter \eqref{kjas8732hj12} with $e^{(a)}_\infty=\lim_{N\to\infty} e^{(a)}_{\scriptscriptstyle\! N}$ and 
$e^{(a)}_{\scriptscriptstyle\! N}$ defined through \eqref{anh23gvbdj} is still valid.
Using the Bethe Ansatz approach,  we investigated   $e_{\scriptscriptstyle\! N}^{(a)}$  for $N\gg1$ in the extra domain. The specific bulk energy 
$e_\infty\equiv e^{(0)}_\infty$ was found to
coincide with that of the singlet state (see formula \eqref{saj2hg3hg123AAAAA}, below, with $r=3$ and $\mu=\pi-3\gamma$). 
Moreover, 
$e_\infty^{(a)}$ with $a=1,2$,  and hence the order parameter   vanishes.\footnote{%
In connection with this, it is worth mentioning a result of the work \cite{Kotousov:2023zps},
where the regime with $\gamma$ close to zero  for the model with   $r\ge 3$ is explored. It was found that the 
low-energy spectrum in the scaling limit organizes into the conformal towers 
with the remarkable property that the conformal primary states turn out to be infinitely degenerate.}
 For $r=4$, two additional domains appear near $\gamma=0$ and $\gamma=\frac{\pi}{2}$, with a two-fold degenerate ground state. 
In these, the ground-state  sector is spanned on two states $\bm{\psi}_0$ and $\hat{\cal K}\bm{\psi}_0$\,, while $\hat{\cal K}^2$
acts as the $2\times2$ identity matrix. Both states are annihilated by the operators 
 $\widetilde{\mathbb{H}}^{(a)}$ with $a=1,2,3$, and hence $e_{\scriptscriptstyle\! N}^{(a)}=0$ already for the finite system. Again, 
for $r=4$  the specific bulk energy  in the extra domains, computed by means of the Bethe Ansatz equations,
was found to be the same as that for the singlet state.
Thus we  confirm that the boundary conditions have no effect on the phase diagram of the model.

 \section{Ground-state Bethe roots $(S^z=0)$\label{sec4}}
The computation of the  eigenvalues of $\widetilde{\mathbb{H}}^{(a)}$ for large lattice sizes is a tractable problem 
thanks to the existence of a mutually commuting  family of operators.
In Sec.\,\ref{sec2} we briefly discussed the role and the construction of the transfer-matrix.
The somewhat more fundamental members of the commuting family are the $Q$-operators. There are two of them
and their construction and key properties
are explained in Sec.\,3 of ref.\cite{Bazhanov:2020new}.
Following that paper they will be denoted as
\be\label{askdkkj12h3}
\mathbb{A}_\pm(\zeta)\, : \ \ \ \big[\mathbb{A}_\pm(\zeta),\mathbb{A}_\pm(\zeta')\big]=
\big[\mathbb{A}_\pm(\zeta),\mathbb{A}_\mp(\zeta')\big]=
\big[\mathbb{A}_\pm(\zeta),\widetilde{\mathbb{H}}^{(a)}\big]=0\, .
\ee 
The $Q$-operators commute with the $z$-projection of the total spin, while
under the ${\cal CP}$ and ${\cal T}$ conjugations they transform as
\bea\label{CP}
\begin{array}{l}
{ \hat {\cal C}}{\hat  {\cal P}}
\,{\mathbb A}_\pm(\zeta)\,{ \hat {\cal C}}{\hat  {\cal P}}
=\zeta^{\frac{N}{2}\mp\,\mathbb{S}^z}\ {\mathbb A}_\mp\big(\zeta^{-1}\big)\, \big[\, \mathbb{A}^{(\infty)}_\pm\,\big]^{-1} \\[0.4cm]
{ \hat {\cal T}}
\,{\mathbb A}_\pm(\zeta)\,{ \hat {\cal T}}
=(\zeta^*)^{\frac{N}{2}\,\mp\,\mathbb{S}^z}\ {\mathbb
  A}_\mp\big((\zeta^*)^{-1}\,\big)\  \big[\,{\mathbb
    A}^{(\infty)}_\mp\,\big]^{-1}
    \end{array}\,.
\eea
Here
\bea\label{Qasymp}
{ \mathbb{A}}^{(\infty)}_\pm=\lim_{N\to\infty}\zeta^{\pm\mathbb{S}^z-\frac{N}{2}}{\mathbb A}_\pm(\zeta)\,,
\eea
provided  the $Q$-operators are normalized as
\be
\mathbb{A}_\pm(0)={\hat{\mathsf{1}}}\, .
\ee
The states which are joint eigenvectors of the commuting family are known as the Bethe states.
In the sector with given value $S^z$ of the $z$-projection of the total spin operator,  the
  eigenvalues of the operators $\mathbb{A}_\pm(\zeta)$ are polynomials in $\zeta$ of order $\frac{N}{2}\mp S^z$.
Their roots 
$\{\zeta_m^{(\pm)}\}_{m=1}^{\frac{N}{2}\mp S^z}$ 
obey the algebraic systems known as the Bethe Ansatz equations. 
In the shorthand $\zeta_m=\zeta_m^{(+)}$, the equations 
read as \cite{Baxter:1971}
\be\label{bae}
\Bigg(
\frac{1+q^{+r} \,\,(\zeta_m)^r}
{1+q^{-r}\,(\zeta_m)^r }\Bigg)^{\frac{N}{r}}
=-\re^{2\pi\ri{\tt k}}\,q^{2S^z}\,
\prod_{j=1}^{\frac{N}{2}-S^z}\,
\frac{\zeta_j-q^{+2}\,\zeta_m }
{\zeta_j-q^{-2}\,\zeta_m }
\,\qquad \qquad \big(\,m=1,2,\ldots,\tfrac{N}{2}-S^z\,\big)\,,
\ee 
while in view of \eqref{CP} those for 
 the roots $\zeta_m^{(-)}$ coincide with the ones above upon the substitution ${\tt k}\mapsto-{\tt k}$ and $S^z\mapsto-S^z$.
Given the set of Bethe roots $\{\zeta_m\}$, i.e., a solution  of the Bethe Ansatz equations \eqref{bae}, the eigenvalues 
$\widetilde{{\cal E}}^{(a)}$
of $\widetilde{\mathbb{H}}^{(a)}$ for the corresponding state are computed as
\be\label{kjjhhg2}
\widetilde{{\cal E}}^{(a)}
=2\ri r\,\re^{\frac{\ri\pi}{r}a}
\sum_{m=1}^{\frac{N}{2}-S^z}
\frac{\big(q^{r-a}-q^{a-r}\big)\,(\zeta_m)^a-\big(q^a-q^{-a}\big)\,(\zeta_m)^{a-r}}{(\zeta_m)^r+(\zeta_m)^{-r}+q^r+q^{-r}}
\ \ .
\ee
In particular, the energy, ${\cal E}=\widetilde{{\cal E}}^{(0)}$,
is given by
\be\label{asnb12bv89hhdf}
{\cal E}=2\ri r\sum_{m=1}^{\frac{N}{2}-S^z}\frac{q^r-q^{-r}}{(\zeta_m)^r+(\zeta_m)^{-r}+q^r+q^{-r}}\, .
\ee
The eigenvalue of the $r$-site translation operator in terms of the Bethe roots reads 
\be
{\cal K}^r=\re^{\ri r\pi{\tt k}}\,q^{-r(\frac{N}{2}-S^z)}
\prod_{m=1}^{\frac{N}{2}-S^z}
\frac{(\zeta_m)^r+q^{+r}}{(\zeta_m)^r+q^{-r}}\ .
\ee

\medskip

\subsection{Case of  periodic spin chain}
The ground  state, which is a simultaneous eigenstate of $\widetilde{\mathbb{H}}^{(a)}$, is a Bethe state. 
The computation of its  eigenvalues $\widetilde{{\cal E}}^{(a)}$ \eqref{kjjhhg2} requires one to identify
the corresponding solution set of \eqref{bae} with $S^z=0$. For the moment, we restrict to the case of
periodic boundary conditions, i.e., ${\tt k}=0$. The advantage of doing so is that 
as
${\tt k}\to 0$ the operators $\mathbb{A}_+(\zeta)$ and $\mathbb{A}_-(\zeta)$ in the sector $S^z=0$
 coincide, and for the ${\cal CP}$ and ${\cal T}$-invariant state eq.\,\eqref{CP} implies
\be\label{iuwe87u12}
{\rm Bethe\ roots\ for}\ \bm{\psi}_0|_{{\tt k}=0}\,:\ \ \quad
\big\{\zeta_m\big\}_{m=1}^{\frac{N}{2}}=
\big\{\zeta_m^{-1}\big\}_{m=1}^{\frac{N}{2}}=
\big\{\zeta_m^*\big\}_{m=1}^{\frac{N}{2}}\ .
\ee
If the ground  state is non-degenerate then the set of Bethe roots would be further invariant with respect to the ${\cal Z}_r$ 
transformation $\zeta_m\mapsto \re^{\frac{2\pi\ri}{r}}\zeta_m$. However, for the case of our interest
this does not hold true.

\medskip

\begin{figure}
\begin{center}
\scalebox{0.95}{
\begin{tikzpicture}
\node at (0,0) {\includegraphics[width=8cm]{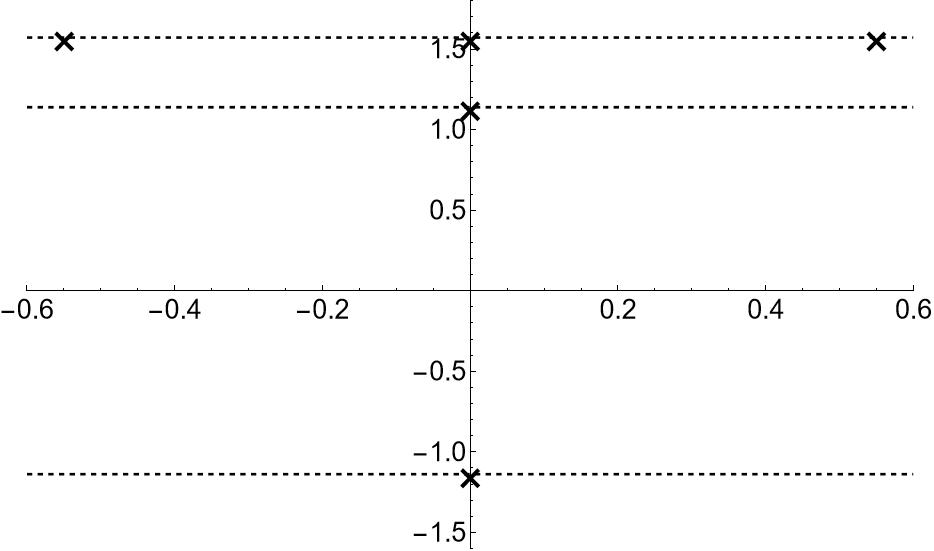}};
\node at (8.5,0) {\includegraphics[width=7.7cm]{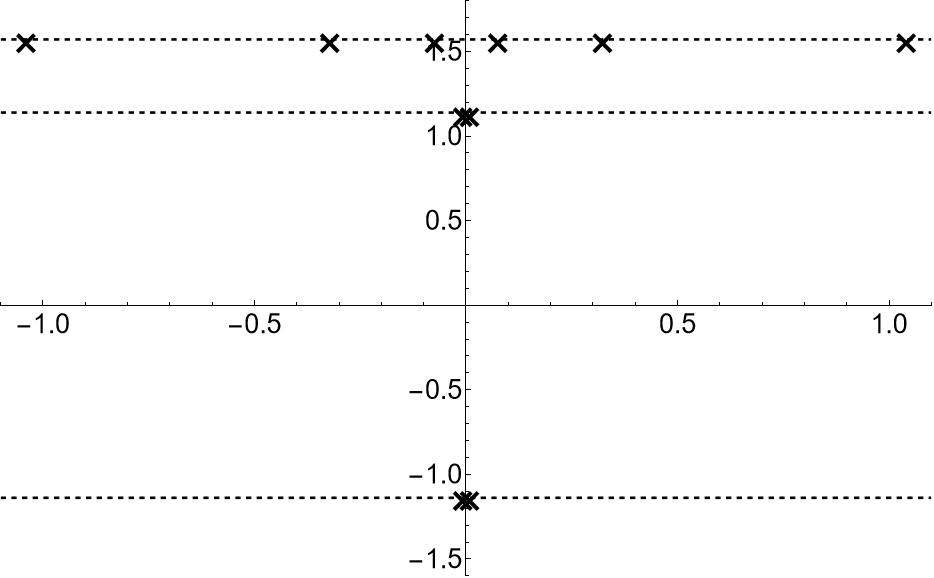}};
\node at (0,3) {$N=10$};
\node at (8.5,3) {$N=20$};
\node at (-3.3,0.8) {\small $\theta$};
\draw  (-3.3,0.8) circle (0.25cm);
\node at (5.2,0.8) {\small $\theta$};
\draw  (5.2,0.8) circle (0.25cm);
\end{tikzpicture}
}
\caption{%
\small%
The  crosses depict the Bethe roots in the complex   $\theta$-plane with $\theta=-\frac{1}{2}\log(\zeta)$,
corresponding to the ${\cal CP}$-invariant  ground state of the spin chain with  $r=5$ 
 and $N=10,20$.
 The anisotropy parameter was taken to be  $\gamma=\frac{\pi}{5}+\frac{10\pi}{133}$, while the twist parameter ${\tt k}=0$.
 The three dashed lines 
represent $\Im m(\theta)=\frac{\pi}{2}$ and $\Im m(\theta)=\pm\frac{1}{2}(\pi-\gamma)$. In the case $N=10$
there is a root located exactly at $\theta=\frac{\ri}{2}(\pi-\gamma)$ and another one at
$\theta=-\frac{\ri}{2}(\pi-\gamma)$, while for $N=20$ the pairs of anomalous roots are close to, but do not coincide with
these values.\label{figvac}}
\end{center}
\end{figure}
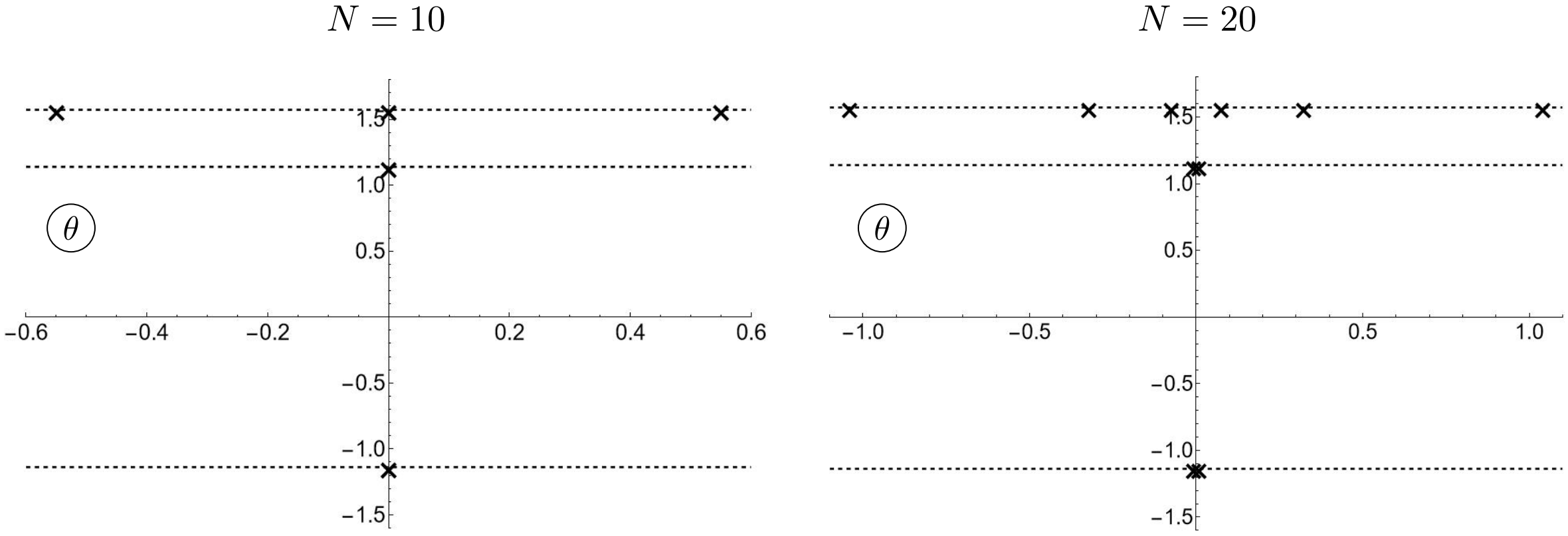

We went about obtaining the Bethe root configuration for the ground state of the spin chain
for $r=5$ in the regime $\gamma\in(\frac{\pi}{5},\frac{2\pi}{5})$ in the following way. 
For the periodic spin chain with $N=10,20,30$  the 
operators $\widetilde{\mathbb{H}}^{(a)}$ were numerically diagonalized 
by means of the procedure briefly discussed in Appendix \ref{app:numerics} and the state $\bm{\psi}_0$ defined through 
eqs.\,\eqref{9832uy1B} and
\eqref{jk87932hjjhsd}  
was explicitly found. 
Then we computed the eigenvalue of  $\mathbb{A}_+(\zeta)$ and extracted the Bethe roots corresponding to this ground state.
For $N=10,20$,  their pattern in the complex $\theta$-plane with $\theta=-\frac{1}{2}\log(\zeta)$  is shown in Fig.\,\ref{figvac}.  
From the picture one can see that the roots are split into three groups. The $\frac{3N}{10}$ 
roots which lie on the ray $\arg (-\zeta)=0$ will be  called the ``normal roots''. The remaining
$\frac{N}{5}$ roots will be referred to as the anomalous roots and are split into two equal size groups,
for which $\zeta_m\approx -q$ and $\zeta_m\approx -q^{-1}$.
It should be pointed out that in the case $N=10$ and $30$,  two  roots
are located exactly at the points $-q$ and $-q^{-1}$ while for $N=20$ the pairs of anomalous
roots are close, but are not equal to $-q^{\pm1}$.\footnote{%
In the presence of a Bethe root that coincides with $-q^{\pm1}$, the formula \eqref{kjjhhg2}
for the computation of $\widetilde{\cal E}^{(a)}$ is not literally applicable.
Instead, these eigenvalues can be obtained from \eqref{Helldef1},\,\eqref{2389hjdsghjksal}, together with the expression for
the eigenvalue of the transfer-matrix in terms of the Bethe roots, given in equation (2.10) of ref.\cite{Bazhanov:2020new}.}

\medskip

For $N=40,50,\ldots\ $, when the dimension of the quantum space exceeds one trillion, obtaining the vacuum Bethe roots via 
the  diagonalization of $\widetilde{\mathbb{H}}^{(a)}$ becomes highly computationally expensive. At the same time,
finding all possible solutions of the algebraic system \eqref{bae} also seems to be a hopeless task.
The usual approach is to apply an iteration procedure to find  the solution, where the success of the algorithm depends crucially 
on the quality of the initial approximation. The remarkable effectiveness of the Bethe Ansatz approach 
for the Heisenberg XXZ spin-$\frac{1}{2}$ chain and similar models relies on the so-called 
string hypothesis \cite{Takahashi,Takahashibook}, which provides an effective way of coming up with the initial approximation.
In the present case, only the normal roots are built from one-strings, while the initial approximation for the
anomalous roots is unclear. In addition, since their location is close to the points
$\zeta=-q^{\pm1}$, from a brief inspection of the Bethe Ansatz equations \eqref{bae} one may expect that
the convergence of the algorithm is  highly sensitive to the initial values for the anomalous roots.
This expectation is confirmed by the numerical work.

\subsubsection{Bethe roots for $\gamma\to\frac{\pi}{r}$\ \ ($r=3,5,7,\ldots$)\label{sec411}}
The idea which  allows one to move forward in the problem of finding the ground-state  Bethe roots is based on the observation 
made for $r=5$ and $N=10,20,30$   that
when $\gamma$ tends to the boundary points of the  domain $(\frac{\pi}{5},\frac{2\pi}{5})$, 
the location of the normal and anomalous roots is described by a decoupled system of equations. We expect that a similar
phenomenon occurs for  all $N=40,50,\ldots$ and, furthermore, can be generalized to any odd $r\ge 3$\ . 
For this reason in the discussion below we prefer to keep $r$ unspecified.\footnote{
The analysis of Sec.\,\ref{sec411} applies to odd $r\geq 3$, whereas that of Sec.\,\ref{sec412} requires odd $r\geq 5$.}
\medskip

For $\gamma$ in the vicinity of 
$\frac{\pi}{r}$  the ground-state Bethe roots are split into three groups as
\be\label{asnmcxj12}
\big\{\zeta_m\big\}_{m=1}^{\frac{N}{2}}=\big\{\!-\re^{-2\alpha_m}\big\}_{m=1}^{(r-2)J}\,{\mathlarger{\mathlarger{ \cup}}}\,
\big\{\!-q\,\re^{-2\epsilon_m}\big\}_{m=1}^{J}\,{\mathlarger{\mathlarger{ \cup}}}\,\big\{\!-q^{-1}\,\re^{-2\epsilon_m^*}\big\}_{m=1}^{J}\,\ \ \ \ \ (r=3,\,5,\,7,\ldots)\ ,
\ee
where  in the right-hand side the number of lattice sites $N$ has been swapped in favour of
\be
J=\frac{N}{2r}
\ee
to lighten up the notation.
 Inspired by the cases $J=1,2,3$,
we assume
\be\label{kjsajhhj21}
\begin{array}{l}
\alpha_m=\alpha_m^{(0)}+O\big(\gamma-\frac{\pi}{r}\big)
\\[0.3cm]
\epsilon_m=\epsilon_m^{(2)}\ (\gamma-\frac{\pi}{r})^2+O\big((\gamma-\frac{\pi}{r})^3\big)
\end{array}
\ee
with $\alpha_m^{(0)}$ real and $\epsilon_m^{(2)}$ some complex numbers.
The latter are determined through the two decoupled systems which follow from the Bethe Ansatz equations \eqref{bae}.
For $\alpha_m^{(0)}$ one has
\bea\label{baesimp1}
\frac{J}{2\pi\ri}\log\Bigg[\frac{\sinh(\frac{\pi\ri}{2r}-\alpha_m^{(0)})}{%
\sinh(\frac{\pi\ri}{2r}+\alpha_m^{(0)})}\Bigg]
\!\!&+&\!\!\frac{J}{2\pi\ri}\log\Bigg[\frac{\sinh(\frac{3\pi\ri}{2r}-\alpha_m^{(0)})}{%
\sinh(\frac{3\pi\ri}{2r}+\alpha_m^{(0)})}\Bigg]  \\[0.3cm]
&+&\!\!
\frac{1}{2\pi\ri}\sum_{j=1}^{(r-2)J}\log\Bigg[\frac{\sinh(\frac{\pi\ri}{r}-\alpha_m^{(0)}+\alpha_j^{(0)})}{\sinh(\frac{\pi\ri}{r}+\alpha_m^{(0)}-\alpha_j^{(0)})}\Bigg]
= I_m\qquad\qquad ({\tt k}=0)\,,\nonumber
\eea
where $I_m$ are (half-)integers -- the so-called Bethe numbers.
They are given by $I_m=I_m^{({\rm vac})}$ with
\be\label{imvacdfasd}
I_m^{({\rm vac})}=-\frac{r-2}{2}\, J+m-\frac{1}{2}
\ee
for $J=1,2,3$ ($N=2r,4r,6r$) provided   
the roots are ordered as
\be
\alpha_1^{(0)}<\alpha_2^{(0)}<\ldots<\alpha_{(r-2)J}^{(0)}
\ee
and the branch of the logarithm function is taken to be
\be\label{baesimp2}
\log(z)=\log|z|+\ri\,{\rm Arg}(z)\qquad\quad  {\rm with} \qquad -\pi<{\rm Arg}(z)\le \pi\ .
\ee
Note that for such a definition of the logarithm, one is not free to combine the   terms in the first line of \eqref{baesimp1} as this would lead to a change in the Bethe numbers.
We expect that  \eqref{baesimp1} with $I_m=I_m^{({\rm vac})}$ \eqref{imvacdfasd}, in the case of the ground-state  Bethe roots,  holds true for any $J$.
\medskip

For $\epsilon_m^{(2)}$, it is convenient to introduce the rescaled variables $Z_m$ according to
\be\label{sakj892jh}
\epsilon_m^{(2)}=\ri  A_J\, Z_m
\ee
with the proportionality constant
\be\label{jksa723huhg}
A_J=\frac{1}{\sin(\frac{2\pi}{r})}\,\Bigg(\prod_{j=1}^{(r-2)J}
\frac{\cosh(\frac{(r-1)\pi\ri}{2r}+\alpha_j^{(0)})}{\cosh(\frac{(r-3)\pi\ri}{2r}-\alpha_j^{(0)})}
\Bigg)^{\frac{1}{J}}\,.
\ee
It is a real positive number since, for periodic boundary conditions,  $\{\alpha_m\}_{m=1}^{(r-2)J}=\{-\alpha_m\}_{m=1}^{(r-2)J}$.
One can show, starting from the Bethe Ansatz equations, that $Z_m$  satisfy the algebraic system
\be \label{ias87uyh2hjd}
\big(Z_m\big)^{2J}=-\prod_{j=1}^{J}\big(Z_j+Z_m\big)\ \qquad\qquad \big(m=1,2,\ldots,J\big)\,.
\ee
The derivation assumes  none of the $Z_m$ vanish. 
This condition is expected to hold true when $J$ is even. For odd $J$ it turns out that one of the $Z_m$ vanishes, say $Z_J=0$,
 and eqs.\,\eqref{ias87uyh2hjd} should then be considered only for $m=1,2,\ldots,J-1$.
Such a  technicality persists throughout the analysis, and to avoid overburdening the discussion with
inessential details,  from now on $J$ will be taken to be even. 
A  numerical analysis of the algebraic system for $Z_m$  for increasing values of $J$ 
allows one to fix the Bethe numbers appearing in its logarithmic form.
This leads to
\be\label{sys1A}
\frac{J}{\ri\pi}\log(Z_m)-\frac{1}{\ri\pi}\sum_{j=1}^{J}\log\bigg(1+\frac{Z_j}{Z_m}\bigg)=J-2m+1\qquad\qquad\qquad
\big(m=1,2,\ldots,J\big)
\ee
if the following  ordering is imposed
\be\label{aksj892hASoi}
\Re e(Z_1)<\Re e(Z_2)<\ldots < \Re e(Z_{\frac{J}{2}})<0 \qquad {\rm and}\qquad \Im m(Z_m)>0 \ \ \ {\rm for}\ \ \ m=1,2,\ldots,\frac{J}{2}\,,
\ee
while
\be
Z_{\frac{J}{2}+m}=Z_{\frac{J}{2}+1-m}^*\qquad\qquad\qquad \Big(\,m=1,2,\ldots,\frac{J}{2}\,\Big)\,.
\ee
\medskip

Both systems \eqref{baesimp1} and \eqref{sys1A} admit a unique solution, whose behaviour can be studied in
the limit when the number of lattice sites goes to infinity.
  The equations for $\alpha_m^{(0)}$ are reminiscent of the logarithmic form of the  Bethe Ansatz equations corresponding to
the ground state  of the ordinary Heisenberg XXZ spin-$\frac{1}{2}$ chain. As $J\to\infty$ the normal roots 
become densely distributed along the real line and their density satisfies the simple linear integral equation
 \bea\label{akjs983hj2}
 \rho^{({\rm n})}(\alpha)&=&\frac{\sin(\frac{\pi}{r})}{2\pi(r-2)\,\sinh(\alpha-\frac{\pi \ri }{2r})\,\sinh(\alpha+\frac{\pi \ri }{2r})} +
 \frac{\sin(\frac{3\pi}{r})}{2\pi(r-2)\,\sinh(\alpha-\frac{3\pi\ri}{2r})\,\sinh(\alpha+\frac{3\pi\ri}{2r})} 
\nonumber\\[0.2cm]
&+&\int_{-\infty}^{\infty}\frac{\rd\alpha'}{2\pi}\,\rho^{({\rm n})}(\alpha')\
\frac{\sin(\frac{2\pi}{r})}{\sinh(\alpha'-\alpha-\frac{\pi \ri }{r})\,\sinh(\alpha'-\alpha+\frac{\pi\ri}{r})}
 \qquad\qquad \Big(\gamma=\frac{\pi}{r}\Big)\,  .
\eea
Though the above holds true only for $\gamma=\frac{\pi}{r}$, the density of normal roots can be defined for any $\gamma$
via the formula
\be\label{oias982y32yttyAA}
\rho^{({\rm n})}(\alpha)=\lim_{N\to\infty}\rho_N^{({\rm n})}(\alpha)
\ee
with
\be
\rho_N^{({\rm n})}\big(\alpha_{m+\frac{1}{2}}\big)=\frac{2r}{(r-2)N}\,\frac{1}{\alpha_{m+1}-\alpha_m}\qquad\qquad
\qquad \Big(\alpha_{m+\frac{1}{2}}\equiv\frac{1}{2}\,\big(\alpha_{m+1}+\alpha_m\big)\Big)\, .
\ee
Here the  factor $\frac{2r}{r-2}$ has been included so that $\rho^{({\rm n})}$ obeys the normalization condition
\be
\int_{-\infty}^{+\infty}\rd \alpha\,\rho^{({\rm n})}(\alpha)=1\ .
\ee
The solution of  \eqref{akjs983hj2} by means of the Fourier transform yields
\be\label{rhoA}
\rho^{({\rm n})}(\alpha)\big|_{\gamma=\frac{\pi}{r}}
=
\frac{2r}{\pi\,(r-1)(r-2)}\,\sum_{n=0}^{\frac{r-3}{2}}
\frac{\cos^2(\chi_n)}{\sin(\chi_n)}
\frac{\cosh\big(\frac{(r-2-2n)\,r\alpha}{r-1}\big)}{\cosh(r\alpha)}\,,\qquad \chi_n=\frac{\pi(2n+1)}{2(r-1)}\, .
\ee
The above result, among other things, allows one to calculate the limiting value of the
proportionality constant in \eqref{sakj892jh}:
\be
\lim_{J\to\infty}A_J =\frac{r}{2(r-1)}\,\tan\Big(\frac{\pi}{2(r-1)}\Big)\, .
\ee
\medskip

\begin{figure}
\begin{center}
\scalebox{0.8}{
\begin{tikzpicture}
\node at (0,0) {\includegraphics[width=12cm]{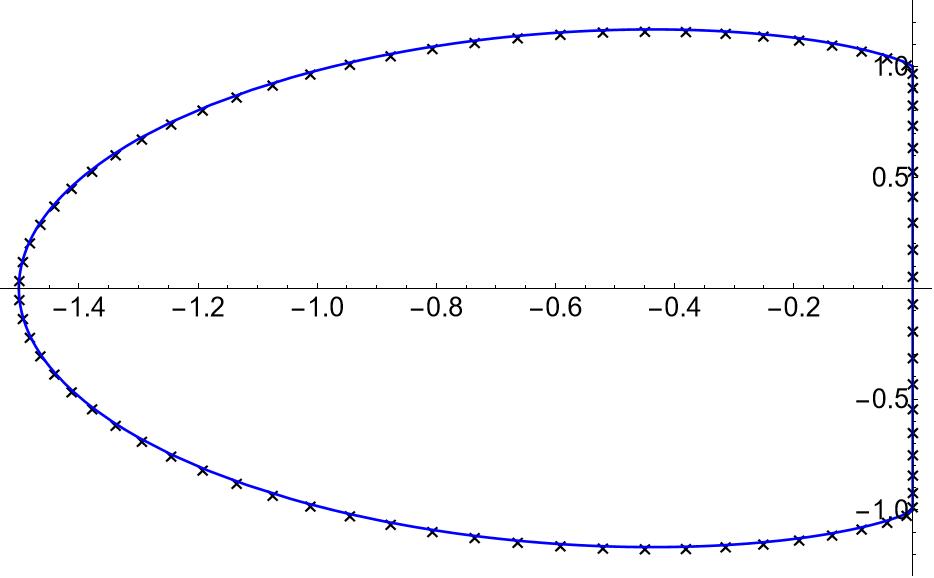}};
\node at (-4.5,3.0) {$Z$};
\draw (-4.5,3.0) circle (0.3cm);
\end{tikzpicture}
}
\end{center}
\caption{%
\small%
The eighty  black crosses represent  the solution of eq.\,\eqref{sys1A} for $J=80$.
The blue line is the locus on which the roots $Z_m$ accumulate as $J\to\infty$, given by the union
of the segment $Z=\ri Y$ with $-1<Y<1$ and the arc defined through eqs.\,\eqref{arcaksjh9y23A} and \eqref{kasjqw876732}.
\label{figX}}
\end{figure}

A numerical study of the system  \eqref{sys1A}  
for large $J$ shows that as $J\to\infty$ the roots $Z_m$ become densely distributed along a certain locus in the complex $Z$-plane, see Fig.\,\ref{figX}.
It is a piecewise smooth curve which is the union of the segment 
$\Re e(Z)=0$ with $-1<\Im m(Z)<1$ as well as a smooth arc, symmetric with respect to a reflection about the real $Z$-axis.
We will describe the arc using
the  polar coordinates in the complex $Z$-plane,
\be\label{arcaksjh9y23A}
Z=\ri R\,\re^{\ri\phi}\qquad \qquad {\rm with}\qquad\qquad 0<\phi<\pi\,,
\ee
by specifying the positive real function $R=R(\phi)$ such that
\be
R(\phi)=R(\pi-\phi)\, .
\ee
Similarly to the case of the normal roots, the $J\to\infty$ limit of 
 \eqref{sys1A} results in a system of  integral equations.
The latter involves, apart from the unknown function $R(\phi)$, the function 
$\rho^{({\rm arc})}(\phi)=\rho^{({\rm arc})}(\pi-\phi)$,
 which gives the density of the roots along the arc, and $\rho^{({\rm seg})}(Y)=\rho^{({\rm seg})}(-Y)$ describing the density of the roots along the segment
$Z=\ri Y$ with $-1<Y<1$.
It turns out that $\rho^{({\rm seg})}(Y)$ can be excluded from the system  and the resulting non-linear integral equations brought to the form
\bea\label{issausaus}
R(\phi)&=&
\exp\!\left(
\int_0^\phi d\phi'\ 
\frac{\Im  m B(\phi')}{\Re e B(\phi')}
\right),\\[0.1in]
\rho^{({\rm arc})}(\phi)&=&
\frac{\Re  e B(\phi)}{4\pi}\, 
\left[
1+\left(\frac{\Im m B(\phi)}{\Re e B(\phi)}\right)^2
\right].
\nonumber
\eea
Here
\bea
B(\phi)=3+
\int_0^{\frac{\pi}{2}} d\phi'\,\rho^{({\rm arc})}(\phi')
\left[
F\!\left(R(\phi')\,\re^{\ri\phi'},R(\phi)\,\re^{\ri\phi}\right)
+
F\!\left(-R(\phi')\,\re^{-\ri\phi'},R(\phi)\,\re^{\ri\phi}\right)
\right]
\eea
with
\bea
F(W,Z)&=& \frac{W-Z}{W+Z}
+\frac{1}{ \ri\pi }\ \Bigg[\,\frac{W^2+Z^2}{W^2-Z^2}\ \log\bigg(\frac{W-1}{W+1}\bigg)
-\frac{2 W Z }{W^2-Z^2}\ \log\bigg(\frac{Z-1}{Z+1}\bigg)\,\Bigg]\ .
\eea
Despite the apparent complexity of the equations, they admit a closed form solution. In particular, the function $R(\phi)$
describing the shape of the arc is
defined implicitly through the relation
\bea\label{kasjqw876732}
\log(R)+\frac{1}{2\pi\ri}\Big({\rm Li}_2(R^{-1}\re^{-\ri\phi})-{\rm Li}_2(R^{-1}\re^{+\ri\phi})-{\rm Li}_2(- R^{-1}\re^{-\ri\phi})+{\rm Li}_2(- R^{-1}\re^{+\ri\phi})\Big)=0\,,
\eea
where ${\rm Li}_2$ stands for the dilogarithm function:
\bea
{\rm Li}_2(z)=\sum_{n=1}^{\infty}\frac{z^n}{n^2}\qquad\qquad (\,|z|<1)\, .
\eea
The density of the roots along the arc as a function of the polar angle $\phi$ is given by
\bea\label{kjabqbwvbeAA}
\rho^{({\rm arc})}(\phi)= \frac{1}{\pi}-  \frac{1- \frac{1}{\pi^2}\log\Big(\frac{1-R^{-1}{\rm e}^{-\ri\phi} }{1+R^{-1}{\rm e}^{-\ri\phi} }\Big)\log\Big(\frac{1-R^{-1}{\rm e}^{+\ri\phi} }{1+R^{-1}{\rm e}^{+\ri\phi} }\Big)}
{2\pi-\ri \log\Big(\frac{(1-R^{-1}{\rm e}^{-\ri\phi}) (1+R^{-1}{\rm e}^{+\ri\phi})}{(1-R^{-1}{\rm e}^{+\ri\phi})(1+R^{-1}{\rm e}^{-\ri\phi}) }\Big)}
\eea
with $R=R(\phi)$ being determined from eq.\,\eqref{kasjqw876732}. Finally, the density of the roots along the imaginary $Z$-axis, where
$Z=\ri Y$, reads as
\bea\label{kjabqbwvbeBB}
\rho^{({\rm seg})}(Y)=\frac{1}{2\pi^2\, Y}\ \log\bigg(\frac{1+Y}{1-Y}\bigg)\qquad\qquad (-1<Y<1)\, .
\eea
Note that  the following normalization conditions have been imposed
\bea\label{kasjqw876732B}
\int_0^{\frac{\pi}{2}}\rd\phi\, \rho^{({\rm arc})}(\phi)=\frac{3}{8}\,,
\qquad\qquad
\int_0^1\rd Y\, \rho^{({\rm seg})}(Y)=\frac{1}{8}\, .
\eea

\subsubsection{Bethe roots for  $\gamma\to\frac{2\pi}{r}$ \ \ ($r=5,7,\ldots$) \label{sec412}}
The splitting of the ground-state Bethe roots into the normal and anomalous ones as in eq.\,\eqref{asnmcxj12} turns out to be true for
the anisotropy parameter belonging to the segment $\Sigma_2^{(+)}$ discussed in Sec.\,\ref{askjh23jbd}. In particular, it applies  for odd $r\ge 5$  when
$\gamma\in(\frac{\pi}{r},\frac{2\pi}{r})$. As the anisotropy parameter approaches $\frac{2\pi}{r}$ the
Bethe roots behave in a similar way to what was described above.
The only essential difference is that  $2J=\frac{N}{r}$ of the normal roots condense to the point $\zeta=-1$
as $\gamma\to\frac{2\pi}{r}$. This way, the leading behaviour of $\alpha_m$ and $\epsilon_m$
parameterizing the Bethe roots as in eq.\,\eqref{asnmcxj12} is described as
\bea\label{ncnbdbhg12}
\alpha_m&=&\begin{cases}
\tilde{\alpha}_m^{(0)}+O\big(\gamma-\frac{2\pi}{r}\big) & {\rm for}\qquad m=1,\ldots,(r-4)J \\[0.2cm]
\tilde{\alpha}_m^{(1)}\,(\gamma-\frac{2\pi}{r})+O\big((\gamma-\frac{2\pi}{r})^2\big) & 
{\rm for}\qquad m=(r-4)J+1,\ldots,(r-2)J
\end{cases}\nonumber\\[0.4cm]
\epsilon_m&=&\tilde{\epsilon}_m^{(2)}\ (\gamma-\tfrac{2\pi}{r})^2+O\big((\gamma-\tfrac{2\pi}{r})^3\big)\,.
\eea
Here  all the numbers $\tilde{\alpha}_m^{(0)}$, $\tilde{\alpha}_m^{(1)}$ and $\tilde{\epsilon}_m^{(2)}$ are non-vanishing
for even $J$ (for odd $J$ one of the numbers $\alpha_m$ and one of $\epsilon_m$ are exactly zero).
A straightforward analysis of the Bethe Ansatz equations \eqref{bae} shows that
\bea\label{askj8732hgsd}
&&\frac{J}{2\pi\ri}\log\Bigg[\frac{\sinh(\frac{\pi\ri}{r}-\tilde{\alpha}_m^{(0)})}{%
\sinh(\frac{\pi\ri}{r}+\tilde{\alpha}_m^{(0)})}\Bigg]
+\frac{J}{2\pi\ri}\log\Bigg[\frac{\sinh(\frac{3\pi\ri}{r}-\tilde{\alpha}_m^{(0)})}{%
\sinh(\frac{3\pi\ri}{r}+\tilde{\alpha}_m^{(0)})}\Bigg] +\frac{J}{\pi\ri}\,\log\Bigg[\frac{\sinh(\frac{2\pi\ri}{r}-\tilde{\alpha}_m^{(0)})}{%
\sinh(\frac{2\pi\ri}{r}+\tilde{\alpha}_m^{(0)})}\Bigg]\nonumber
\\[0.3cm]
&&\,+\,
\frac{1}{2\pi\ri}\sum_{j=1}^{(r-4)J}\log\Bigg[\frac{\sinh(\frac{2\pi\ri}{r}-\tilde{\alpha}_m^{(0)}+\tilde{\alpha}_j^{(0)})}{\sinh(\frac{2\pi\ri}{r}+
\tilde{\alpha}_m^{(0)}-\tilde{\alpha}_j^{(0)})}\Bigg]
=-\frac{r-4}{2}\,J+m-\frac{1}{2}\qquad\qquad ({\tt k}=0)\,,
\eea
while the equations for $\tilde{\alpha}_m^{(1)}$ turn out to be simple and can be solved explicitly, yielding
\be\label{98ui32yt7621}
\tilde{\alpha}_m^{(1)}=\frac{1}{2}\,\tan\Big(\frac{\pi}{4J}\,\big(2m-1-2(r-5)J\big)\Big)\qquad\qquad \big(\,m=(r-4)J+1,\ldots,(r-2)J\,\big)\, .
\ee
In the limit $J\to\infty$ the  system \eqref{askj8732hgsd} results in a linear integral equation.
It allows one to obtain  the density of the normal roots \eqref{oias982y32yttyAA} at the right boundary point
for the parametric domain of $\gamma$:
\be\label{rhoB}
{\rho}^{({\rm n})}({\alpha})\big|_{\gamma=\frac{2\pi}{r}}=\frac{2 r}{\pi (r-2)^2}\,\sum_{n=0}^{\frac{r-5}{2}}\cos(2\psi_n)\cot(\psi_n)\,
\frac{\sinh\big(\frac{(r-3-2n)\,r\alpha}{r-2}\big)}{\sinh(r\alpha)}+\frac{2}{r-2}\,\delta(\alpha)\,,
\ee
where we use  $\psi_n=\frac{\pi(2n+1)}{2(r-2)}$.
The presence of the $\delta$-function reflects the fact that the fraction $\frac{2}{r-2}$ of all the normal roots 
become located  at $\alpha=0$ as $\gamma\to\frac{2\pi}{r}$. 
\medskip

The analysis of the anomalous roots is similar to the case when $\gamma\to\frac{\pi}{r}$.
Namely, the rescaled coefficients $Z_m$ introduced through the relation
\be\label{kjsasdasdasda8923hjbn}
\tilde{\epsilon}_m^{(2)}=\ri\tilde{A}_J\, Z_m
\qquad{\rm with}\qquad
\tilde{A}_J=\frac{\sin^2(\frac{\pi}{r})}{\sin^2(\frac{3\pi}{r})\,\sin(\frac{4\pi}{r})}\ 
\Bigg(\prod_{m=1}^{(r-4)J}
\frac{\cosh(\frac{(r-2)\pi\ri}{2r}+\tilde{\alpha}_m^{(0)})}{\cosh(\frac{(r-6)\pi\ri}{2r}-\tilde{\alpha}_m^{(0)})}
\Bigg)^{\frac{1}{J}}
\ee
obey the same equations as before, i.e., the system \eqref{ias87uyh2hjd} or, in logarithmic form, \eqref{sys1A}.
Again, like  $A_J$ in eq.\,\eqref{jksa723huhg}, the constant $\tilde{A}_J$ is a real number (in the case of periodic boundary conditions)
and its limiting value
is given by
\be
\lim_{J\to\infty}\tilde{A}_J=\frac{r}{2(r-2)}\,\tan^2\Big(\frac{\pi}{2(r-2)}\Big)\tan\Big(\frac{\pi}{r-2}\Big)\,.
\ee

\subsubsection{Bethe roots  for $\gamma\in(\frac{\pi}{r},\frac{2\pi}{r})$ ($r=5,7,\ldots$)}

Formulae \eqref{kjabqbwvbeAA} and \eqref{kjabqbwvbeBB} describe the $J\to\infty$ distribution of 
$Z_m$ along the locus. They also provide a way of constructing
an approximate solution to eq.\,\eqref{sys1A} for large but finite $J$ through
a  Bohr-Sommerfeld type quantization condition.
Since  $Z_{\frac{J}{2}+m}=Z^*_{\frac{J}{2}+1-m}$
with $m=1,2,\ldots,\frac{J}{2}$, 
which is a consequence of the general symmetry relations \eqref{iuwe87u12},
it is sufficient to consider only the first
$\frac{J}{2}$ roots  lying in the upper half complex $Z$-plane. 
For those accumulating along the arc, the approximation reads as
\be\label{akjsu23hg12AAA}
Z_m\approx\ri R_m\,\re^{\ri\phi_m}\,,\qquad\qquad m=1,2,\ldots,\bigg[\frac{3J}{8}+\frac{1}{2}\bigg]\,,
\ee
where the square brackets $[\,\ldots\,]$ denote the integer part and
$(R_m,\phi_m)$ satisfy \eqref{kasjqw876732} together with the ``quantization condition''
\be
\pi-2\phi+\frac{1}{\pi}\,
\Big({\rm Li}_2(R^{-1}\re^{-\ri\phi}) + {\rm Li}_2(R^{-1}\re^{\ri\phi})  -
{\rm Li}_2(-R^{-1}\re^{-\ri\phi})  - {\rm Li}_2(-R^{-1}\re^{\ri\phi}) \Big)=\frac{2\pi}{J}\,(2m-1)\, .
\ee 
The roots lying on the segment $\Re e(Z)=0$ and $\Im m(Z)\in(0,1)$ are approximated by
\be\label{kjas89jh3}
Z_m\approx(-\delta+\ri)\, Y_m\,,\qquad\qquad  
m=\bigg[\frac{3J}{8}+\frac{1}{2}\bigg]+1,\ldots,\frac{J}{2}
\ee
with $Y_m$ determined through
\be\label{89267ty12}
\frac{2}{\pi}\,\Big({\rm Li}_2(Y)-{\rm Li}_2(-Y)\Big)=\frac{2\pi}{J}\,\big(J+1-2m\big)\, .
\ee
Notice that an infinitesimal positive real number $\delta\to 0^+$ has been included in formula  \eqref{kjas89jh3}. Since $Y_m$ are positive  and
$Y_m>Y_{m+1}$, it
ensures that the roots are ordered as in \eqref{aksj892hASoi}.
This is important when using eqs.\eqref{akjsu23hg12AAA} and \eqref{kjas89jh3} as an initial approximation
for the numerical solution of the algebraic system \eqref{ias87uyh2hjd}. 
\medskip

\begin{figure}
\begin{center}
\scalebox{0.95}{
\begin{tikzpicture}
\node at (0,0) {\includegraphics[width=8cm]{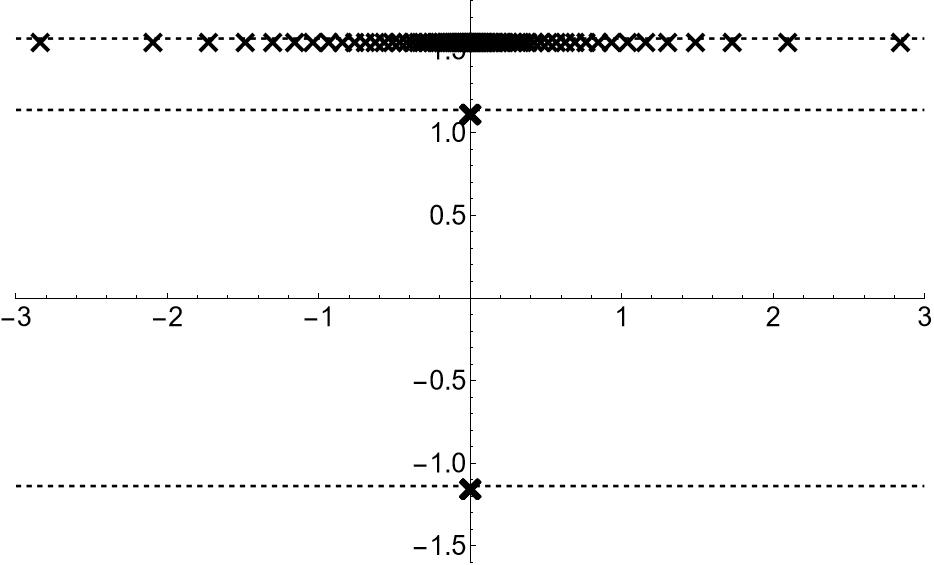}};
\node at (9,0) {\includegraphics[width=8cm]{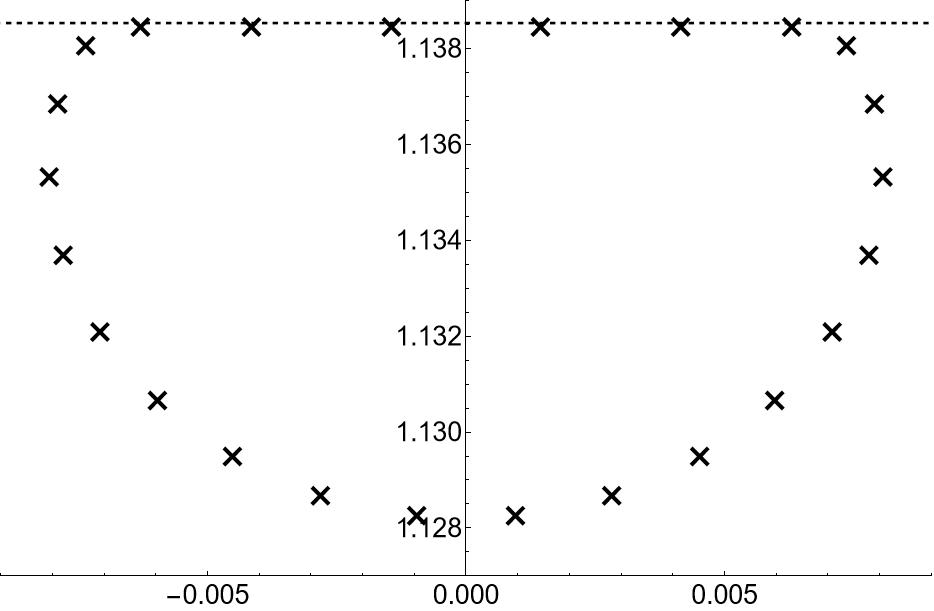}};
\draw[red] (0.04,1.47) circle (0.2cm);
\draw[red,-{Stealth},thick] (0.145,1.3) -> (4.8,1.3);
\node at (-3.3,0.8) {\small $\theta$};
\draw  (-3.3,0.8) circle (0.25cm);
\end{tikzpicture}
}
\caption{%
\small%
Depicted is the pattern of the Bethe roots in the complex $\theta=-\frac{1}{2}\log(\zeta)$ plane
for the ${\cal CP}$-invariant ground state   $(S^z=0)$ of the periodic spin chain
with $r=5$, $N=240$ and $\gamma=\frac{\pi}{5}+\frac{10\pi}{133}$. 
The right panel provides a magnified view of the anomalous roots clustered in the vicinity of 
$\theta=\frac{\ri}{2}(\pi-\gamma)$. The dashed lines in the left panel correspond to $\Im m(\theta)=\frac{\pi}{2}$ 
and $\Im m(\theta)=\pm\frac{1}{2}(\pi-\gamma)$.
\label{figvac240}}
\end{center}
\end{figure}
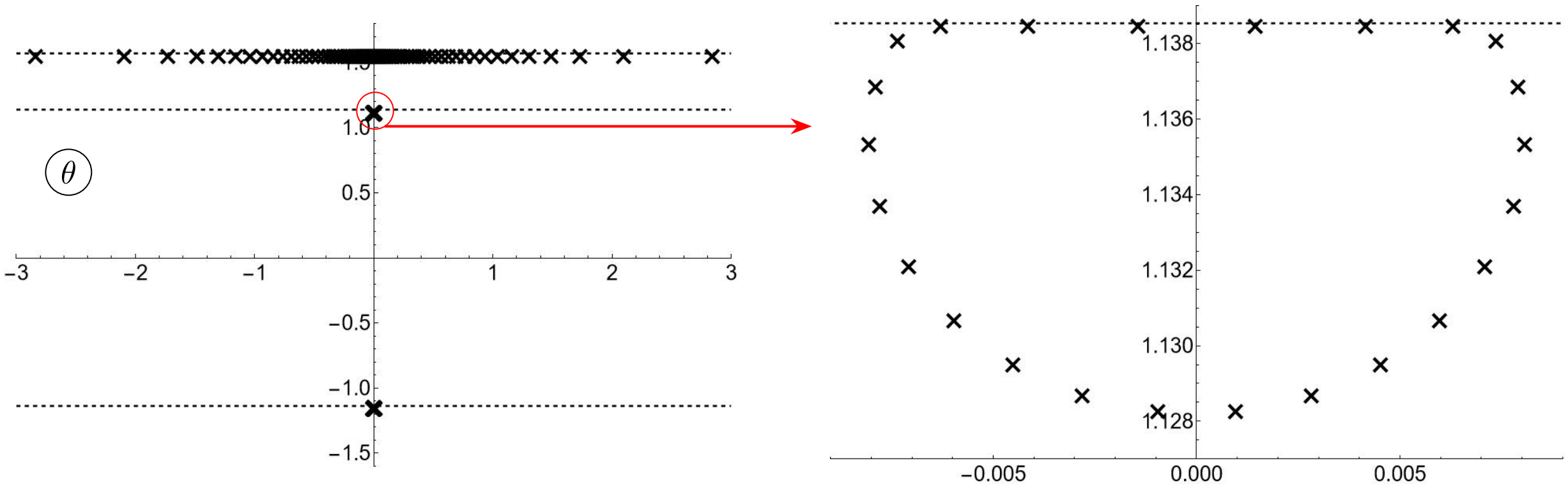

Solving the systems \eqref{baesimp1} for $\alpha_m^{(0)}$ and \eqref{askj8732hgsd}
for $\tilde{\alpha}_m^{(0)}$ numerically poses no difficulties.
Thus, formula \eqref{asnmcxj12} combined with \eqref{kjsajhhj21},\,\eqref{sakj892jh} or
\eqref{ncnbdbhg12},\,\eqref{98ui32yt7621} and \eqref{kjsasdasdasda8923hjbn} with the correction terms ignored, provides
an initial approximation for the iterative  solution of the Bethe Ansatz equations when the anisotropy parameter is close to
$\frac{\pi}{r}$ or $\frac{2\pi}{r}$, respectively.
The Bethe roots may then be continuously deformed in the parameter $\gamma$ to any value within the interval $(\frac{\pi}{r},\frac{2\pi}{r})$
with $r=5,7,\ldots\ $ (in fact, to the whole domain $\Sigma_2^{(+)}$).
The procedure remains stable provided the step size $\Delta\gamma$ is chosen to be sufficiently small.
In Fig.\,\ref{figvac240} shown is numerical data for the Bethe roots obtained in this way for $r=5$, $N=240$ and
$\gamma=\frac{\pi}{5}+\frac{10\pi}{133}$.
\medskip

\begin{figure}
\begin{center}
\scalebox{0.85}{
\begin{tikzpicture}
\node at (-4.15,3.3) {$\bar{\epsilon}$};
\node at (5.3,-2.5) {\small $\dfrac{\gamma}{\pi}$};
\node at (0,0) {\includegraphics[width=10cm]{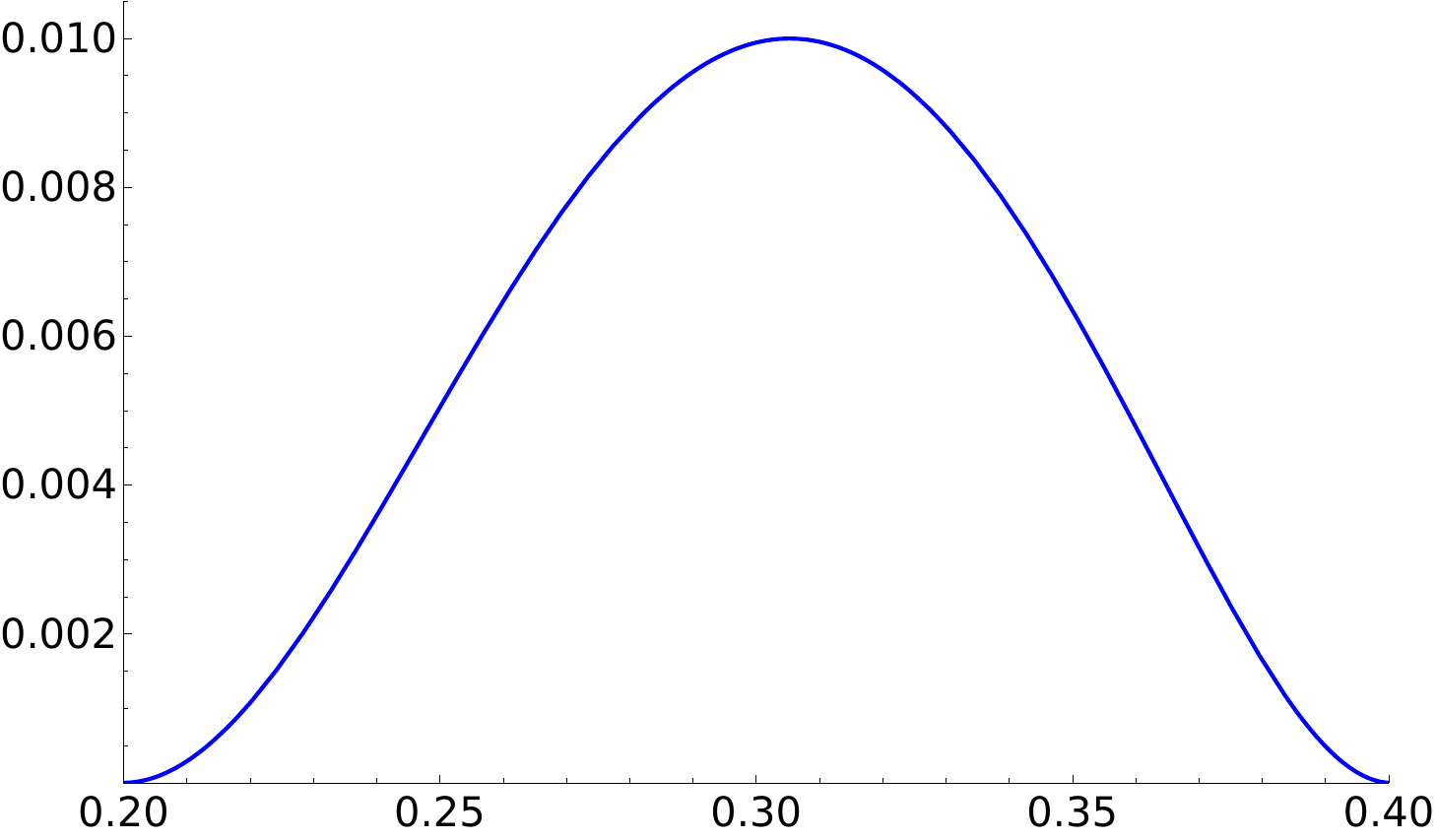}};
\end{tikzpicture}
}
\caption{%
\small%
Shown is a plot of the root mean square deviation \eqref{asjkhg2309}
as a function of the anisotropy parameter for $r=5$ and ${\tt k}=0$. The size of the lattice system was taken to be $N=240$ ($J=24$), however,
  a substantial increase in $N$ does not bring about a visible change in the plot. The maximum is located around $\frac{\gamma}{\pi}= 0.305$ 
  with the corresponding value being $\bar{\epsilon}_{\rm max}=0.010$.
For the anomalous Bethe roots depicted in the right panel of Fig.\ref{figvac240}, where $\frac{\gamma}{\pi}=\frac{1}{5}+\frac{10}{133}=
0.275$, the root mean square deviation is $0.008$. 
\label{epsRMS}}
\end{center}
\end{figure}

A study of the ground-state  Bethe roots for the spin chain of length $N=2rJ$ reveals a clear and robust structure, already evident in Fig.\,\ref{figvac240}.
The $(r-2)J$ normal roots are spread along the  line $\Im m(\theta)=\frac{\pi}{2}$ in the complex plane of $\theta=-\frac{1}{2}\log(\zeta)$. 
In contrast, the anomalous roots lie in the vicinity of the two points $\theta=\pm\frac{\ri}{2}(\pi-\gamma)$, 
tracing a closed piecewise smooth curve.
Each cluster of anomalous roots is contained within a disc whose radius is of the order of the root mean square deviation
\be\label{asjkhg2309}
\bar{\epsilon}=\bigg(\frac{1}{J}\sum_{m=1}^J|\epsilon_m|^2\bigg)^{\frac{1}{2}}\,.
\ee
The dependence of $\bar{\epsilon}$ on the anisotropy parameter is shown in Fig.\,\ref{epsRMS} for  $r=5$ and $J=24$. It vanishes at the boundaries 
of the interval $(\frac{\pi}{5},\frac{2\pi}{5})$, indicating the collapse of the anomalous roots, while it reaches a maximum near $\frac{\gamma}{\pi}\approx 0.305$. 
We observed that the function $\bar{\epsilon}(\gamma)$   exhibits only a weak dependence on $J>10$. 
\medskip

In the limit $N\to\infty$ the normal roots become densely distributed along the  line $\theta=\frac{\ri\pi}{2}+\alpha$ with the density 
$\rho^{({\rm n})}(\alpha)$ \eqref{oias982y32yttyAA}, while the anomalous roots accumulate along two compact loci, which 
are related to each other via complex conjugation.  Unlike for the  
  cases  when $\gamma\to\frac{\pi}{r},\frac{2\pi}{r}$, the non-linear integral equations for the determination of $\rho^{({\rm n})}(\alpha)$ 
  do not decouple from those for the shape 
 of the loci and the corresponding densities. The equations are rather complicated and since we were not able to solve them analytically they are not presented here.
 We just mention that the Fourier transform of the density for the normal roots defined through
\bea\label{jkas7812hgd}
\rho^{({\rm n})}(\alpha)=\int_{-\infty}^{\infty}\frac{\rd k}{2\pi}\ \tilde{\rho}^{({\rm n})}(k)\ \re^{\ri k\alpha} \ ,
\eea
is given by
\be
\tilde{\rho}^{({\rm n})}(k)=
\frac{1}{(r-2)\cosh(\frac{\pi-\gamma}{2}\,k\big)}\bigg[
\frac{
\sinh(\frac{\pi k}{2})\,\sinh\big((\frac{\gamma}{2}-\frac{\pi}{2r})\,k\big)}{\sinh(\frac{\pi k}{2r})
\,\sinh\big(\frac{\gamma}{2}\, k\big) }
+\sinh\big((\tfrac{\pi}{2}-\gamma) \,k\big)\Big(S(k)+\coth(\tfrac{\gamma}{2}\, k)\Big)\bigg],
\ee
where $S(k)$ encodes the contribution of the anomalous roots:
\be
S(k)=\lim_{J\to\infty}\Bigg(\frac{1}{J}\,\sum_{m=1}^{J}
\sinh\big(\ri k\epsilon_m\big)\Bigg)\, .
\ee
In the limiting cases $\gamma\to\frac{\pi}{r}$ and $\gamma\to\frac{2\pi}{r}$ all $\epsilon_m$ vanish for finite  $J$ (see \eqref{kjsajhhj21},\,\eqref{ncnbdbhg12}),
so that $S(k)=0$.
The computation of the Fourier transform \eqref{jkas7812hgd} then results in formulae \eqref{rhoA} and \eqref{rhoB}, respectively.
\medskip

If the densities of the Bethe roots  were available in closed form, the specific bulk energy $e_\infty$ as well as 
all $e_\infty^{(a)}$ from eq.\,\eqref{kjas8732hj12} could have been found analytically by means of eqs.\,\eqref{kjjhhg2} and \eqref{jashg87y3bsd}.
In the absence of such analytic expressions, we resorted to their numerical computation via the solution of 
the Bethe Ansatz equations for increasing $N$ followed by an  interpolation to $N=\infty$. 
For $r=5$ we have presented our data for 
$e_\infty^{(a)}$   in Figs.\,\ref{fufig} and \ref{vinfty_fig}.
\medskip

Apart from the numerical work, we have obtained some analytical results concerning the functions $e_\infty^{(a)}(\gamma)$ for $r=5$. These are based on 
systematically developing the perturbative expansion for the ground-state Bethe roots in the vicinity of $\gamma=\frac{\pi}{5},\frac{2\pi}{5}$,
which was initiated in eqs.\,\eqref{kjsajhhj21} and \eqref{ncnbdbhg12}. Our computations yield
\bea\label{masnbnbv21nbv23}
\sin^2(5\gamma)\,e_\infty&=&
-\frac{10}{\pi^2}(\pi-\gamma)\,\cot\Big(\frac{\pi^2}{10(\pi-\gamma)}\Big)  \\[0.2cm]
&+&\Bigg(\frac{8\cot^2\big(\frac{\pi^2}{10(\pi-\gamma)}\big) }{5(\pi-\gamma)}
+\frac{\cos(5\gamma)}{\cos^2\big(\frac{\pi^2}{5(\pi-\gamma)}\big)}\Bigg)\, \sin(5\gamma)
+O\big(\sin^2(5\gamma)\big)\qquad\qquad (r=5)\,.\nonumber
\eea
Here $O\big(\sin^2(5\gamma)\big)$ means  the corrections are such that their absolute value is uniformly bounded by 
$C\,\sin^2(5\gamma)$ on the full interval $\gamma\in(\frac{\pi}{5},\frac{2\pi}{5})$ with some constant $C$\ (which may  be chosen as $C=2.06$).
In addition, we have found 
\be\label{masnbnbv21nbv23AA}
e^{(a)}_\infty-e_\infty=
 - \frac{\cot(5\gamma)}{\cos^2\big(\frac{\pi^2}{5(\pi-\gamma)}\big)}\ \sin^2\Big(\frac{a \pi}{5}\Big)- \frac{\cot(\frac{5\gamma}{2})}{4\cos^2\big(\frac{\pi^2}{5(\pi-\gamma)}\big)}\ 
 \sin^2\Big(\frac{2a \pi}{5}\Big)
+O(1)
\qquad\qquad (r=5)\, .\\[0.2cm]
\ee
The above formulae are presented mainly as a compact way of encoding
the first two terms in the expansion of $e^{(a)}_\infty$ about  $\gamma=\frac{\pi}{5}$ and $\frac{2\pi}{5}$.
Of course, there is  significant freedom in writing them.
\medskip

Finally, we note that the functions
$\sin^2(r\gamma)\,e^{(0)}_\infty$  as well as the ratios $e^{(a)}_\infty/e_\infty$ are analytic  at $\gamma=\frac{\pi}{r},\frac{2\pi}{r}$. Thus we expect that no phase transition occurs for
$\gamma=\frac{\pi}{r},\frac{2\pi}{r}$ with $r= 3,5,7,\ldots\ $, which may have been already guessed from the degeneracy diagrams
for finite system size from Fig.\,\ref{difisds}. 
At the same time, as $\gamma=\frac{\pi}{r}\,A$, with $A=1,2,\ldots,r-1$, the matrix $\sin^2(r\gamma)\,\mathbb{H}$ turns out to be non-diagonalizable for finite $N$.
This explains why the Bethe Ansatz equations are not literally  applicable for such values of the anisotropy parameter.

\subsubsection{Comments on  case of even $r\ge 4$}
The above analysis, performed for odd $r$, can be readily adapted to the case of even $r$ as well.
We will not elaborate on it here
in any detail, but just mention that the analogue of \eqref{asnmcxj12}, describing
the splitting of the roots into the groups of normal and anomalous ones, reads as
\be\label{eq:split-even}
\big\{\zeta_m\big\}_{m=1}^{\frac{N}{2}}=
\big\{\!-\re^{-2\alpha_m+\frac{\ri\pi}{r}}\big\}_{m=1}^{(r-2)J}\,{\mathlarger{\mathlarger{ \cup}}}\,
\big\{\!-q\,\re^{-2\epsilon_m+\frac{\ri\pi}{r}}\big\}_{m=1}^{J}\,{\mathlarger{\mathlarger{ \cup}}}\,
\big\{\!-q^{-1}\re^{-2\epsilon^*_m+\frac{\ri\pi}{r}}\big\}_{m=1}^{J}
\ \ \ \ (r=4,6,8,\ldots)\,.
\ee
This pattern differs from that for  odd $r$ by the
rotation $\zeta\mapsto \re^{\frac{\ri\pi}{r}}\zeta$. 
Recall that when  $r$ is even  the ground state $\bm{\psi}_0$ is not ${\cal CPT}$-invariant:
as follows from eqs.\,\eqref{k23j54nbfk} and \eqref{9832uy1}, it is  unchanged under a combination of 
the ${\cal CPT}$  transformation and one-site translation. At the level of the Bethe roots, it implies that the set 
$\{\zeta_m\}$ is invariant under a reflection across the line containing the ray 
$\arg(\zeta)=\frac{\pi}{r}\!:\, $ $\zeta\mapsto \re^{\frac{2\pi\ri}{r}}\,\zeta^*$. This exchanges the  groups of
anomalous roots in \eqref{eq:split-even}, while the normal ones are mapped to themselves.
 In the limits $\gamma\to\frac{\pi}{r}$ and $\gamma\to\frac{2\pi}{r}$ the 
anomalous roots tend to $\zeta=-q^{\pm1}\,\re^{\frac{\ri\pi}{r}}$.
As in the case of odd $r$, their  leading behaviour is described by the same system of equations \eqref{ias87uyh2hjd} for
$Z_m$ with the same scales $A_J$ \eqref{jksa723huhg} and $\tilde{A}_J$ \eqref{kjsasdasdasda8923hjbn}.
At $\gamma=\frac{2\pi}{r}$ the point
$\zeta=-\re^{\frac{\ri\pi}{r}}$ on the ray of the normal roots becomes a zero of the
source term, and $2J$ of the normal roots condense there  similar to what happens for odd $r$.
\medskip

The description of the ground-state Bethe roots is valid in the larger domains $\gamma\in\Sigma_2$ (even $r$) and $\gamma\in\Sigma_2^{(+)}$ (odd $r$), which include the segment $\gamma\in(\frac{\pi}{r},\frac{2\pi}{r})$,
see Fig.\,\ref{difisds}. However, for the  ${\cal Z}_4$ invariant spin chain at finite $N\le 24$
and with the anisotropy parameter  in the close vicinity of 
$\gamma/\pi=0.164$,
it was observed that although the ground-state is $r$-fold degenerate the corresponding Bethe roots 
are not of the form \eqref{eq:split-even}.  Instead, the number of normal roots is $(r-2)J+2$, while 
there are $J-1$ anomalous roots clustering around $\zeta=-q^{\pm1}\re^{\frac{\ri\pi}{r}}$.
We constructed the so-called RG trajectory (see Sec.\,\ref{sec5}, below) for  this state by means of the Bethe Ansatz equations.
It was found that for  larger system sizes its energy exceeds the energy of the state with the pattern \eqref{eq:split-even}.
Thus as $\gamma\in\Sigma_2,\Sigma_2^{(+)}$ we expect that the pattern of Bethe roots for $\bm{\psi}_0$ is described by \eqref{asnmcxj12} and \eqref{eq:split-even}
provided the number of lattice sites is sufficiently large.

\subsection{Ground-state Bethe roots for quasi-periodic boundary conditions $(r=5,7,\ldots)$}
The previous analysis is  readily generalized to the case of quasi-periodic boundary conditions.
The effect of a non-zero twist parameter ${\tt k}$ is to slightly deform the positions of the Bethe roots
without bringing about a qualitative change in their pattern.
The relation
\be
\{\zeta_m\}_{m=1}^{\frac{N}{2}}=\{\zeta_m^*\}_{m=1}^{\frac{N}{2}}
\ee
continues to hold true and is a manifestation of the ${\cal CPT}$-invariance of the ground  state,
\be
\hat{\cal C}\hat{\cal P}\hat{\cal T}\bm{\psi}_0=\bm{\psi}_0\, ,
\ee
however, the sets  $\{\zeta_m\}_{m=1}^{\frac{N}{2}}$ and  $\{\zeta_m^{-1}\}_{m=1}^{\frac{N}{2}}$
no longer coincide. The roots are
still split into three groups as in \eqref{asnmcxj12}, where the behaviour of  $\alpha_m$ and $\epsilon_m$ 
near the boundary of the  domain  $\gamma\in(\frac{\pi}{r},\frac{2\pi}{r})$ is described by eqs.\,\eqref{kjsajhhj21} and \eqref{ncnbdbhg12}. 
The  coefficients controlling the leading behaviour
appearing therein now satisfy a slightly modified system of equations following from the Bethe Ansatz equations.
As an illustration, consider the limit $\gamma\to\frac{\pi}{r}$, where the relevant expansion coefficients are 
$\alpha_m^{(0)}$ and $\epsilon_m^{(2)}$.
The equations determining $\alpha_m^{(0)}$ are of the same form as \eqref{baesimp1},  but in  the right-hand side 
one should replace the Bethe numbers $I_m$ by $I_m^{({\rm vac})}-{\tt k}$ with $I_m^{({\rm vac})}$ given by \eqref{imvacdfasd}.
For ${\tt k}\ne 0$ the constant $A_J$ in eq.\,\eqref{jksa723huhg} is no longer real and positive --
it becomes a complex number.
Consequently, for the anomalous roots, it is convenient to introduce $Z_m$ as
\be\label{asdh21g3hjasdA}
\epsilon_m^{(2)}=\ri |A_J|\, Z_m\,.
\ee
Then, they would satisfy the algebraic equations
\be\label{kas9872uy3hds}
\big(Z_m\big)^{2J}=-\re^{2\pi\ri\chi}\prod_{j=1}^{J}\big(Z_j^*+Z_m\big)\ \qquad\qquad \big(m=1,2,\ldots,J\big)
\ee
with $\chi\in(-\frac{1}{2},\frac{1}{2}]$ such that
\be\label{asdh21g3hjasdAA}
\chi=-{\tt k}+\frac{J}{2\pi}\,\arg(A_J)\, \qquad {\rm mod}\ 1\,.
\ee
In the case of periodic boundary conditions the phase $\chi$ vanishes, while the set $\{Z_m\}$ coincides with its complex conjugate. This way
  \eqref{kas9872uy3hds} reduces to the algebraic system \eqref{ias87uyh2hjd}.

\bigskip
The equations \eqref{kas9872uy3hds} have many solutions. To specify the one corresponding to the ground state  they should
be re-written in logarithmic form, where the phases arising from the multi-valuedness of the logarithm
can be fixed by comparing the ${\tt k}\to0$ limit of the resulting system with \eqref{sys1A}.
As $J\to\infty$ the relevant solution  $\{Z_m\}$ accumulates along
the locus which turns out to be the same as in the case of periodic boundary conditions. 
 Moreover, the densities describing their distribution remain unchanged. Of course, for
 large but finite $J$ the roots $Z_m$ depend on ${\tt k}$. In Appendix \ref{AppBB}
 the quantization condition generalizing  eqs.\,\eqref{akjsu23hg12AAA}--\eqref{89267ty12} is quoted, which
  provides an approximate solution for  \eqref{kas9872uy3hds}.
 \medskip

\begin{figure}
\begin{center}
\scalebox{0.85}{
\begin{tikzpicture}
\node at (-4.4,3.6) {$\sin^2(5\gamma)\,v$};
\node at (5.3,-2.6) {\small $\dfrac{\gamma}{\pi}$};
\node at (0,0) {\includegraphics[width=10cm]{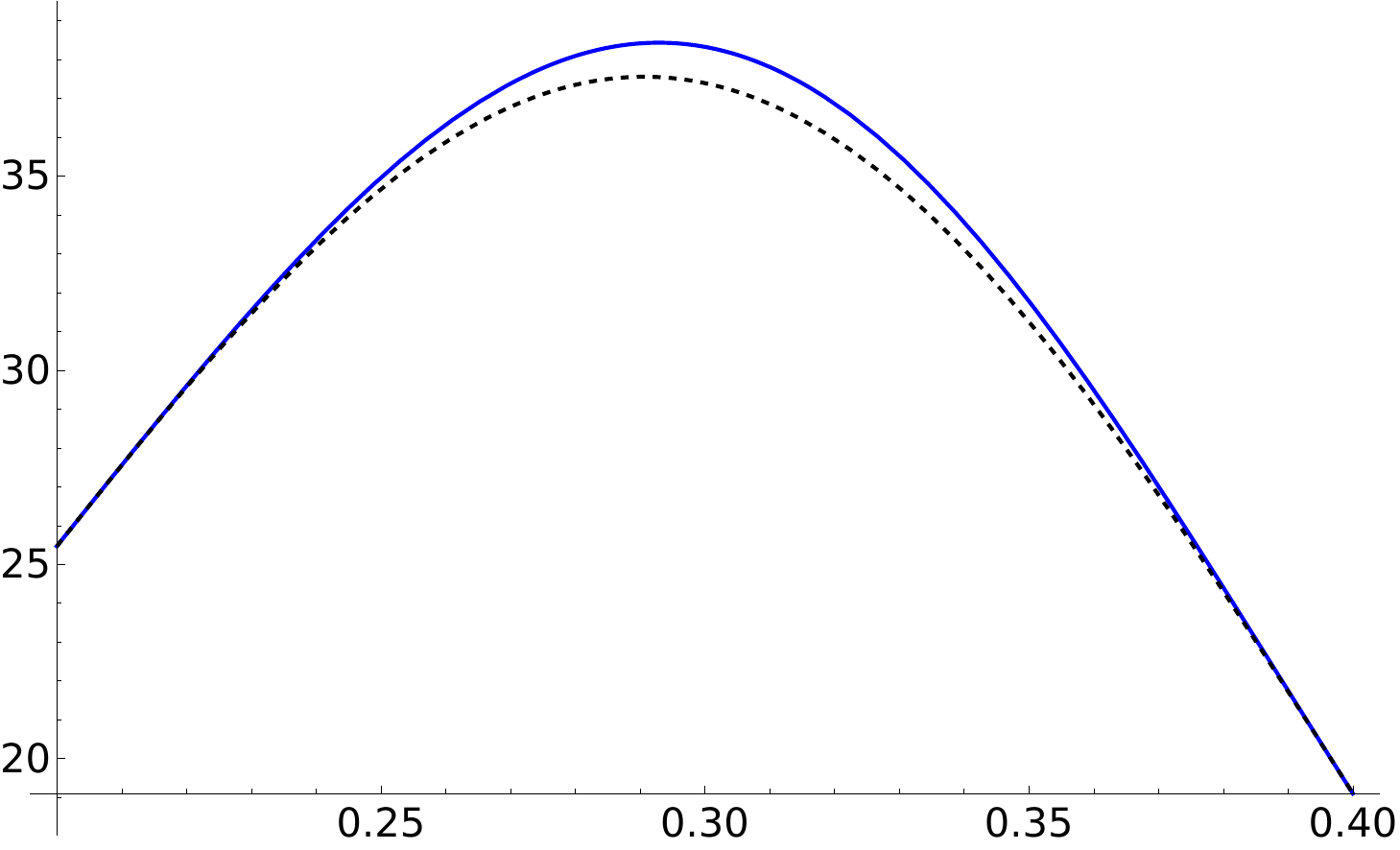}};
\end{tikzpicture}
}
\caption{%
\small%
The solid blue curve in the figure represents the numerical results for $v$ from eq.\,\eqref{kmzxvwqer723jfsd} for the case of the ${\cal Z}_5$-invariant spin chain.
The black dashed line is a plot of the right hand side of \eqref{kjh7823656521} with the correction terms omitted.
\label{vferm_fig}}
\end{center}
\end{figure}

 Now, following the line discussed in the previous subsection, one can obtain numerically the Bethe roots
 for the ground state of the spin chain for   $\gamma\in\big(\frac{\pi}{r},\frac{2\pi}{r}\big)$ and 
 ${\tt k}\in\big(\!\!-\frac{1}{2},\frac{1}{2}\big]$. From this data the eigenvalues  of
 ${\widetilde {\mathbb{H}}}^{(a)}$ are computed by means of eq.\,\eqref{kjjhhg2}. As expected, the extensive part turns out to not depend on the twist parameter ${\tt k}$.
 We also found that the difference of the ground-state  energies of the ${\cal Z}_r$-invariant inhomogeneous XXZ spin-$\frac{1}{2}$ chain 
 for quasi-periodic and periodic boundary conditions behaves as
\be\label{kmzxvwqer723jfsd}
{\cal E}_{\bm{\psi}_0}-{\cal E}_{\bm{\psi}_0}\big|_{{\tt k}=0}\asymp \frac{2r\pi v}{N}\,\frac{\pi}{2\gamma}\,{\tt k}^2+ o(N^{-1})\, .
\ee
Here $v$ is a certain function of the anisotropy parameter $\gamma$. Similar to the specific bulk energy, it is singular as $\gamma\to\frac{\pi}{r},\frac{2\pi}{r}$,
but the combination $\sin^2(r\gamma)\,v$ remains finite and non-vanishing at the end-points
of the domain for $\gamma$, see Fig.\,\ref{vferm_fig} concerning the case $r=5$.
We did not obtain an analytical expression for this function except the first few
terms of its expansion near $\frac{\pi}{5}$ and $\frac{2\pi}{5}$ for $r=5$, which can be encoded by the formula similar to eqs.\,\eqref{masnbnbv21nbv23} and \eqref{masnbnbv21nbv23AA},
\be\label{kjh7823656521}
\sin^2(5\gamma)\,v=\frac{100}{\pi^2}\,(\pi-\gamma)-
\frac{16\sin(5\gamma)}{\pi-\gamma}\,\cot\Big(\frac{\pi^2}{10(\pi-\gamma)}\Big)+
O\big(\sin^2(5\gamma)\big)\qquad\qquad (r=5)\  .
\ee

\subsection{Partition function of  ${\cal Z}_r$-invariant inhomogeneous six-vertex model\label{sec43}}
The ${\cal Z}_r$-invariant inhomogeneous six-vertex model 
shares the same integrable structure as the ${\cal Z}_r$-invariant inhomogeneous XXZ spin-$\frac{1}{2}$ chain.
Here we discuss some  properties concerning the partition function of the classical statistical system in the thermodynamic limit,
which readily follow from the above analysis of the ground-state sector of the spin chain.
\medskip

\medskip
The partition function is expressed in terms of the $r$-row transfer-matrix \eqref{askjdhk2jh31}.
It is straightforward to show that the latter
for $\zeta=-q^{-1}$  becomes the 
$r$-site translation operator $\mathbb{K}$ up to an overall factor (see, e.g., eq.\,(6.10) in ref.\cite{Bazhanov:2020new}).
Furthermore,
taking into account the definition of the Hamiltonian $\mathbb{H}$ \eqref{Helldef1A},
one finds 
\be\label{2389jhsdas}
\mathbb{T}^{{\scriptscriptstyle(r{\textrm -}{\rm row})}}\big(-q^{-1}\re^{-2\ri\beta}\big)=\re^{\frac{\ri}{2}(\pi-r\gamma)N}\, 
\big(2\sin(r\gamma+r\beta)\big)^N\,\mathbb{K}\ \re^{-\beta\mathbb{H}}\,
\big(1+O(\beta^2)\big)
\ee
as $\beta\to 0$.
The obtained  formula implies that
the ground state of the ${\cal Z}_r$-invariant spin-$\frac{1}{2}$ chain is also an  eigenstate of the $r$-row transfer-matrix 
$\mathbb{T}^{{\scriptscriptstyle(r{\textrm -}{\rm row})}}(\zeta)$ \eqref{rrowaosdfh18792},
corresponding to an eigenvalue $\Lambda_{\rm vac}^{{\scriptscriptstyle(r{\textrm -}{\rm row})}}$ of maximal absolute value, provided
\be\label{n23b4mnb3123}
\zeta=-q^{-1}\ \re^{-2\ri \beta}
\ee
and $\beta\in(0,\beta_*)$ 
with some $\beta_*=\beta_*(N)>0$.
This eigenvalue has the following large-$N$ asymptotic behaviour:
\be\label{kasdnb23mn123}
\Lambda_{\rm vac}^{{\scriptscriptstyle(r{\textrm -}{\rm row})}}\asymp \,
\sigma_{\scriptscriptstyle\! N}\,\re^{\ri (\frac{\pi}{2}-\frac{r\gamma}{2}-r\beta) N}\,
\exp\big(
-NF(\beta)+O(N^{-1})\big)\, .
\ee
Here $\sigma_{\scriptscriptstyle\! N}$ is the value of the $r$-site translation operator in the ground-state sector \eqref{n238712hgvblas}. 
In the case of a  ${\cal T}$-invariant ground state,  $F(\beta)$ is a real valued function when $\beta$ is real.
This follows from the definition of the $r$-row transfer-matrix, $\mathbb{T}^{{\scriptscriptstyle(r{\textrm -}{\rm row})}}(\zeta)=\prod_{\ell =1}^r\mathbb{T}(\zeta\eta_\ell)$,
and the action of the time reversal conjugation  on  $\mathbb{T}(\zeta)$ 
\eqref{kjsa8723uhjuioq}.
The presence of the phase factor
multiplying the exponential  in \eqref{kasdnb23mn123}
 comes from the non-standard
convention \eqref{rmat},\eqref{iaisauys} with $\eta_j=(-1)^r\,\re^{\frac{\ri\pi}{r}(2j-1)}$ for the one-row transfer-matrix.
\medskip

Let us redefine the Boltzmann weights of the  ${\cal Z}_r$-invariant inhomogeneous six-vertex model by making the replacement
$R^{b_1 b_2}_{a_1 a_2}\mapsto (q/\zeta)^{\frac{1}{2}}\,R^{b_1 b_2}_{a_1 a_2}$. 
Then
one may  expect that  the function $\frac{1}{r}\, F(\beta)$  coincides with 
the specific free energy of the  classical statistical system  for $\beta$ belonging to some finite interval,
\be
\beta\in(0,\beta_{\rm crit})\qquad\qquad {\rm with}\qquad\qquad \beta_{\rm crit}=\beta_{\rm crit}(\gamma)>0\ .
\ee 
It is worth pointing out that the  $N\to\infty$ limit of $\beta_*(N)$,
which determines the range of $\beta$ when the ground-state of the spin chain is  the eigenstate of the $r$-row transfer-matrix  with maximum absolute value,
 does not necessarily coincide 
with $\beta_{\rm crit}$. This is related to the fact that, in the thermodynamic limit, an infinite number of eigenvalues $\Lambda^{{\scriptscriptstyle(r{\textrm -}{\rm row})}}$ possess the leading asymptotic \eqref{kasdnb23mn123}
with the same $F(\beta)$ as for the ground state.
 The curve $\beta=\beta_{\rm crit}(\gamma)$ delineates  the phase boundaries
  of the  ${\cal Z}_r$-invariant inhomogeneous six-vertex model in the $(\gamma,\beta)$-plane. We postpone a  detailed
discussion of the phase diagram of the system, including our results for $\beta_{\rm crit}(\gamma)$, 
to the separate publication \cite{paper2}.

\medskip
For a non-degenerate ground state, the function $F(\beta)$ can be obtained in closed analytical form.  This is because,
in view of the  ${\cal Z}_r$-invariance of the state,
 the corresponding  Bethe roots
for finite $N$ organize into exact $r$-strings:
\be\label{asbbvhg23vh4gf}
\zeta_j^{(a)}=\re^{\frac{2\pi\ri}{r}(a-1)}\,\big(\tilde{\zeta}_j\big)^{\frac{1}{r}}\qquad{\rm with} \qquad  a=1,\ldots,r\, .
\ee
It is easy to check that, if $\zeta_j^{(a)}$ obey  the Bethe Ansatz equations   \eqref{bae} for the ${\cal Z}_r$-invariant spin-$\frac{1}{2}$ chain, then
 the set  $\{(-1)^A\tilde{\zeta}_j\}$, with $A=[\frac{r\gamma}{\pi}]$, satisfies the Bethe Ansatz equations for
 the Heisenberg XXZ spin-$\frac{1}{2}$ chain. In the latter equations $q$ and $N$  should be replaced by
$\tilde{q}=(-1)^A \,q^r$ and $\tilde{N}=\frac{N}{r}$, respectively. Moreover, if $\{(-1)^A\tilde{\zeta}_j\}$ are the Bethe roots corresponding
to the ground state of the Heisenberg chain, then the roots \eqref{asbbvhg23vh4gf} are the ground-state Bethe roots for the 
${\cal Z}_r$-invariant spin chain. This follows from the fact that the formula for the energy \eqref{asnb12bv89hhdf}, 
upon  the substitution \eqref{asbbvhg23vh4gf}, coincides with the expression for the energy of the homogeneous model  
multiplied by $r^2$. 
Carrying over the  well-known result for the usual six-vertex model \cite{Baxter:1982zz} and taking into account 
that the eigenvalue of the $r$-site translation operator for the singlet ground state  is given by \eqref{2n3bv4v32}, i.e.,
\be
\sigma_{\scriptscriptstyle\! N}=(-1)^{\frac{N}{2}A}\ \qquad\qquad \qquad  ({\rm singlet\ ground \ state  })\,,
\ee
one can show
\be\label{asdmnbm3nb123}
F(\beta)=-\log\big(2\sin(\mu-r\beta)\big) -\int_0^\infty\frac{{\rm d}x}{x}\ \frac{\sinh( 2r\beta x)\sinh\big( (\pi-\mu) x\big)}
{\sinh(\pi x)\,\cosh(\mu x)}\qquad 
  \big({\rm singlet\ ground \ state   }\big)\, .
\ee
Here, instead of the anisotropy parameter 
we use  $\mu\in(0,\pi)$ defined as
\be
\mu=\pi\,(A+1)-r\gamma\ .
\ee
A comparison of eqs.\,\eqref{2389jhsdas}  and \eqref{kasdnb23mn123}  shows that the specific bulk energy of the associated spin chain is given by
\be\label{saj2hg3hg123}
e_\infty=-r\,\cot(\mu)+\partial_\beta F(\beta)|_{\beta=0}\,.
\ee
Combining this with eq.\,\eqref{asdmnbm3nb123} yields
\be\label{saj2hg3hg123AAAAA}
e_\infty =
-2r\,\int_0^\infty{\rm d}x\ \frac{\sinh\big((\pi-\mu) x\big)}
{\sinh(\pi x)\,\cosh(\mu x)}\qquad \qquad\qquad \big({\rm singlet\ ground \ state  }\big)\, .
\ee
\medskip

The following comment is in order here.
 The asymptotic formula \eqref{kasdnb23mn123} for the eigenvalue of the
$r$-row transfer-matrix corresponding to the state
whose Bethe roots are of the form \eqref{asbbvhg23vh4gf}   is valid in the range
$-\frac{1}{2r}\,{\rm min}(\mu,\pi-\mu)<\beta< \frac{1}{2r}\,{\rm min}(3\mu,\pi+\mu)$, 
provided $F(\beta)$ is understood through
the analytical continuation of \eqref{asdmnbm3nb123}.
In connection with this, we note that although
 the  integral in that equation converges only for $\Re e(\beta)\in(-\frac{\mu}{r},\frac{\mu}{r})$,
 the  function   
\be
W(\beta)=\re^{F(\beta)}
\ee
can be analytically continued using the  so-called 
  unitarity and crossing-symmetry relations,
\begin{subequations}
 \bea\label{asjdnk1}
 &&W(\beta) W(-\beta)=\frac{1}{4\sin(\mu-r\beta)\,\sin(\mu+r\beta)} \\[0.2cm]\label{asjdnk2}
 &&W(\tfrac{\mu}{r}-\beta)= W(\beta)\,,
 \eea
\end{subequations}
resulting in   a meromorphic function on the  entire complex $\beta$-plane.

\begin{figure}
\begin{center}
\scalebox{0.90}{
\begin{tikzpicture}
\node at (-4.4,3.4) {$F(\beta)$};
\node at (5.3,-2.6) { $\beta$};
\node at (0,0) {\includegraphics[width=10cm]{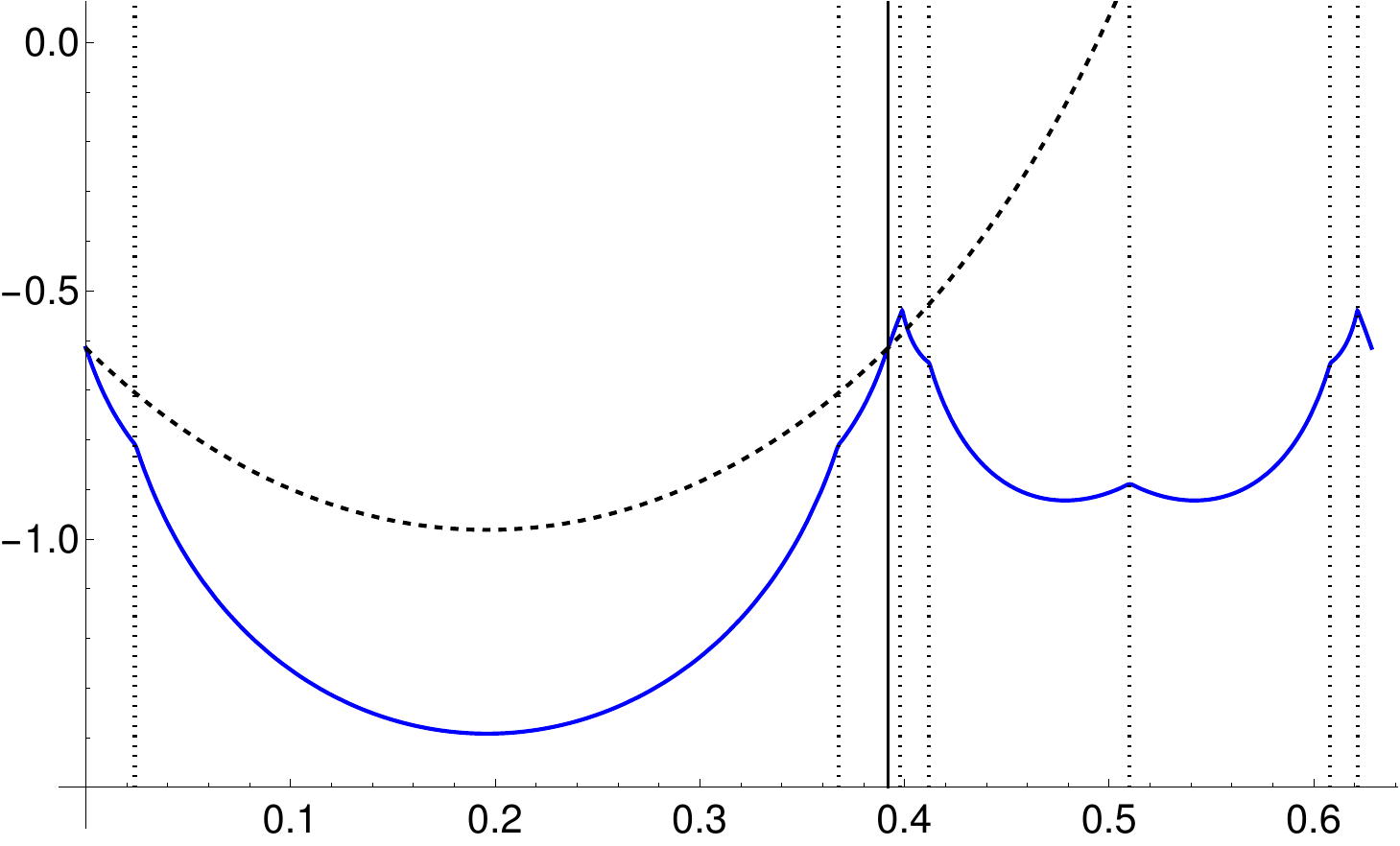}};
\end{tikzpicture}
}
\caption{%
\small%
Using the Bethe Ansatz equations,  the eigenvalue of the five-row transfer-matrix
for the ground state  of the ${\cal Z}_5$-invariant inhomogeneous 
XXZ spin-$\frac{1}{2}$ chain was computed for $\gamma=\frac{\pi}{5}+\frac{10\pi}{133}$.
The blue line  depicts $F(\beta)$, which occurs in the large-$N$ asymptotic behaviour \eqref{kasdnb23mn123} of this eigenvalue.
The dashed black line represents the function \eqref{asdmnbm3nb123} for $r=5$ and $\mu =\frac{83\pi}{133}$,
corresponding to the considered value of $\gamma$.
One may observe that the two functions intersect at the point 
$\beta=\frac{\mu}{5}=0.3921$, which is indicated by the vertical solid line.
The appearance of  seven cusps on the blue solid curve, marked by the vertical dotted lines, is explained at the end of this section.
\label{fsf2sad}}
\end{center}
\end{figure}

\medskip
Most of the  results of the present paper are illustrated on the ${\cal Z}_5$-invariant spin chain with $\gamma\in(\frac{\pi}{5},\frac{2\pi}{5})$.
In this case the ground-state energy is five-fold degenerate,
while the eigenvalue of the $r$-site translation operator is $\sigma_{\scriptscriptstyle\! N}=+1$.
All the ground states  can be chosen to be 
  ${\cal T}$-invariant. 
The singlet state, where the Bethe roots take the form \eqref{asbbvhg23vh4gf}, is still an eigenstate of the Hamiltonian.
However, the corresponding
 specific bulk energy given by formula \eqref{saj2hg3hg123AAAAA} with $r=5$ and $\mu=2\pi-5\gamma$ ($A=\big[\frac{5\gamma}{\pi}\big] =1$) is significantly greater than
 $e_\infty$ coming from the data used to produce   Fig.\,\ref{vinfty_fig} (for example,
$e_\infty=-2.03995$ versus  $e_\infty=-9.59782$ 
 for 
$\gamma=\frac{\pi}{5}+\frac{10\pi}{133}$).
 One may compute the free energy of the ${\cal Z}_5$-invariant inhomogeneous six-vertex model for $\beta\in(0,\beta_{\rm crit})$
through the solution of the Bethe Ansatz equations discussed in the previous subsections.
In Fig.\,\ref{fsf2sad} we plot $F(\beta)$,  defined through \eqref{kasdnb23mn123},
for  $\gamma=\frac{\pi}{5}+\frac{10\pi}{133}$,
 together with the function
\eqref{asdmnbm3nb123} specialized to $r=5$ and $\mu =2\pi-5\gamma=\frac{83\pi}{133}$.
The values of these  functions  coincide for $\beta=\frac{\mu}{r}$.
The picture remains qualitatively the same for any $\gamma$ belonging to the interval $(\frac{\pi}{r},\frac{2\pi}{r})$. This implies that,
 in the case under consideration,
\be\label{askdjhkh123}
\beta_{\rm crit}\le\tfrac{\mu}{r}\,\qquad \qquad {\rm for}\qquad \qquad \gamma\in(\tfrac{\pi}{r},\tfrac{2\pi}{r})\qquad \qquad  (r=5)\, .
\ee

\medskip

The numerical data presented in Fig.\,\ref{fsf2sad} shows that the function $F(\beta)$,  defined through the asymptotic formula  \eqref{kasdnb23mn123},
obeys the crossing symmetry relation
\be\label{annb32nb12}
F(\tfrac{\mu}{r}-\beta)= F(\beta)\ .
\ee
In fact, this can be proved in the following way. From the ${\cal C}$ and ${\cal P}$ transformation properties of the one-row transfer-matrix 
\eqref{n23iu21jhbnbvasqw} and the definition of the $r$-row transfer-matrix \eqref{rrowaosdfh18792}, one has
\be
 {\hat {\cal C}} {\hat {\cal P}} \,{\mathbb T}^{{\scriptscriptstyle(r{\textrm -}{\rm row})}}\big(\zeta\big)\, {\hat {\cal C}} {\hat {\cal P}}=
\zeta^{rN}\,{\mathbb T}^{{\scriptscriptstyle(r{\textrm -}{\rm row})}}\big(\zeta^{-1}\big)\, .
\ee
Thus any eigenvalue of ${\mathbb T}^{{\scriptscriptstyle(r{\textrm -}{\rm row})}}$
corresponding to a ${\cal CP}$-invariant state (which requires  $S^z=0$ and hence $N$ is even) would obey
\be
\Lambda^{{\scriptscriptstyle(r{\textrm -}{\rm row})}}(\beta)=
\re^{-\ri(2\beta+\gamma)Nr}\,\Lambda^{{\scriptscriptstyle(r{\textrm -}{\rm row})}}(-\gamma-\beta)=
\re^{\ri(\mu-2r\beta)N}\,\Lambda^{{\scriptscriptstyle(r{\textrm -}{\rm row})}}(\tfrac{\mu}{r}-\beta)
\ ,
\ee
where in the second equality we took into account the periodicity condition
$
\Lambda^{{\scriptscriptstyle(r{\textrm -}{\rm row})}}(\beta+\tfrac{\pi}{r})=\Lambda^{{\scriptscriptstyle(r{\textrm -}{\rm row})}}(\beta)\, .
$
Combining this with \eqref{kasdnb23mn123} yields  \eqref{annb32nb12}.

\medskip
An immediate question arises whether  $W(\beta)=\re^{F(\beta)}$, together with
the crossing symmetry  \eqref{asjdnk2}, would also obey the unitarity 
relation \eqref{asjdnk1} in the case $r=5$ and $\mu=2\pi-5\gamma\in(0,\pi)$. In connection with this, one may note
that any eigenvalue $\Lambda$ of the one-row transfer-matrix, considered as a function of $\beta$
such that $\zeta=-q^{-1}\re^{-2\ri\beta}$, satisfies
\be\label{asdbjh1g2j3h12}
\lim_{N\to\infty}\big(\Lambda(\beta)\Lambda(\beta-\gamma)\big)^{\frac{r}{N}}=\Big(1+(-1)^r\, \re^{-2\ri  r (\beta-\gamma)}\Big)\Big(1+(-1)^r \re^{-2\ri r( \beta+\gamma)}\Big)\,,
\ee
provided $\beta$ is restricted to a certain domain.
The proof is based on the elegant arguments originally proposed by Yu. Stroganov \cite{Stroganov} and uses the so-called
fusion relation for the transfer-matrices:
\be\label{askdn1b2m3nb123}
\mathbb{T}_{\scriptscriptstyle\frac{1}{2}}(\zeta)\,\mathbb{T}_{\scriptscriptstyle\frac{1}{2}}(q^2\zeta)=f(\zeta/q)f(q^3\zeta)\, \hat{\mathsf{1}}+f(\zeta q)\,\mathbb{T}_1(\zeta)\, .
\ee
Here $\mathbb{T}_{\scriptscriptstyle\frac{1}{2}}(\zeta)\equiv\mathbb{T}(\zeta)$ is the one-row
transfer-matrix defined in eq.\,\eqref{iaisauys}, while 
$\mathbb{T}_1(\zeta)$  is another member of the commuting family (see footnote \ref{ft2} on page 6). 
The function $f(\zeta)$ is given by
\be
f(\zeta)=\prod_{j=1}^N\big(1+\zeta/\eta_j\big)\,.
\ee
\medskip

The fusion relation \eqref{askdn1b2m3nb123}
 does not assume any constraints on the inhomogeneities.  For the ${\cal Z}_r$-invariant case with
 $\eta_j=(-1)^r\,\re^{\frac{\ri\pi}{r}(2j-1)}$ the function $f(\zeta)$
 simplifies to
\be
f(\zeta)=\big(1+\zeta^r\big)^{\frac{N}{r}}\ .
\ee
Hence
the prefactor in front of $\mathbb{T}_1(\zeta)$ in  \eqref{askdn1b2m3nb123}
has a zero of order $\frac{N}{r}$ at $\zeta=q^{-1}\,\re^{-\frac{\ri\pi}{r}\,(2m+1)}$  with integer $m$
or, equivalently,
\be\label{ask23n4nb324}
\beta=\frac{\pi}{2r}\,(2m+\kappa)\ \ \ ({\rm mod}\ \pi)\,,\qquad {\rm where}
\qquad\kappa=\begin{cases} 0 & {\rm for}\ r\ {\rm odd}\\[0.2cm]
1 &  {\rm for}\ r\ {\rm even}
\end{cases}\, .
\ee
At the same time,  the eigenvalues of $\mathbb{T}_1(\zeta)$ and  $\mathbb{T}(\zeta)$ are both 
polynomials of order $N$ in $\zeta$.
With this observation and specializing eq.\,\eqref{askdn1b2m3nb123} to a particular common eigenstate of the 
commuting family, it is straightforward to deduce
 \eqref{asdbjh1g2j3h12}. However, it remains unclear in what domain of $\beta$ 
the relation holds true. Ignoring the subtlety for the moment
and taking into account that 
\be\label{askn23bndsm}
\frac{\re^{\ri  (\frac{\mu}{2}-r\beta)}}{W(\beta)}=\lim_{N\to\infty}\Bigg(\prod_{\ell=1}^r\Lambda\Big(\beta+\frac{\pi}{2r}\,
\big(2\ell+\kappa\big)\Big)\Bigg)^{\frac{1}{N}}
\ee
one may derive
\be\label{aksjdhkj1h23123}
\frac{\re^{-2\ri r \beta}}{W(\beta)W(\beta+\frac{\mu}{r})}=\big(1-\re^{-2\ri  (r\beta+\mu )}\big)\big(1-\re^{-2\ri ( r\beta-\mu)}\big)\ .
\ee
Together with the crossing symmetry relation, $W(\tfrac{\mu}{r}-\beta)= W(\beta)$,
this  implies
\eqref{asjdnk1}. 
\medskip

\begin{figure}
\begin{center}
\scalebox{1.1}{
\begin{tikzpicture}[font=\Huge, 
Deco/.style={postaction={
pattern={
Lines[angle=-45, distance=6mm,  line width=3mm]
},    pattern color=blue,
}},
]
\draw[fill = blue, draw = white, opacity = 0.3] (1.6,0) circle (0.07cm and 0.32cm);
\draw[fill = blue, draw = white, opacity = 0.3] (-1.585,0) circle (0.07cm and 0.32cm);
\draw[fill = blue, draw = white, opacity = 0.3]  (8.5,0) circle (2.6cm);
\draw[fill = blue, draw = white, opacity = 0.3]  (2.9,-2.5) rectangle (4,2.5);
\draw[fill = white, draw = white] (3.77,0) circle (0.1cm and 0.4cm);
\draw[fill = blue, draw = white, opacity = 0.3]  (-2.9,-2.5) rectangle (-4,2.5);
\draw[fill = white, draw = white] (-3.77,0) circle (0.1cm and 0.4cm);
\node at (0,0) {\includegraphics[width=8cm]{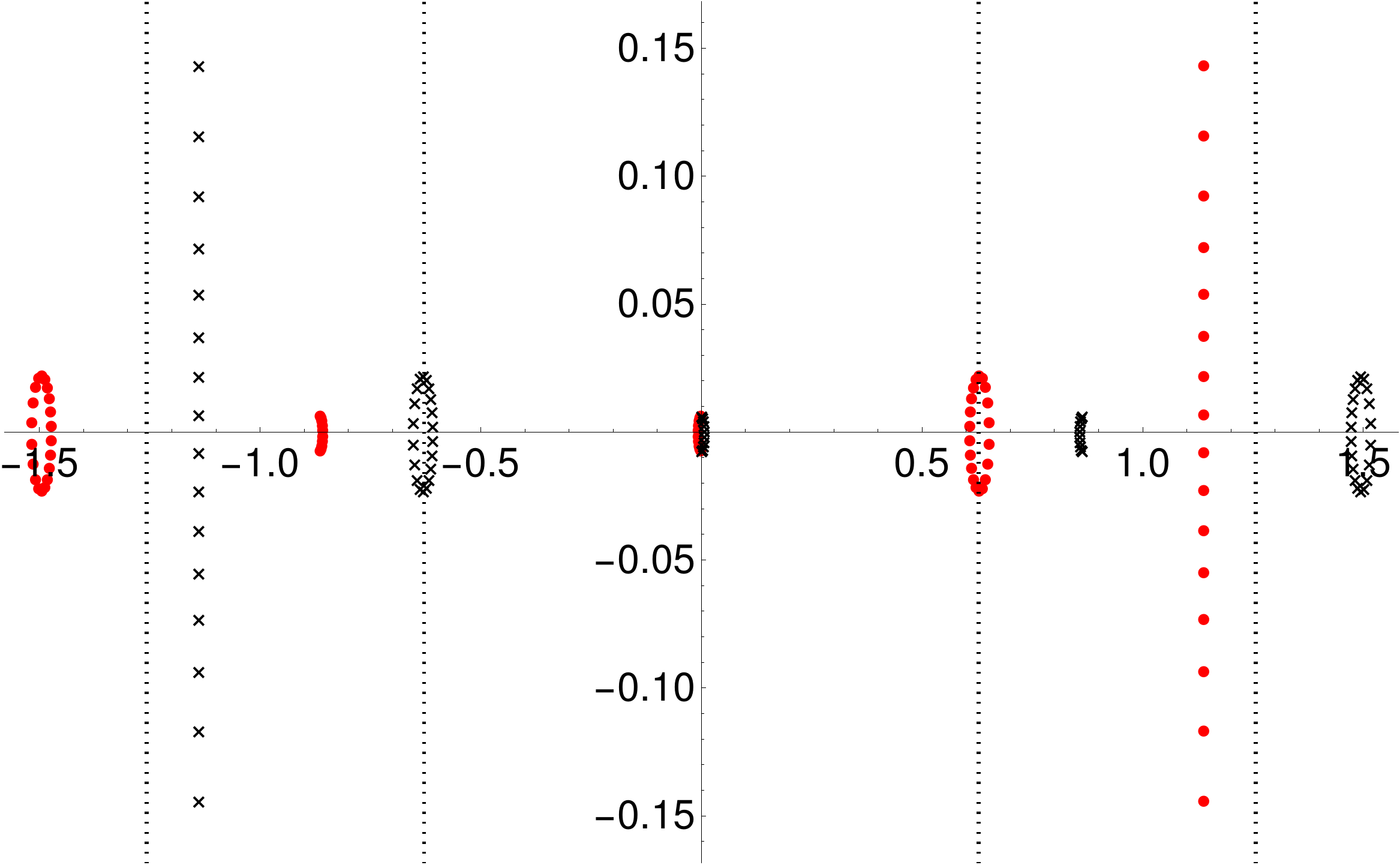}};
\node at (8.5,0) {\includegraphics[width=5.5cm]{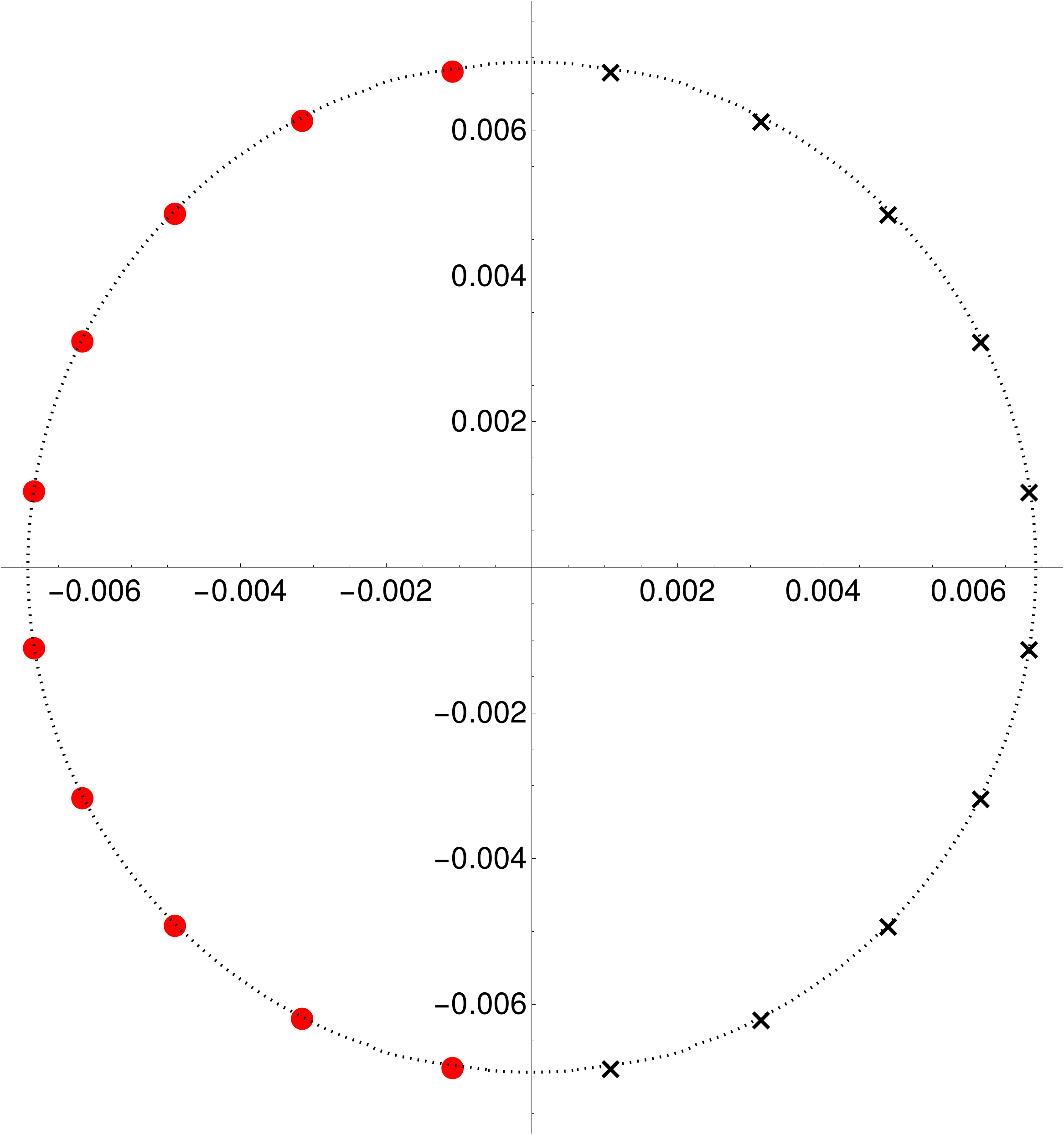}};
\node at (-2.4,1.48) {\small $\beta$};
\draw  (-2.4,1.5) circle (0.25cm);
\node at (11,1.98) {\small $\beta$};
\draw  (11,2) circle (0.25cm);
\draw[red,-{Stealth}] (0.1,-0.2)  arc
[start angle = -160,
end angle = -40,
x radius = 3cm,
y radius = 1.5cm];
\end{tikzpicture}
}
\caption{%
\small%
Shown in the complex plane of $\beta$ 
 are the zeroes of  $\Lambda(\beta)\,\Lambda(\beta-\gamma)$, where
$\Lambda(\beta)$ is the eigenvalue of the one-row transfer-matrix for the ground state $\bm{\psi}_0$ of the
${\cal Z}_5$-invariant inhomogeneous XXZ spin-$\frac{1}{2}$
 chain. Recall that $\beta$ is related to the spectral parameter as $\zeta=-\re^{-\ri (2\beta+\gamma)}$ and
hence the points $\beta$ and $\beta+\pi$ should be identified. The size of the spin chain was set to $N=100$, while
the parameters were  taken to be $\gamma=\frac{\pi}{5}+\frac{10\pi}{133}$ and ${\tt k}=\frac{1}{20}$.
The red bullets correspond to the zeroes of $\Lambda(\beta)$, while the black crosses represent those
of $\Lambda(\beta-\gamma)$. The vertical dotted lines mark
$\Re e(\beta)=\pm\frac{\pi}{5},\,\pm\frac{2\pi}{5}$.  In the right panel
provided is a close up for the zeroes  in the vicinity of $\beta=0$.
Note that some of the zeroes with $\Re e(\beta)=\pm\frac{1}{2}(\pi-\gamma)$ are not shown in the left panel since their imaginary parts are too large to be displayed conveniently.
As  $N\to\infty$, all of the zeroes become densely distributed
along the two vertical lines $\Re e(\beta)=\pm\frac{1}{2}(\pi-\gamma)$,  as well as the seven loci, whose shape can be already 
qualitatively deduced from the data for $N=100$. Five of the loci form closed curves
resembling circles, 
while two of them are open curves, well approximated by semi-circles. 
The formula \eqref{asdbjh1g2j3h12}, involving  the   $N\to\infty$ limit,
holds  in the connected regions containing the points  $\beta=0,\,\pm\frac{\pi}{5},\,\pm\frac{2\pi}{5}$, which are shaded in blue.
Near $\beta=0$, this relation is satisfied in the interior of the circle-like curve depicted by the dotted line in the right panel of the figure.
The latter is well approximated by  the generalized conic with the quadrupole angular dependence 
$p/|\beta|=1+\varepsilon\cos\big(2\,{\rm arg}(\beta)\big)$ with $p= 6.9\times 10^{-3}$ and $\varepsilon= 1.1\times 10^{-3}$.
\label{Tzeroes}}
\end{center}
\end{figure}
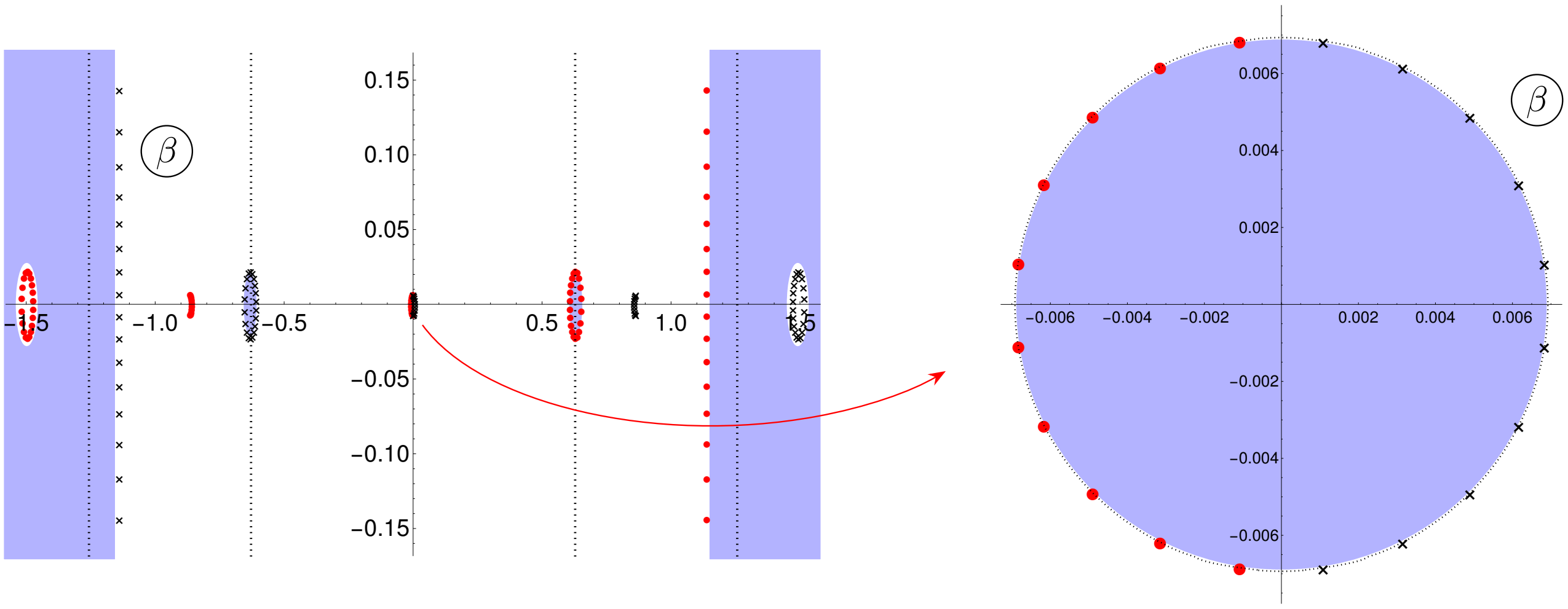

For the case $r=5$ and  $\gamma\in(\frac{\pi}{5},\frac{2\pi}{5})$, to explore the domain of applicability of formula \eqref{asdbjh1g2j3h12}, we performed a numerical study
of the eigenvalue of the one-row transfer-matrix $\Lambda(\beta)$ corresponding to the ground state of the spin chain.
In particular, 
it was found that as $N\to\infty$ the zeroes of the product $\Lambda(\beta)\Lambda(\beta-\gamma)$ accumulate along 
the two lines $ \Re e(\beta)=\pm\frac{1}{2}(\pi-\gamma)$ as well as certain loci in the complex $\beta$-plane as explained in the caption to 
 Fig.\,\ref{Tzeroes}. 
These curves split the complex $\beta$-plane into regions in which  the $N\to\infty$ limit of
$\big(\Lambda(\beta)\Lambda(\beta-\gamma)\big)^{\frac{r}{N}}$ is  analytic.
It follows that the relation \eqref{asdbjh1g2j3h12} holds true in each connected analyticity domain containing the points \eqref{ask23n4nb324} with $r=5$,  shaded in blue in Fig.\,\ref{Tzeroes}.
For real $\beta$, eq.\,\eqref{asdbjh1g2j3h12} is satisfied in the union of six open segments, which include    the points
$\beta=0,\pm\frac{\pi}{5},\pm\frac{2\pi}{5},\frac{\pi}{2}$. The segment containing $\beta=0$
has the minimum length.
When
$\gamma=\frac{\pi}{5}+\frac{10\pi}{133}$, corresponding to the data displayed in Fig.\,\ref{Tzeroes}, 
this length 
 is twice  $6.9\times 10^{-3}$ and of the same order
as the mean squared deviation  $\bar{\epsilon}$ \eqref{asjkhg2309} ($\bar{\epsilon}=0.008$, see Fig.\,\ref{epsRMS}).
As a result formula \eqref{aksjdhkj1h23123} and, consequently, the unitarity relation \eqref{asjdnk1}
can only be established for $\beta$ in a small region containing the point $\beta=0$. 
In the case $\gamma=\frac{\pi}{5}+\frac{10\pi}{133}$  this domain is the interior of the dotted curve
 depicted  in the right panel of Fig.\,\ref{Tzeroes}.
\smallskip

The function  obtained as the $N\to\infty$ limit of  $\big(\Lambda(\beta)\big)^{\frac{1}{N}}$ is not analytic 
along the loci where the zeroes of $\Lambda(\beta)$ condense. For $r=5$ and  $\gamma=\frac{\pi}{5}+\frac{10\pi}{133}$, these loci can  be discerned from 
Fig.\,\ref{Tzeroes},  which shows  the zeroes  of $\Lambda(\beta)$  
for $N=100$  as  filled red bullets.  Within  the periodicity domain $-\frac{\pi}{2}<\Re e(\beta)\le \frac{\pi}{2}$,
the real axis intersects the loci at seven points.  It then  follows  from 
eq.\,\eqref{askn23bndsm} that the function $W(\beta)=\re^{F(\beta)}$ has a discontinuous derivative
 at seven points  in the interval  $(0,\frac{\pi}{5})$.  
This explains the  seven visible cusps in the plot in Fig.\,\ref{fsf2sad}. 

\section{Low-energy Bethe states of ${\cal Z}_5$-invariant spin chain with $\gamma\in(\frac{\pi}{5},\frac{2\pi}{5})$\label{sec5}}
The notion of a low-energy state is somewhat subtle, especially 
for non-unitary theories. In the case of the 
${\cal Z}_r$-invariant inhomogeneous XXZ spin-$\frac{1}{2}$ chain, the energies can be ordered according to their real part
and the energy of the ${\cal T}$-invariant ground state turns out to be real. A further simplification comes from the existence
 of the mutually commuting family of operators. These are   expected to resolve all the degeneracies in the spectrum,
at least for generic values of the  anisotropy and twist parameters, and allow one to unambiguously define the Bethe states forming a basis in
the $2^N$ dimensional space $\mathscr{V}_N$ \eqref{vec1}.
Suppose that for some lattice size $N_{\rm in}$ a Bethe state $\bm{\Psi}_{N_{\rm in}}\in\mathscr{V}_{N_{\rm in}}$ is given. 
One may then ask how to assign to it an $N$-dependence for increasing values of $N>N_{\rm in}$, thereby
organizing the Bethe states for different lattice sizes into a one parameter family $\bm{\Psi}_N$.
The latter will be referred to as a Renormalization Group (RG) trajectory.
Of course,  this could potentially   only make sense for the 
low-energy part of the spectrum, as the
 spaces $\mathscr{V}_N$ are not isomorphic for different lattice sizes. Unfortunately, a mathematically 
 rigorous way of constructing an RG trajectory is currently unavailable. 
 Our heuristic approach is based on the analysis of the Bethe Ansatz equations.
In brief,  the Bethe roots for $\bm{\Psi}_{N_{\rm in}}$ are used  to come up with an initial approximation
from which one obtains
 the Bethe roots for $\bm{\Psi}_{N_{\rm in}+\Delta N}$  such that their qualitative pattern is preserved (in the problem at hand $\Delta N=2r$ or $4r$).
Repeated iterations yield an RG trajectory for sufficiently large values of $N$, allowing the $N\to\infty$ limit to be explored.
\medskip

The  approach for the construction of  $\bm{\Psi}_N$  was already illustrated  in the previous section in the
 case of the ground  states. 
Extending the procedure,  a large amount of  data was accumulated
for numerous RG trajectories for the ${\cal Z}_5$-invariant spin chain with $\gamma\in(\frac{\pi}{5},\frac{2\pi}{5})$.
We separated out those,
for which the extensive part of the energy,
\be
e_\infty=\lim_{N\to\infty}{\cal E}_N/N\,,
\ee
is the same as for the ground states.
All such states are split into five  sectors, which are distinguished
by the values of $e^{(a)}_\infty$ \eqref{jashg87y3bsd}.
 Recall that these quantities play the role of the order parameter.
Since the ${\cal Z}_5$ transformation intertwines the  sectors, it is sufficient to focus on one of them, which will be taken to be
 the sector containing the ${\cal CP}$-invariant ground state   $\bm{\psi}_0$ \eqref{jk87932hjjhsd}.

\medskip
We adopt the following working definition of a low-energy state. It is an RG trajectory $\bm{\Psi}_N$ whose excitation energy    vanishes in the limit $N\to\infty$:
\bea\label{mn32821sadv}
 \lim_{N\to\infty}\big({\cal E}_N-{\cal E}_{\bm{\psi}_0}\big)=0\,.
\eea
 Before discussing the technical details of the construction  of the low-energy states,
 a summary of our findings is presented regarding their energy-momentum spectrum.

\subsection{Summary of results}
For all the low-energy states  found, a stronger condition than \eqref{mn32821sadv} 
is satisfied, namely, that the limit $\lim_{N\to\infty}N\big({\cal E}_N-{\cal E}_{\bm{\psi}_0}\big)$  exists.
Furthermore, it turns out to be real,
even though ${\cal E}_N$ is, in general,  a complex number.
The constructed low-energy states $\bm{\Psi}_N$, belonging to the same sector as the ground state  $\bm{\psi}_0$,  can be assigned
the set of integers:
\be\label{aksj1ty23ghasd}
\arraycolsep=0.1cm
\bm{\Psi}_N=\bm{\Psi}{\Big[\,S^z \,\Big|\,\begin{array}{ccc}  {\scriptstyle {\tt w}} & 
 {\scriptstyle  {\tt L}_{\tt n}} &  {\scriptstyle  \bar{\tt L}_{\tt n}} \\[-0.1cm]
 {\scriptstyle {\tt M}} &    {\scriptstyle  {\tt L}_{\tt a}} &  {\scriptstyle  \bar{\tt L}_{\tt a}}
\end{array}\Big]_N}\, .
\ee
We  focused on the lattice with an even number of sites and with the $z$-projection of the total spin operator  $S^z=0,1,2,3,\ldots\, $.\footnote{%
Due to the ${\cal CP}$ symmetry, 
the analysis of the spectrum of the spin chain may always be restricted  to the case with $S^z\ge0$.
 Recall that the generator of the  ${\cal CP}$  conjugation intertwines the sectors with
$S^z$ and $-S^z$ and maps the set of  zeroes of the eigenvalues of $\mathbb{A}_+(\zeta)$ to those of 
$\mathbb{A}_-(\zeta^{-1})$, see eq.\,\eqref{CP}.} 
The quantum numbers ${\tt w},\,{\tt M}$ may take integer values, while
 ${\tt L}_{\tt n},\bar{\tt L}_{\tt n},{\tt L}_{\tt a},\bar{\tt L}_{\tt a}$  are
non-negative integers.
The large-$N$ behaviour of ${\cal E}_N$ corresponding to the RG trajectory
\eqref{aksj1ty23ghasd},  as well as the eigenvalue 
of the
$r$-site translation operator $\mathbb{K}=\hat{{\cal K}}^r$, are described by
\begin{subequations}\label{jhsahgfg2187}
\bea\label{nas87vvyqcvjas}
{\cal E}_N&=&e_\infty\,N+\frac{10\pi  v_{\rm F}^{({\tt n})}}{N}\,\Bigg(\frac{\gamma}{2\pi}\,(S^z)^2+
\frac{\pi}{2\gamma}\ ({\tt k}+{\tt w})^2
+{\tt L}_{\tt n}+\bar{\tt L}_{\tt n}-\frac{1}{12}\Bigg)\\[0.2cm]
&+&
\frac{10\pi  v_{\rm F}^{({\tt a})}}{N}\,\Bigg(
\frac{g}{2}\ {\tt M}^2+
{\tt L}_{\tt a}+\bar{\tt L}_{\tt a}-\frac{1}{12}\Bigg)+O(N^{-2})\nonumber\\[0.3cm]
{\cal K}^r_N&=&(-1)^{{\tt w}}\,
\exp\Bigg(\frac{10\pi\ri}{N}\,\Big(({\tt k}+{\tt w})\,S^z
+{\tt L}_{\tt n}+{\tt L}_{\tt a}-\bar{\tt L}_{\tt n}-\bar{\tt L}_{\tt a}\Big)\Bigg)\, ,
\eea
\end{subequations}
where $v_{\rm F}^{({\tt n})}$, $v_{\rm F}^{({\tt a})}$ and $g$ are certain functions of the anisotropy parameter.
\medskip

The subleading corrections to the energy  in
formula  \eqref{nas87vvyqcvjas}
contain two terms, each proportional to the Fermi velocities
$v_{\rm F}^{({\tt n})}$  and $v_{\rm F}^{({\tt a})}$. The first term can be understood as
the energy of a compactified massless boson, with compactification radius
$\sqrt{2\gamma/\pi}$. Then  the integer ${\tt w}$ would be identified with the winding number.
The second term, proportional to $v_{\rm F}^{({\tt a})}$, has a similar structure to the first one. However, its analogous interpretation as the
contribution to the energy of a second compactified boson, with compactification radius   $\sqrt{2g}$, is problematic.
This is because we have been unable to construct a low-energy RG trajectory flowing to  a state with non-vanishing winding number 
for the second boson.
In fact, we believe  no such trajectories exist (see Sec.\,\ref{sec53}, below).
\medskip

\begin{figure}
\begin{center}
\scalebox{0.95}{
\begin{tikzpicture}
\node at (-4.5,3.6) {$v_{\rm F}^{({\tt a})}/v_{\rm F}^{({\tt n})}$};
\node at (5.3,-2.65) {\small $\dfrac{\gamma}{\pi}$};
\node at (0,0) {\includegraphics[width=10cm]{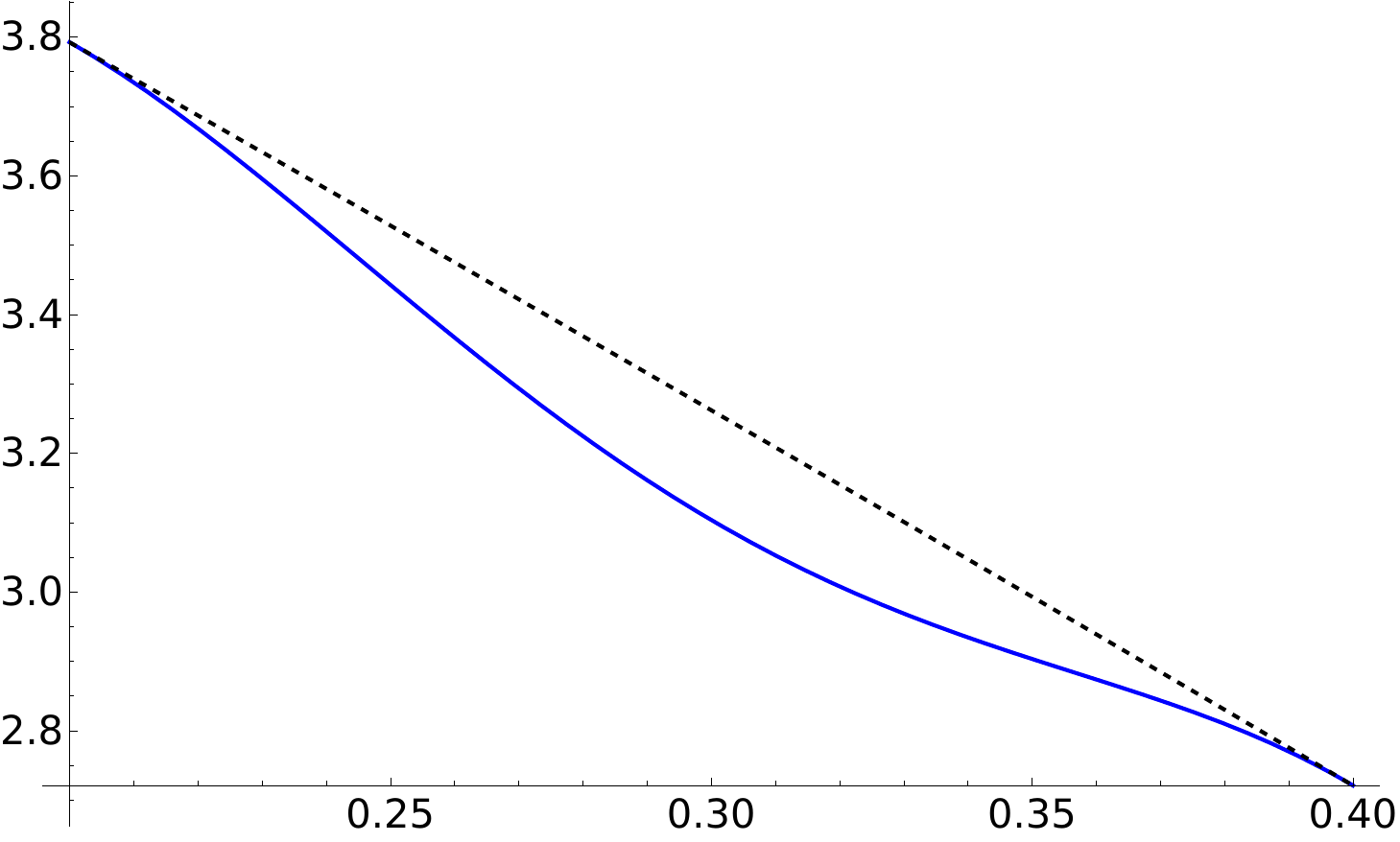}};
\end{tikzpicture}
}
\caption{%
\small%
Numerical data for the ratio of the Fermi velocities entering into the asymptotic formula \eqref{nas87vvyqcvjas}
is represented by the solid blue line. The black dashed line depicts the right hand side of \eqref{ask2gsjdhfg1828}
with the correction term neglected.
\label{ratvF}}
\end{center}
\end{figure}

\begin{figure}
\begin{center}
\scalebox{0.95}{
\begin{tikzpicture}
\node at (-4.3,3.35) {$\delta$};
\node at (5.3,-2.55) {\small $\dfrac{\gamma}{\pi}$};
\node at (0,0) {\includegraphics[width=10cm]{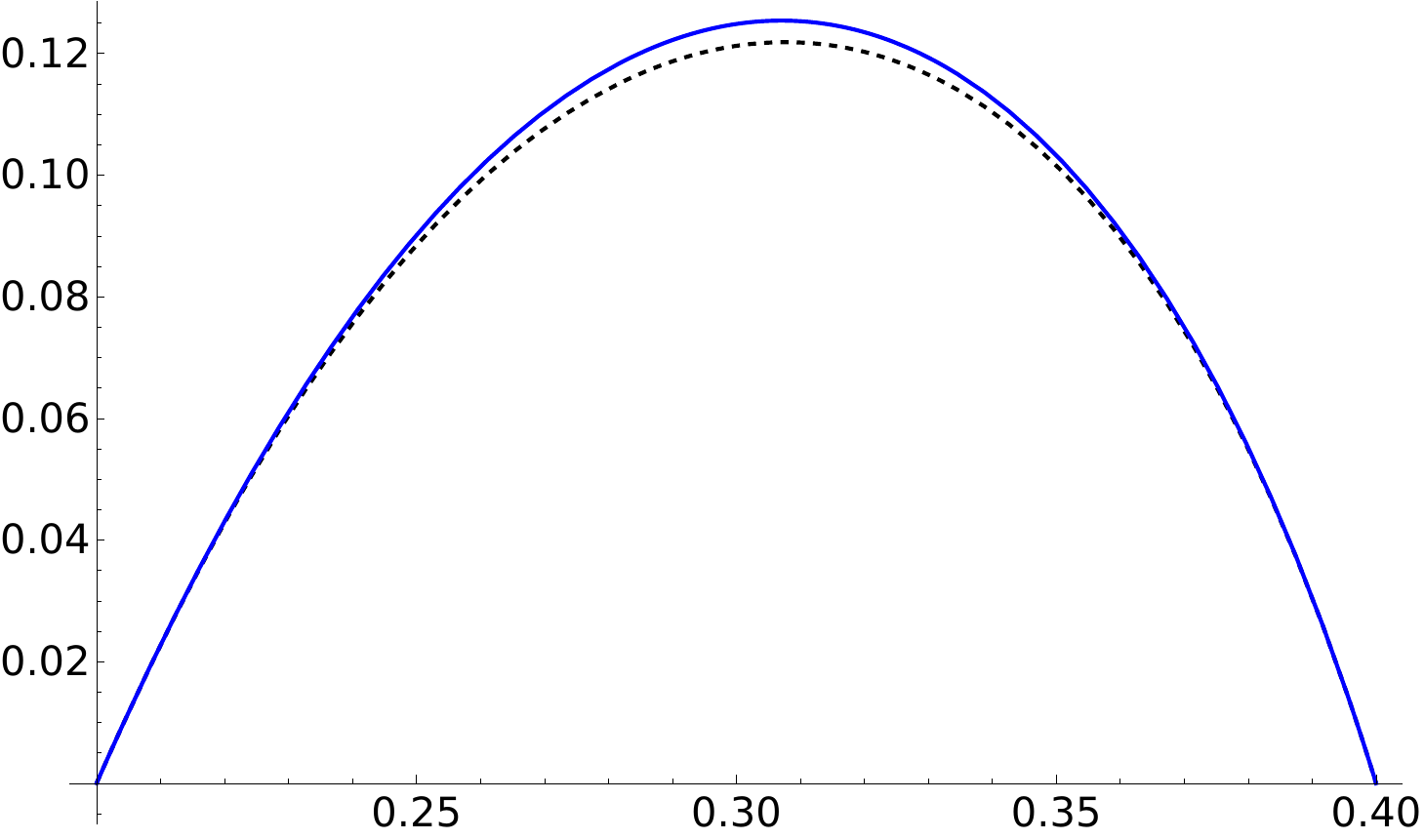}};
\end{tikzpicture}
}
\caption{%
\small%
The blue solid line depicts $\delta$, which is related to the $\gamma$-dependent constant $g$ appearing in the asymptotic formula \eqref{nas87vvyqcvjas}
as $g=\frac{1}{2}(1-\delta^2)$. The black dashed line corresponds to the right hand side of \eqref{isissausa},
ignoring the correction terms.
\label{delfig}}
\end{center}
\end{figure}

The  Fermi velocity $v_{\rm F}^{({\tt n})}$
coincides with $v$ from eq.\,\eqref{kmzxvwqer723jfsd},
\be
v_{\rm F}^{({\tt n})}=v(\gamma)\big|_{r=5}\,.
\ee
For  its $\gamma$-dependence  see Fig.\,\ref{vferm_fig}. 
 The ratio of the  second Fermi velocity to the first one is plotted 
as a function of $\gamma$ in Fig.\,\ref{ratvF}. It shows that $v_{\rm F}^{({\tt a})}$ is 
 around three times larger than  $v_{\rm F}^{({\tt n})}$.
The behaviour of this ratio in the vicinity of $\frac{\pi}{5}$ and $\frac{2\pi}{5}$ is uniformly described by
\be\label{ask2gsjdhfg1828}
\frac{v_{\rm F}^{({\tt a})}}{v_{\rm F}^{({\tt n})}}=\frac{\pi}{2}\,\cot\Big(\frac{\pi^2}{10(\pi-\gamma)}\Big)\,\Big(1+
O\big(\sin^2(5\gamma)\big)\Big)\ .
\ee
The value of the state independent constant $g$ in \eqref{nas87vvyqcvjas} is always slightly less than one-half
for $\gamma\in(\frac{\pi}{5},\frac{2\pi}{5})$.
As such, rather than $g$, we present in Fig.\,\ref{delfig} numerical data for $\delta$, defined 
through the relation 
\be\label{98873asdasd27612}
g=\frac{1}{2}\, \big(1-\delta^2\big)\, .
\ee
It is well approximated by
\bea\label{isissausa}
\delta =
-\frac{\sqrt{\pi}\,\sin(5\gamma)}{5(\pi-\gamma)\,\cos\big(\frac{\pi^2}{10(\pi-\gamma)}\big)}\,\Bigg(
1- 
\frac{\pi}{10}\,\frac{\sin(5\gamma)\cot\big(\frac{\pi^2}{10(\pi-\gamma)}\big)}{ \,(\pi-\gamma)
\cos\big(\frac{\pi^2}{5(\pi-\gamma)}\big)}+O\big(\sin^2(5\gamma)\big)\Bigg)^{-1}\ .
\eea
\medskip

It should be emphasized that the formula \eqref{jhsahgfg2187} might not describe the energy spectrum of
 all possible low-energy Bethe states -- these are just the ones we found. Below it is  
explained in detail how the RG trajectories  \eqref{aksj1ty23ghasd} can be  constructed.

\medskip

\subsection{RG trajectories with ${\tt M}={\tt L}_{\tt a}=\bar{\tt L}_{\tt a}=0$\label{sec52}}

For the ${\cal Z}_5$-invariant inhomogeneous XXZ spin-$\frac{1}{2}$ chain, there exists a class of Bethe states whose Bethe root configurations differ 
from the ground state one essentially only in the number and positions of the normal roots.
Their construction follows the same line as that
for the   low-energy Bethe states
of the Heisenberg XXZ spin-$\frac{1}{2}$ chain. 
In the latter model, all Bethe states are ${\cal CPT}$-invariant, implying any solution set of the Bethe Ansatz equations coincides with its complex conjugate, i.e., $\{\zeta_m\}=\{\zeta_m^*\}$.
Similarly, an important feature of the RG trajectories to be discussed is their satisfying
\be
\hat{\cal C}\hat{\cal P}\hat{\cal T}\,\bm{\Psi}_N=\bm{\Psi}_N\qquad\qquad\qquad 
\big({\tt M}={\tt L}_{\tt a}=\bar{\tt L}_{\tt a}=0\big)\, .
\ee

\medskip

The ${\cal CPT}$ invariance  suggests that the splitting of the Bethe roots into the normal and anomalous ones has  a similar form  to the case of the ground state:
\be\label{asnmcxj12A}
\{\zeta_m\}_{m=1}^{\frac{N}{2}-S^z}=\big\{-\re^{-2\alpha_m}\big\}_{m=1}^{3J-S^z}\,{\mathlarger{\mathlarger{ \cup}}}\,
\big\{-q\,\re^{-2\epsilon_m}\big\}_{m=1}^{J}\,{\mathlarger{\mathlarger{ \cup}}}\,\big\{-q^{-1}\,\re^{-2\epsilon_m^*}\big\}_{m=1}^{J}
\qquad\ \ \  (J= N/10)\,,
\ee
where the set of normal roots coincides with its complex conjugate.
Again, we assume  all
$\epsilon_m$ vanish  at  $\gamma=\frac{\pi}{5}$.  The equations for  $\alpha_m^{(0)}=\lim_{\gamma\to\frac{\pi}{5}}\alpha_m$
 are a minor modification of \eqref{baesimp1} specialized to $r=5$. However,
since $\alpha_m^{(0)}$  are generally complex,  to unambiguously specify the Bethe numbers $I_m$,
a careful choice of the branch of the logarithms is required. For this reason, we rewrite the system \eqref{baesimp1}, 
modified to account for the quasi-periodic boundary conditions and $S^z\ge 0$, as
\be\label{askjd1892u3ih}
\frac{J}{2\pi\ri}\log\bigg(\frac{\sinh(\frac{\pi\ri}{10} - \alpha_m^{(0)})}{\sinh(\frac{\pi\ri}{10} + \alpha_m^{(0)})}\bigg)+
\frac{J}{2\pi\ri}\, \log\bigg(\frac{\sinh(\frac{3\pi\ri}{10}- \alpha_m^{(0)})}{\sinh(\frac{3\pi\ri}{10}+\alpha_m^{(0)})}\bigg)+
\sum_{j=1}^{3J-S^z}\Theta\big(\alpha_m^{(0)},\alpha_j^{(0)}\big)
=I_m-{\tt k}\,.
\ee
The first two terms here involve a logarithm function, which is convenient to define as in \eqref{baesimp2}, while 
 $\Theta(\alpha_1,\alpha_2)$
stands for a branch of 
$$
\frac{1}{2\pi\ri}\,\log\bigg(\frac{\sinh(\frac{\pi\ri}{5} - \alpha_1+\alpha_2)}{\sinh(\frac{\pi\ri}{5}+\alpha_1-\alpha_2)}\bigg)\ .
$$
 We expect   there to  exist a function  $\Theta(\alpha_1,\alpha_2)$ such that
 the following two conditions are fulfilled:
\begin{itemize}
\item[$(i)$]
 Any  sets  of Bethe numbers $\{I_m\}$ and $\{I_m'\}$ corresponding to  
different solutions 
of \eqref{askjd1892u3ih}  are different. 
\item[$(ii)$] All the Bethe numbers
within a given set $\{I_m\}$ are distinct.  
\end{itemize}
A constructive definition of $\Theta(\alpha_1,\alpha_2)$, suitable for an efficient numerical analysis of eq.\,\eqref{askjd1892u3ih}, seems difficult to achieve. 
Nevertheless, the above requirements imply that the solutions of those coupled equations can be labelled by
the  Bethe  numbers, just as in the case of the Heisenberg XXZ spin-$\frac{1}{2}$ chain.
In practice, we found that  for large $J$,  the most  effective approach for the numerical investigation of eq.\,\eqref{askjd1892u3ih} is to 
adapt the techniques  based on the string hypothesis \cite{Takahashi,Takahashibook}.

\medskip

The similarity between the system \eqref{askjd1892u3ih} and the Bethe Ansatz equations for the
Heisenberg XXZ spin-$\frac{1}{2}$ chain with $\gamma=\frac{\pi}{5}$ extends to the properties of their solutions.
In the homogeneous model,  for any value of the anisotropy parameter $\gamma\in(0,\pi)$,
the Bethe states can be classified
in the same way as for $\gamma=\frac{\pi}{2}$ --  the so-called free fermion point   (see, e.g., ref.\,\cite{Barber} as well as   ref.\cite{Kotousov:2025stk},
where  the adopted   notation and conventions are consistent with the present work). Based on our numerical work, we expect that this is
carried over to the case at hand, so that, at least for the class of low-energy states, the solutions $\{\alpha_m^{(0)}\}$
are classified as follows.
\medskip

For the  solution  $\{\alpha_m^{(0)}\}$  corresponding to
 the vacuum state
 with non-zero $S^z$, the Bethe numbers in the right hand side of  \eqref{askjd1892u3ih} are given by
$I_m=I_m^{({\rm vac})}$ with
\be\label{ask21uyt273t}
I_m^{({\rm vac})}=-\frac{3J-S^z}{2}+m-\frac{1}{2}\qquad \qquad\qquad (m=1,2,\ldots,3J-S^z)\,.
\ee
For a generic low-energy excitation, the set  $\{I_m\}_{m=1}^{3J-S^z}$
differs from the vacuum one by deleting a certain number of entries
and creating some number of distinct  entries near $I_{\rm min}=-\frac{3J-S^z}{2}+\frac{1}{2}$ and 
$I_{\rm max}=+\frac{3J-S^z}{2}-\frac{1}{2}$.
Thus the states can be labelled by the four ordered sets 
\begin{subequations}\label{sanbdjhjhg2123AAAA}
\bea\label{sanbdjhjhg2123AA}
&&\{{\tt n}_j^\pm\}_{j=1}^{M^\pm_{{\tt n}}}\  :\ \  1\le {\tt n}_1^\pm < {\tt n}_2^\pm<\ldots<{\tt n}_{M^{\pm}_{{\tt n}}}^\pm\ll N/10 \\[0.2cm]
\label{sanbdjhjhg2123BB}
&&\{\bar{{\tt n}}_j^\pm\}_{j=1}^{\bar{M}^\pm_{{\tt n}}}\ 
 :\ \  1\le \bar{{\tt n}}_1^\pm < \bar{{\tt n}}_2^\pm<\ldots<\bar{{\tt n}}_{\bar{M}^{\pm}_{{\tt n}}}^\pm \ll N/10
\eea
\end{subequations}
such that the missing entries (``holes'') from $\big\{I_m^{({\rm vac})}\big\}$ coincide with
 $I_{\rm min}-1+\bar{{\tt n}}_j^-$ and $I_{\rm max}+1-{{\tt n}}_j^-$, while the added entries (``particles'') are
$I_{\rm min}-\bar{{\tt n}}_j^+$ and $I_{\rm max}+{{\tt n}}_j^+$.
Since we are working in the sector with fixed $S^z$,
the total number of holes must be equal to the total number of particles, i.e.,
\be\label{0129jdsbnbjhwA}
M^-_{{\tt n}}+\bar{M}^-_{{\tt n}}=M^+_{{\tt n}}+\bar{M}^+_{{\tt n}}\ .
\ee
Having specified the Bethe numbers $I_m$, the equations
  \eqref{askjd1892u3ih}, in principle,  determine  $\{\alpha_m^{(0)}\}$ uniquely. 
\medskip

The behaviour of the anomalous roots 
\be
\log(\zeta_m)=-\ri \,(\pi-\gamma)-2\epsilon_m^{(2)}\,(\gamma-\tfrac{\pi}{5})^2+\ldots
\ee
and their complex conjugates in the vicinity of $\gamma=\frac{\pi}{5}$
is controlled by the coefficient $\epsilon_m^{(2)}$.
The rescaled variables
\be\label{jksa723huhgAAA}
Z_m=-\frac{\ri \epsilon_m^{(2)}}{|A_J|}\,,\qquad {\rm where}\qquad
A_J=\frac{1}{\sin(\frac{2\pi}{5})}\,\Bigg(\prod_{j=1}^{3J-S^z}
\frac{\cosh(\frac{2\pi\ri}{5}+\alpha_j^{(0)})}{\cosh(\frac{\pi\ri}{5}-\alpha_j^{(0)})}
\Bigg)^{\frac{1}{J}}
\ee
satisfy the same equations  as for the vacuum state \eqref{kas9872uy3hds} with
\be
\chi=\frac{S^z}{2}-{\tt k}+\frac{J}{2\pi}\,\arg(A_J)\, \qquad {\rm mod}\ 1\ .
\ee
The quantization condition
for $Z_m$, which allows one to single out the relevant solution of the system \eqref{kas9872uy3hds}, are
 presented in Appendix \ref{AppBB}.
With both  $\epsilon_m^{(2)}$  and $\alpha_m^{(0)}$ at hand, 
 one can  construct  numerically
a solution of the Bethe Ansatz equations near  $\gamma=\frac{\pi}{5}$. 
It may then be continuously deformed in the anisotropy parameter, 
allowing one to obtain the Bethe roots for any $\gamma\in(\frac{\pi}{5},\frac{2\pi}{5})$ and, in fact, the full interval $\gamma\in(0,\pi)$.
\medskip

Given $S^z$ and the sets of integers $\{{\tt n}_j^\pm\}$  and $\{\bar{{\tt n}}_j^\pm\}$,
we found  for the corresponding RG trajectory that the energy and eigenvalue of the $r$-site translation operator
are  described  by \eqref{jhsahgfg2187} with ${\tt M}={\tt L}_{\tt a}=\bar{\tt L}_{\tt a}=0$.
 The  winding number turns out to coincide with
\be\label{nnbbv2v32}
{\tt w}=M^-_{\tt n}-M^+_{\tt n}=\bar{M}^+_{\tt n}-\bar{M}^-_{\tt n}\,,
\ee
while
\be\label{aksj902j212309A}
\begin{array}{l}
\displaystyle
{\tt L}_{\tt n}=\sum_{j=1}^{M^+_{\tt n}}\big({\tt n}_{j}^+ - \tfrac{1}{2})
+\sum_{j=1}^{M^-_{\tt n}}\big({\tt n}_{j}^- - \tfrac{1}{2})
-\frac{{\tt w}^2}{2}\\[0.8cm]
\displaystyle
\bar{{\tt L}}_{\tt n}=\sum_{j=1}^{\bar{M}^+_{\tt n}}\big(\bar{{\tt n}}_{j}^+ - \tfrac{1}{2})
+\sum_{j=1}^{\bar{M}^-_{\tt n}}\big(\bar{{\tt n}}_{j}^- - \tfrac{1}{2})
-\frac{{\tt w}^2}{2}
\end{array}\, .
\ee
As $N\to\infty$, the number of all possible sets \eqref{sanbdjhjhg2123AAAA}, 
which lead to the same values of ${\tt w}$, ${\tt L}_{\tt n}$ and
$\bar{\tt L}_{\tt n}$ is equal to ${\rm par}({\tt L}_{\tt n})\,{\rm par}(\bar{\tt L}_{\tt n})$,
where ${\rm par}({\tt L})$ stands for the number of partitions of the integer ${\tt L}$.
All the above is entirely analogous to the classification of the low-energy states for the Heisenberg XXZ spin-$\frac{1}{2}$ chain 
in the critical regime.
\medskip

\begin{figure}
\begin{tikzpicture}
\node at (0,2.8) {${\tt n}^+=10,\ {\tt n}^-=1$};
\node at (9,2.8) {${\tt n}^+=1,\ {\tt n}^-=10$};
\node at (0,0) {\includegraphics[width=7.5cm]{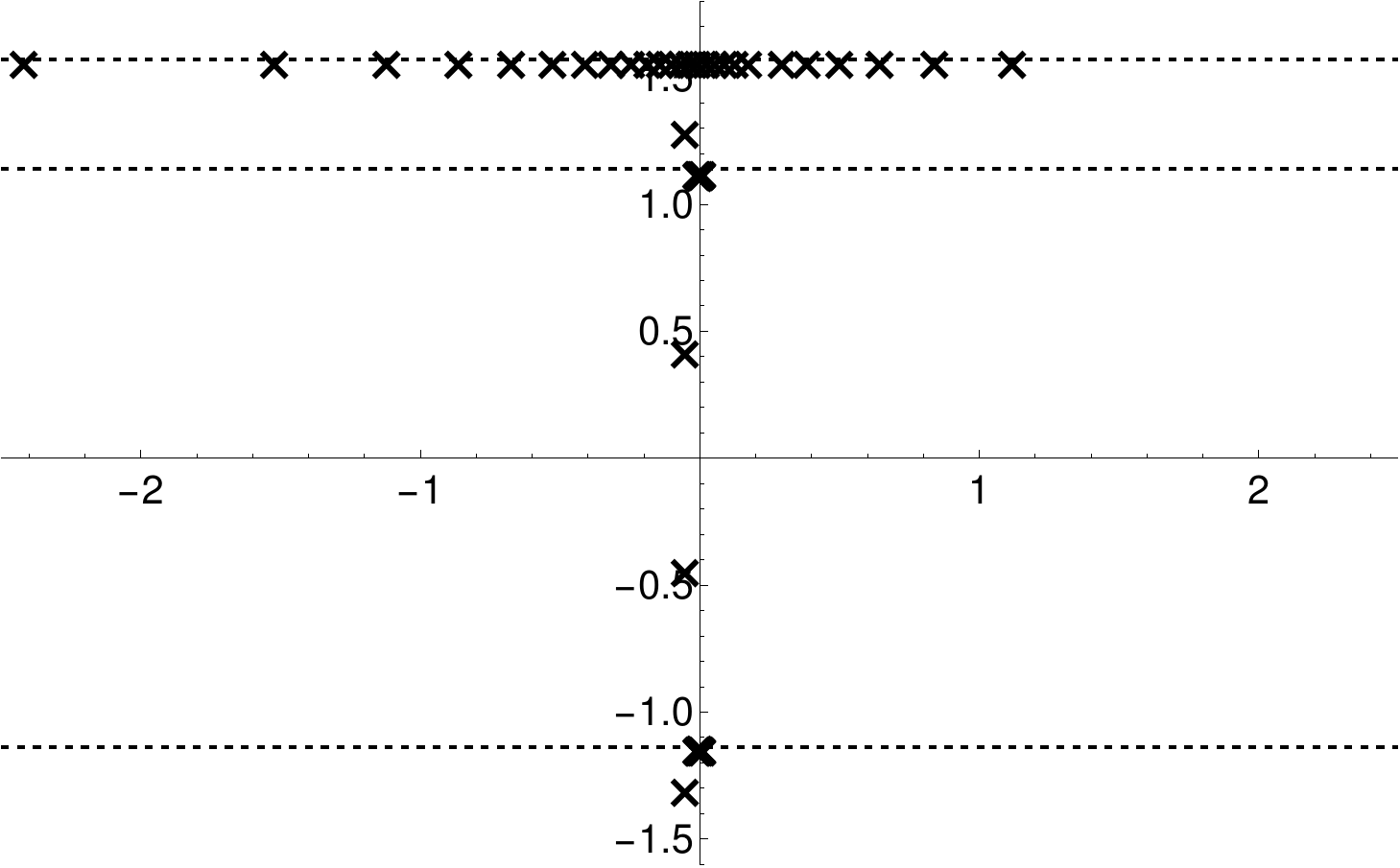}};
\node at (-3.3,0.8) {\small $\theta$};
\draw  (-3.3,0.8) circle (0.25cm);
\node at (9,0) {\includegraphics[width=7.5cm]{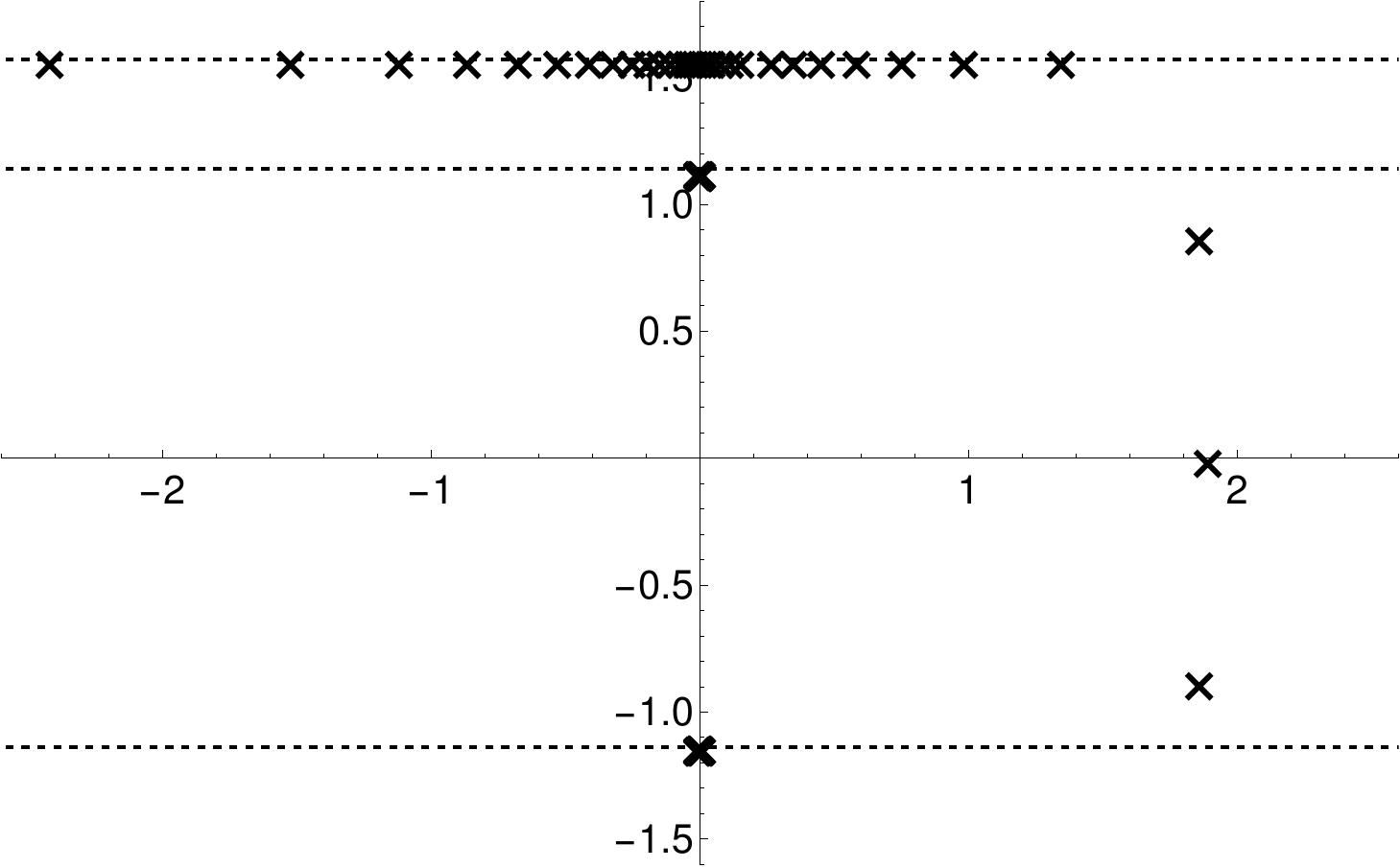}};
\node at (5.7,0.9) {\small $\theta$};
\draw  (5.7,0.9) circle (0.25cm);
\end{tikzpicture}
\caption{\small%
Presented are the patterns of Bethe roots in the complex $\theta$-plane with $\theta=-\frac{1}{2}\log(\zeta)$
for the states of the ${\cal Z}_5$-invariant spin chain with $N=100$, $S^z=0$, $\gamma=\frac{\pi}{5}+\frac{10\pi}{133}$ and ${\tt k}=\frac{1}{11}$.
These states correspond to particle-hole excitations 
characterized by the integer sets \eqref{sanbdjhjhg2123AAAA}, where  $\{\bar{{\tt n}}_j^\pm\}$ are empty, while 
$\{{\tt n}_j^\pm\}$ each contain just a single element ${\tt n}^\pm_1\equiv {\tt n}^\pm$. The values of the latter are shown above the plots. 
The qualitative difference between the
displayed patterns and that of the ground state Bethe roots is the presence of a four-string (left panel) and
three-string (right panel).
Note that the energies corresponding to the Bethe states from the left and right panels are
not the same and are given by $-851.567$ and $-854.086$, respectively. 
 The dashed lines  correspond to $\Im m(\theta)=\frac{\pi}{2}$ 
and $\Im m(\theta)=\pm\frac{1}{2}(\pi-\gamma)$.
\label{rtsPH}}
\end{figure}
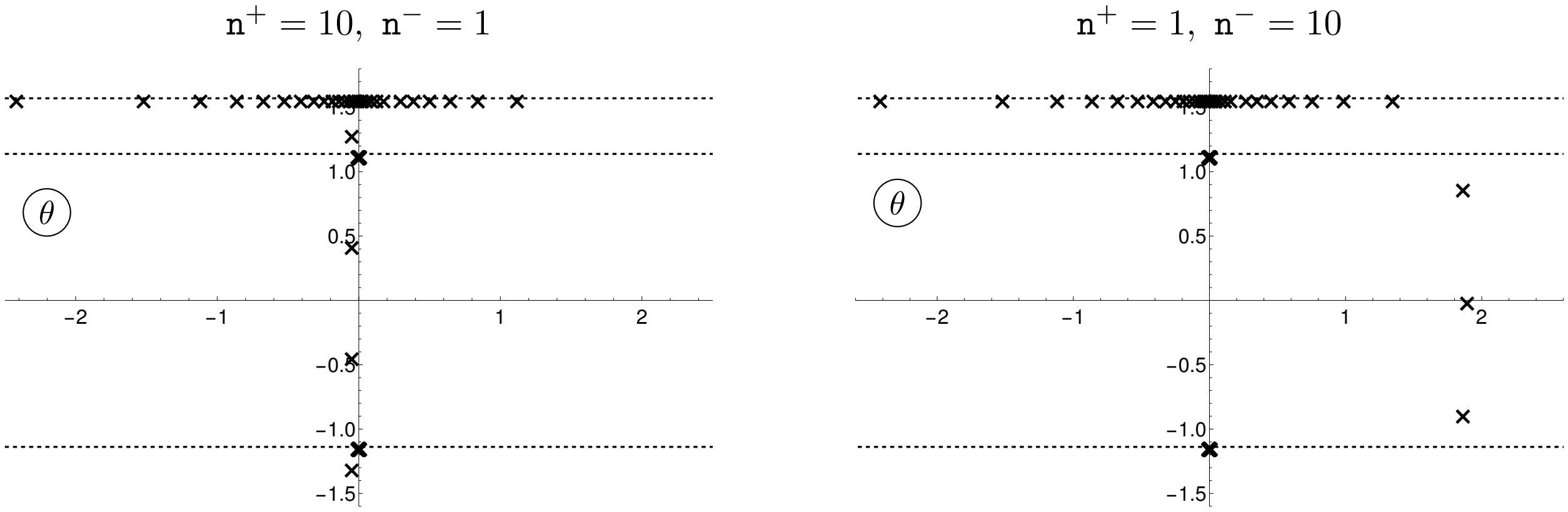

In the definition of the sets $\{{\tt n}^\pm_j\}$ and $\{\bar{{\tt n}}^\pm_j\}$  \eqref{sanbdjhjhg2123AAAA},
it was explicitly emphasized that the integers contained therein must be much smaller than $J=\frac{N}{10}$. 
This condition was imposed to ensure that the resulting RG trajectory corresponds to a low-energy state, i.e.,
the difference between its energy and that of the vacuum vanishes as $N\to\infty$.
In fact, one may construct the Bethe states, where the
restriction is relaxed. 
Since  the total number of particles  must
coincide with the total number of holes (see eq.\,\eqref{0129jdsbnbjhwA}), 
the simplest such state in the case of an even number of lattice sites would be the 
one, where
the Bethe number distribution compared to the vacuum distribution has 
 an added entry at  $I_{\rm max}+{\tt n}^+$ and missing  entry  at $I_{\rm max}+1-{\tt n}^-$
with positive integers  ${\tt n}^\pm=1,2,3,\ldots,3J\pm S^z$. 
As an illustration, in Fig.\,\ref{rtsPH} we present the pattern of Bethe roots for the states corresponding to
$({\tt n}^+,{\tt n}^-)=(10,1)$ and $(1,10)$, while the barred sets \eqref{sanbdjhjhg2123BB} are empty.

\begin{figure}
\begin{center}
\scalebox{0.88}{
\begin{tikzpicture}
\node at (0,0) {\includegraphics[width=10cm]{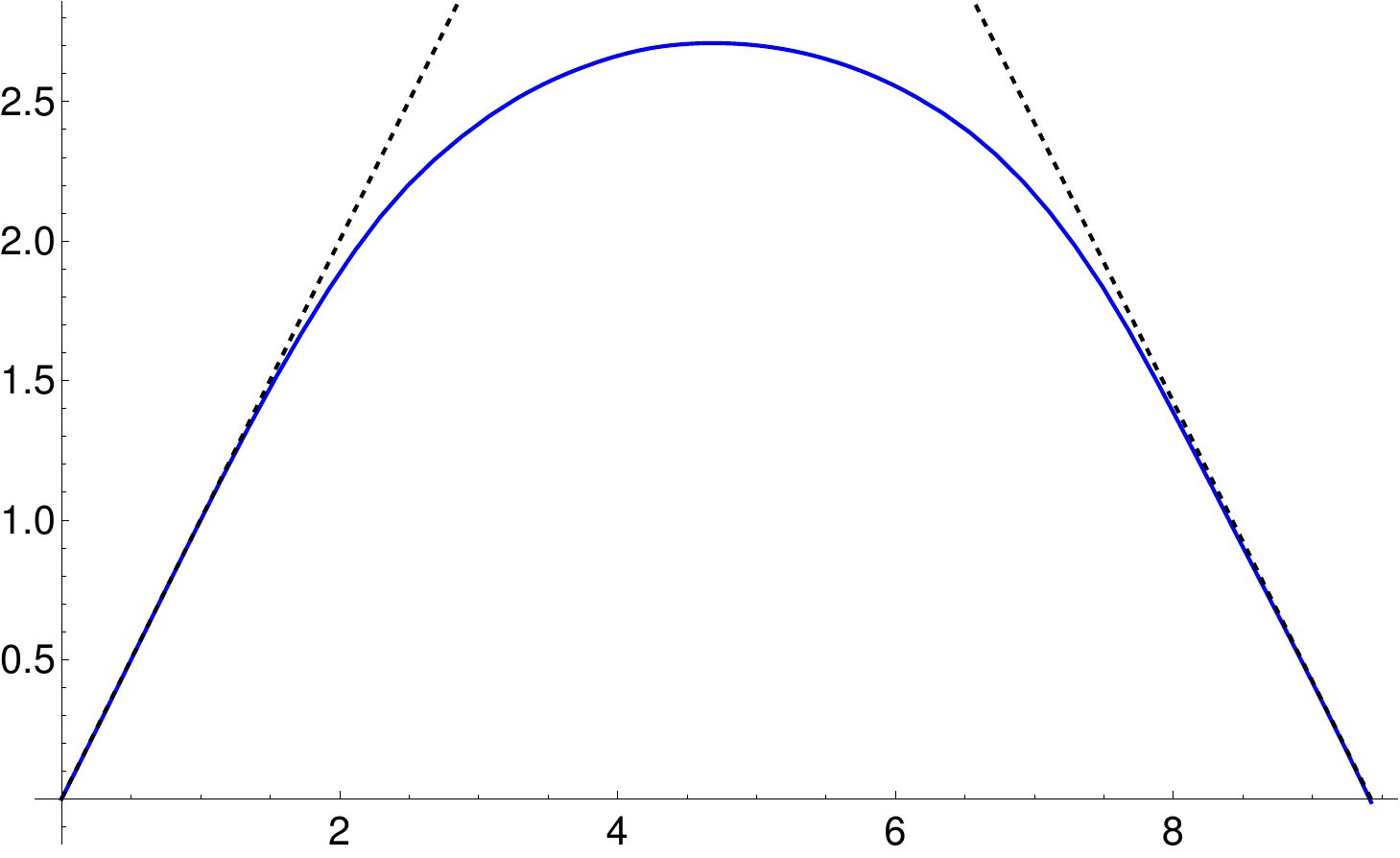}};
\node at (5.2,-2.65) {\small $p$};
\node at (-4.5,3.5) {\small $\varepsilon_p^{({\tt n},\pm)}/v_{\rm F}^{({\tt n})}$};
\end{tikzpicture}
}
\caption{%
\small%
Depicted is the dispersion relation, up to an overall factor $1/v_{\rm F}^{({\tt n})}$,
for the spinon excitations with  quasi-momentum $p\in(0,3\pi)$.
The slope of the dashed lines is $\pm 1$. The $\gamma$-dependence of the Fermi velocity 
$v_{\rm F}^{({\tt n})}$ is described in Fig.\,\ref{vferm_fig}. In the case at hand,
$\gamma=\frac{\pi}{5}+\frac{10\pi}{133}$ so that $\sin^2(5\gamma)\,v_{\rm F}^{({\tt n})}=37.79$.
 For the low-energy states
the quasi-momentum lies in the vicinity of the zeroes of $\varepsilon_p^{({\tt n},\pm)}$, i.e., $p=0,3\pi$.
\label{dispnom}}
\end{center}
\end{figure}

\medskip
In taking the limit $N\to\infty$ one can simultaneously increase  ${\tt n}^\pm$ keeping fixed the ratio
\be
p^\pm=\frac{10\pi }{N}\,{\tt n}^\pm\,,\qquad\qquad p^\pm\in(0,3\pi)\, .
\ee
The latter are interpreted as the quasi-momenta of the elementary one-particle
and one-hole excitations. This is because,
 with a such defined thermodynamic limit, the
 eigenvalue of the 
$r$-site translation operator is given by
\be
\lim_{N\to\infty}{\cal K}^r_N= \re^{\ri (p^++p^-)}\,,
\ee 
while
\be
\lim_{N\to\infty} \big({\cal E}_N-{\cal E}_{\bm{\psi}_0}\big)=\varepsilon_{p^+}^{({\tt n},+)}+\varepsilon_{p^-}^{({\tt n},-)}\,.
\ee
It turns out  
$\varepsilon_p^{({\tt n},\pm)}$ are real and   depend  neither on the twist parameter ${\tt k}$ nor on $S^z$. 
In addition,
we found that
\be
\varepsilon_p^{({\tt n},+)}=\varepsilon_p^{({\tt n},-)}\ .
\ee
Similar to the usual XXZ spin-$\frac{1}{2}$ chain,  the equation
$\varepsilon=\varepsilon_p^{({\tt n},\pm)}$  can be interpreted
as the dispersion relation for spinon excitations. 
A plot of   $\varepsilon_{p}^{({\tt n},\pm)}/v_{\rm F}^{({\tt n})}$ 
for  $\gamma=\frac{\pi}{5}+\frac{10\pi}{133}$
is presented
in Fig.\,\ref{dispnom}. 
We expect that together with the spinon excitations,
the ${\cal Z}_5$-invariant spin chain supports the spin-wave like excitations and the spin-wave bound states
as in the case of the Heisenberg XXZ spin-$\frac{1}{2}$ chain, see sections 4.10.3 and 4.10.4 in the book \cite{Takahashibook}.
However, we did not investigate this question in detail.

\subsection{RG trajectories with ${\tt M}\ne 0$\label{sec53}}
\begin{figure}
\begin{tikzpicture}
\node at (0,3) {$N=20$};
\node at (9,3) {$N=200$};
\node at (0,0) {\includegraphics[width=7.5cm]{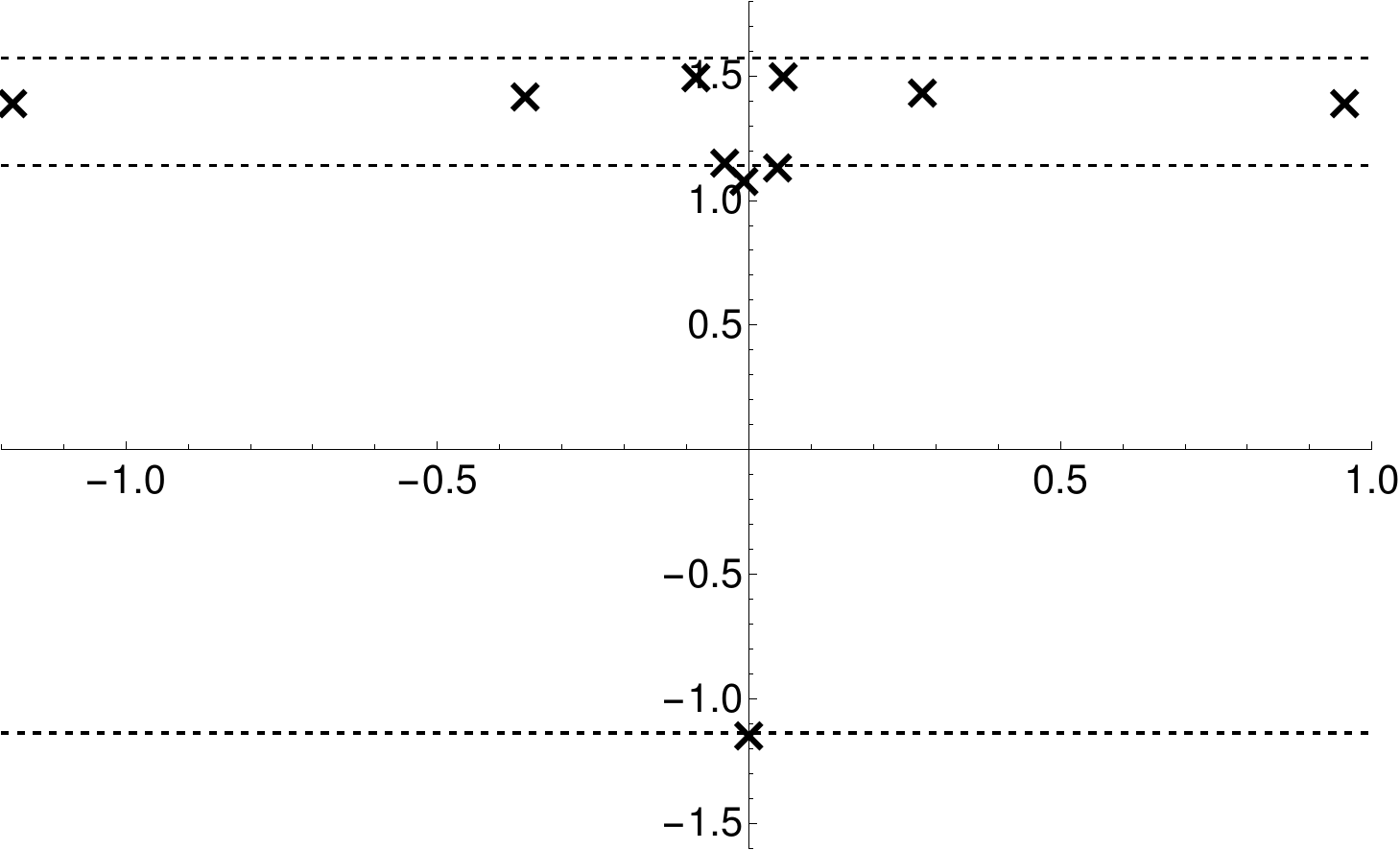}};
\node at (-3.3,0.8) {\small $\theta$};
\draw  (-3.3,0.8) circle (0.25cm);
\node at (9,0) {\includegraphics[width=7.5cm]{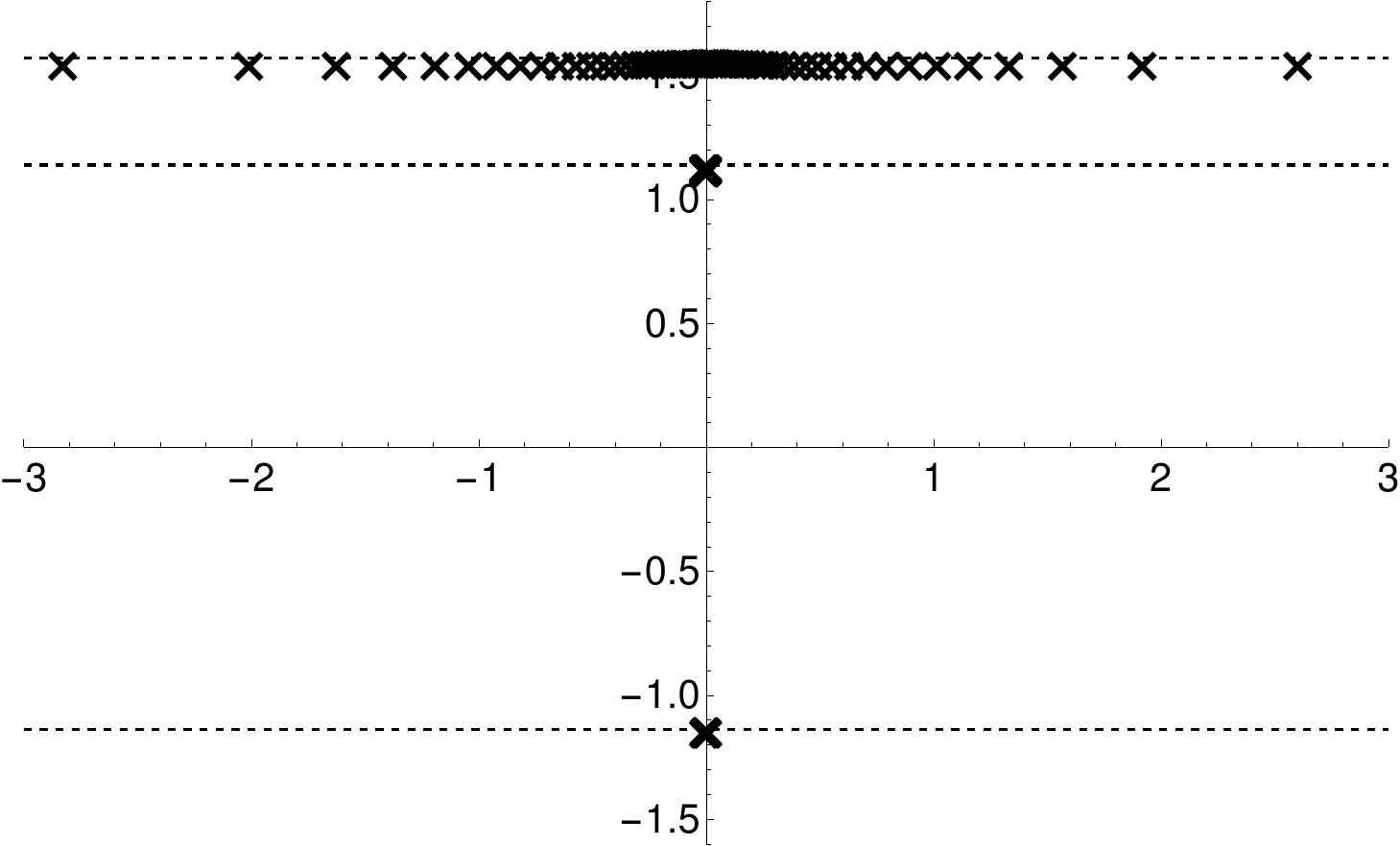}};
\node at (5.7,0.8) {\small $\theta$};
\draw  (5.7,0.8) circle (0.25cm);
\end{tikzpicture}
\caption{\small%
In the left panel, depicted in the complex $\theta$-plane with $\theta=-\frac{1}{2}\log(\zeta)$, is the Bethe root configuration for
the state \eqref{askdbjb132}, where all the quantum numbers are zero apart from ${\tt M}=1$. 
The numerical data came from a direct diagonalization of the Hamiltonian 
of the spin chain in the sector $S^z=0$ with $\gamma=\frac{\pi}{5}+\frac{10\pi}{133}$ and ${\tt k}=\frac{1}{20}$.
The Bethe roots depicted in the right panel correspond to a Bethe state belonging to the same RG trajectory  and
were obtained  by means of the procedure discussed in this subsection.
The dashed lines represent $\Im m(\theta)=\frac{\pi}{2}$ and $\Im m(\theta)=\pm\frac{1}{2}(\pi-\gamma)$.
\label{state2fig}}
\end{figure}
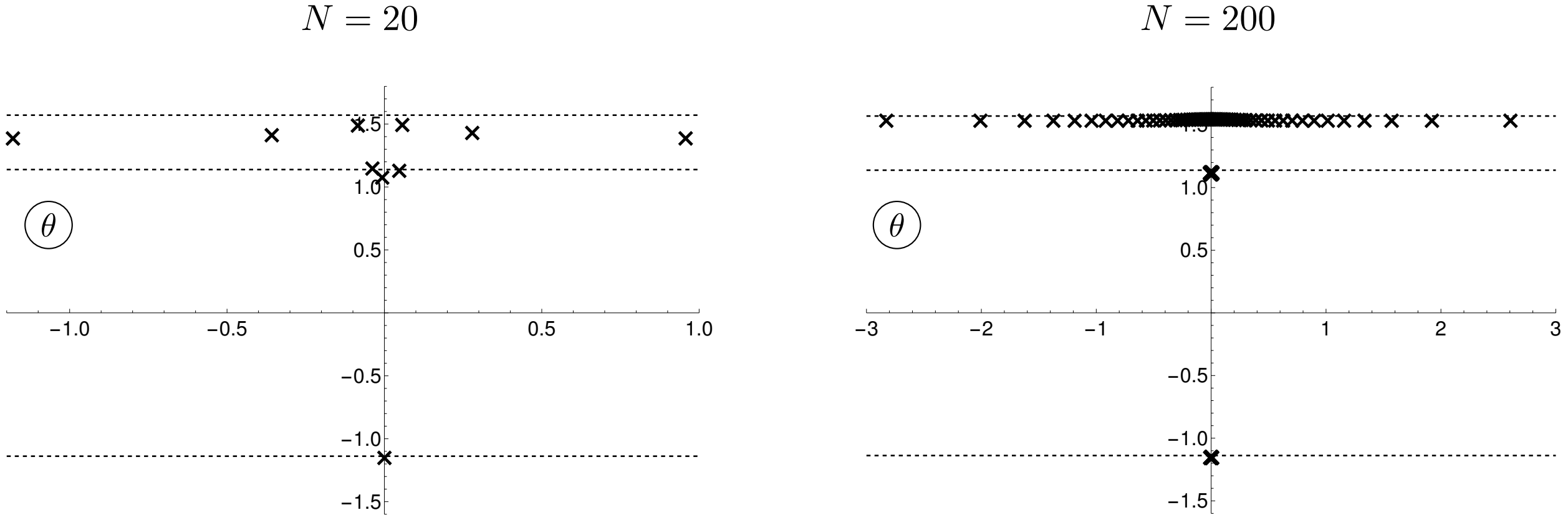

Among the first few low-energy states of the quantum spin chain with $N=20$ we found a set of ten 
${\cal T}$-invariant Bethe states,
all having the same real energy. 
In the notation  \eqref{aksj1ty23ghasd},
they have been identified with
\be\label{aksj1ty23ghasBSd}
\arraycolsep=0.1cm
\hat{{\cal D}}^m\bm{\Psi}{\Big[\,S^z=0 \,\Big|\,\begin{array}{ccc}  {\scriptstyle 0} & 
 {\scriptstyle  0} &  {\scriptstyle  0} \\[-0.1cm]
 {\scriptstyle \pm 1} &    {\scriptstyle  0} &  {\scriptstyle  0}
\end{array}\Big]_{N=20}}
\qquad\qquad  \big(m=0,1,2,3,4\big)\ .
\ee
The two groups of five states are related via the ${\cal CP}$, or, equivalently, ${\cal CPT}$ conjugation:
\be\label{aksj1ty23ghasBSdasdd}
\arraycolsep=0.1cm
\hat{{\cal D}}^m\bm{\Psi}{\Big[\,S^z=0\,\Big|\,\begin{array}{ccc}  {\scriptstyle 0} & 
 {\scriptstyle  0} &  {\scriptstyle  0} \\[-0.1cm]
 {\scriptstyle + 1} &    {\scriptstyle  0} &  {\scriptstyle  0}
\end{array}\Big]_{N=20}}\qquad \overset{{\cal CPT}}{\longleftrightarrow} \qquad
\hat{{\cal D}}^m\bm{\Psi}{\Big[\,S^z=0 \,\Big|\,\begin{array}{ccc}  {\scriptstyle 0} & 
 {\scriptstyle  0} &  {\scriptstyle  0} \\[-0.1cm]
 {\scriptstyle - 1} &    {\scriptstyle  0} &  {\scriptstyle  0}
\end{array}\Big]_{N=20}}\ .
\ee
An example of the  pattern of Bethe roots for
\be\label{askdbjb132}
\bm{\Psi}{\Big[\,S^z=0 \,\Big|\,\begin{array}{ccc}  {\scriptstyle 0} & 
 {\scriptstyle  0} &  {\scriptstyle  0} \\[-0.1cm]
 {\scriptstyle 1} &    {\scriptstyle  0} &  {\scriptstyle  0}
\end{array}\Big]_{N=20}}
\ee
is presented in the left panel of Fig.\,\ref{state2fig}. It has the following characteristic properties.
First of all, the normal roots lie in the vicinity of the line $\Im m(\theta)=\frac{\pi}{2}$.
This  allows one to deduce that the low-energy state belongs to the same  sector as 
the ground state  $\bm{\psi}_0$ \eqref{9832uy1B},\,\eqref{jk87932hjjhsd}. 
There are also  two clusters of anomalous roots. However, unlike for the ground state,
the number of roots where $\zeta_m\approx -q^{+1}$
exceeds the number of those with $\zeta_m\approx -q^{-1}$ by two.
The  state for which  there are two more roots near $-q^{-1}$ than $-q^{+1}$,
but with the normal roots still having $\Im m(\theta_m)\approx \frac{\pi}{2}$,
corresponds to 
\be
\bm{\Psi}{\Big[\,S^z=0 \,\Big|\,\begin{array}{ccc}  {\scriptstyle 0} & 
 {\scriptstyle  0} &  {\scriptstyle  0} \\[-0.1cm]
 {\scriptstyle - 1} &    {\scriptstyle  0} &  {\scriptstyle  0}
\end{array}\Big]_{N=20}}\, .
\ee
It is related to the state \eqref{askdbjb132}   via the ${\cal CPT}$ conjugation.
\medskip

Inspired by the numerical data coming from the direct diagonalization of the spin chain Hamiltonian
 for twenty sites, we considered solutions of the Bethe Ansatz equations, where
the roots are split as
\be\label{asnmcxj12asdasd}
\{\zeta_m\}_{m=1}^{\frac{N}{2}-S^z}=\big\{-\re^{-2\alpha_m}\big\}_{m=1}^{3J-S^z}\,{\mathlarger{\mathlarger{ \cup}}}\,
\big\{-q\,\re^{-2\mu_m}\big\}_{m=1}^{J+{\tt M}}\,
{\mathlarger{\mathlarger{ \cup}}}\,\big\{-q^{-1}\,\re^{-2\nu_m}\big\}_{m=1}^{J-{\tt M}}\, .
\ee
Here
\be
{\tt M}=0,\pm1,\pm2,\ldots
\qquad\qquad \big(|{\tt M}|\ll J\equiv N/10\big)
\ee
is the  integer occuring in the notation
\be\label{aksjdn2bnb123}
\arraycolsep=0.1cm
\bm{\Psi}{\Big[\,S^z \,\Big|\,\begin{array}{ccc}  {\scriptstyle {\tt w}} & 
 {\scriptstyle  {\tt L}_{\tt n}} &  {\scriptstyle  \bar{\tt L}_{\tt n}} \\[-0.1cm]
 {\scriptstyle {\tt M}} &    {\scriptstyle  {\tt L}_{\tt a}} &  {\scriptstyle  \bar{\tt L}_{\tt a}}
\end{array}\Big]_N}\ .
\ee
Since the ${\cal CPT}$   conjugation  maps the set of Bethe roots $\{\zeta_m\}$ to the complex
conjugated set $\{\zeta_m^*\}$, it interchanges the groups of anomalous roots in \eqref{asnmcxj12asdasd}.
Thus, 
\be\label{asjhg3uhjuhjdsa}
\hat{\cal C}\hat{\cal P}\hat{\cal T}\bm{\Psi}{\Big[\,S^z \,\Big|\,\begin{array}{ccc}  {\scriptstyle {\tt w}} & 
 {\scriptstyle  {\tt L}_{\tt n}} &  {\scriptstyle  \bar{\tt L}_{\tt n}} \\[-0.1cm]
 {\scriptstyle {\tt M}} &    {\scriptstyle  {\tt L}_{\tt a}} &  {\scriptstyle  \bar{\tt L}_{\tt a}}
\end{array}\Big]_N}=\bm{\Psi}{\Big[\,S^z \,\Big|\,\begin{array}{ccc}  {\scriptstyle {\tt w}} & 
 {\scriptstyle  {\tt L}_{\tt n}} &  {\scriptstyle  \bar{\tt L}_{\tt n}} \\[-0.1cm]
 {\scriptstyle -{\tt M}} &    {\scriptstyle  {\tt L}_{\tt a}} &  {\scriptstyle  \bar{\tt L}_{\tt a}}
\end{array}\Big]_N}\ .
\ee
The case ${\tt M}={\tt L}_{\tt a}=\bar{{\tt L}}_{\tt a}=0$ has already been discussed. We were not able to construct any RG trajectories for which
${\tt M}=0$, while ${\tt L}_{\tt a}$  and/or $\bar{{\tt L}}_{\tt a}$ are non-vanishing. 
Below, we  describe the states \eqref{aksjdn2bnb123} with ${\tt M}>0$.  Results for the states with negative ${\tt M}$ follow from the relation \eqref{asjhg3uhjuhjdsa}.
Again, to construct  the RG trajectory one may consider the behaviour of the roots
in the vicinity of the boundaries of the domain $(\frac{\pi}{5},\frac{2\pi}{5})$  for the anisotropy parameter.
We will focus on the limit $\gamma\to\frac{\pi}{5}$, while the case
$\gamma\to\frac{2\pi}{5}$ is entirely analogous.
\medskip

As $\gamma\to\frac{\pi}{5}$ it is assumed that   for the normal roots
\be\label{asnbbvnb123A}
\alpha_m=\alpha_m^{(0)}+O\big(\gamma-\tfrac{\pi}{5}\big)\,,
\ee
whereas  $\mu_m$ and $\nu_m$ specifying the location of the anomalous roots tend to zero.
From the  numerical data 
 corresponding to the state with ${\tt M}=1$ and $N=20$ we observed
\be\label{asnbbvnb123}
\mu_m=\mu_m^{(\kappa)}\,(\gamma-\tfrac{\pi}{5})^{\kappa}+O\big((\gamma-\tfrac{\pi}{5})^2\big)\,,
\qquad\qquad 
\nu_m=\nu_m^{(2)}\,(\gamma-\tfrac{\pi}{5})^2+O\big((\gamma-\tfrac{\pi}{5})^3\big)\,,
\ee
where the leading behaviour of the anomalous roots belonging to the larger cluster
is controlled by the exponent $\kappa:\,1<\kappa<2$. 
The value of the latter may be determined via an analysis of the Bethe Ansatz equations \eqref{bae}
for $\zeta_m=-q\,\re^{-2\mu_m}$ in the limit $\gamma\to \frac{\pi}{5}$. Substituting  
 \eqref{asnmcxj12asdasd} into those equations and taking into account
\eqref{asnbbvnb123A},\,\eqref{asnbbvnb123}  one finds that both the left and
right hand sides diverge as $(\gamma-\tfrac{\pi}{5})^{-2J(\kappa-1)}$ and 
$(\gamma-\tfrac{\pi}{5})^{-(J-{\tt M})\kappa}$,
 respectively, yielding
\be\label{asjk98hjsa334}
\kappa=\frac{2J}{J+{\tt M}}\  .
\ee
\medskip

The
Bethe Ansatz equations in the limit $\gamma\to\frac{\pi}{5}$
 implies the decoupled system  
for $\alpha_m^{(0)}$:
\bea\label{askhjgh1g23}
&&\frac{J}{2\pi\ri}\log\bigg(\frac{\sinh(\frac{\pi\ri}{10} - \alpha_m^{(0)})}{\sinh(\frac{\pi\ri}{10} + \alpha_m^{(0)})}\bigg)+
\frac{J}{2\pi\ri}\, \log\bigg(\frac{\sinh(\frac{3\pi\ri}{10}- \alpha_m^{(0)})}{\sinh(\frac{3\pi\ri}{10}+\alpha_m^{(0)})}\bigg)
\\[0.2cm]&&+\,
\frac{{\tt M}}{2\pi\ri}\,\log\bigg(
\frac{\sinh(\frac{\pi\ri}{10}-\alpha_m^{(0)})\,\sinh(\frac{\pi\ri}{10}+\alpha_m^{(0)})}{%
\sinh(\frac{3\pi\ri}{10}-\alpha_m^{(0)})\,\sinh(\frac{3\pi\ri}{10}+\alpha_m^{(0)})}\bigg)+
\sum_{j=1}^{3J-S^z}\Theta\big(\alpha_m^{(0)},\alpha_j^{(0)}\big)
=I_m-{\tt k}\,.\nonumber
\eea
This reduces to  eq.\,\eqref{askjd1892u3ih} for ${\tt M}=0$ and its analysis for finite ${\tt M}$ and $J\gg 1$
goes along the same line as that of the simpler system. In particular,  
for the lowest energy state with given ${\tt M}$ and $S^z$, 
\be\label{ksahdkjh123}
\arraycolsep=0.1cm
\bm{\Psi}{\Big[\,S^z \,\Big|\,\begin{array}{ccc}  {\scriptstyle 0} & 
 {\scriptstyle  0} &  {\scriptstyle  0} \\[-0.1cm]
 {\scriptstyle {\tt M}} &    {\scriptstyle  0} &  {\scriptstyle  0}
\end{array}\Big]_N}\,,
\ee
the Bethe numbers
$I_m$
coincide with $I_m^{({\rm vac})}$  \eqref{ask21uyt273t}.
\medskip

In  the case of the anomalous roots clustering around $\zeta=-q$, we rescale $\mu_m^{(\kappa)}$ as
\be\label{kh23j4hbdf}
\mu_m^{(\kappa)}=\ri A_J\,U_m
\ee
with the proportionality coefficient depending on the position of the normal roots:
\be
A_J=\big(\sin(\tfrac{2\pi}{5})\big)^{1-\kappa}
\,\Bigg(\prod_{j=1}^{3J-S^z}
\frac{\cosh(\frac{2\pi\ri}{5}+\alpha_j^{(0)})}{\cosh(\frac{\pi\ri}{5}-\alpha_j^{(0)})}
\Bigg)^{\frac{1}{J+{\tt M}}}\ .
\ee
The equations for $U_m$
turn out to be considerably 
simpler than the algebraic system \eqref{kas9872uy3hds}, which determines the 
analogous variables $Z_m$  for the case ${\tt M}=0$. Namely,
\be\label{sannb312}
(U_m)^{J+{\tt M}}=(-1)^{J+S^z-1}\,\re^{-2\pi\ri {\tt k}}\,.
\ee
Though the anomalous roots all tend to the same value $(-q)$ as $\gamma\to\frac{\pi}{5}$,
we assume 
 the coefficients  $\mu_m^{(\kappa)}$ 
 governing their leading behaviour are different.
Then,  the  $J+{\tt M}$ variables $U_m$ are  fixed completely to be
\be\label{mn3nmb1kkas}
U_m=\exp\bigg(\frac{\ri\pi}{J+{\tt M}}\ \big(2m-2{\tt k}-J+S^z-1\big)\bigg)\,,\qquad
\qquad m=1,2,\ldots,J+{\tt M}\ .
\ee
\medskip

Finally, the equations for $\nu_m^{(2)}$, which determine the leading behaviour of the
anomalous roots near $(-q^{-1})$, 
can be brought to the form similar to \eqref{sannb312}:
\be\label{23j9iujhdfks}
 (V_m)^{2J}=(-1)^{J-{\tt M}+1}\, .
\ee
Here $V_m$ is related to $\nu_m^{(2)}$ as
\be
\nu_m^{(2)}=\ri B_J\,V_m
\ee
with  $B_J$ a certain coefficient depending on both $\alpha_m^{(0)}$ and $\mu_m^{(\kappa)}$.
Taking into account \eqref{kh23j4hbdf}-\eqref{mn3nmb1kkas}, it can be expressed as
\be
B_J=\frac{1}{\sin(\frac{2\pi}{5})}\,
 \Bigg(\prod_{j=1}^{3J-S^z}
\frac{\cosh(\frac{2\pi\ri}{5}+\alpha_j^{(0)})\,
\cosh(\frac{2\pi\ri}{5}-\alpha_j^{(0)})}{
\cosh(\frac{\pi\ri}{5}+\alpha_j^{(0)})\,\cosh(\frac{\pi\ri}{5}-\alpha_j^{(0)})}
\Bigg)^{\frac{1}{2J}} \, .
\ee
Again, we assume   all $V_m$ with $m=1,2,\ldots,J-{\tt M}$ are distinct.
This way
\be\label{kasjh223ghg12}
V_m=\exp\Big(-\frac{\ri\pi}{J}\,I_m^{(V)}\Big)\,,
\ee
where $I_m^{(V)}$ are some (half)-integers no two of which are equal.
It is straightforward to deduce that  $I_m^{(V)}=I_m^{(V,{\rm vac})}$ with
\be\label{amsnbui12hbafo}
I_m^{(V,{\rm vac})}=-\frac{J-{\tt M}}{2}+m-\frac{1}{2} \qquad\qquad \big(m=1,2,\ldots,J-{\tt M}\big)
\ee
 for
the state \eqref{ksahdkjh123} which has the lowest energy value.
\medskip

As $J=\frac{N}{10}\gg1$  the exponent  $\kappa=\frac{2J}{J+{\tt M}}$
approaches two so that
 the subleading corrections for $\mu_m$ in formula \eqref{asnbbvnb123} need to be taken into account.
An analysis of the Bethe Ansatz equations shows
\be\label{asnb32vbv21}
\mu_m=\mu_m^{(\kappa)}\,\big(\gamma-\tfrac{\pi}{5}\big)^{\kappa}\,
\bigg(1+\sum_{n=1}^\infty
b_m^{(n)}\,\big(\gamma-\tfrac{\pi}{5}\big)^{\frac{n}{J+{\tt M}}}\bigg)\ .
\ee
The first $J+{\tt M}-2$ coefficients in the series expansion are simple to obtain.
They satisfy a closed system of equations  involving
the already known quantities $\mu_m^{(\kappa)}$ and $\nu_m^{(2)}$. 
It may be written in the form
\be\label{sak981u23gjhashd}
2J\,\log\big(1+b_m(z)\big)-\sum_{j=1}^{J-{\tt M}}\log\Big(1+b_m(z)-\nu_j^{(2)}/\mu_m^{(\kappa)}\,z^{2{\tt M}}\,\Big)=
O\big(z^{J+{\tt M}-1}\big)\,,
\ee
where we use
 the generating function
\be\label{sak981u23gjhashdA}
b_m(z)=\sum_{n=1}^{J+{\tt M}-2} b_m^{(n)}\,z^{n}\ .
\ee
This implies, among other things, that
\be
b_m^{(n)}=0\qquad {\rm unless}\qquad n=0\ \qquad {\rm mod}\ 2{\tt M}\qquad\qquad  (n=1,2,\ldots,J+{\tt M}-2)\,.
\ee
Having at hand $\alpha_m^{(0)}$, $\nu_m^{(2)}$, and
$\mu_m^{(\kappa)}$, as well as the first $J+{\tt M}-2$
coefficients $b_m^{(n)}$ in the series \eqref{asnb32vbv21}, one obtains
a sufficiently accurate initial approximation to the Bethe Ansatz
equations, enabling their numerical solution for $\gamma$ close to
$\frac{\pi}{5}$.
Then, by gradually varying the anisotropy parameter, the set of Bethe roots $\{\zeta_m\}$
corresponding to the state  \eqref{ksahdkjh123}  for  ${\tt M}>0$, $S^z=0,1,2,\ldots$ 
and $\gamma\in(\frac{\pi}{5},\frac{2\pi}{5})$ can be found.
Recall that the Bethe roots for the  state with negative ${\tt M}$  are given by the complex conjugated
set $\{\zeta_m^*\}$.
\medskip

\begin{figure}
\begin{center}
\scalebox{0.88}{
\begin{tikzpicture}
\node at (0,0) {\includegraphics[width=7.5cm]{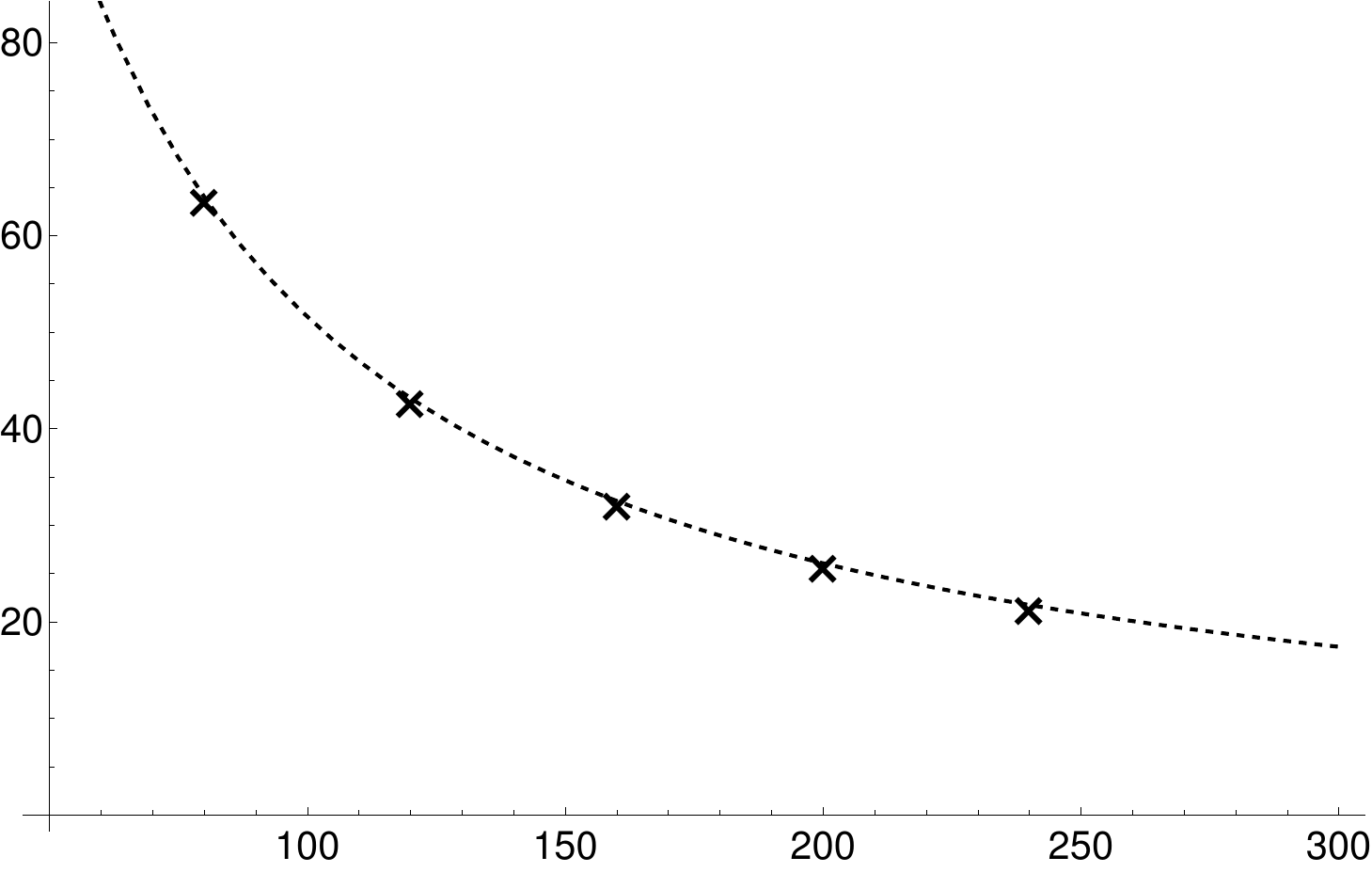}};
\node at (9.5,0) {\includegraphics[width=7.5cm]{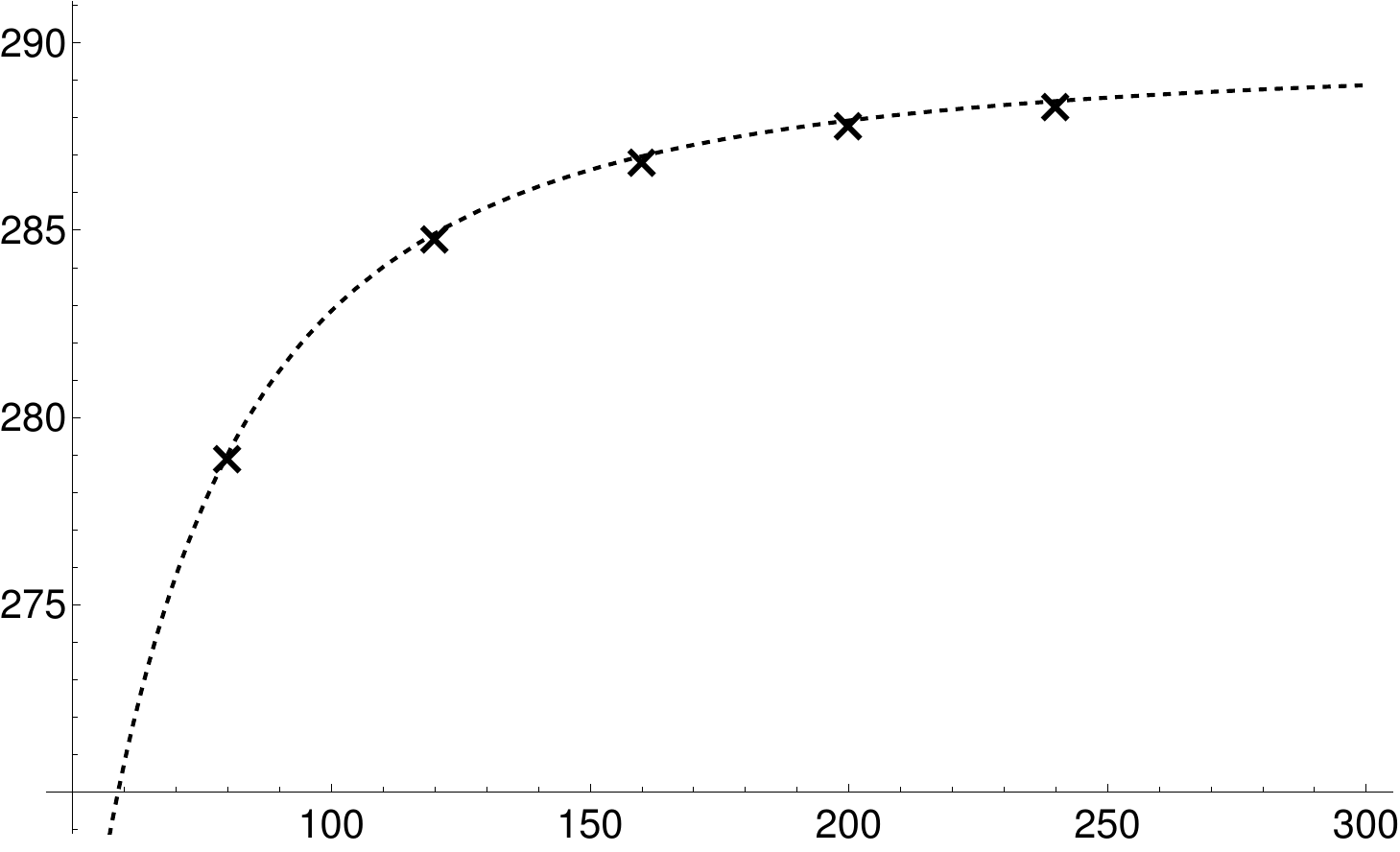}};
\node at (13.5,-2) {\small $N$};
\node at (4.05,-2.1) {\small $N$};
\node at (-3,2.85) {\small $\Re e\big({\cal E}-e_\infty N\big)$};
\node at (6.5,2.85) {\small $\Im m\big({\cal E}-e_\infty N\big)$};
\end{tikzpicture}
}
\caption{%
\small%
The black crosses represent numerical data for the energy computed at different $N=80,120,\ldots,240$ 
for an RG trajectory $\bm{\Psi}_N$ with $S^z=0$ and 
${\tt M}=1$. For this trajectory the Bethe numbers for $\alpha_m^{(0)}$ in eq.\,\eqref{askhjgh1g23}
were taken to be the same as for the vacuum, i.e., $I_m=I_m^{({\rm vac})}$ \eqref{ask21uyt273t}. 
The Bethe numbers entering into  eq.\,\eqref{kasjh223ghg12}
are given by $I_m^{(V)}=
I_m^{(V,{\rm vac})}-1=-\frac{J-{\tt M}}{2}+m-\frac{3}{2}$.
This means, compared to the vacuum, the 
set $\{I_m^{(V)}\}$ contains a single right anomalous hole at ${\tt a}^-_1=1$ 
and left anomalous particle at $\bar{{\tt a}}^+_1=1$ and hence
$M^-_{\tt a}-M^+_{\tt a}=\bar{M}^+_{\tt a}-\bar{M}^-_{\tt a}=1$. 
The dashed lines are plots of 
$5227.\,N^{-1}\,(1-130.6\,N^{-2})$  and 
$289.6\,(1-234.1\,N^{-2})$, 
obtained through fitting the real and imaginary parts of ${\cal E}-e_\infty N$, respectively. 
The  anisotropy and twist parameters
were set to $\gamma=\frac{\pi}{5}+\frac{10\pi}{133}$ and ${\tt k}=\frac{1}{10}$.
\label{WEplot}}
\end{center}
\end{figure}
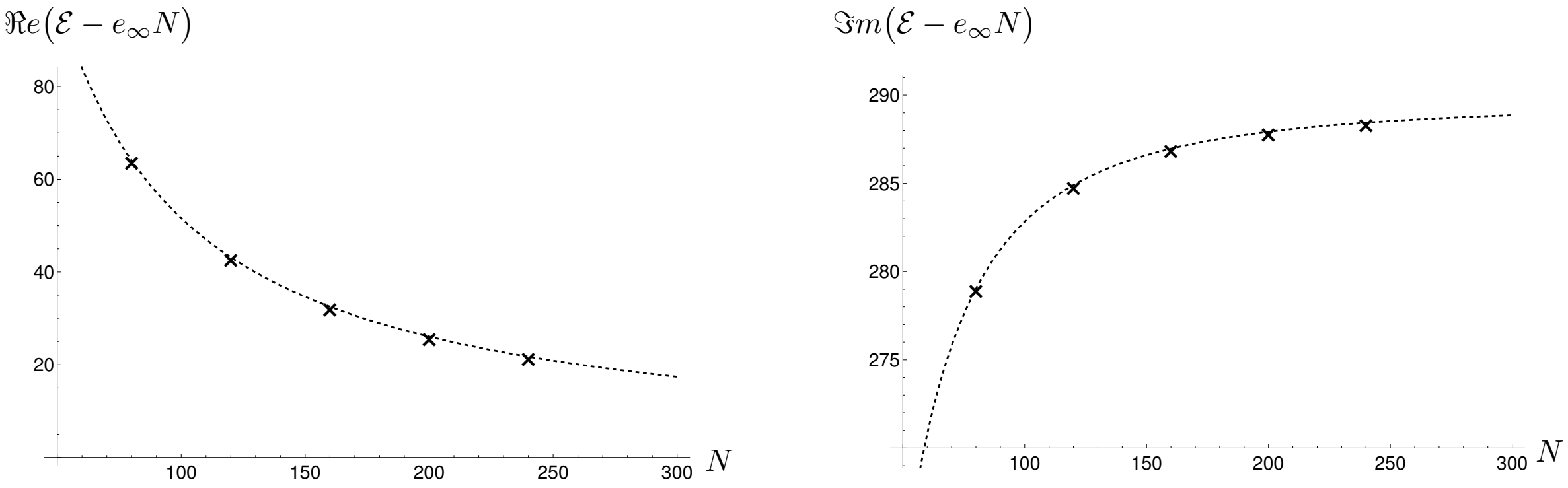

To construct  the generic RG trajectory
\be
\arraycolsep=0.1cm
\bm{\Psi}{\Big[\,S^z \,\Big|\,\begin{array}{ccc}  {\scriptstyle {\tt w}} & 
 {\scriptstyle  {\tt L}_{\tt n}} &  {\scriptstyle  \bar{\tt L}_{\tt n}} \\[-0.1cm]
 {\scriptstyle {\tt M}} &    {\scriptstyle  {\tt L}_{\tt a}} &  {\scriptstyle  \bar{\tt L}_{\tt a}}
\end{array}\Big]_N}\nonumber
\ee
with  ${\tt M}\ne 0$,
what needs to be modified are the Bethe numbers entering 
into the  equations for $\alpha_m^{(0)}$ \eqref{askhjgh1g23}
and $V_m$ \eqref{kasjh223ghg12}. In the previous 
subsection it was explained how to obtain the Bethe roots for the states with generic
${\tt w}$, ${\tt L}_{{\tt n}}$, $\bar{\tt L}_{{\tt n}}$ and vanishing ${\tt M}$,  ${\tt L}_{{\tt a}}$, $\bar{\tt L}_{{\tt a}}$. This is achieved by
introducing the particle-hole excitations near the edges of the vacuum Bethe number distribution
 \eqref{ask21uyt273t}, which are enumerated  by the ordered sets of integers 
$\{{\tt n}_j^\pm\}$ and $\{\bar{{\tt n}}_j^\pm\}$ \eqref{sanbdjhjhg2123AAAA}. 
Since the equations for the normal and anomalous roots decouple in the limit $\gamma\to\frac{\pi}{5}$, we expect that the same integer sets can be used to label the solutions of 
 \eqref{askhjgh1g23} corresponding to the low-energy states.
At the same time,
distinct solutions $\{V_m\}$ of \eqref{23j9iujhdfks} are classified by the sets
\begin{subequations}\label{sanbdjhjhg2123}
\bea\label{sanbdjhjhg2123A}
&&\{{\tt a}_j^\pm\}_{j=1}^{M^\pm_{{\tt a}}}\  :\ \  1\le {\tt a}_1^\pm < {\tt a}_2^\pm<\ldots<{\tt a}_{M^{\pm}_{{\tt a}}}^\pm\ll N/10 \\[-0.1cm]
&&\qquad\qquad\qquad\qquad\qquad\qquad
\qquad\qquad\qquad\qquad\quad\ .\nonumber \\
\label{sanbdjhjhg2123B}
&&\{\bar{{\tt a}}_j^\pm\}_{j=1}^{\bar{M}^\pm_{{\tt a}}}\ 
 :\ \  1\le \bar{{\tt a}}_1^\pm < \bar{{\tt a}}_2^\pm<\ldots<\bar{{\tt a}}_{\bar{M}^{\pm}_{{\tt a}}}^\pm \ll N/10
\eea
\end{subequations}
Since ${\tt M}$ is fixed, the total number of ``anomalous particles'' must be equal to the total number of
``anomalous holes'',
\be\label{0129jdsbnbjhwAAA}
M^-_{{\tt a}}+\bar{M}^-_{{\tt a}}=M^+_{{\tt a}}+\bar{M}^+_{{\tt a}}\ .
\ee
An equivalent formulation of this condition is that the number
of left holes minus the number of left particles is equal to the  difference between the
number of right particles and right holes:
$M^-_{\tt a}-M^+_{\tt a}=\bar{M}^+_{\tt a}-\bar{M}^-_{\tt a}$. When introducing the
particle/hole excitations in the distribution of the Bethe numbers for $\alpha_m^{(0)}$,
such a difference was interpreted as the winding number for the compact boson, 
see eq.\,\eqref{nnbbv2v32}. In the case of the anomalous particles/holes we were forced to set
\be\label{k23jbndbfbdsf}
M^-_{\tt a}-M^+_{\tt a}=\bar{M}^+_{\tt a}-\bar{M}^-_{\tt a}=0\, .
\ee
Of course, it is possible to construct RG trajectories, where the far-right-hand side of the above equation
is an arbitrary integer.
However, in all the examples we considered, the resulting state does not belong 
to the class of low-energy ones, as it was introduced through the condition \eqref{mn32821sadv}.
In Fig.\,\ref{WEplot}
a plot is presented of the real and imaginary parts of ${\cal E}_N-e_\infty \,N$
for an RG trajectory, where  $M^-_{\tt a}-M^+_{\tt a}=\bar{M}^+_{\tt a}-\bar{M}^-_{\tt a}=1$.
While the real part tends to zero as $N\to\infty$, the limiting value of the imaginary part 
seems to be non-vanishing. On the basis of such observations we believe 
the  constraint \eqref{k23jbndbfbdsf} 
must be imposed.
\medskip

Given the sets  $\{{\tt n}_j^\pm\}$, $\{\bar{{\tt n}}_j^\pm\}$
\eqref{sanbdjhjhg2123AAAA} subject to  \eqref{0129jdsbnbjhwA},
as well as  $\{{\tt a}_j^\pm\}$, $\{\bar{{\tt a}}_j^\pm\}$ \eqref{sanbdjhjhg2123} satisfying 
\eqref{k23jbndbfbdsf},
 the large-$N$
behaviour  of the energy and eigenvalue of the $r$-site translation operator of the corresponding RG trajectory are described by 
\eqref{jhsahgfg2187}. The
 quantum numbers ${\tt w}$, ${\tt L}_{\tt n}$ and $\bar{{\tt L}}_{\tt n}$ 
entering therein are given by formulae \eqref{nnbbv2v32},\,\eqref{aksj902j212309A},
while ${\tt L}_{\tt a}$ and $\bar{\tt L}_{\tt a}$ are expressed as
\be\label{2b34b3bvbvsdfasd}
{\tt L}_{\tt a}=\sum_{j=1}^{M_{{\tt a}}}\big({\tt a}_{j}^+ +{\tt a}_{j}^- - 1)
\,,\qquad\qquad
\bar{{\tt L}}_{\tt a}=\sum_{j=1}^{\bar{M}_{{\tt a}}}\big(\bar{{\tt a}}_{j}^+ +
\bar{{\tt a}}_{j}^- -1)
\ee
with $M_{{\tt a}}=M_{{\tt a}}^+=M_{{\tt a}}^-$ and 
$\bar{M}_{{\tt a}}=\bar{M}_{{\tt a}}^+=\bar{M}_{{\tt a}}^-$.
The number of sets 
$\{{\tt n}_j^\pm\},\,\{\bar{{\tt n}}_j^\pm\},\,\{{\tt a}_j^\pm\}$ 
and $\{\bar{{\tt a}}_j^\pm\}$ 
leading to the same values of the non-negative integers ${\tt L}_{\tt n}$, $\bar{\tt L}_{\tt n}$ and 
$ {\tt L}_{\tt a}$,  ${\bar{\tt L}_{\tt a}}$
coincides with the product of the integer partitions
$$
{\rm par}({\tt L}_{\tt n})\,{\rm par}(\bar{\tt L}_{\tt n})\,{\rm par}({\tt L}_{\tt a})\,{\rm par}(\bar{\tt L}_{\tt a})\, .
$$
\medskip

For the low-energy states that have been considered in this section, the
 set of Bethe roots $\{\zeta_m\}$ \eqref{asnmcxj12asdasd} contains exactly $2J= \frac{N}{5}$
 anomalous roots 
clustering near $\zeta=-q^{\pm1}$.
Relaxing this condition, one may search for 
solutions to the Bethe Ansatz equations of the more general form
\be
\{\zeta_m\}_{m=1}^{\frac{N}{2}-S^z}=\big\{-\re^{-2\alpha_m}\big\}_{m=1}^{J_\alpha}\,{\mathlarger{\mathlarger{ \cup}}}\,
\big\{-q\,\re^{-2\mu_m}\big\}_{m=1}^{J_\mu}\,
{\mathlarger{\mathlarger{ \cup}}}\,\big\{-q^{-1}\,\re^{-2\nu_m}\big\}_{m=1}^{J_\nu}
\ee
with any positive integers $J_\alpha$, $J_\mu$ and $J_\nu$, such that
 $J_\alpha+J_\mu+J_\nu=\frac{N}{2}-S^z$. Based on the analysis of the limit $\gamma\to\frac{\pi}{5}$, where it is assumed 
 both $\mu_m$ and $\nu_m$ tend to zero faster than $\gamma-\frac{\pi}{5}$,
we found several such solutions $\{\zeta_m\}$ including one where $J_\alpha=3J+1$, $J_\mu=J$ and $J_\nu=J-1$. However,
it did not turn out to correspond to a low-energy RG trajectory since its excitation energy above the ground-state energy 
does not tend to zero as  the system size becomes infinite.
\medskip

In the previous subsection it was discussed how to organize the thermodynamic limit
for a pair of  ``normal'' particle-hole excitations.
The case of an  ``anomalous'' particle-hole pair  is entirely analogous. It involves the RG
trajectory, where the distribution of Bethe numbers 
$I_m^{({V})}$  compared to the vacuum one \eqref{amsnbui12hbafo} has a particle
at $I_{\rm max}^{(V,{\rm vac})}+{\tt a}^+$ and hole at $I_{\rm max}^{(V,{\rm vac})}+1-{\tt a}^-$, 
where $I_{\rm max}^{(V,{\rm vac})}=\frac{J-{\tt M}-1}{2}$
and ${\tt a}^\pm=1,2,\ldots,J\pm{\tt M}$. 
Keeping fixed
\be
p^\pm=\frac{10\pi}{N}\, {\tt a}^\pm\,,\qquad\qquad\qquad\qquad p^\pm\in(0,\pi)
\ee
as $N\to\infty$, the eigenvalue of the $r$-site translation operator becomes
\be\label{askiu2hjbsdfA}
\lim_{N\to\infty}{\cal K}^r_N= \re^{\ri (p^++p^-)}\, .
\ee 
Also, one may expect that
\be\label{asdb1n2b3nbsadoi}
\lim_{N\to\infty} ({\cal E}-{\cal E}_{\bm{\psi}_0})=\varepsilon_{p^+}^{({\tt a},+)}+\varepsilon_{p^-}^{({\tt a},-)}\,,
\ee
where $\varepsilon_{p}^{({\tt a},\pm)}$ depend on neither   the twist parameter ${\tt k}$ nor the quantum number ${\tt M}$.
This was confirmed through the numerical analysis.
Formula \eqref{asdb1n2b3nbsadoi} allows one to unambiguously determine the derivative of  $\varepsilon_{p}^{({\tt a},\pm)}$
with respect to the quasi-momentum  
and we observed the relation
\be\label{askn2b31123}
\big(\partial_p\,\varepsilon_{p}^{({\tt a},+)}\big)^*=\partial_p\,\varepsilon_{p}^{({\tt a},-)}\ .
\ee
The functions $\varepsilon_{p}^{({\tt a},\pm)}$
themselves  can be recovered up to  the transformation
$\varepsilon_p^{({\tt a},\pm)}\mapsto \varepsilon_p^{({\tt a},\pm)}\pm C$
with $C$  being a $p$\,-\,independent complex constant.

\medskip

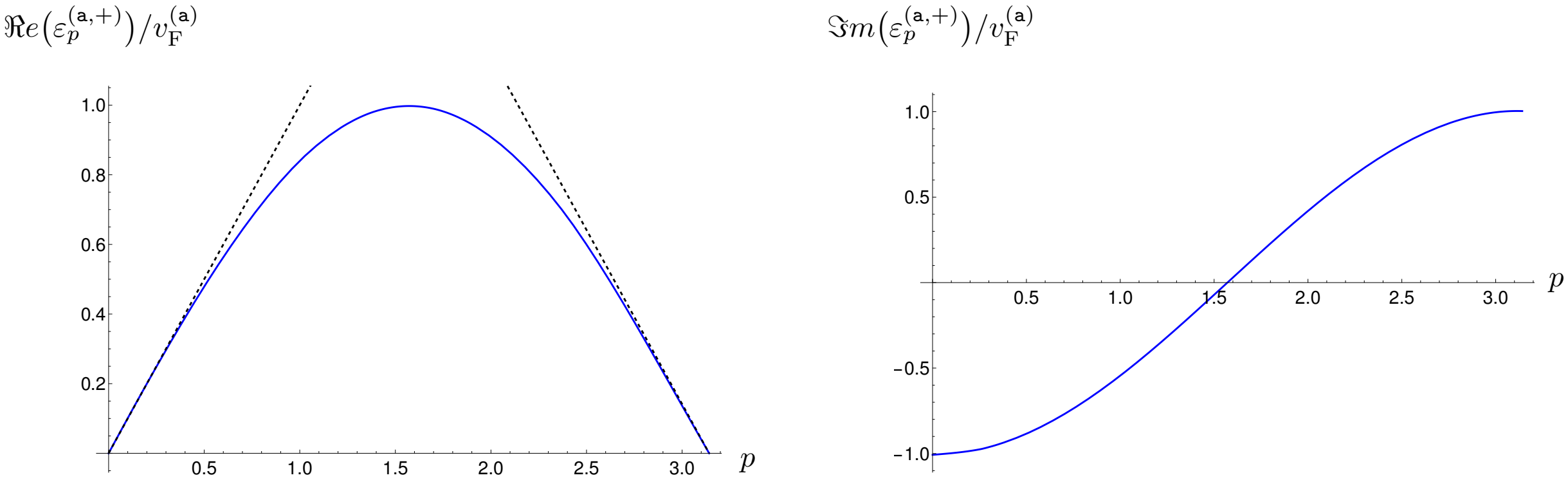
\begin{figure}
\begin{center}
\scalebox{0.88}{
\begin{tikzpicture}
\node at (0,0) {\includegraphics[width=7.5cm]{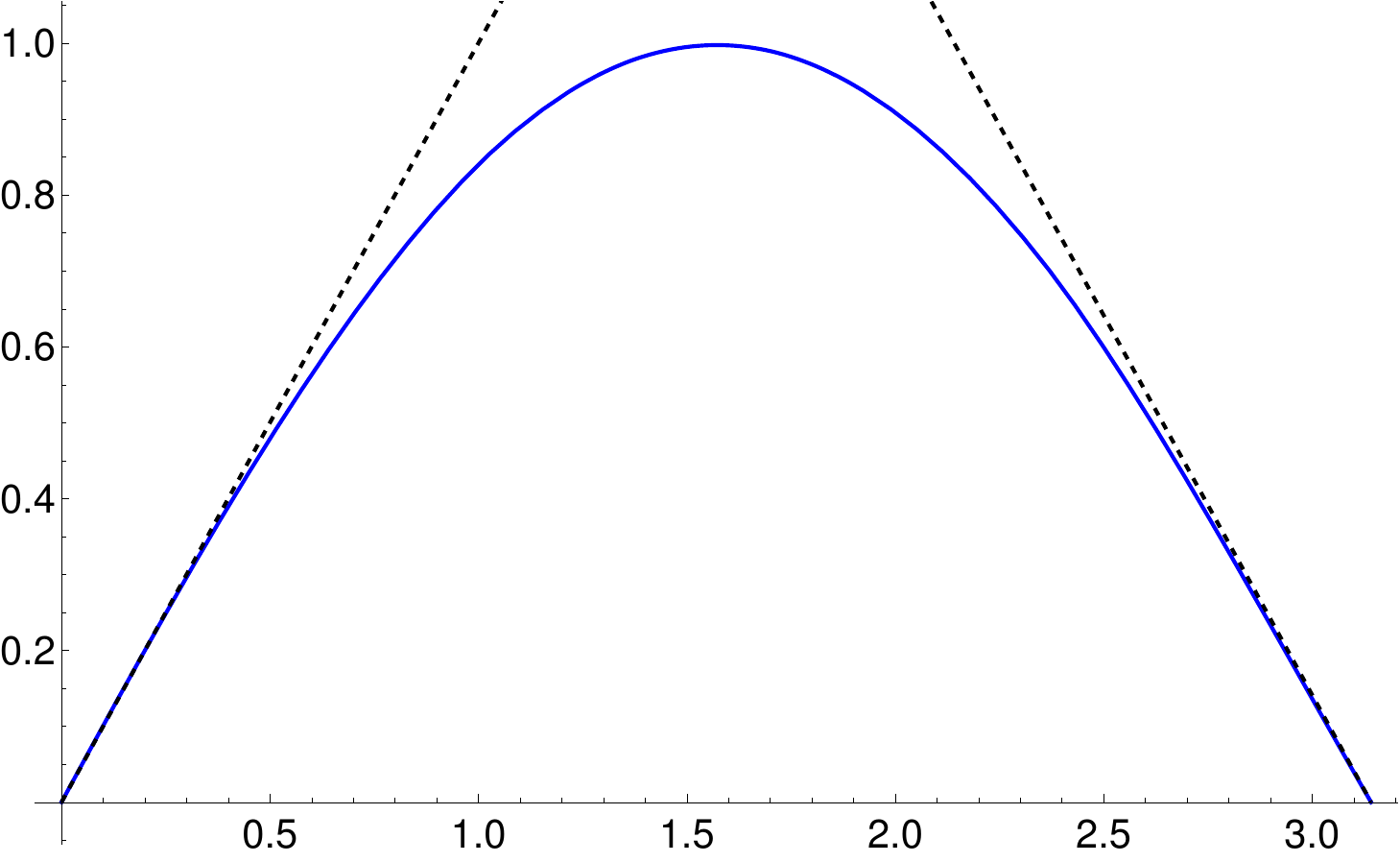}};
\node at (9.5,0) {\includegraphics[width=7.5cm]{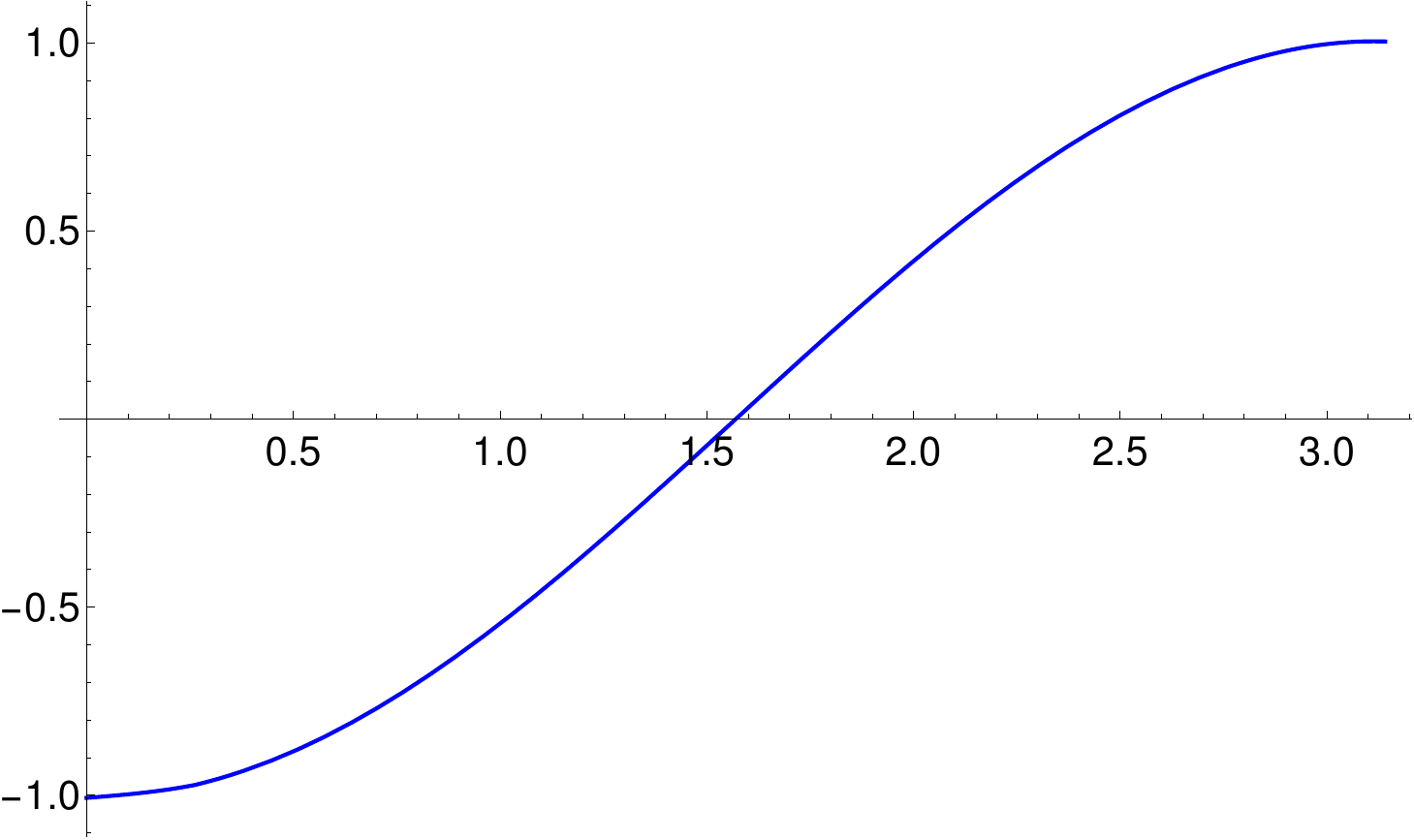}};
\node at (13.5,0) {\small $p$};
\node at (4.05,-2.1) {\small $p$};
\node at (-3.5,3) {\small $\Re e\big(\varepsilon_p^{({\tt a},+)}\big)/v_{\rm F}^{({\tt a})}$};
\node at (6.2,3) {\small $\Im m\big(\varepsilon_p^{({\tt a},+)}\big)/v_{\rm F}^{({\tt a})}$};
\end{tikzpicture}
}
\caption{%
\small%
Depicted  are plots of the real and imaginary part of 
$\varepsilon_p^{({\tt a},+)}=\big(\varepsilon_p^{({\tt a},-)}\big)^*$
from \eqref{asdb1n2b3nbsadoi},  divided by the Fermi
velocity $v_{\rm F}^{({\tt a})}$ as a function of the quasi-momentum $p\in(0,\pi)$.
 The dashed lines have slope $+1$ and $-1$. 
The anisotropy parameter was taken to be
$\gamma=\frac{\pi}{5}+\frac{10\pi}{133}$.
In this case $v_{\rm F}^{(\tt a)}=143.86$. 
Notice that the limiting value of   ${\cal E}_N-e_\infty N$   presented in Fig.\,\ref{WEplot}
coincides with  $\varepsilon_{p=\pi}^{({\tt a},+)}-\varepsilon_{p=0}^{({\tt a},+)}=
\varepsilon_{p=0}^{({\tt a},-)}-\varepsilon_{p=\pi}^{({\tt a},-)}$.
The functions $\varepsilon_p^{({\rm a},\pm)}$  are well approximated by a Hatano-Nelson-type dispersion
\eqref{ksajh23uihj} with $\rho=1$ and $v=v_{\rm F}^{({\tt a})}$, across the entire interval $p\in(0,\pi)$.  In particular, for 
the anisotropy parameter corresponding to the displayed data,
we found 
$|\varepsilon_{p=\pi}^{({\rm a},+)}/v_{\rm F}^{({\tt a})}|=1.006700$, where the number of digits 
presented reflects the accuracy of the calculations. The deviation from one is of the order of $\delta^2$ from eq.\,\eqref{isissausa},
see  Fig.\,\ref{delfig}.
\label{dispanom}}
\end{center}
\end{figure}
Formulae \eqref{askiu2hjbsdfA} and \eqref{asdb1n2b3nbsadoi} suggest the existence of one-particle
and  one-hole excitations having dispersion relations 
$\varepsilon=\varepsilon_p^{({\tt a},+)}$ and
$\varepsilon=\varepsilon_p^{({\tt a},-)}$, respectively.
The solutions to the Bethe Ansatz equations corresponding to such states
have not been obtained.
 Nevertheless, we expect that
\be\label{asmbnbdvnas123}
\varepsilon_{p=0}^{({\tt a},-)}=\varepsilon_{p=\pi}^{({\tt a},+)}\, .
\ee
Accepting such a gluing condition, the functions $\varepsilon_{p}^{({\tt a},\pm)}$ may be 
recovered unambiguously from the relation \eqref{asdb1n2b3nbsadoi}. 
 In particular,  eq.\,\eqref{askn2b31123} supplemented with \eqref{asmbnbdvnas123} implies
\be
\varepsilon_{p}^{({\tt a},-)}=\big(\varepsilon_{p}^{({\tt a},+)}\big)^*\,.
\ee
\medskip

The $p$-dependence of $\varepsilon_p^{({\tt a},+)}$, presented in Fig.\,\ref{dispanom}
for $\gamma=\frac{\pi}{5}+\frac{10\pi}{133}$, resembles 
the Hatano-Nelson dispersion \cite{Hatano,Ryu}. The latter occurs in the description of the spectrum for the simple fermionic 
 Hamiltonian
\be\label{asjhui32hbdjsk}
\mathbb{H}_{{\rm HN}}=-\frac{v}{2}\,\sum_i \Big((1+\rho)\, \mathsf{c}_{i+1}^\dag\mathsf{c}_i + (1-\rho)\, 
\mathsf{c}_i^\dag\mathsf{c}_{i+1}\Big)\,,
\ee
where $\mathsf{c}_i^\dag$ and  $\mathsf{c}_i$ are the creation  and  annihilation operators of a spinless fermion at site $i$.
The  Hamiltonian $\mathbb{H}_{{\rm HN}}$  is not Hermitian for real, non-vanishing $\rho$, similar to that
of the  ${\cal Z}_r$-invariant inhomogeneous XXZ spin-$\frac{1}{2}$ chain with $r>1$.
The fundamental excitations  of the fermionic model 
(particles and holes) are characterized by
the complex dispersion relations $\varepsilon=\varepsilon_p^{(\pm)}$ with
\be\label{ksajh23uihj}
\varepsilon_p^{(\pm)}/v=\sin(p)\mp\ri\rho\cos(p)\ . 
\ee
In the case $\rho=1$ and  $v$  identified with the Fermi velocity $v_{\rm F}^{({\tt a})}$, this provides a good approximation to the dispersion relation
$\varepsilon=\varepsilon_{p}^{({\tt a},\pm)}$, as is pointed out in the caption to Fig.\,\ref{dispanom}.
For $\rho=0$ the Hamiltonian $\mathbb{H}_{{\rm HN}}$ is Hermitian and, as is well known (see, e.g., ref.\cite{Sachdev}), its  spectrum of low energy excitations 
can be equivalently described in terms of a compactified massless
boson  with compactification radius $1$. These excitations are built from the particle-hole pairs, whose quasi-momenta lie in the vicinity of 
the Fermi points $p=0$ and $p=\pi$. Note that the state consisting of a particle with quasi-momentum close to 0 $(\pi)$ and 
hole with quasi-momentum near $\pi$ ($0$) is identified with a state carrying non-trivial winding number $(\pm1)$.
In the case of generic real $\rho$,  
a particle-hole pair, where the quasi-momenta of the particle and hole are both close to zero or both close to $\pi$,
would still be a low energy state. This is because the imaginary parts of  $\varepsilon_p^{(+)}$  and  $\varepsilon_p^{(-)}$, though non-vanishing, differ in sign
and hence cancel upon being summed. 
However, for a particle-hole pair, where the quasi-momenta of each of the two species is near
 $p=0$ and $p=\pi$, the imaginary part of the energy is doubled.  Hence, 
such states do not belong to the class of  low energy states for  the free-fermion model \eqref{asjhui32hbdjsk}.
It is expected that the similar phenomenon occurs in the ${\cal Z}_5$-invariant inhomogeneous XXZ spin-$\frac{1}{2}$ chain and  
is the reason behind why we are forced to impose the condition \eqref{k23jbndbfbdsf}.
In connection with this, we note that the ``anomalous'' low-energy excitations have been classified in the same way as the low-energy states of  the Hamiltonian
$\mathbb{H}_{{\rm HN}}$  \eqref{asjhui32hbdjsk}. 
Furthermore, for $\gamma=\frac{\pi}{5}$ and $\gamma=\frac{2\pi}{5}$, where $2g$ appearing in formula \eqref{nas87vvyqcvjas}
coincides with one, the contribution of the ``anomalous'' excitations to the energy is identical to that of the free-fermion model. 
For generic $\gamma\in(\frac{\pi}{5},\frac{2\pi}{5})$, the ``compactification radius'' $\sqrt{2g}$ is slightly less than one, see 
eq.\,\eqref{98873asdasd27612}.
\medskip

From  Fig.\,\ref{dispanom} it is clear that
\be
\inf_p\,\Big(\Re e\big(\varepsilon_p^{({\tt a},\pm)}\big)\Big)=0\, .
\ee
In general, interpreting the equation $\varepsilon=\varepsilon_p$ as the dispersion relation
for the one-particle excitations requires 
\be\label{lMakshdkjh123}
\inf_p\,\Big(\Re e\big(\varepsilon_p\big)\Big)\ge 0\, .
\ee
For $\varepsilon_p^{({\tt a},\pm)}$  and also   $\varepsilon_p^{({\tt n},\pm)}$, 
corresponding to the spinon
excitations discussed in the previous subsection,
the infimum turns out to be zero. These will be referred to as gapless excitations (modes).
Such terminology could be a source of confusion. Indeed, the
 dispersion relations like the Hatano-Nelson one \eqref{ksajh23uihj} are sometimes described as 
 having  a pure imaginary gap. However, we find it more convenient for the later discussion to define the gapless modes to be those, where
the infimum of the real part of $\varepsilon_p$, rather than its absolute value,  vanishes.
In the case when the infimum \eqref{lMakshdkjh123}  is  a positive number,  the 
mode will be called gapped.

\section{Gapped mode  of  ${\cal Z}_5$-invariant spin chain with $\gamma\in(\frac{\pi}{5},\frac{2\pi}{5})$\label{sec6}}
So far, for all of the  Bethe states considered, the anomalous Bethe roots 
lie in the vicinity of $\zeta=-q$ and $\zeta=-q^{-1}$. As a matter of fact, we have also found 
solutions to the Bethe Ansatz equations with roots clustering around other points.
Here we discuss the case when
 there is a third set of anomalous roots located near $\zeta=\re^{-\frac{3\pi\ri}{5}}\,q$,
so that 
\be\label{aksjhkj12h3123}
\{\zeta_m\}_{m=1}^{\frac{N}{2}-S^z}= \big\{-\re^{-2\alpha_m}\big\}_{m=1}^{J_\alpha}\,{\mathlarger{\mathlarger{ \cup}}}\,
\big\{-q\,\re^{-2\mu_m}\big\}_{m=1}^{J_\mu}\,{\mathlarger{\mathlarger{ \cup}}}\,
\big\{-q^{-1}\,\re^{-2\nu_m}\big\}_{m=1}^{J_\nu}\,{\mathlarger{\mathlarger{ \cup}}}\,
\big\{\re^{-\frac{3\pi\ri}{5}}\,q\,\re^{-2\xi_m}\big\}_{m=1}^{J_\xi} 
\ee
with
\be
J_\alpha+J_\mu+J_\nu+J_\xi=\frac{N}{2}-S^z\ .
\ee
This possibility was inspired by the study of the first hundred excited states of the spin chain with twenty lattice sites.
As before, a systematic construction of such  solutions  is based on the analysis
 of the limit when the anisotropy parameter approaches
the boundary of the domain $(\frac{\pi}{5},\frac{2\pi}{5})$. 
For $\gamma\to \frac{\pi}{5}$, we assume
 that $\mu_m$, $\nu_m$ and $\xi_m$, specifying the positions of the anomalous roots, tend to zero.
Then the limiting values of the normal roots,
\be
\{\alpha_m^{(0)}\}_{m=1}^{J_\alpha}\, \ : \qquad
\alpha_m^{(0)}=\lim_{\gamma\to\frac{\pi}{5}}\alpha_m\,,
\ee
satisfy the system
\bea\label{kasjdkhk1j23}
&&
\frac{J_\mu}{2\pi\ri}\,
\log\Bigg(\frac{\sinh\big(\frac{\pi\ri}{10}-\alpha_m^{(0)}\big)}{\sinh\big(\frac{3\pi\ri}{10}+\alpha_m^{(0)}\big)}\Bigg)
+
\frac{J_\nu}{2\pi\ri}\,
\log\Bigg(\frac{\sinh\big(\frac{3\pi\ri}{10}-\alpha_m^{(0)}\big)}{\sinh\big(\frac{\pi\ri}{10}+\alpha_m^{(0)}\big)}\Bigg)
+
\frac{J_\xi}{2\pi\ri}\,
\log\Bigg(\frac{\sinh\big(\frac{\pi\ri}{10}+\alpha_m^{(0)}\big)}{\sinh\big(\frac{\pi\ri}{2}-\alpha_m^{(0)}\big)}\Bigg)
\nonumber \\[0.3cm]
&&+
\frac{1}{2\pi\ri}\,\sum_{j=1}^{J_\alpha}\log\Bigg(\frac{\sinh\big(\frac{\pi\ri}{5}-\alpha_m^{(0)}+\alpha_j^{(0)}\big)}{%
\sinh\big(\frac{\pi\ri}{5}+\alpha_m^{(0)}-\alpha_j^{(0)}\big)}\Bigg)=
I_m-{\tt k}\qquad\qquad (m=1,2,\ldots,J_\alpha)\,.
\eea
Here $I_m$ are half-integers if $J+J_\xi+S^z$ is even and integers otherwise.
The specialization of the Bethe numbers
 requires a precise choice of the branch of the logarithms
which can be done along the previously discussed  line.
\medskip

To describe the  behaviour of the anomalous roots as $\gamma\to\frac{\pi}{5}$, we look for expansions of the form
\bea\label{askdhjh1h2g3jhg12}\arraycolsep=0.5cm
\begin{array}{ll}
\mu_m=\mu_m^{(\kappa_1)}\,\big(\gamma-\tfrac{\pi}{5}\big)^{\kappa_1} +o\big((\gamma-\tfrac{\pi}{5})^{\kappa_1}\big)
\,, & 
\nu_m=  \nu_m^{(\kappa_2)}\,\big(\gamma-\tfrac{\pi}{5}\big)^{\kappa_2} +
o\big((\gamma-\tfrac{\pi}{5})^{\kappa_2}\big)\\[0.2cm]
\xi_m=\xi_m^{(\kappa_3)}\,\big(\gamma-\tfrac{\pi}{5}\big)^{\kappa_3}+o\big((\gamma-\tfrac{\pi}{5})^{\kappa_3}\big)
&
\end{array}\,.
\eea
Assuming the exponents obey the inequalities $1<\kappa_1<\kappa_2<2$ and $1<\kappa_3<2$, they 
are fixed via the Bethe Ansatz equations to be
\be
\kappa_1=\frac{2J-J_\xi}{2J-J_\nu} \,,\qquad \kappa_2=1+\frac{J_\mu}{2J}\,\frac{2J-J_\xi}{2J-J_\nu}\,,\qquad
 \kappa_3=1+\frac{J_\mu}{2J} \,,
\ee
where, as usual, we use the notation $J= \frac{N}{10}$.
Given a solution of  \eqref{kasjdkhk1j23}, the expansion coefficients
 $\mu_m^{(\kappa_1)}$,  $\nu_m^{(\kappa_2)}$ and $\xi_m^{(\kappa_3)}$  
are obtained as follows.
\medskip

 First, we 
 rescale  $\mu_m^{(\kappa_1)}$ as
\be\label{asmnb32nb1v23A}
\mu_m^{(\kappa_1)}=\ri A_J\,U_m
\ee
with the factor $A_J$  depending on the position of the normal roots:
\be
A_J=\big(\sin(\tfrac{2\pi}{5})\big)^{\frac{J_\xi-J_\nu}{2J-J_\nu}}\,
\Bigg(\prod_{j=1}^{J_\alpha}\frac{\cosh\big(\frac{2\pi\ri}{5}+\alpha_j^{(0)}\big)}{%
\cosh\big(\frac{\pi\ri}{5}-\alpha_j^{(0)}\big)}\Bigg)^{\frac{1}{2J-J_\nu}} \, .
\ee
A  computation shows that the rescaled variables obey
\be\label{asmnb32nb1v23B}
(U_m)^{2J-J_\nu} =(-1)^{J+S^z-1}\,\re^{-2\pi\ri {\tt k}}\qquad\qquad (m=1,2,\ldots,J_\mu)\, .
\ee
Similarly, we swap the set 
$\{\nu_m^{(\kappa_2)}\}$ in favour of $\{V_m\}$, defined by means of the relation
\be\label{asmnb32nb1v23C}
\nu_m^{(\kappa_2)}=\ri  B_J\,V_m\, .
\ee
It is convenient to take the proportionality coefficient $B_J$ to be
\bea\label{asmnb32nb1v23D}
B_J=\big(2\cos(\tfrac{2\pi}{5})\big)^{\frac{J_\xi}{2J}}\,
\big(\sin(\tfrac{2\pi}{5})\big)^{-\frac{J_\mu}{2J}}\ 
\bigg(\prod_{j=1}^{J_\mu}\big(-\ri\mu_j^{(\kappa_1)}\big)\bigg)^{\frac{1}{2J}}
\Bigg(\prod_{j=1}^{J_\alpha}\frac{\cosh\big(\frac{2\pi\ri}{5}-\alpha_j^{(0)}\big)}{%
\cosh\big(\frac{\pi\ri}{5}+\alpha_j^{(0)}\big)}\Bigg)^{\frac{1}{2J}}\ ,
\eea
so that it depends  on  $\{\alpha_m^{(0)}\}$ and,
in contrast to $A_J$,  also on $\{\mu_m^{(\kappa_1)}\}$. With such a choice, 
 $V_m$ satisfy 
\be\label{askjj12h3kj123}
(V_m)^{2J}= (-1)^{J+J_\xi+S^z-1}\,\re^{2\pi\ri{\tt k}}\qquad\qquad (m=1,2,\ldots,J_\nu) \,.
\ee
Finally, we introduce $W_m$ as
\be\label{asmnb32nb1v23E}
\xi_m^{(\kappa_3)}=\ri C_J\,W_m
\ee
with 
\be\label{asmnb32nb1v23F}
C_J=\big(2\cos(\tfrac{2\pi}{5})\big)^{\frac{J_\nu}{2J}}\,
\big(\sin(\tfrac{2\pi}{5})\big)^{-\frac{J_\mu}{2J}}\ 
\Bigg(\prod_{j=1}^{J_\alpha}\frac{\sinh\big(\frac{\pi\ri}{10}+\alpha_j^{(0)}\big)}{%
\sinh\big(\frac{\pi\ri}{2}-\alpha_j^{(0)}\big)}\Bigg)^{\frac{1}{2J}}\,.
\ee
The Bethe Ansatz equations imply
\be\label{as234o123}
(W_m)^{2J}=(-1)^{J_\alpha+J_\nu+J+S^z-1}\,\re^{-2\pi\ri {\tt k}}\qquad\qquad (m=1,2,\ldots,J_\xi)\, .
\ee

\medskip

\begin{figure}
\begin{tikzpicture}
\node at (0,3) {$N=20$};
\node at (9,3) {$N=200$};
\node at (0,0) {\includegraphics[width=7.5cm]{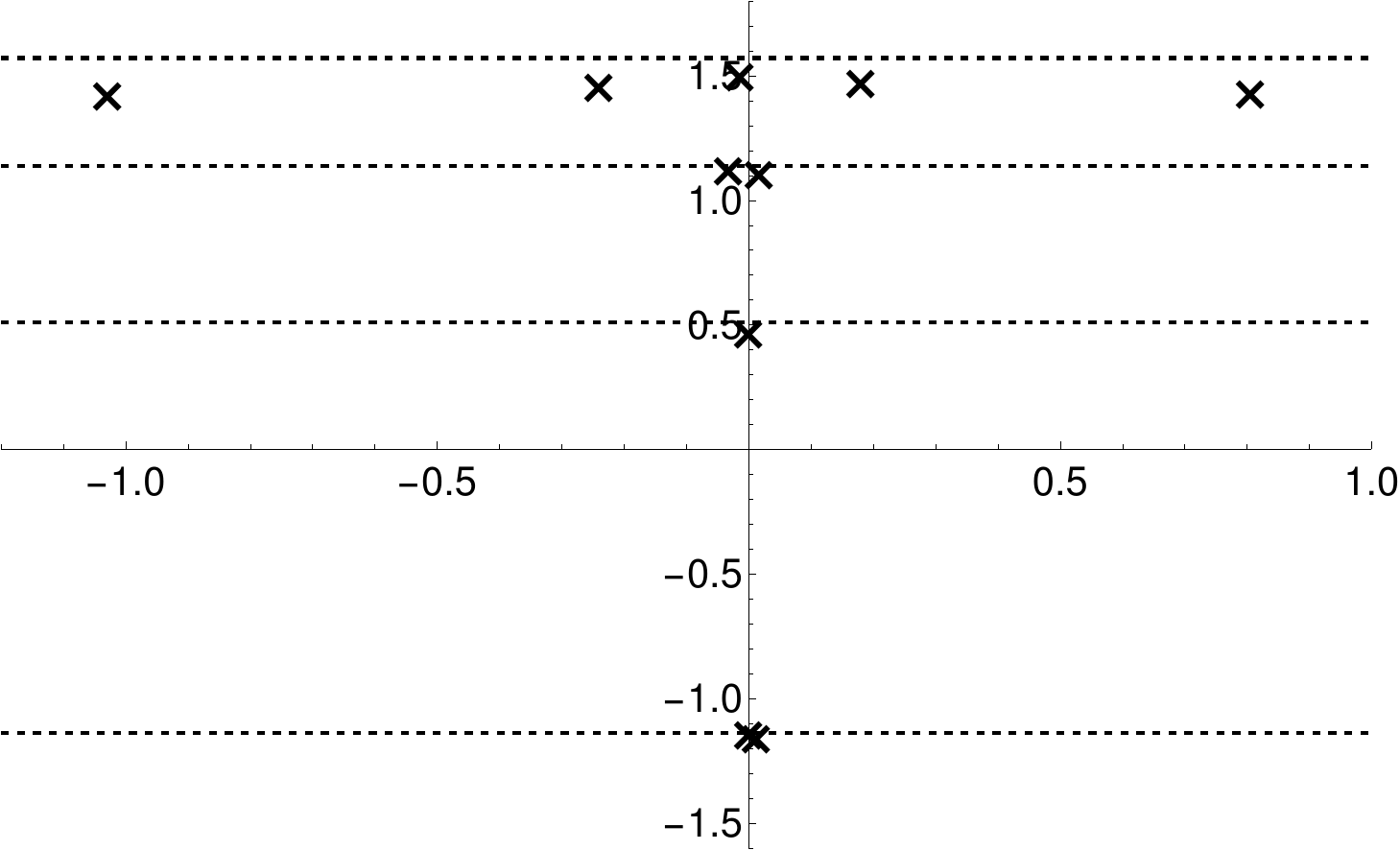}};
\node at (-3.3,0.9) {\small $\theta$};
\draw  (-3.3,0.9) circle (0.25cm);
\node at (9,0) {\includegraphics[width=7.5cm]{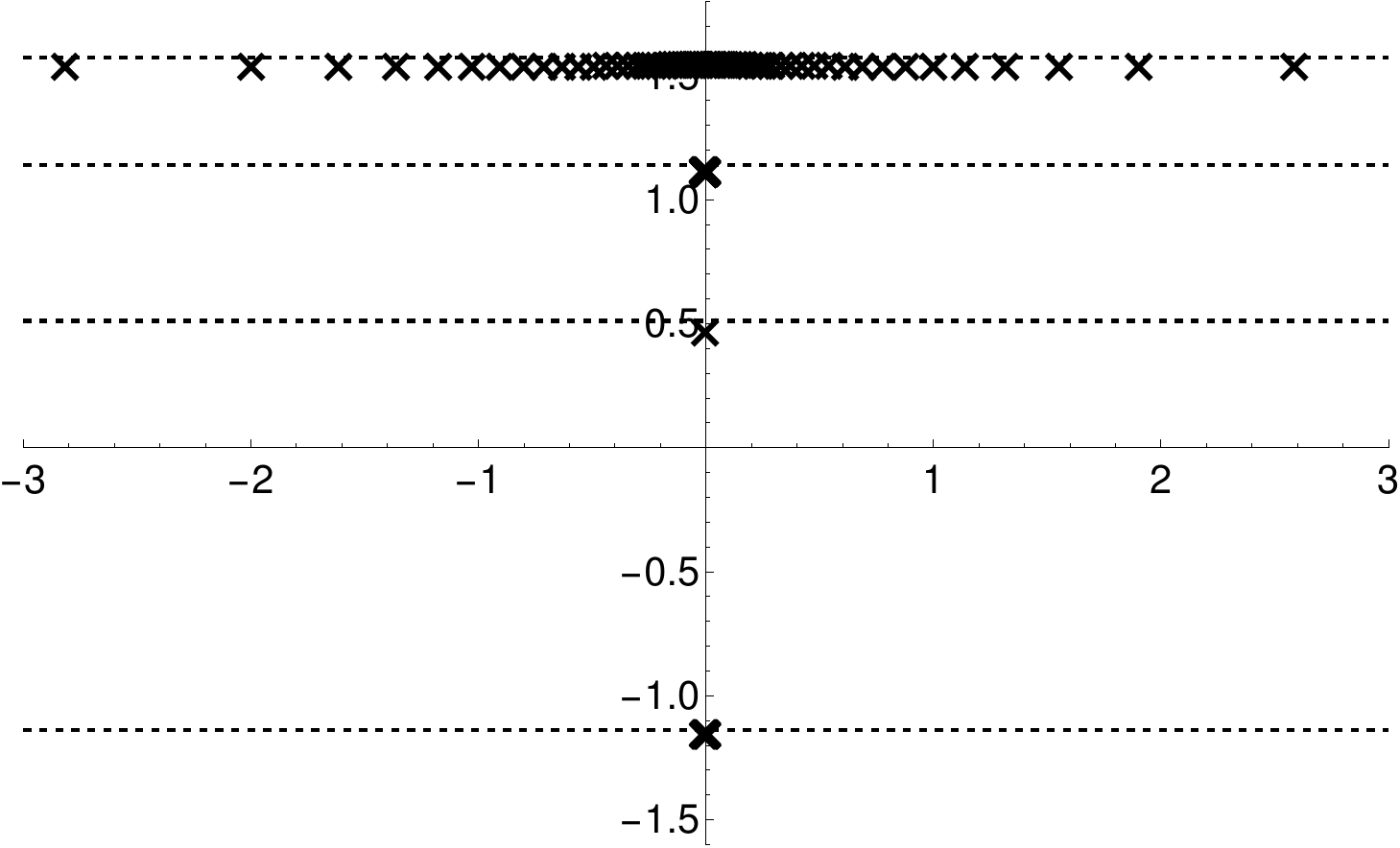}};
\node at (5.7,0.9) {\small $\theta$};
\draw  (5.7,0.9) circle (0.25cm);
\end{tikzpicture}
\caption{\small%
Depicted in the complex $\theta$-plane, where $\theta=-\frac{1}{2}\log(\zeta)$, is the pattern of Bethe roots for the RG trajectory $\bm{\Psi}_N^{({\rm g})}$ with $N=20$ and $N=200$. 
The anisotropy parameter was taken to be $\gamma=\frac{\pi}{5}+\frac{10\pi}{133}$, while the twist parameter, controlling the boundary conditions, was set to ${\tt k}=\frac{1}{20}$.
The dashed lines correspond to
$\Im m(\theta)=\frac{\pi}{2},\pm\frac{1}{2}(\pi-\gamma),\frac{3\pi}{10}-\frac{\gamma}{2}$.
\label{figS4}}
\end{figure}
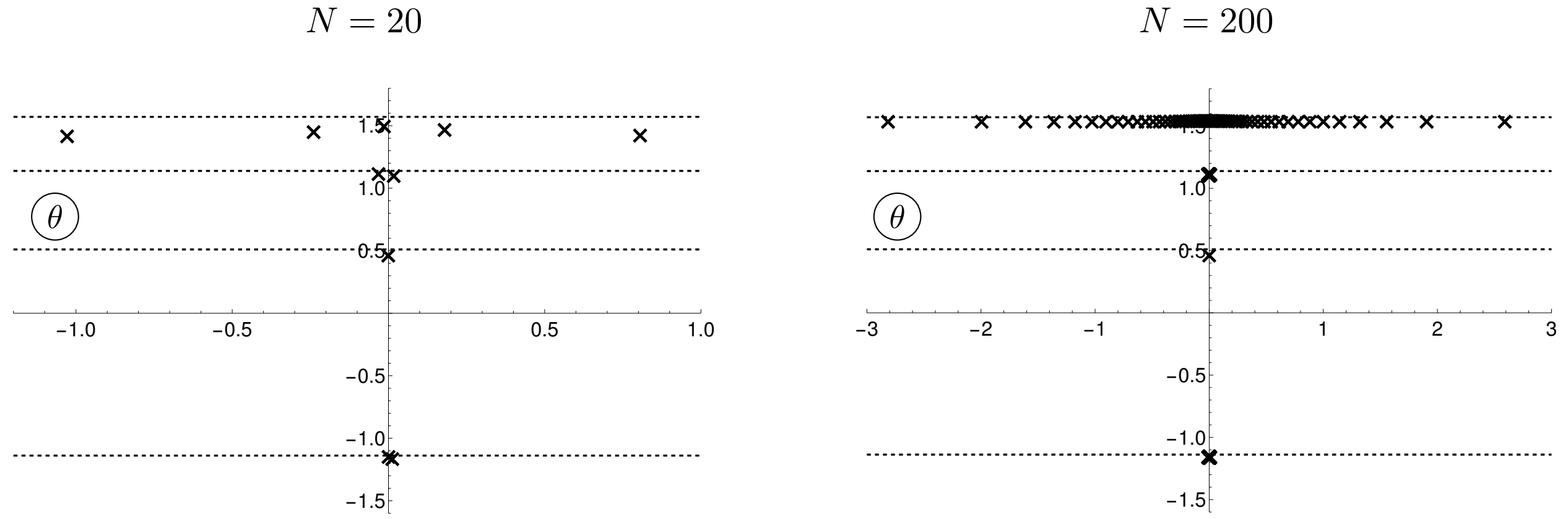

For different choices of the positive integers 
$J_\alpha,J_\mu,J_\nu, J_\xi$,   equations \eqref{kasjdkhk1j23},\eqref{asmnb32nb1v23B},\eqref{askjj12h3kj123},\eqref{as234o123}  possess a large class of
 solutions. These, in turn, give rise to  solutions of the 
Bethe Ansatz equations in the whole interval
of the anisotropy parameter $\gamma\in(\frac{\pi}{5},\frac{2\pi}{5})$ via a deformation starting from the vicinity of  $\gamma=\frac{\pi}{5}$.
As an example,   in Fig.\,\ref{figS4}  the pattern of Bethe roots is shown  for 
a certain RG trajectory, which will be referred to as $\bm{\Psi}_N^{({\rm g})}$.
Such a state is an eigenstate of the   ${\cal Z}_5$-invariant inhomogeneous XXZ spin-$\frac{1}{2}$ chain Hamiltonian in the sector $S^z=0$ when $J$ is even.
It was spotted
 among the first 105 lowest energy states of the model with $N=20$ lattice sites (see Sec.\,\ref{sec71}, below).
\medskip

For the state $\bm{\Psi}_N^{({\rm g})}$, the number of roots belonging to each of the groups in eq.\,\eqref{aksjhkj12h3123} is given by
\be\label{asldho12h3k1j23h}
\bm{\Psi}_N^{({\rm g})}\, : \ \ \ \ J_\alpha=3J-1\,,\qquad\qquad J_\mu=J_\nu=J\,,\qquad\qquad J_\xi=1\, .
\ee
The limiting values of the normal roots are fixed through eq.\,\eqref{kasjdkhk1j23}
upon the following specification of the Bethe numbers occurring therein,
\be\label{akjshjbnmdsf}
\bm{\Psi}_N^{({\rm g})}\, : \ \ \ \ I_m= -\frac{3J}{2} + m\,,\qquad\qquad m=1,2,\ldots, 3J-1\, .
\ee
The set  $\{\mu_m^{(\kappa_1)}\}$   is defined uniquely by 
eqs.\eqref{asmnb32nb1v23A}-\eqref{asmnb32nb1v23B}   provided all
$\mu_m^{(\kappa_1)}$ are assumed to be different,
\be\label{2131y28yuygad}
\bm{\Psi}_N^{({\rm g})}\, : \ \ \ \ \mu_m^{(\kappa_1)}=\ri A_J\,\re^{\frac{2\pi\ri}{J}(-\frac{J+1}{2}+m-{\tt k})}\,,\qquad\qquad m=1,2,\ldots,J\, .
\ee
If we also require  all $\nu_m^{(\kappa_2)}$ to be distinct, 
a brief inspection of eqs.\,\eqref{asmnb32nb1v23C}-\eqref{askjj12h3kj123}
shows that there are
 $(2J)!/(J!)^2$ possible solutions sets $\{\nu_m^{(\kappa_2)}\}_{m=1}^J$. The RG trajectory 
$\bm{\Psi}_N^{({\rm g})}$ corresponds to the particular one,
\be\label{skjadhkj1h2k3123}
\bm{\Psi}_N^{({\rm g})}\, : \ \ \ \ \nu_m^{(\kappa_2)}=\ri B_J\,
\re^{\frac{\ri\pi}{J}(-\frac{J}{2}-1+m+{\tt k})} \,,\qquad\qquad
m=1,2,\ldots,J\, .
\ee
The definition of the proportionality coefficient $B_J$
\eqref{asmnb32nb1v23D} involves the $\frac{1}{2J}$\,-\,th power of  products over $\mu_m^{(\kappa_1)}$ and $\alpha_m^{(0)}$.
In the case of periodic boundary conditions (${\tt k}=0$)  these products are positive and we can also take $B_J$ to be positive. For
${\tt k}\ne0$, while $B_J$ is complex, we observed  that the combination $B_J\,\re^{\frac{\ri\pi}{J}{\tt k}}$,
which appears in \eqref{skjadhkj1h2k3123}, is real and positive.
 The condition $J_\xi=1$ means  there is only one  root 
in the vicinity of the point $\zeta=\re^{-\frac{3\pi\ri}{5}}\,q$. 
Its behaviour as $\gamma\to\frac{\pi}{5}$ is determined through the coefficient
$\xi_1^{(\kappa_3)}$ in \eqref{askdhjh1h2g3jhg12}, which is one of the $2J$ solutions 
to eqs.\,\eqref{asmnb32nb1v23E}-\eqref{as234o123}.
We set
\be\label{skjadhkj1h2k3123A}
\bm{\Psi}_N^{({\rm g})}\, : \ \ \ \ \xi_1^{(\kappa_3)}=-\ri C_J\,\re^{-\frac{\ri\pi}{J}{\tt k}}\qquad\qquad (J-{\rm even})
\ee
with $C_J\,\re^{-\frac{\ri\pi}{J}{\tt k}}>0$ similar  to $B_J\,\re^{\frac{\ri\pi}{J}{\tt k}}>0$.

\medskip

Having at hand the leading coefficients 
controlling the $\gamma\to\frac{\pi}{5}$ behaviour
of the anomalous roots, together with the limiting values of the normal roots,
one can construct an approximate solution of the Bethe Ansatz equations
when the anisotropy parameter is in the neighbourhood of 
$\frac{\pi}{5}$. 
The convergence of an iterative solution of these equations, initialized using such an approximation, depends crucially on how well the approximation describes the roots. 
This, in turn, is controlled by the subleading corrections in \eqref{askdhjh1h2g3jhg12}.
As follows from the Bethe Ansatz equations and the values of the exponents
\be
\kappa_1=2-\frac{1}{J}\,,\qquad \kappa_2=2-\frac{1}{2J}\,,\qquad \kappa_3=\frac{3}{2}\,,
\ee
 the corrections are of the order of $ (\gamma-\frac{\pi}{5})^{\kappa_1+\frac{1}{2J}}$, 
$ (\gamma-\frac{\pi}{5})^{\kappa_2+\frac{1}{2}}$ and 
$ (\gamma-\frac{\pi}{5})^{\kappa_3+\frac{1}{2}}$ for $\mu_m$, $\nu_m$
and $\xi_m$, respectively. Notice that the leading and subleading terms in the expansion
of $\mu_m$ become comparable as $J\gg1$. In general,
the expansion of $\mu_m$ near $\gamma=\frac{\pi}{5}$ has the form
\be\label{askdkj1h2k3jh12}
\mu_m=  \mu_m^{(\kappa_1)}\,\big(\gamma-\tfrac{\pi}{5}\big)^{2-\scriptstyle{\frac{1}{J}}} 
\Bigg(1+\sum_{n=1}^{\infty} b_{m}^{(n)}\,(\gamma-\tfrac{\pi}{5})^{\frac{n}{2J}}
\Bigg)\,.
\ee
The first   $J-1$ coefficients $b_m^{(n)}$ are determined through a system of equations involving
$\mu_m^{(\kappa_1)}$  and $\nu_m^{(\kappa_2)}$ only. 
It  can be written in a way similar to  eqs.\,\eqref{sak981u23gjhashd} and \eqref{sak981u23gjhashdA}:
\bea
&& 2J
\log\big(1+b_m(z)\big)-
\sum_{j=1}^{J}\log\Big(1+b_m(z)-\nu_j^{(\kappa_2)}/\mu_m^{(\kappa_1)}\,z
\Big)=O\big(z^{J}\big)\,,
\eea
where $b_m(z)$ stands for the generating function
\be
b_m(z)=\sum_{n=1}^{J-1} b_m^{(n)}\,z^n\ .
\ee

\medskip

We found that the 
approximation of $\mu_m$, given by  \eqref{askdkj1h2k3jh12} with the  sum  truncated at
 $n=J-1$, together with formula \eqref{askdhjh1h2g3jhg12} for $\nu_m$ and $\xi_m$,
with the correction terms ignored, is sufficient for the construction of 
 $\bm{\Psi}_N^{({\rm g})}$. This was  how the Bethe roots for the RG trajectory with $N=200$, 
presented in the right panel of Fig.\,\ref{figS4}, were obtained. 
The resulting state is neither ${\cal C}{\cal P}$- nor ${\cal T}$-invariant. Its energy is
ten-fold degenerate and has a non-vanishing imaginary part. 
The state $\hat{\cal C}\hat{\cal P}\bm{\Psi}_N^{({\rm g})}$ lies outside the class of 
states, whose Bethe roots are of the form \eqref{aksjhkj12h3123}.
At the same time, $\hat{\cal T}\bm{\Psi}_N^{({\rm g})}$,
with the complex conjugated energy,  belongs to this class and can be constructed in a similar way to  $\bm{\Psi}_N^{({\rm g})}$.
In particular, 
 formulae \eqref{asldho12h3k1j23h}\,-\,\eqref{2131y28yuygad} and \eqref{skjadhkj1h2k3123A} are applicable for
the RG trajectory  $\hat{\cal T}\bm{\Psi}_N^{({\rm g})}$,
whereas \eqref{skjadhkj1h2k3123}  should be modified by swapping 
the combination $\big(-\frac{J}{2}-1+m+{\tt k}\big)$, occurring in the right-hand side in the exponent, for  $\big(\!-\frac{J}{2}+m+{\tt k}\big)$.

\begin{figure}
\begin{center}
\scalebox{0.9}{
\begin{tikzpicture}
\node at (0,0) {\includegraphics[width=7.5cm]{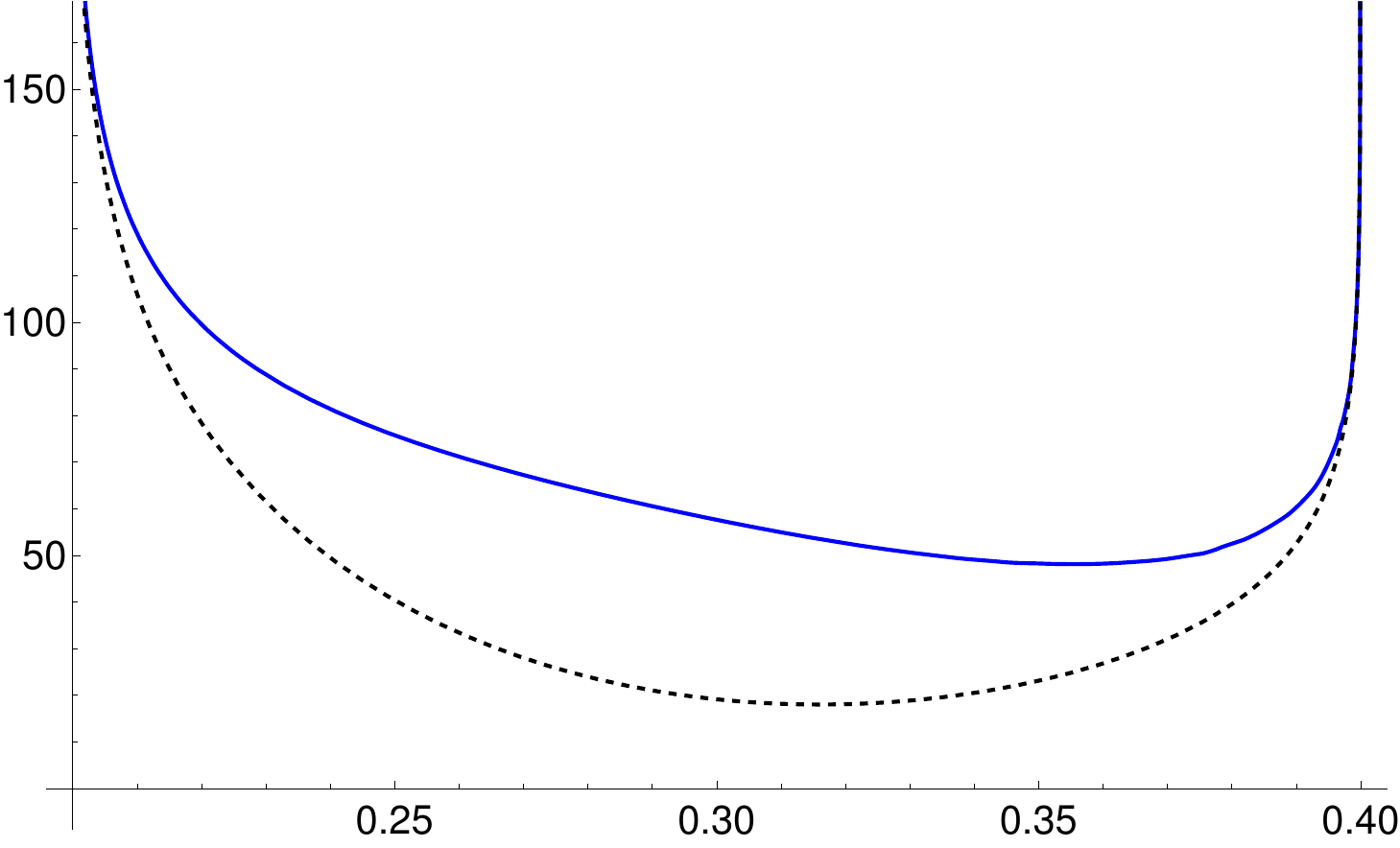}};
\node at (9.5,0) {\includegraphics[width=7.5cm]{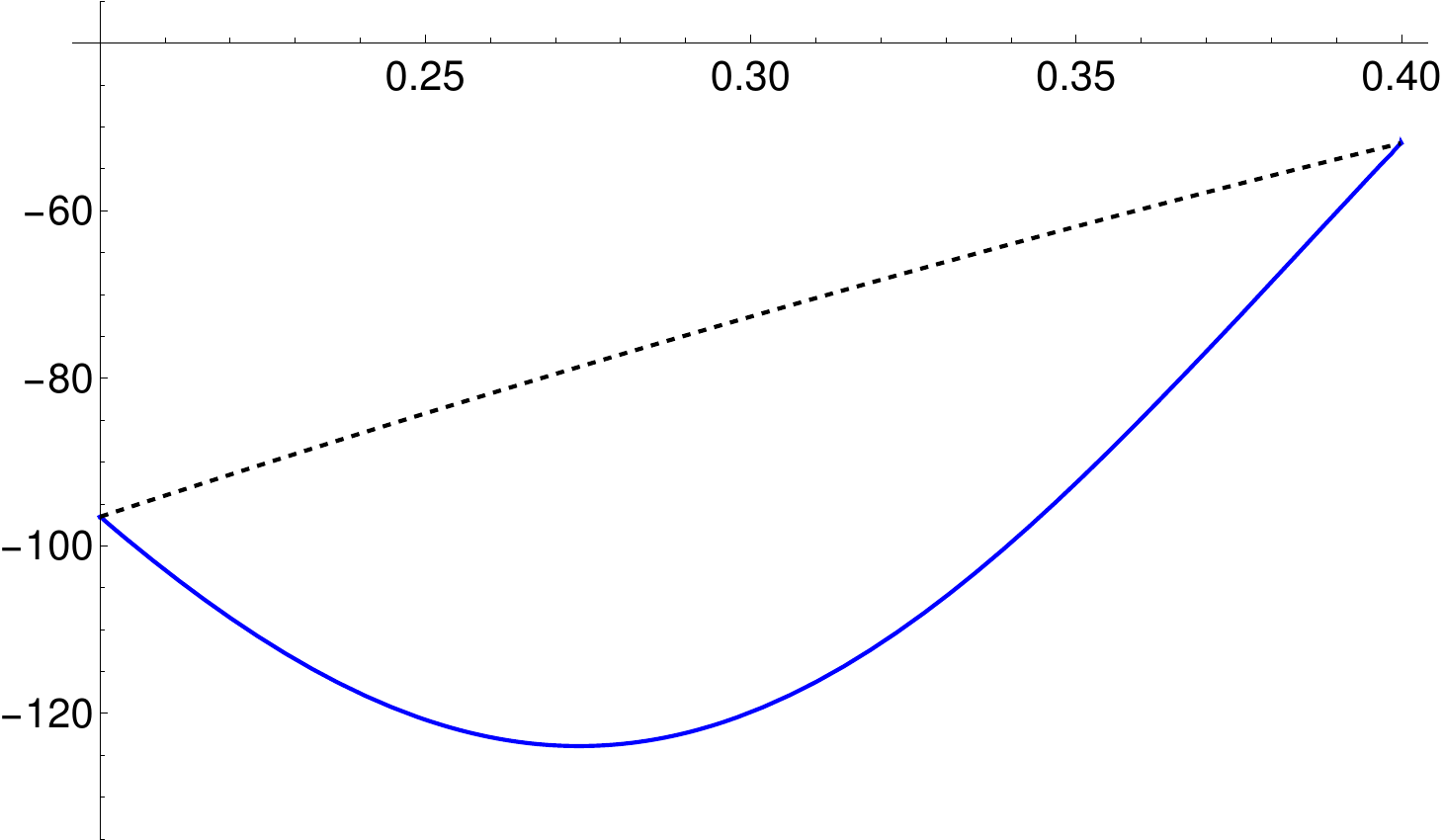}};
\node at (13.7,2.0) {\small $\gamma/\pi$};
\node at (4.3,-2) {\small $\gamma/\pi$};
\node at (-3.5,2.7) {\small $\sin^2(5\gamma)\,\Re e\big(\Delta\big)$};
\node at (6,2.7) {\small $\sin^2(5\gamma)\,\Im m\big(\Delta\big)$};
\end{tikzpicture}
}
\caption{%
\small%
The solid blue line depicts  the real and imaginary parts of $\sin^2(5\gamma)\,\Delta$
as a function of $\frac{\gamma}{\pi}\in\big(\frac{1}{5},\frac{2}{5}\big)$.
Here $\Delta$ is the gap in the excitation energy of the state $\bm{\Psi}_N^{({\rm g})}$
above the ground state, see eq.\,\eqref{askkj1h2k3jhk23h4}.
The dashed lines represent the right-hand side of eq.\,\eqref{asm12j3hvvasd} 
with $p=\frac{\pi}{2}$ and the correction
terms ignored.
\label{figgap}}
\end{center}
\end{figure}
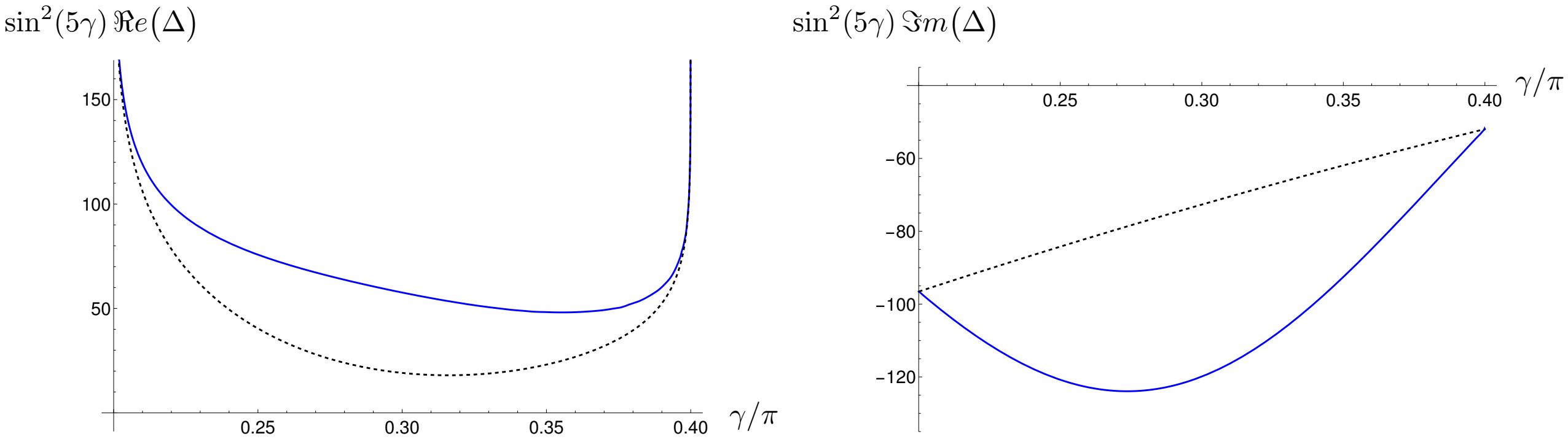

\medskip
The state  $\bm{\Psi}_N^{({\rm g})}$  turns out to have
 the same specific bulk energy as the ground state in the $N\to\infty$ limit.
However, it is not a low-energy state as it was  defined in eq.\,\eqref{mn32821sadv}.
Instead, we found that
\be\label{askkj1h2k3jhk23h4}
\lim_{N\to\infty}\big({\cal E}_N^{({\rm g})}-{\cal E}_{\bm{\psi}_0}\big)=\Delta
\ee
with non-vanishing complex $\Delta=\Delta(\gamma)$,
 independent of the twist
parameter ${\tt k}$. 
The real and imaginary parts of 
$\sin^2(5\gamma)\Delta(\gamma)$ are plotted as  functions of the anisotropy parameter in Fig.\,\ref{figgap}.
\medskip

Apart from $\bm{\Psi}_N^{({\rm g})}$, we have studied a class of  
states $\bm{\Psi}_N^{({\rm g},j)}$, which are a  generalization of that
 RG trajectory   with $\bm{\Psi}_N^{({\rm g})}\equiv \bm{\Psi}_N^{({\rm g},0)}$.
For them, the formulae \eqref{asldho12h3k1j23h}-\eqref{skjadhkj1h2k3123} remain the same, while
\eqref{skjadhkj1h2k3123A} is replaced by 
\be
\bm{\Psi}_N^{({\rm g},j)}\, : \  \ \xi_1^{(\kappa_3)}=-\ri C_J\,\re^{\frac{\ri\pi}{J}(j-{\tt k})}\,,\qquad
{\rm where}\ \ \ \  j=\begin{cases}
-J,-J+1,\ldots,J-1 & {\rm for}\ J-{\rm even}\\[0.2cm]
-J+\frac{1}{2},-J+\frac{3}{2},\ldots,J-\frac{1}{2}& {\rm for}\ J-{\rm odd}
\end{cases},
\ee
so that the index $j$ takes integer values for $J$ even and half-integer values otherwise.
Keeping $j$ fixed as $N\to\infty$, the energy of  $\bm{\Psi}_N^{({\rm g},j)}$  will still obey
\eqref{askkj1h2k3jhk23h4} with the same 
limiting value $\Delta$. The states can be distinguished by their
 eigenvalue of the $r$-site translation
operator, 
\be\label{jau8uijbndfjki}
\bm{\Psi}_N^{({\rm g},j)}\,:\ \ \ {\cal K}^r_N=\ri\,\re^{\frac{10\pi\ri }{N}\,j}\ .
\ee

\begin{figure}
\begin{center}
\scalebox{0.9}{
\begin{tikzpicture}
\node at (0,0) {\includegraphics[width=7.5cm]{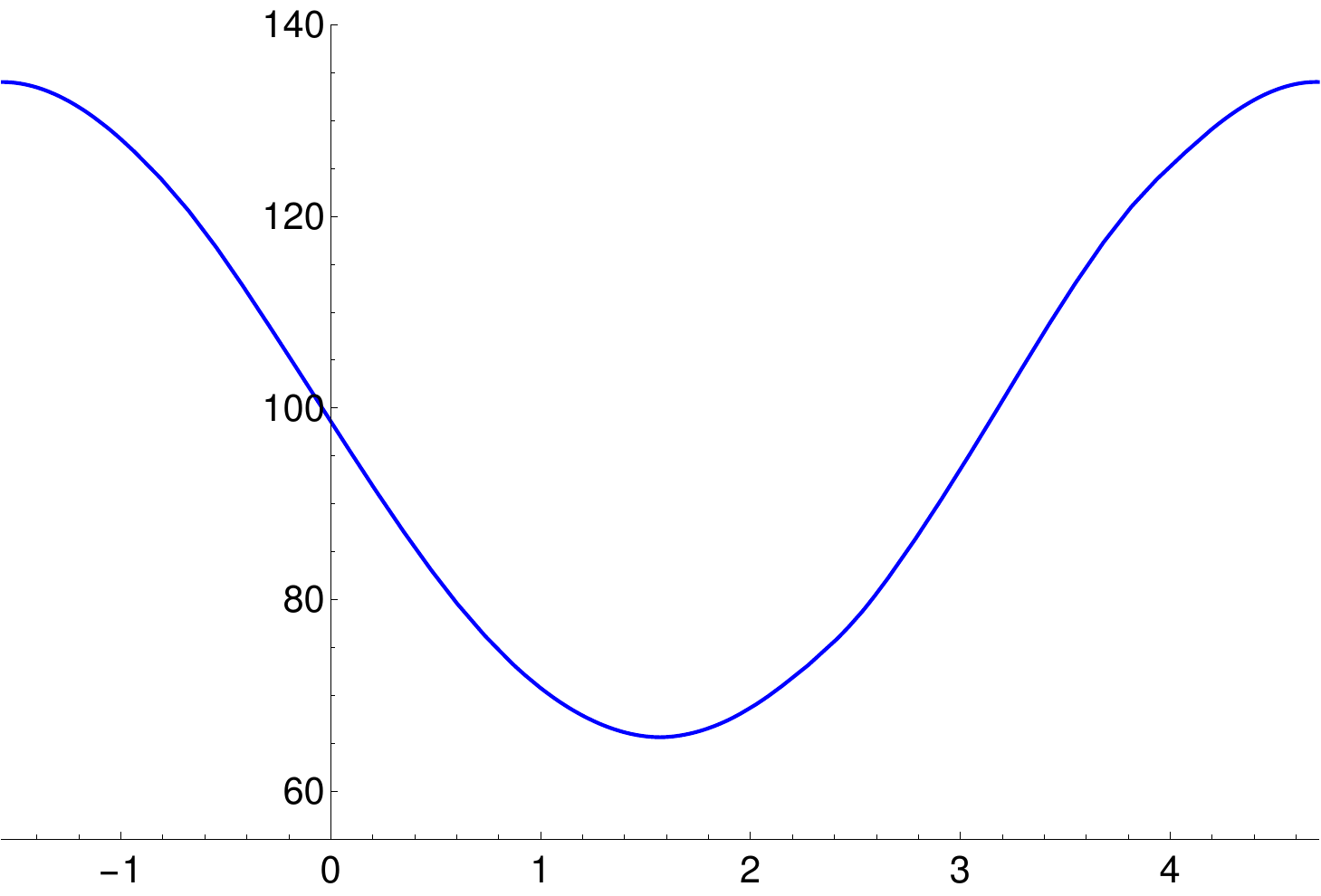}};
\node at (9.5,0) {\includegraphics[width=7.5cm]{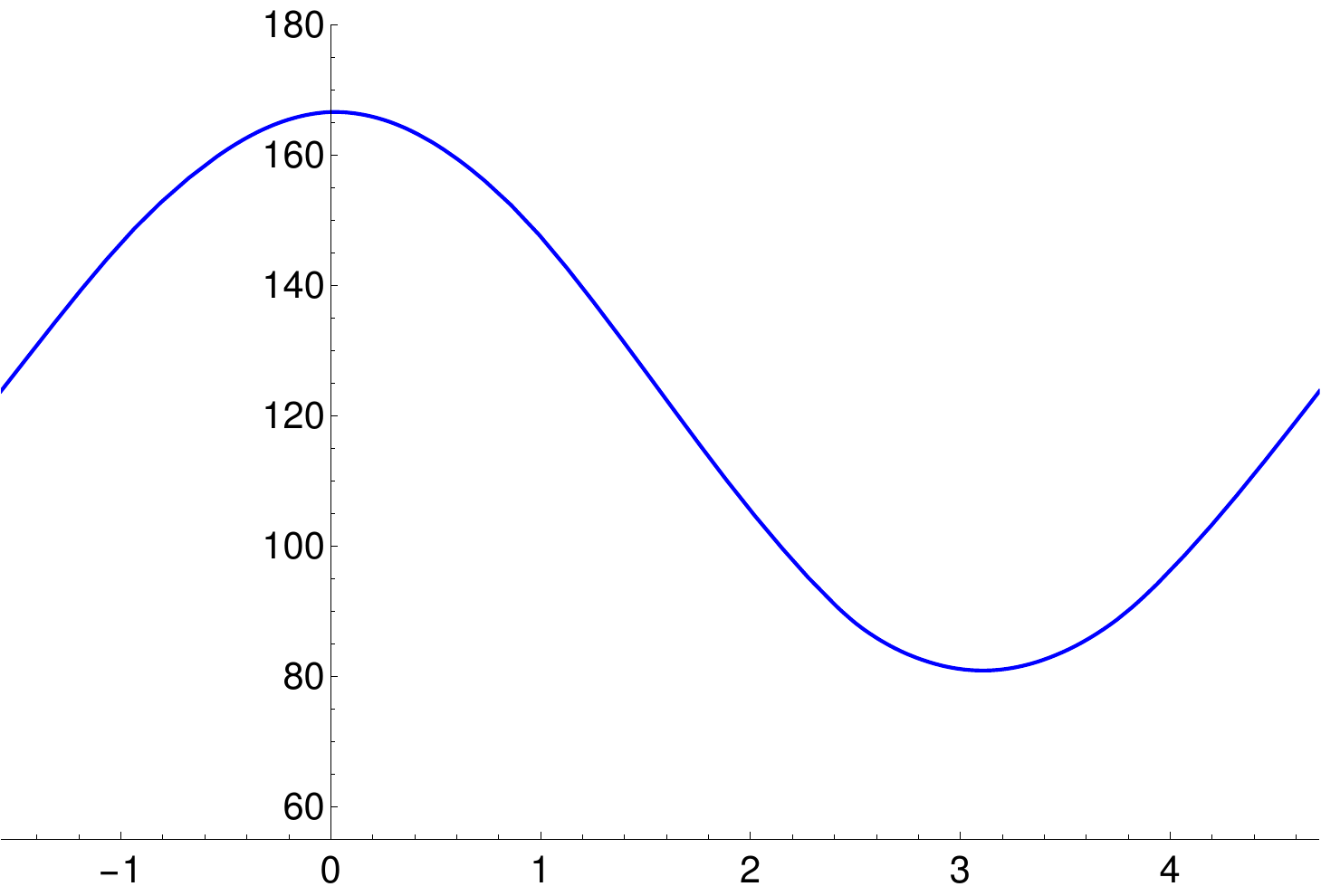}};
\node at (13.5,-2.25) {\small $p$};
\node at (4.05,-2.25) {\small $p$};
\node at (-2,2.85) {\small $\sin^2(5\gamma)\,\Re e\big(\varepsilon_p^{({\rm g},+)}\big)$};
\node at (7.5,2.85) {\small $\sin^2(5\gamma)\,\Im m(\varepsilon_p^{({\rm g},+)}\big)$};
\end{tikzpicture}
}
\caption{%
\small%
Depicted are the real and imaginary parts of $\sin^2(5\gamma)\,\varepsilon_p^{({\rm g},+)}$
 \eqref{hj87yghwe09ew},\,\eqref{hj87yghwe09ewAAA}
as a function of the quasi-momentum $p\in\big[-\frac{\pi}{2},\frac{3\pi}{2}\big)$ for $\gamma=\frac{\pi}{5}+\frac{10\pi}{133}$.\label{disp}}
\end{center}
\end{figure}
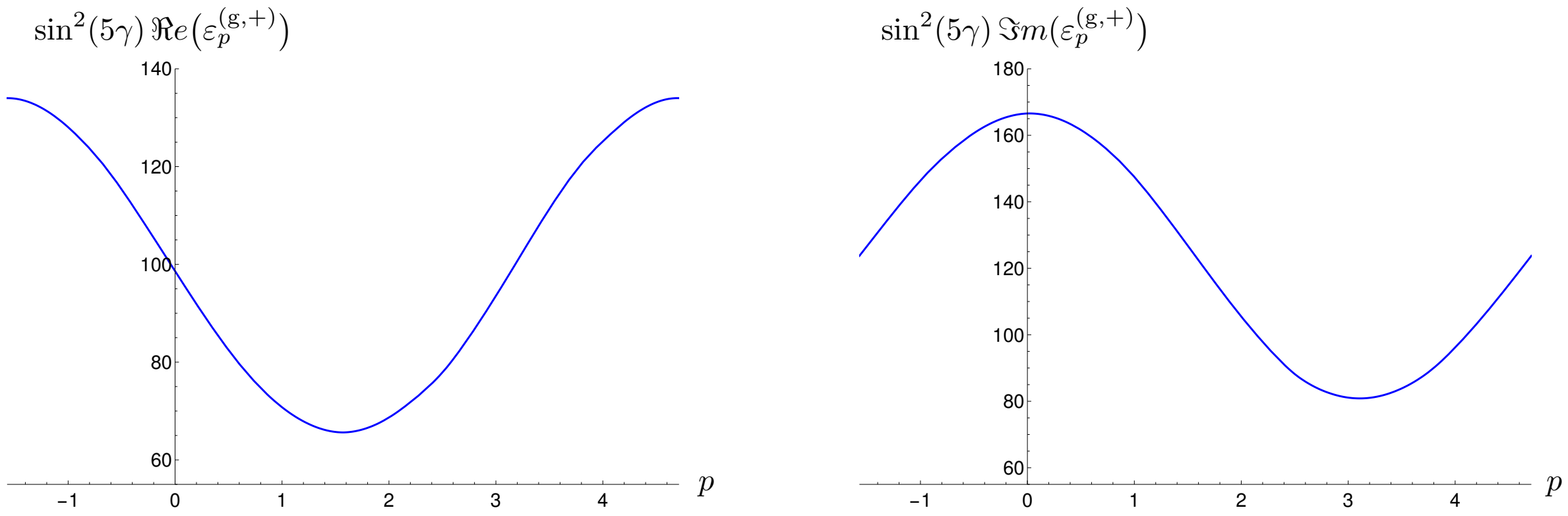

\medskip

When taking the $N\to\infty$ limit of $\bm{\Psi}_N^{({\rm g},j)}$, one may simultaneously increase  the (half-)integer $j$ with $N$, keeping the quasimomentum,
\be
p=\frac{\pi}{2}+\frac{10\pi}{N}\,j\qquad\qquad p\in\Big[\,-\frac{\pi}{2}\,,\,\frac{3\pi}{2}\,\Big)\,,
\ee
fixed. In such an understood thermodynamic limit, 
the excitation energy above the ground state 
would be a function of $p$.
We expect the RG trajectories to correspond to  one-particle states with  dispersion relation
$\varepsilon=\varepsilon_p^{({\rm g},{\tt -})}$, where
\be\label{hj87yghwe09ew}
\varepsilon_p^{({\rm g},{\tt -})}=\lim_{N\to\infty\atop p-{\rm fixed}}
\big({\cal E}_N^{({\rm g},j)}-{\cal E}_{\bm{\psi}_0}\big)\, .
\ee 
Applying the ${\cal CPT}$ transformation to  $\bm{\Psi}_N^{({\rm g},j)}$  yields the 
one-particle  state with the complex conjugated excitation energy
\be\label{hj87yghwe09ewAAA}
\varepsilon_p^{({\rm g},{\tt +})}=\big(\varepsilon_p^{({\rm g},{\tt -})}\big)^*\, .
\ee
Numerical data for $\varepsilon^{({\rm g},+)}_p$ with $\gamma=\frac{\pi}{5}+\frac{10\pi}{133}$
is presented in  Fig.\,\ref{disp}. It shows that the minimum of the real part
of $\varepsilon^{({\rm g},\pm)}_p$  occurs at  $p=\frac{\pi}{2}$ and is a positive number. We have checked that this property
holds throughout the full domain
 $\big(\frac{\pi}{5},\frac{2\pi}{5}\big)$ of the anisotropy parameter. 
 Thus,
\be\label{mnb324nmb123m}
\inf_p\,\Big(\Re e\big(\varepsilon_p^{({\rm g},\pm)}\big)\Big)=\Delta(\gamma)> 0
\ee
and the RG trajectories   $\bm{\Psi}_N^{({\rm g},j)}$  and
$\hat{\cal C}\hat{\cal P}\hat{\cal T}\,\bm{\Psi}_N^{({\rm g},j)}$ correspond to the
gapped one-particle excitations for  $\gamma\in\big(\frac{\pi}{5},\frac{2\pi}{5}\big)$.
\medskip

An analytical study of 
the functions $\varepsilon_p^{({\rm g},\pm)}$ is possible 
for $\gamma$ 
near the boundary points $\frac{\pi}{5}$ and  $\frac{2\pi}{5}$.
Based on the perturbative expansions
\eqref{askdhjh1h2g3jhg12},\,\eqref{askdkj1h2k3jh12}, and the similar one for $\gamma\to\frac{2\pi}{5}$,
we found that
\bea\label{asm12j3hvvasd}
\sin^2(5\gamma)\,
\varepsilon^{({\rm g},\pm)}_p&=&\frac{50(\pi-\gamma)}{\pi^2}\,\cot\Big(\frac{\pi^2}{10(\pi-\gamma)}\Big)\,
\bigg(\!\log\bigg(\frac{8\sin^3(\frac{2\pi^2}{5(\pi-\gamma)})}{\big|\!\sin(5\gamma)\big|}\bigg)\pm\ri\pi\!\bigg)
-10\sqrt{2}\,\sin^{\frac{3}{2}}\Big(\frac{2\pi^2}{5(\pi-\gamma)}\Big)\nonumber\\[0.2cm]
&\times&
\bigg(
\bigg(1+2\cos\Big(\frac{\pi^2}{5(\pi-\gamma)}\Big)\bigg)\ 
\re^{\pm\ri (p-\frac{\pi}{2})}-\frac{2}{\pi}\,\cos^2\Big(\frac{\pi^2}{5(\pi-\gamma)}\Big)\bigg)\,\big|\!\sin(5\gamma)\big|^{\frac{1}{2}}
\nonumber\\[0.2cm]
&+&O\big(\sin(5\gamma)\,
\log\big|\!\sin(5\gamma)\big|\big)\, .
\eea
The formula shows that $\sin^2(5\gamma)\,\varepsilon^{({\rm g},\pm)}_p$  diverges at
$\gamma=\frac{\pi}{5},\frac{2\pi}{5}$, where the operator $\sin^2(5\gamma)\,\mathbb{H}$ 
is no longer diagonalizable. This is in contrast to the dispersion relations for the gapless modes, plotted in Figs.\,\ref{dispnom} and \ref{dispanom}.

\section{${\cal Z}_5$-invariant spin chain with $\gamma\in(\frac{\pi}{5},\frac{2\pi}{5})$ in scaling limit\label{sec7}}
\begin{table}
\begin{center}
\scalebox{0.9}{
\begin{tabular}{|c|l||c|l|}
\hline
 & & & \\[-0.4cm]
${\cal E}^{(1)}$ & $-218.338310$ & ${\cal E}^{(6)}$   & $-120.997652$\\[0.0cm]
\hline
 & & & \\[-0.4cm]
${\cal E}^{(2)}$ & $-157.488750$ & ${\cal E}^{(7,\pm)}$  & $-118.280721 \pm 117.640199\,\ri$ \\[0.0cm]
\hline
 & & & \\[-0.4cm]
${\cal E}^{(3)}$ & $-151.263860$ & ${\cal E}^{(8)}$  & $-116.518914$ \\[0.0cm]
\hline
 & & & \\[-0.4cm]
${\cal E}^{(4,\pm)}$ & $-126.405245 \pm 81.389668\,\ri$ &  ${\cal E}^{(9,\pm)}$  & $-111.224538 \pm 8.867113\,\ri$ \\[0.0cm]
\hline
 & & & \\[-0.4cm]
${\cal E}^{(5)}$ & $-121.397782$  &   ${\cal E}^{(10)}$& $-107.912281$ \\[0.0cm]
\hline
\end{tabular}
}
\caption{\small%
Listed are  the first 13 distinct eigenvalues, 
ordered according to their real part, of the Hamiltonian for the ${\cal Z}_5$-invariant inhomogeneous
XXZ spin-$\frac{1}{2}$ chain with $N=20$ in the sector $S^z=0$.
These energies correspond to 105 states.
The values of the parameters were taken to be
$\gamma=\frac{\pi}{5}+\frac{10\pi}{133}$ and ${\tt k}=\frac{1}{20}$.
\label{Etab}}
\end{center}
\end{table}
\subsection{Low-energy spectroscopy  for twenty sites\label{sec71}}
The initial seed for constructing an RG trajectory comes from the
 data obtained through the direct diagonalization of the Hamiltonian and $Q$-operators for 
the  model with a small number of lattice sites.
 In the case of the ${\cal Z}_5$-invariant  inhomogeneous XXZ spin-$\frac{1}{2}$ chain, if one focuses on the sector 
with $S^z=0$, the number of sites must be divisible by ten. 
The largest such value of $N$ for which the numerical diagonalization of the Hamiltonian can be 
straightforwardly achieved, without the use of extensive computing resources and specialized algorithms, is $N=30$.
In our work we restricted ourselves to considering  approximately the first 
hundred eigenstates of  the commuting family ordered according to the real part of their energy.
We focused on the sector $S^z=0$, while   the parameters were fixed to be $\gamma=\frac{\pi}{5}+\frac{10\pi}{133}$ and ${\tt k}=\frac{1}{20}$.
Below  the results of the low-energy spectroscopy  for twenty sites are discussed. A quick summary of
what was found for $N=30$  is presented at the end of the subsection. 
\medskip

When $N=20$ the first 105 states of the ${\cal Z}_5$-invariant inhomogeneous XXZ spin-$\frac{1}{2}$ chain
possess 13 distinct eigenvalues,
given in Tab.\,\ref{Etab}.
Most of them  have been identified with the  states described  in the previous two sections. 
In particular,   for 60 states,  one has
\bea\label{asdmnk21j3kjh123}
{\cal E}^{(1)}\,&:& \ \ \ \hat{\cal K}^m\bm{\Psi}{\Big[\,S^z=0 \,\Big|\,\begin{array}{ccc}  {\scriptstyle 0} & 
 {\scriptstyle  0} &  {\scriptstyle  0} \\[-0.1cm]
 {\scriptstyle 0} &    {\scriptstyle  0} &  {\scriptstyle  0}
\end{array}\Big]_{N=20}}\nonumber\\[0.2cm]
{\cal E}^{(2)}\,&:& \ \ \ \hat{{\cal K}}^m\bm{\Psi}{\Big[\,S^z=0 \,\Big|\,\begin{array}{ccc}  {\scriptstyle 0} & 
 {\scriptstyle  0} &  {\scriptstyle  0} \\[-0.1cm]
 {\scriptstyle \pm 1} &    {\scriptstyle  0} &  {\scriptstyle  0}
\end{array}\Big]_{N=20}}\nonumber\\[0.2cm]
{\cal E}^{(3)}\, &:& \ \ \ \hat{\cal K}^m\,\bm{\Psi}{\Big[\,S^z=0 \,\Big|\,\begin{array}{ccc}  {\scriptstyle 0} & 
 {\scriptstyle  1} &  {\scriptstyle  0} \\[-0.1cm]
 {\scriptstyle 0} &    {\scriptstyle  0} &  {\scriptstyle  0}
\end{array}\Big]_{N=20}}\,,
\quad\ \ \ \,
\hat{\cal K}^m\,\bm{\Psi}{\Big[\,S^z=0 \,\Big|\,\begin{array}{ccc}  {\scriptstyle 0} & 
 {\scriptstyle  0} &  {\scriptstyle  1} \\[-0.1cm]
 {\scriptstyle 0} &    {\scriptstyle  0} &  {\scriptstyle  0}
\end{array}\Big]_{N=20}}\nonumber\\[0.2cm]
{\cal E}^{(8)}\, &:& \ \ \ \hat{{\cal K}}^m\bm{\Psi}{\Big[\,S^z=0 \,\Big|\,\begin{array}{ccc}  {\scriptstyle -1} & 
 {\scriptstyle  0} &  {\scriptstyle  0} \\[-0.1cm]
 {\scriptstyle 0} &    {\scriptstyle  0} &  {\scriptstyle  0}
\end{array}\Big]_{N=20}}\\[0.2cm]
{\cal E}^{(9,\pm)}\, &:& \ \ \ \hat{\cal K}^m\bm{\Psi}{\Big[\,S^z=0 \,\Big|\,\begin{array}{ccc}  {\scriptstyle 0} & 
 {\scriptstyle  1} &  {\scriptstyle  0} \\[-0.1cm]
 {\scriptstyle \pm1 } &    {\scriptstyle  0} &  {\scriptstyle  0}
\end{array}\Big]_{N=20}}\,,\ \ \ 
\hat{\cal K}^m\bm{\Psi}{\Big[\,S^z=0 \,\Big|\,\begin{array}{ccc}  {\scriptstyle 0} & 
 {\scriptstyle  0} &  {\scriptstyle  1} \\[-0.1cm]
 {\scriptstyle \pm1 } &    {\scriptstyle  0} &  {\scriptstyle  0}
\end{array}\Big]_{N=20}}\nonumber\\[0.2cm]
{\cal E}^{(10)}\, &:& \ \ \ \hat{\cal K}^m\bm{\Psi}{\Big[\,S^z=0 \,\Big|\,\begin{array}{ccc}  {\scriptstyle 0} & 
 {\scriptstyle  2} &  {\scriptstyle  0} \\[-0.1cm]
 {\scriptstyle 0 } &    {\scriptstyle  0} &  {\scriptstyle  0}
\end{array}\Big]_{N=20}}\,,\ \ \ \ \ \ 
 \hat{\cal K}^m\bm{\Psi}{\Big[\,S^z=0 \,\Big|\,\begin{array}{ccc}  {\scriptstyle 0} & 
 {\scriptstyle  0} &  {\scriptstyle  2} \\[-0.1cm]
 {\scriptstyle 0 } &    {\scriptstyle  0} &  {\scriptstyle  0}
\end{array}\Big]_{N=20}}\ \  .
\nonumber
\eea
 Here we use  the notation  \eqref{aksj1ty23ghasd}, 
while $m=0,1,2,3,4$. Note that for each of the energies ${\cal E}^{(2)}$,
${\cal E}^{(3)}$, ${\cal E}^{(9,\pm)}$ and ${\cal E}^{(10)}$, which are ten times degenerate, 
the eigenspace is spanned by two groups
of five states  related via the ${\cal CP}$ transformation. 
\medskip

The  five ground states $\hat{{\cal K}}^m\,\bm{\psi}_0$ along with the 25 states
\bea\label{askbnbn2b34}
\arraycolsep=0.1cm
&\hat{{\cal K}}^m\,\bm{\Psi}{\Big[\,S^z=0 \,\Big|\,\begin{array}{ccc}  {\scriptstyle 0} & 
 {\scriptstyle  1} &  {\scriptstyle  0} \\[-0.1cm]
 {\scriptstyle 0} &    {\scriptstyle  0} &  {\scriptstyle  0}
\end{array}\Big]_{N=20}}\qquad &\overset{{\cal CP}}{\longleftrightarrow}
\qquad\ \ \ 
\hat{{\cal K}}^m\,\bm{\Psi}{\Big[\,S^z=0 \,\Big|\,\begin{array}{ccc}  {\scriptstyle 0} & 
 {\scriptstyle  0} &  {\scriptstyle  1} \\[-0.1cm]
 {\scriptstyle 0} &    {\scriptstyle  0} &  {\scriptstyle  0}
\end{array}\Big]_{N=20}} \nonumber\\[0.0cm]
&&\qquad\qquad\qquad\qquad\qquad\qquad\qquad\qquad\ \ \ \ \\[0.0cm]
&\hat{{\cal K}}^m\,\bm{\Psi}{\Big[\,S^z=0 \,\Big|\,\begin{array}{ccc}  {\scriptstyle 0} & 
 {\scriptstyle  2} &  {\scriptstyle  0} \\[-0.1cm]
 {\scriptstyle 0} &    {\scriptstyle  0} &  {\scriptstyle  0}
\end{array}\Big]_{N=20}}\qquad &\, \overset{{\cal CP}}{\longleftrightarrow}
\qquad\ \ \ 
\hat{{\cal K}}^m\,\bm{\Psi}{\Big[\,S^z=0 \,\Big|\,\begin{array}{ccc}  {\scriptstyle 0} & 
 {\scriptstyle  0} &  {\scriptstyle  2} \\[-0.1cm]
 {\scriptstyle 0} &    {\scriptstyle  0} &  {\scriptstyle  0}
\end{array}\Big]_{N=20}}\nonumber
\eea
and
\be\label{2389hjbhjk}
\hat{{\cal K}}^m\,\bm{\Psi}{\Big[\,S^z=0 \,\Big|\,\begin{array}{ccc}  {\scriptstyle -1} & 
 {\scriptstyle  0} &  {\scriptstyle  0} \\[-0.1cm]
 {\scriptstyle 0} &    {\scriptstyle  0} &  {\scriptstyle  0}
\end{array}\Big]_{N=20}}\,,
\ee
listed in \eqref{asdmnk21j3kjh123}, have  quantum numbers
${\tt M}={\tt L}_{\tt a}=\bar{\tt L}_{\tt a}=0$.  
The construction of the RG trajectories originating from
such states was discussed in Sec.\ref{sec52}. There are two possible choices of the integers 
$\{{\tt n}_j^\pm\}$ \eqref{sanbdjhjhg2123AA} which lead to ${\tt L}_{\tt n}=2$ and  the state 
having that quantum number with the energy ${\cal E}^{(10)}$
 corresponds to $\{{\tt n}_j^+\}=\{{\tt n}_1^+\}$ and $\{{\tt n}_j^-\}=\{{\tt n}_1^-\}$ with ${\tt n}_1^+=2$ and ${\tt n}_1^-=1$.
The state where ${\tt n}_1^+=1$ and ${\tt n}_1^-=2$ does not appear among the first 105 eigenstates of the spin chain Hamiltonian.
In Figs.\,\ref{state3fig}-\ref{figS8}
from  Appendix \ref{SuppFig}, the pattern of Bethe roots for some of
the states  \eqref{askbnbn2b34},\,\eqref{2389hjbhjk} for
 $N=20$ and those belonging to the same RG trajectories for $N=200$ are shown.
\medskip

Half of the identified states  from  \eqref{asdmnk21j3kjh123}
 have ${\tt M}=\pm1$. Ten of them were already mentioned at the beginning of Sec.\,\ref{sec53},
see formula \eqref{aksj1ty23ghasBSdasdd} and Fig.\ref{state2fig}.
The other twenty have  complex  energies and hence are not ${\cal T}$-invariant.
Under the action of the  global symmetry transformations, they get reshuffled as
\bea
\begin{tikzpicture}
\node at (0,0) {$\displaystyle\hat{\cal K}^m\bm{\Psi}{\Big[\,S^z=0 \,\Big|\,\begin{array}{ccc}  {\scriptstyle 0} & 
 {\scriptstyle  1} &  {\scriptstyle  0} \\[-0.1cm]
 {\scriptstyle +1} &    {\scriptstyle  0} &  {\scriptstyle  0}
\end{array}\Big]_{N=20}}$};
\node at (7,0) {$\displaystyle\hat{\cal K}^m\bm{\Psi}{\Big[\,S^z=0 \,\Big|\,\begin{array}{ccc}  {\scriptstyle 0} & 
 {\scriptstyle  0} &  {\scriptstyle  1} \\[-0.1cm]
 {\scriptstyle -1} &    {\scriptstyle  0} &  {\scriptstyle  0}
\end{array}\Big]_{N=20}}$};
\node at (0,-2) {$\displaystyle\hat{\cal K}^m\bm{\Psi}{\Big[\,S^z=0 \,\Big|\,\begin{array}{ccc}  {\scriptstyle 0} & 
 {\scriptstyle  1} &  {\scriptstyle  0} \\[-0.1cm]
 {\scriptstyle -1} &    {\scriptstyle  0} &  {\scriptstyle  0}
\end{array}\Big]_{N=20}}$};
\node at (7,-2) {$\displaystyle\hat{\cal K}^m\bm{\Psi}{\Big[\,S^z=0 \,\Big|\,\begin{array}{ccc}  {\scriptstyle 0} & 
 {\scriptstyle  0} &  {\scriptstyle  1} \\[-0.1cm]
 {\scriptstyle +1} &    {\scriptstyle  0} &  {\scriptstyle  0}
\end{array}\Big]_{N=20}}$};
\node at (3.5,0) {$\overset{{\cal CP}}{\longleftrightarrow}$};
\node at (3.5,-2) {$\overset{{\cal CP}}{\longleftrightarrow}$};
\node[rotate=90] at (0,-1) {$\overset{}{\longleftrightarrow}$};
\node[rotate=90] at (7,-1) {$\overset{}{\longleftrightarrow}$};
\node at (-0.5,-1) {$\scriptstyle {\cal CPT}$};
\node at (6.5,-1) {$\scriptstyle {\cal CPT}$};
\node at (10,-1) {$.$};
\end{tikzpicture}
\nonumber \\[-2cm]
\\[0.4cm]
\nonumber
\eea
The  Bethe root configuration   for one of these states
is presented in Fig.\,\ref{state7} in Appendix \ref{SuppFig}.

\medskip

For the trajectory
$$
\arraycolsep=0.1cm
\bm{\Psi}{\Big[\,S^z \,\Big|\,\begin{array}{ccc}  {\scriptstyle {\tt w}} & 
 {\scriptstyle  {\tt L}_{\tt n}} &  {\scriptstyle  \bar{\tt L}_{\tt n}} \\[-0.1cm]
 {\scriptstyle {\tt M}} &    {\scriptstyle  {\tt L}_{\tt a}} &  {\scriptstyle  \bar{\tt L}_{\tt a}}
\end{array}\Big]_N}
$$
the excitation energy above the ground state  vanishes as $N\to\infty$.
However, we did not identify any state
of the spin chain with twenty sites which 
could be continued to this RG trajectory 
 with $|{\tt M}|\ge 2$ or one with  non-vanishing 
${\tt L}_{\tt a}$ and/or $\bar{\tt L}_{\tt a}$.
Presumably, the reason is because the Fermi velocity $v_{\rm F}^{({\tt a})}$ 
is around three times greater than $v_{\rm F}^{({\tt n})}$
(see Fig.\,\ref{ratvF}) so that such states have relatively large energy and do 
not appear within the first few hundred states.  On the other hand,  we did observe 
the gapped states  discussed in Sec.\,\ref{sec6}. Namely, the
 twenty states with energies ${\cal E}^{(4,\pm)}$ were identified as
\bea
\arraycolsep=0.6cm
\begin{array}{lllll}
{\cal E}^{(4,-)}\, : & \hat{\cal K}^m\bm{\Psi}_{N=20}^{({\rm g})}& ({\cal K}^r=+\ri)\,, &
 \hat{\cal C}\hat{\cal P}\hat{\cal K}^m\bm{\Psi}_{N=20}^{({\rm g})}& ({\cal K}^r=-\ri)
\\[0.2cm]
{\cal E}^{(4,+)}\, : &  \hat{\cal C}\hat{\cal P}\hat{{\cal T}}\hat{\cal K}^m
\bm{\Psi}_{N=20}^{({\rm g})}& ({\cal K}^r=+\ri)\,, &
\hat{{\cal T}}\hat{\cal K}^m\bm{\Psi}_{N=20}^{({\rm g})}& ({\cal K}^r=-\ri)
\end{array}\!\!\!\!\!\! .
\eea
The pattern of Bethe roots in the complex $\theta=-\frac{1}{2}\log(\zeta)$ plane for
$\bm{\Psi}_{N}^{({\rm g})}$ with
$N=20$ and $N=200$ is shown  in Fig.\,\ref{figS4}.
\medskip

Of the 105 lowest energy states of the spin chain with $N=20$, we have yet to discuss the
25 states with energies ${\cal E}^{(5)}$, ${\cal E}^{(6)}$ and ${\cal E}^{(7,\pm)}$ from Tab.\,\ref{Etab}.
These can be obtained via the action of the global symmetry transformations
on just three Bethe states $\bm{\Psi}^{(5)}$, $\bm{\Psi}^{(6)}$ and $\bm{\Psi}^{(7)}$,
whose patterns of Bethe roots are presented in the left panels of 
 Fig.\,\ref{figS5} from
Appendix \ref{SuppFig}. The ten states with energy ${\cal E}^{(5)}$ 
break up into two groups for which the 
eigenvalue of the $r$-site translation operator is $-\re^{-\frac{10\pi\ri}{N}}=+\ri$ and $-\re^{+\frac{10\pi\ri}{N}}=-\ri$,
\be\label{asmb234m}
\arraycolsep=0.6cm
\begin{array}{lllll}
{\cal E}^{(5)}\, : &  \hat{\cal K}^m\bm{\Psi}^{(5)}& ({\cal K}^r=+\ri)\,, &
\hat{\cal C}\hat{\cal P}\hat{\cal K}^m\bm{\Psi}^{(5)}& ({\cal K}^r=-\ri)\,.
\end{array}
\ee
The five Bethe states with energy ${\cal E}^{(6)}$ are given by
\be\label{asmb234mA}
\arraycolsep=0.6cm
\begin{array}{ll}
{\cal E}^{(6)}\,:& \hat{\cal K}^m\bm{\Psi}^{(6)}
\end{array}\!\!\!\!\!\!\!.
\ee
Both the above energies are real and all the
states in \eqref{asmb234m} and \eqref{asmb234mA} are ${\cal T}$-invariant.
The remaining
ten Bethe states having the complex  energies  ${\cal E}^{(7,\pm)}$ coincide with
\be
\arraycolsep=0.6cm
\begin{array}{ll}
{\cal E}^{(7,+)}\,:& \hat{\cal K}^m\bm{\Psi}^{(7)} \\[0.2cm]
{\cal E}^{(7,-)}\,:&  \hat{\cal C}\hat{\cal P}\hat{\cal T}\hat{\cal K}^m\bm{\Psi}^{(7)}
\end{array}\!\!\!\!\!.
\ee
\medskip

The Bethe roots for   $\bm{\Psi}^{(i)}$ with $i=5,6,7$  
were obtained through the direct diagonalization of the $Q$-operator $\mathbb{A}_+(\zeta)$. With them at hand
we constructed the corresponding RG trajectories   $\bm{\Psi}^{(i)}_N$ up to $N=200$,
see the right  panels of Fig.\,\ref{figS5}.  For the procedure the cases when $\frac{N}{10}$ is an even or odd number
should be treated separately and  here we present the data only for the trajectory with even  $\frac{N}{10}$.
In Tab.\,\ref{Edel} listed is the value of
\be\label{saknb31n2bv3}
\Delta e_{\scriptscriptstyle\! N}^{(i)}=\frac{1}{N}\,({\cal E}^{(i)}_N-{\cal E}_{\bm{\psi}_0})
\ee
for $N=20,40,80,\ldots, 200$ as well as the interpolation of the numerical data to $N=\infty$.
One observes that $\Delta e_{\scriptscriptstyle\! N}^{(5)}$  and the real part of  $\Delta e_{\scriptscriptstyle\! N}^{(7,\pm)}$ 
is  a monotonic function of $N$ only for $N\ge 40$.
This may raise the question of whether the states $\bm{\Psi}^{(5)}_N$  and  $\bm{\Psi}^{(7)}_N$ for $N=40$
 were correctly identified in the construction of the RG trajectories. Without going into  details, we just mention that $\bm{\Psi}^{(5)}_{N=40}$ and $\bm{\Psi}^{(7)}_{N=40}$
are    the states  with the lowest value of the real part of the energy
 found within the classes of Bethe states whose pattern of Bethe roots share the same distinctive features as
that for  $\bm{\Psi}^{(5)}_{N=20}$ and $\bm{\Psi}^{(7)}_{N=20}$  shown in the  left panels of Fig.\,\ref{figS5}.
\medskip

\begin{table}
\begin{center}
\scalebox{0.9}{
\begin{tabular}{|c|c|c|l||l|l|l|l|l||l|}
\hline
& & & & & & & & & \\[-0.4cm]
 & degen. & ${\cal K}^r$ &
$\Delta e^{(i)}_{20}$  &$\Delta e^{(i)}_{40}$  &$\Delta e^{(i)}_{80}$  & $\Delta e^{(i)}_{120}$  & $\Delta e^{(i)}_{160}$  & $\Delta e^{(i)}_{200}$ &  $\Delta e^{(i)}_{\infty}$ \\[0.0cm]
\hline
& & & & & & & & & \\[-0.4cm]
 ${\cal E}^{(5)}$ & 10 & $-\re^{\pm\frac{10\pi\ri}{N}}$  &$4.8470$ & $3.2994$ & $3.5893$ & $3.8025$ & $3.9275$ & $4.0080$ & $4.367$ \\[0.0cm]
\hline
& & & & & & & & & \\[-0.4cm]
 ${\cal E}^{(6)}$ & 5 & 1  &$4.8670$ &$4.4845$ &$4.3963$ & $4.3802$ & $4.3747$ & $4.3721$ & $4.3674788$ \\[0.0cm]
\hline
& & & & & & & & & \\[-0.4cm]
 ${\cal E}^{(7,+)}$ &5 & \multirow{2}{*}{$1$}   & $5.0029\,\pm$   & $3.3657\,\pm$ & $3.6077\,\pm$&
$3.8108\,\pm$ &
 $3.9322\,\pm$ &  $4.0110\,\pm$ & 
 \multirow{2}{*}{$4.367$}   \\[0.0cm]
\cline{1-2}
& & & $ 5.8820\,\ri$ &$2.8020\,\ri$  & $1.2736\,\ri$ & $0.8154\,\ri$ & $0.5984\,\ri$ & $0.4723\,\ri$   & \\[-0.4cm]
 ${\cal E}^{(7,-)}$ & 5 & &  &
 &  & & &&  \\[0.0cm]
\hline
\end{tabular}
}
\end{center}
\caption{\small%
The numerical data concerns the  states with the energies listed in Tab.\,\ref{Etab} which were not identified as 
either the low-energy states or the gapped states.
Presented are the differences $\Delta e_{\scriptscriptstyle\! N}^{(i)}$ \eqref{saknb31n2bv3}   between the specific energies 
of the corresponding RG trajectories and the ground state  for increasing values of $N$ along with
its numerical interpolation to $N=\infty$. 
 To save space in the table  only 
4 figures after the decimal point are shown for the data for finite $N$.
In the last column, the number of digits displayed reflects the accuracy of our estimation of $\Delta e_\infty^{(i)}$.
The parameters are the same as in Tab.\,\ref{Etab}, i.e.,
$\gamma=\frac{\pi}{5}+\frac{10\pi}{133}$ and ${\tt k}=\frac{1}{20}$.
\label{Edel}}
\end{table}

From the  data presented in Tab.\,\ref{Edel}, one may conclude
that the RG trajectories originating from all the twenty-five Bethe states with energies ${\cal E}^{(5)}$,
${\cal E}^{(6)}$ and ${\cal E}^{(7,\pm)}$
 have the same limiting value of the specific bulk energy and the latter is different from $e_\infty$. This  was confirmed 
for all values of the anisotropy parameter in the domain $\gamma\in(\frac{\pi}{5},\frac{2\pi}{5})$,
though the numerical data is only presented here for 
$\gamma=\frac{\pi}{5}+\frac{10\pi}{133}$.
For the RG trajectories  $\bm{\Psi}^{(5)}_N$, $\bm{\Psi}^{(6)}_N$ and $\bm{\Psi}^{(7)}_N$,
whose patterns of Bethe roots are shown in Fig.\,\ref{figS5}, 
the  limiting values  $\lim_{N\to\infty}\frac{1}{N}\,\widetilde{{\cal E}}^{(a)}$ 
coincide not only for $a=0$, but  for $a=1,2,3,4$  as well. In other words, the three states belong
to the same sector, similarly to the states \eqref{aksj1ty23ghasd}.
In addition, among the five states with energy ${\cal E}^{(6)}_N$, the state $\bm{\Psi}^{(6)}_N$ 
 is distinguished by being ${\cal CP}$-invariant:
\be\label{ansu8732uyhdsbj}
\hat{{\cal C}}\hat{{\cal P}}\,\bm{\Psi}^{(6)}_N=\bm{\Psi}^{(6)}_N \ .
\ee
It has the same  ${\cal CP}$ parity as the vacuum $ \bm{\psi}_0$, see eq.\,\eqref{jk87932hjjhsd}
with $c_{\scriptscriptstyle\! N}=+1$.
\medskip

We have also explored the low-lying part of the spectrum of the  ${\cal Z}_5$-invariant inhomogeneous XXZ spin-$\frac{1}{2}$ chain
with thirty sites. Only the sector where $S^z=0$ was considered and the
 values of the parameters were kept the same, i.e., $\gamma=\frac{\pi}{5}+\frac{10\pi}{133}$ and
${\tt k}=\frac{1}{20}$. The first  100  low-lying states were identified,
which correspond to eight distinct real energies and two pairs of distinct complex conjugate energies. 
Among them are the 60 states belonging to the same RG trajectories as the states from eq.\,\eqref{asdmnk21j3kjh123},  
the two groups of 5 states related via the ${\cal CP}$ transformation,
\be\label{askjhgrjkfd}
 \hat{\cal K}^m\bm{\Psi}{\Big[\,S^z=0 \,\Big|\,\begin{array}{ccc}  {\scriptstyle 0} & 
 {\scriptstyle  2} &  {\scriptstyle  0} \\[-0.1cm]
 {\scriptstyle 0 } &    {\scriptstyle  0} &  {\scriptstyle  0}
\end{array}\Big]_{N=30}}\qquad
\overset{{\cal CP}}{\longleftrightarrow}\qquad
 \hat{\cal K}^m\bm{\Psi}{\Big[\,S^z=0 \,\Big|\,\begin{array}{ccc}  {\scriptstyle 0} & 
 {\scriptstyle  0} &  {\scriptstyle  2} \\[-0.1cm]
 {\scriptstyle 0 } &    {\scriptstyle  0} &  {\scriptstyle  0}
\end{array}\Big]_{N=30}}\ ,
\ee
and the 5 states with winding ${\tt w}=+1$:
\be
\hat{{\cal K}}^m\bm{\Psi}{\Big[\,S^z=0 \,\Big|\,\begin{array}{ccc}  {\scriptstyle 1} & 
 {\scriptstyle  0} &  {\scriptstyle  0} \\[-0.1cm]
 {\scriptstyle 0} &    {\scriptstyle  0} &  {\scriptstyle  0}
\end{array}\Big]_{N=30}}\ .
\ee
The state
$$
\bm{\Psi}{\Big[\,S^z=0 \,\Big|\,\begin{array}{ccc}  {\scriptstyle 0} & 
 {\scriptstyle  2} &  {\scriptstyle  0} \\[-0.1cm]
 {\scriptstyle 0 } &    {\scriptstyle  0} &  {\scriptstyle  0}
\end{array}\Big]_{N=30}}
$$
from \eqref{askjhgrjkfd}  has the same quantum numbers   ${\tt w}=\bar{{\tt L}}_{\tt n}={\tt M}={\tt L}_{\tt a}=\bar{\tt L}_{\tt a}=0$ and ${\tt L}_{\tt n}=2$
as one of the states  corresponding to ${\cal E}^{(10)}$ from \eqref{asdmnk21j3kjh123}.
 However,  they
belong to different RG trajectories distinguished by the sets of integers $\{{\tt n}_j^+\}=\{{\tt n}_1^+\}$ and $\{{\tt n}_j^-\}=\{{\tt n}_1^-\}$ \eqref{sanbdjhjhg2123AA}:
the former one has ${\tt n}_1^+=1$ and ${\tt n}_1^-=2$, while in the case of the latter,
as it was already mentioned,  ${\tt n}_1^+=2$ and ${\tt n}_1^-=1$.
\medskip

Of the remaining 25 states, five are related via the one-site translation operator  to a certain Bethe state ${\bm{\Psi}'}^{(6)}$, 
which is both ${\cal CP}$- and ${\cal T}$- invariant.
Its  pattern of Bethe roots looks similar  to that for  the RG trajectory ${\bm{\Psi}}^{(6)}_N$ \eqref{ansu8732uyhdsbj}
with $N=20,40,60,\ldots$\ ,
illustrated  in the middle panels of Fig.\,\ref{figS5}. However, while ${\bm{\Psi}}^{(6)}_N$ has 
 $\frac{N}{10}$ anomalous roots clustering near $\zeta=\re^{\frac{\pi\ri}{5}}\,q$ and $\zeta=\re^{-\frac{\pi\ri}{5}}\,q^{-1}$, the state
${\bm{\Psi}'}^{(6)}$ has two such anomalous roots in each group.
We constructed the  RG trajectory ${\bm{\Psi}'}^{(6)}_N$ for  $N=30,50,70,\ldots$ keeping the number of anomalous roots  per cluster 
to be  $\frac{N}{10}-1$.
It was confirmed that the limits
 $\lim_{N\to\infty}\frac{1}{N}\,\widetilde{{\cal E}}^{(a)}$  with $a=0,1,2,3,4$ coincide for all four RG trajectories
$\bm{\Psi}^{(5)}_N$, $\bm{\Psi}_N^{(6)}$, ${\bm{\Psi}'}^{(6)}_N$ and $\bm{\Psi}^{(7)}_N$. 
\medskip

The final two groups of $10$ states with complex conjugated energies are obtained via the ${\cal CP}$, ${\cal CPT}$ and ${\cal K}$
transformations of a Bethe state ${\bm{\Psi}'}^{({\rm g})}$, whose set of Bethe roots belongs to the class of solutions to the Bethe Ansatz equations discussed in Sec.\,\ref{sec6}.
The number of Bethe roots in each of the four subsets from eq.\,\eqref{aksjhkj12h3123} is given by  $J_\alpha=3J-1$, $J_\mu=J+1$, $J_\nu=J-1$ and $J_\xi=1$
with $J=3$.  In the thermodynamic limit, the RG trajectory ${\bm{\Psi}'}^{({\rm g})}_N$ can be interpreted as a gapped excitation above the low-energy state
$$
\bm{\Psi}{\Big[\,S^z=0 \,\Big|\,\begin{array}{ccc}  {\scriptstyle 0} & 
 {\scriptstyle  0} &  {\scriptstyle  0} \\[-0.1cm]
 {\scriptstyle {\tt M}} &    {\scriptstyle  0} &  {\scriptstyle  0}
\end{array}\Big]_{N}}
$$
with ${\tt M}=1$.
Recall that the quantum number ${\tt M}$ is identified with $\frac{1}{2}(J_\mu-J_\nu)$, i.e., half the difference between the numbers of anomalous roots clustering near $\zeta=-q$ and those near $\zeta=-q^{-1}$.
Similarly, the RG trajectory ${\bm{\Psi}}^{({\rm g})}_N$ in the limit $N\to\infty$ may be understood as a gapped excitation above the ground state.
A study of the large-$N$ behaviour of the energy of ${\bm{\Psi}'}^{({\rm g})}_N$  shows that 
$\lim_{N\to\infty}({\cal E}_N-{\cal E}_{\bm{\psi}_0})$ is non-vanishing and coincides with  the gap $\Delta$ from eq.\,\eqref{askkj1h2k3jhk23h4} and
 Fig.\,\ref{figgap}. Moreover, the eigenvalue of the $r$-site translation operator
computed on ${\bm{\Psi}'}^{({\rm g})}_N$ is given by \eqref{jau8uijbndfjki} with $j=-\frac{1}{2}$.
\medskip

A similar analysis was performed for
the periodic $({\tt k}=0)$  ${\cal Z}_3$-invariant inhomogeneous XXZ spin-$\frac{1}{2}$ chain in the sector $S^z=0$
 at $\gamma = \frac{3\pi}{10}$. 
The latter point belongs to the domain of the anisotropy parameter $\Sigma_2$, where the ground state is $3$-fold degenerate
(see Fig.\,\ref{difisds}).
We found that the low-lying spectrum is organized similar to the case $r=5$ discussed above. In particular,
one can distinguish  a class
of low energy states
\be
\arraycolsep=0.1cm
\bm{\Psi}{\Big[\,S^z \,\Big|\,\begin{array}{ccc}  {\scriptstyle {\tt w}} & 
 {\scriptstyle  {\tt L}_{\tt n}} &  {\scriptstyle  \bar{\tt L}_{\tt n}} \\[-0.1cm]
 {\scriptstyle {\tt M}} &    {\scriptstyle  {\tt L}_{\tt a}} &  {\scriptstyle  \bar{\tt L}_{\tt a}}
\end{array}\Big]_N}\,,
\ee
where the energy-momentum spectrum follows formulae \eqref{jhsahgfg2187} with each of the three occurrences 
of $\frac{10}{N}$  replaced by $\frac{2r}{N}$. The value of $g$, for this choice of model parameters,
 is estimated  as $g\approx 0.50$ from an interpolation of the numerical data  for $N = 12,18,24,30$. 
The ratio of the Fermi velocities  turns out to be
$v_{\rm F}^{({\tt a})}/v_{\rm F}^{({\tt n})}\approx1.65$, which may be approximated by the formula
\begin{equation}
\frac{v_{\rm F}^{({\tt a})}}{v_{\rm F}^{({\tt n})}}\approx\frac{\pi}{2}\,\cot\Big(\frac{\pi^2}{2r(\pi-\gamma)}\Big)\,=1.69\qquad\qquad\qquad
\Big(r=3,\ \gamma=\frac{3\pi}{10}\Big)\,.
\label{eq:v_ratio}
\end{equation}
This is an evident
 generalization of eq.\,\eqref{ask2gsjdhfg1828}.
The Fermi velocity $v_{\rm F}^{({\tt a})}$ itself is estimated as $v_{\rm F}^{({\tt a})}\approx 135.3$.
Notably, the states corresponding to~${\tt M}={\tt w}=\bar{\tt L}_{\tt n}= {\tt L}_{\tt n}=0$, $({\tt L}_{\tt a}, \bar{\tt L}_{\tt a})=(1, 0)$ and $(0, 1)$ were also observed. 
Since the ${\cal Z}_3$-invariant spin chain  for $\gamma = \frac{3\pi}{10}$ exhibits many qualitative features in common with the ${\cal Z}_5$-invariant chain
for  $\gamma\in(\frac{\pi}{5},\frac{2\pi}{5})$, this finding
provides support to our expectation that
the states with  ${\tt M}=0$ and  non-vanishing  ${\tt L}_{\tt a}$ and/or $\bar{\tt L}_{\tt a}$  are present
in the spectrum of  the latter model as well.

\subsection{Scaling limit\label{sec72}}
The scaling limit 
  brings the quantum spin chain to a
continuous  field theory. 
Loosely speaking, it is taken by sending 
 the number of  sites  to infinity
while  simultaneously zooming in on the low-energy  excitations. 
The field  theory Hamiltonian can be formally defined as
\be\label{ksajdhgj}
\hat{H}_{\rm FT}=\slim_{N\to\infty}\,N\,\big(\mathbb{H}-e_\infty N\,{\hat{\mathsf{1}}}\big)\,.
\ee
Here the symbol ``$\slim$'' is used to emphasize that the limit exists only
if the Hamiltonian  of the spin chain $\mathbb{H}$ is restricted to  a certain class of admissible states. 
Its full description allows one to determine
the  space of states of the continuous theory.
\medskip

In the case  of the  
${\cal Z}_5$-invariant inhomogeneous XXZ spin-$\frac{1}{2}$ chain
with $\gamma\in(\frac{\pi}{5},\frac{2\pi}{5})$ we constructed the Bethe states
$\bm{\Psi}^{(5)}_N$, 
$\bm{\Psi}^{(6)}_N$
 and $\bm{\Psi}^{(7)}_N$, whose specific bulk energy in the $N\to\infty$ limit is different from that of the vacuum, i.e.,
$e_\infty$. Clearly, such states do not belong to the class of admissible states and
they should be discarded when taking the scaling limit.
For a gapped state to be an admissible one,
the gap   must
vanish  for certain values of the parameters. Then, 
the non-trivial scaling limit can be achieved 
by  assigning these parameters an $N$-dependence such that 
$N({\cal E}_N-{\cal E}_{\bm{\psi}_0})$ is kept fixed as $N\to\infty$. 
 For the Bethe states constructed in Sec.\,\ref{sec6},
the gap depends only on the anisotropy parameter and
 is non-zero for any $\gamma\in(\frac{\pi}{5},\frac{2\pi}{5})$, see eq.\,\eqref{mnb324nmb123m}.
\medskip

The only Bethe states  found which belong to the class of admissible states
 are the low-energy ones  discussed in Sec.\,\ref{sec5}.
This provides  evidence for the existence
of a non-trivial scaling limit of the spin chain. 
Formula \eqref{jhsahgfg2187} 
for the energy and eigenvalue of the $r$-site translation operator suggests that the continuous theory
is possibly scale invariant.  
At the same time, the presence of two distinct
Fermi velocities $v_{\rm F}^{({\tt n})}$ and 
$v_{\rm F}^{(\tt a)}$ 
implies the absence of Lorentz invariance and, more generally,
conformal invariance.
This situation is reminiscent of integrable   XXZ   Heisenberg  spin-$S$
  chains   \cite{spinA,spinB}, the one-dimensional Hubbard model \cite{HubA,HubB}
and the  integrable  XXZ Heisenberg  spin-$\frac{1}{2}$ chain with an additional competing interaction 
\cite{Tsvelik,Frahm}.
In particular, for the last model, the continuous field theory occurring in the scaling limit 
consists of two compact bosons with different Fermi velocities. However, there is no spontaneous breaking of any symmetries 
like in the lattice system discussed in this work.
\medskip

Strictly speaking, our analysis does not rule out the possibility of there being additional gapped modes,
resulting in the massive states in the continuous field theory for certain values
of the anisotropy parameter. Nevertheless,
if we suppose  only the massless excitations occur in the scaling limit, so that the field theory is scale invariant,
an immediate question is raised of how this could be consistent with the spontaneous breaking of the ${\cal Z}_5$ symmetry.
A simple-minded explanation may be that the whole space of states decomposes into five superselection sectors, with no local field having nonzero matrix elements between different sectors. 
Here, by a local field we mean a field whose equal-time (anti)commutator vanishes at distinct spatial points.
Further investigation along these lines would require, among other things, a more detailed spectroscopy of the
low-lying states of the spin chain for $N=20,30,\ldots$ sites, which captures a larger part of the low-lying spectrum than just the first  hundred states.

\section{Scaling limit of  normal Bethe roots\label{sec8}}
Apart from the low-energy spectrum, 
the study of the eigenvalues of the other members of the commuting family
yields important insights into the scaling limit of an integrable lattice system.
For the  ${\cal Z}_r$-invariant inhomogeneous XXZ spin-$\frac{1}{2}$ chain, this   has been already performed
in several domains of the anisotropy parameter. In all the cases, the key observation
is that the Bethe roots for the low-energy Bethe states exhibit a scaling behaviour, and
their scaling limit can be described in terms of the monodromy properties of a certain class of
 linear ordinary differential equations.
This is an instance of the general phenomenon known as the  ODE/IQFT correspondence,
i.e., the 
correspondence between  Ordinary Differential Equations  and
Integrable Quantum Field Theory \cite{Voros:1994,Dorey:1998pt,Bazhanov:1998wj,Bazhanov:2003ni}.
\medskip

For the anisotropy parameter $\gamma$ near the lower and upper boundaries of the interval $(0,\pi)$,
the correspondence was established in refs.\cite{Kotousov:2021vih} and \cite{Kotousov:2023zps}, respectively.
The case of odd $r$ with  $\gamma$ in the vicinity of the free fermion point $\gamma=\frac{\pi}{2}$ was treated in ref.\cite{Kotousov:2025stk}.
The analysis in all these papers made use of a common property of  the ground state. 
Namely, as was already mentioned in Sec.\,\ref{sec43},
it is non-degenerate and
the corresponding Bethe roots are expressed in terms of the ground-state Bethe roots  
of the ordinary spin-$\frac{1}{2}$ Heisenberg XXZ chain as in eq.\,\eqref{asbbvhg23vh4gf}.
This allows one to  conclude that the 
 differential equation describing the scaling behaviour of the vacuum in the sector with given $S^z$
is the Schr\"{o}dinger equation
with anharmonic potential:
\be\label{askdjhk12jh3hfksdf}
\bigg(-\frac{\rd^2}{\rd x^2}+\frac{\ell(\ell+1)}{x^2}+x^{2\alpha}-E\bigg)\psi=0\, .
\ee
The parameters of the ODE are identified with those of the spin chain as
\be\label{asnbbvnb423u}
\alpha=\frac{\pi}{r\gamma-A\pi}-1\,,\qquad\qquad \ell=-\frac{1}{2}+\frac{S^z}{r}+\frac{\pi{\tt k}}{r\gamma-A\pi}
\ee
with $A=[\frac{r\gamma}{\pi}]$.
\medskip

In the case under consideration, where   $\gamma\in(\frac{\pi}{r},\frac{2\pi}{r})$ and $r=5$,
the  Bethe roots for the vacua  are not of the form \eqref{asbbvhg23vh4gf}.
They 
are split into the normal roots belonging to the ray
\be\label{aksbj1h2jhg23}
\arg\big(-\zeta_j^{({\tt n},m)}\big)=\frac{2\pi}{5}\,m\qquad ({\rm mod}\ 2\pi)
\ee
 and the anomalous ones clustering around the two points
\be
\zeta_j^{({\tt a},m)}\approx -q^{-1}\,\re^{\frac{2\pi\ri}{5}m}\,,\, -q^{+1}\,\re^{\frac{2\pi\ri}{5}m}\  .
\ee
Here the integer $m=0,1,2,3,4$ labels the different vacua as in eq.\,\eqref{n23hgccvzcxas}. 
Of the  roots, the
 normal ones share some similarities with the ground-state Bethe roots of the Heisenberg XXZ spin-$\frac{1}{2}$ chain.
This is most apparent when $\gamma$ lies in the vicinity of the boundaries of $(\frac{\pi}{5},\frac{2\pi}{5})$,
where $\{\zeta_j^{({\tt n},m)}\}$ obey the Bethe Ansatz equations reminiscent of those which occur for the 
Heisenberg XXZ spin-$\frac{1}{2}$ chain \big(see, e.g.,
eq.\,\eqref{askjd1892u3ih} where $\alpha_j ^{(0)}:\   \zeta_j^{({\tt n},m)}=-\re^{\frac{2\pi\ri}{5}m}\,\re^{-2\alpha_j^{(0)}}+ O(\gamma-\frac{\pi}{5})$\big).
As $N\to\infty$, most of the normal Bethe roots become densely distributed, while the ones closest to $\zeta=0$ 
exhibit a certain scaling behaviour.  
Namely, ordering the roots according to their absolute value,
\be
\big|\zeta_1^{({\tt n},m)}\big|<\big|\zeta_2^{({\tt n},m)}\big|<\ldots<\big|\zeta_{\frac{3N}{10}-S^z}^{({\tt n},m)}\big|\,,
\ee
one may observe that the following limits exist:
\be\label{asjhkjh13}
E_j=-\re^{-\frac{2\pi\ri}{5}m}\lim_{N\to\infty\atop j-{\rm fixed}}
\bigg(\frac{N}{N_0}\bigg)^{2(1-\gamma/\pi)}\zeta_j ^{({\tt n},m)}\ .
\ee
Remarkably, with a certain choice of the  constant $N_0$ (which has no effect on the existence of the limit)
the limiting values  $E_j$ turn out to coincide with the energy levels for the same Schr\"{o}dinger equation
 \eqref{askdjhk12jh3hfksdf}. However,  the parameters of the ODE and the spin chain are identified now as 
\be\label{sak983hja}
\alpha=\frac{\pi}{\gamma}-1\,,\qquad\qquad \ell=-\frac{1}{2}+S^z+\frac{\pi{\tt k}}{\gamma}\ .
\ee
\medskip

\begin{figure}
\begin{center}
\scalebox{0.95}{
\begin{tikzpicture}
\node at (-4.3,3.35) {${\tilde \delta}$};
\node at (5.3,-2.55) {\small $\dfrac{\gamma}{\pi}$};
\node at (0,0) {\includegraphics[width=10cm]{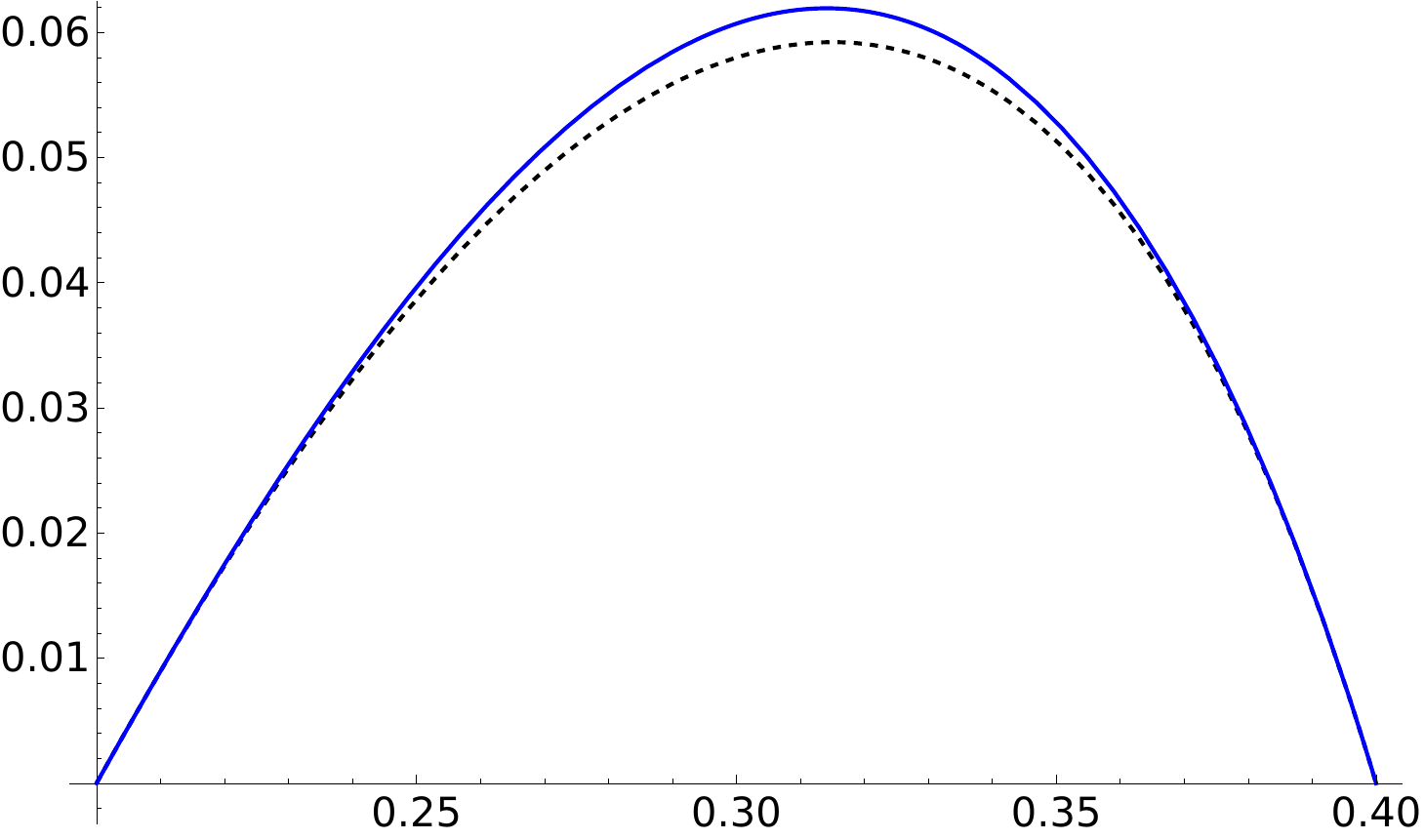}};
\end{tikzpicture}
}
\caption{%
\small%
The blue solid line depicts the numerical data for 
$ {\tilde \delta}$  appearing in the expression \eqref{askbvn12bv3} for 
the non-universal constant $N_0$. The  latter is involved in the definition of the scaling limit
of the normal Bethe roots \eqref{asjhkjh13}.
The black dashed line is a plot of 
the right hand side of eq.\eqref{asmdmn12b3m123}
with the correction term ignored.
\label{Cfig}}
\end{center}
\end{figure}

Notice that the relations  \eqref{asnbbvnb423u} for $r=1$ and $A=0$,  corresponding to the
Heisenberg XXZ spin-$\frac{1}{2}$ chain  \eqref{hasasat}   with the  quasi-periodic boundary conditions 
\eqref{asnb123bnv12idfs},\,\eqref{mnbcxbbvsadasd} imposed, reduce to \eqref{sak983hja}. It turns out   the solution to the Bethe Ansatz equations 
 for the vacuum of the homogeneous model, $\{\zeta_j\}_{j=1}^{\frac{N}{2}-S^z}$,  exhibits essentially the same scaling behaviour as the
 normal
Bethe roots for the vacua of the ${\cal Z}_5$-invariant inhomogeneous XXZ spin-$\frac{1}{2}$ chain with $\gamma\in(\frac{\pi}{5},\frac{2\pi}{5})$.
To be more precise, formula  \eqref{asjhkjh13} holds true with
 $\zeta_j ^{({\tt n},m)}$ 
replaced by $\zeta_j $ and without the phase factors $-\re^{\pm\frac{2\pi\ri}{5}m}$.\footnote{%
The existence of the non-trivial $N\to\infty$ limit of  $N^{2(1-\gamma/\pi)}\zeta_j $ with fixed  $j$ was first pointed out in ref.\cite{Klumper}.}
The main  difference for the two lattice systems is the value of the non-universal constant $N_0$.
In the case of the Heisenberg XXZ spin-$\frac{1}{2}$ chain it reads as (see, e.g., \cite{Kotousov:2019ygw})
\be
N_0^{({\rm XXZ})}=\frac{\sqrt{\pi}\,\Gamma\big(1+\frac{\gamma}{2(\pi-\gamma)}\big)}{%
2\Gamma\big(\frac{3}{2}+\frac{\gamma}{2(\pi-\gamma)}\big)}\ .
\ee
For the ${\cal Z}_5$-invariant spin chain  an analytical expression for $N_0$ is not available.
From the numerical work we were motivated to represent it in the form
\be\label{askbvn12bv3}
N_0=\frac{\sqrt{\pi}\,\Gamma\big(1+\frac{\gamma}{2(\pi-\gamma)}\big)}{%
2\Gamma\big(\frac{3}{2}+\frac{\gamma}{2(\pi-\gamma)}\big)}\ 
\frac{5\tan\big(\tfrac{\pi^2}{10(\pi-\gamma)}\big)}{\cos\big(\tfrac{\pi\gamma}{2(\pi-\gamma)}\big)}\,
\big(\,1+{\tilde \delta}^2\,\big)
\ee
since $\tilde{\delta}$ turns out to be of the order of $10^{-2}$, see Fig.\,\ref{Cfig}.
The first few terms in the expansion of $\tilde{\delta}$ near the boundary points 
$\gamma=\frac{\pi}{5}$ and $\frac{2\pi}{5}$ can be obtained analytically,
which allows one to come up with the following approximation
\be\label{asmdmn12b3m123}
{\tilde \delta}(\gamma)=-\frac{\sqrt{\pi}\,\sin(5\gamma) \tan\big(\frac{\pi^2}{10(\pi-\gamma)}\big) }{5(\pi-\gamma)}\,\Bigg(
1- \frac{2\pi^2}{25}\ 
\frac{\sin(5\gamma)\cot\big(\frac{\pi^2}{10 (\pi-\gamma)}\big)}{  (\pi-\gamma)^2}+O\big(\sin^2(5\gamma)\big)\Bigg)^{-1}\,.
\ee
\medskip

Apart from the vacua, we investigated the scaling behaviour of the Bethe roots for  other 
RG trajectories.
It was observed that the limit \eqref{asjhkjh13}  exists 
for a broad class of Bethe states. The latter includes the class of admissible states 
 involved in the definition of the scaling limit of the Hamiltonian \eqref{ksajdhgj}. Now 
$\zeta_j ^{({\tt n},m)}$ in \eqref{asjhkjh13} are the normal Bethe roots for the
low-energy state $\bm{\Psi}_N$ belonging to the same sector as  the $m$-th vacuum.
Let  $A_\pm(\zeta)$ be the corresponding eigenvalues of the $Q$-operators \eqref{askdkkj12h3}.
Then
another (in fact, somewhat more general) way of formulating the statement is that the limits 
\be\label{asdkj12h3jh12}
\slim_{N\to\infty}A_\pm\Big(-\re^{+\frac{2\pi\ri}{5}m}\,
\big(N/N_0\big)^{-2(1-\gamma/\pi)}E\Big)=D_\pm\big(E\big)
\ee
exist.
Notice that the anomalous roots, which remain in the vicinity of 
the points $ -q^{\pm 1}\,\re^{\frac{2\pi\ri}{5}m}$  as $N\to\infty$,  give no contribution to $D_\pm(E)$.
\medskip

The $Q$-operators  obey the quantum Wronskian relations
\be\label{qwron}
\omega\, q^{\mathbb{S}^z}\ 
\mathbb{A}_+\big(q^{+1}\zeta\big)\,\mathbb{A}_-\big(q^{-1}\zeta \big)-
\omega^{-1}\, q^{-\mathbb{S}^z}\ 
  \mathbb{A}_-\big(q^{+1}\zeta\big)\,\mathbb{A}_+\big(q^{-1}\zeta
  \big)=
\big(\omega\, q^{\mathbb{S}^z}-
\omega^{-1}\, q^{-\mathbb{S}^z}\,\big)\, \big(1+\zeta^r\big)^{\frac{N}{r}}
 \ee
(for details see Sec.\,3 of ref.\cite{Bazhanov:2020new}). This implies 
\be\label{asd9h12jhbsa}
\re^{\ri(\pi {\tt k}+\gamma S^z)}\,D_+\big(\re^{\ri\gamma}\,E\big)\,D_-\big(\re^{-\ri\gamma}\,E\big)
-\re^{-\ri(\pi {\tt k}-\gamma S^z)}\,D_-\big(\re^{\ri\gamma}\,E\big)\,
D_+\big(\re^{-\ri\gamma}\,E\big)=2\ri\sin(\pi {\tt k}+\gamma S^z)\ .
\ee
In the case of the vacua,
such functional relations, supplemented with certain analytic conditions, allow  one to show 
that $D_\pm(E)$ coincide with the spectral determinants of the Schr\"{o}dinger equation \eqref{askdjhk12jh3hfksdf}.
The proof follows the line of arguments presented in the original paper \cite{Bazhanov:1998wj}.
\medskip

For the low-energy  Bethe state  of the ${\cal Z}_5$-invariant spin chain
\be\label{asdjkh24b}
\arraycolsep=0.1cm
\hat{{\cal K}}^m\bm{\Psi}{\Big[\,S^z \,\Big|\,\begin{array}{ccc}  {\scriptstyle {\tt w}} & 
 {\scriptstyle  {\tt L}_{\tt n}} &  {\scriptstyle  \bar{\tt L}_{\tt n}} \\[-0.1cm]
 {\scriptstyle {\tt M}} &    {\scriptstyle  {\tt L}_{\tt a}} &  {\scriptstyle  \bar{\tt L}_{\tt a}}
\end{array}\Big]_N}\, ,
\ee
we found that the
functions  $D_\pm(E)$ appearing in the scaling limit \eqref{asdkj12h3jh12} are  described similarly  
as for the Heisenberg XXZ spin-$\frac{1}{2}$ chain. Namely,  they
coincide with the spectral determinants of the Schr\"{o}dinger equations with monstrous potentials 
\cite{Bazhanov:2003ni}:
\bea\label{sa903hjbdf32}
\bigg(- {\frac{{\rd}^2}{{\rd} x^{2}}} +
\frac{\ell(\ell+1)}{x^2}+x^{2\alpha}-2\, \frac{{\rd}^2}{{\rd} x^2}\sum_{j=1}^{{\tt L}}\log\big(x^{2\alpha+2}
-z_j\big)\bigg)\, \psi=E\psi\ .
\eea
Here 
the set of complex numbers $\{z_j\}_{j=1}^{{\tt L}}$ satisfy the
algebraic system
\bea\label{jssysys}
\sum_{m=1\atop m\not= j}^{{\tt L}}
\frac{z_j\,\big(z_j^2+(3+\alpha)(1+2\alpha)\,z_j z_m+\alpha (1+2\alpha)\,z_m^2\big)}{(z_j-z_m)^3}-
\frac{\alpha z_j}{4(1+\alpha)}+\frac{(2\ell+1)^2-4\alpha^2}{16(\alpha+1)}=0\, .
\eea
The parameter $\alpha$ is expressed in terms of $\gamma$ as before \eqref{sak983hja}. The
general relation for $\ell$
involves the winding number ${\tt w}$,
\be\label{nmnbsdmfnbasd}
\ell=-\frac{1}{2}+S^z+\frac{\pi}{\gamma}\, ({\tt k}+{\tt w})\,,
\ee
while the integer ${\tt L}$ is the same as ${\tt L}_{{\tt n}}$ from \eqref{asdjkh24b}.
In ref.\cite{Bazhanov:2003ni} it was discussed how a  particular solution of \eqref{jssysys}  (modulo
the action of the permutation group) can be labelled by the 
pairs of ordered  integers 
\be
\{{\tt n}_j^\pm\}_{j=1}^{M^\pm_{{\tt n}}}\  :\ \  1\le {\tt n}_1^\pm < {\tt n}_2^\pm<\ldots<{\tt n}_{M^{\pm}_{{\tt n}}}^\pm\ .
\ee
These coincide with the integers in \eqref{sanbdjhjhg2123AA}, which are involved in the
specification of the RG trajectories.
\medskip\

Together with the normal Bethe roots accumulating near $\zeta=0$, there are the ones tending to $\zeta=\infty$
as $N\to\infty$, which also develop a scaling behaviour. In this case, formula \eqref{asjhkjh13} 
is replaced by
\be\label{askdb213nvn1b2v3}
\bar{E}_j=-\re^{+\frac{2\pi\ri}{5}m}\lim_{N\to\infty\atop j-{\rm fixed}}
\bigg(\frac{N}{N_0}\bigg)^{2(1-\gamma/\pi)}\Big(\zeta_{\frac{3N}{10}-S^z-j} ^{({\tt n},m)}\Big)^{-1}\ .
\ee
Here  $\bar{E}_j$  are the energy levels of a certain Schr\"{o}dinger equation with monstrous potentials. 
For the Bethe state \eqref{asdjkh24b}  it has the 
form \eqref{sa903hjbdf32},\,\eqref{jssysys}  except that
 $\ell$ is replaced by 
\be
\bar{\ell}=-\frac{1}{2}+S^z-\frac{\pi}{\gamma}\,({\tt k}+{\tt w})\,,
\ee
 $E$ by $\bar{E}$,
the integer ${\tt L}$ by $\bar{\tt L}=\bar{\tt L}_{{\tt n}}$ and $\{z_j\}$ by the solution set $\{\bar{z}_j\}$.
The latter is specified by the integers  $\{\bar{{\tt n}}_j^\pm\}$ from \eqref{sanbdjhjhg2123BB}.

\medskip

It was already suggested that  the scaling limit of the eigenvalues of the $Q$-operators exists for a broader class of states
than the  low-energy ones. In fact, it contains all the
RG trajectories appearing in this paper. Among them are the gapped states discussed in Sec.\,\ref{sec6} 
and the 
states $\bm{\Psi}^{(i)}_N$ with $i=5,6,7$ from the previous section. For the last three states, the specific bulk energy in the $N\to\infty$ limit differs
from that of the ground state and therefore they must be excluded from the class of admissible states when taking the limit \eqref{ksajdhgj} of the Hamiltonian.
Nevertheless, for  the eigenvalues of the $Q$-operators corresponding to $\bm{\Psi}^{(i)}_N$,  it was confirmed  that
\be
\lim_{N\to\infty}A_\pm\Big(
\big(N/\tilde{N}_0\big)^{-2(1-\gamma/\pi)}E\Big)=D_\pm\big(E\big)\,,
\ee
where $D_\pm$, which are the same for all three states, are the spectral determinants of the 
Schr\"{o}dinger equation for the anharmonic oscillator \eqref{askdjhk12jh3hfksdf}. The identification of the parameters on the ODE side with
those of the spin chain remains as in \eqref{sak983hja}. However, the constant 
$\tilde{N}_0$ is different from $N_0$ \eqref{askbvn12bv3}, which occurs in the description of the scaling limit \eqref{asdkj12h3jh12}
applicable for the low-energy states.
\medskip

A final comment is in order here. It concerns
 the singlet vacuum state, whose Bethe roots are of the form \eqref{asbbvhg23vh4gf}.
The scaling behaviour of these roots, 
as  was mentioned at the beginning of the section, 
is described by the ODE \eqref{askdjhk12jh3hfksdf} with the  parameters identified as in \eqref{asnbbvnb423u}.
This scaling relation was extended in ref.\cite{Gehrmann:2024tue}   to the
inhomogeneous XXZ spin-$\frac{1}{2}$ chain with so-called softly broken ${\cal Z}_r$ symmetry 
for $\gamma\in\big(\frac{\pi}{r}\,A,\frac{\pi}{r}\,(A+1)\big)$  and any $A=0,1,\ldots,r-1$.
Along the way, 
informed by the cases considered in the works \cite{Kotousov:2021vih,Kotousov:2023zps,Kotousov:2025stk},
it was  erroneously claimed that the  vacuum is non-degenerate
for any $\gamma\in(0,\pi)$.   Although the  statement is incorrect in general, the discrepancy
has no effect on the results and conclusions  of ref.\cite{Gehrmann:2024tue}.

\section{Conclusion}
In this work, the  ${\cal Z}_r$-invariant
inhomogeneous XXZ spin-$\frac{1}{2}$ chain is investigated in two stages.
We first explore the ground-state sector of the finite periodic chain for various values of $r$ and
over the entire range  of the anisotropy parameter $\gamma\in(0,\pi)$.  
The analysis suggests the existence of multiple phases of the spin chain occurring in different domains of $\gamma$, including the possibility of phases 
with   spontaneously broken cyclic symmetry. 
By combining exact diagonalization of the Hamiltonian with the Bethe Ansatz, 
it is demonstrated that the ${\cal Z}_r$-invariant
inhomogeneous XXZ spin-$\frac{1}{2}$ chain 
possesses a phase with  broken  cyclic symmetry for $r=5$ and $\gamma\in(\frac{\pi}{5},\frac{2\pi}{5})$.
A  detailed study of the low-energy spectrum in this case is carried out in the second part of the work. 
As  expected for a one-dimensional quantum spin chain with   broken  discrete symmetry,
 the spectrum was found to contain   gapped modes. We also observed two branches  
of gapless excitations. Their presence indicates that the lattice system possesses a non-trivial scaling limit, where
among the states of the continuous  quantum field theory there are, at the very least, two types of massless excitations with different Fermi velocities.
Although our analysis  does not exclude the presence of other branches of excitations
that  contribute to the scaling limit, we expect the   resulting
field theory  to be scale-, but not conformally invariant. 
This could be consistent with the observed spontaneous breaking of the ${\cal Z}_5$ symmetry if the QFT 
space of states splits into five superselection sectors which are fully decoupled in the sense that no local   fields intertwine them.
To substantiate such speculations, one should carry out a  spectroscopy of the finite chain capturing a larger portion of the low-lying states
as well as a study of lattice correlation functions. 
Based on our experience, we believe  the use of AI tools could greatly improve the speed and efficiency of this analysis.

\medskip

The  ${\cal Z}_r$-invariant inhomogeneous XXZ spin-$\frac{1}{2}$ chain  is exactly solvable and
was analyzed using the
Bethe Ansatz approach.
Within the area of integrable lattice systems, the term ``exactly solved'' \cite{Baxter:1982zz} has been tacitly understood to mean that 
at least some   physical quantities of the model, such as the specific bulk energy
and  the dispersion relations for one-particle excitations, have been obtained in closed analytic form  in the thermodynamic limit.
For the system  at hand, however, the solutions to the Bethe Ansatz equations 
turn out to have a rather complicated structure, in general, even for the ground state. As such,
we were not able to meet this golden standard, and
the physically relevant quantities were mostly computed numerically.
Their analytical treatment seems to be a challenging problem, which would be interesting to pose
to  experts in exactly solvable models.

\section*{Acknowledgments}
The authors are grateful to Sascha Gehrmann for collaboration at the early stages of the project and to Vladimir Bazhanov
for sharing his valuable insights. They also acknowledge numerous useful discussions with  Gennady Chitov, Holger Frahm and Daria Shabetnik. 
\smallskip

\noindent
Part of this work was carried out during GK's visit to the NHETC at Rutgers University. 
He is grateful for the support and hospitality he received during the stay.
The research of GK is funded by the Deutsche Forschungsgemeinschaft (DFG, German Research Foundation), project number  566482125.
AR was supported by the U.S. Department of Energy, Office of Basic Energy Sciences, under Contract No. DE-SC0012704.
\medskip

\noindent
The  evaluation of the Hamiltonian densities from Appendix~A and the 
exact-diagonalization code were developed with the assistance of the AI models Claude  Opus 5.5 and Claude Fable 5.1 (Anthropic). 
All results were verified independently by the authors using numerical methods and the Bethe Ansatz, and the authors take full responsibility for the presented results.

\appendix

\section{Hamiltonian density for ${\cal Z}_r$-invariant spin chain}\label{app:exact}
This appendix describes how two different forms of the Hamiltonian density were obtained.
The computation is carried out
in a cyclotomic number field with rational coefficients, and floating point numbers enter only in the final checks.

\subsection*{Different  forms of Hamiltonian density}\label{app:local}
Following Sec.~6.3 of the work \cite{Bazhanov:2020new}, each  operator
\be
\mathbb{H}^{(\ell)}=
2\ri\,\zeta\partial_\zeta\log\Big(\mathbb{T}(-q^{-1}\zeta)\Big)\big|_{\zeta=\eta_\ell} \
-\bigg(\frac{2\ri  N}{r}\ \sum_{\ell'=1}^r\big(1-q^2\eta_{\ell'}/\eta_{\ell}\big)^{-1}\bigg)\ \hat{\mathsf{1}}
\,\qquad \quad (\,\ell=1,2,\ldots,r\,)
\ee
is a sum over translations by $r$ sites of a local
operator acting on $r+1$ consecutive sites:
\begin{equation}\label{eq:A:local}
\Hb^{(\ell)}=\sum_{m=0}^{\frac{N}{r}-1}\Kb^{m}\,\Hh^{(\ell)}\,\Kb^{-m}\qquad\qquad \big(\Kb=\Kh^{\,r}\big)
\end{equation}
with
\begin{equation}\label{eq:A:Hhat}
\begin{aligned}
\Hh^{(\ell)}&=\sum_{m=1}^{r}\Sh^{(\ell)}_m\,\Jh_{\ell+m,\ell+m-1}\bigl(\eta_\ell/\eta_{\ell+m-1}\bigr)\bigl(\Sh^{(\ell)}_m\bigr)^{-1}\,,
\qquad \Jh_{n+1,n}(\zeta)=2\rmi\,\zeta\,\partial_\zeta\log\Rc_{n+1,n}(\zeta)\,,\\[2pt]
\Sh^{(\ell)}_m&=\Rc_{\ell+r,\ell+r-1}\Bigl(\tfrac{\eta_\ell}{\eta_{\ell+r-1}}\Bigr)\cdots\Rc_{\ell+m+1,\ell+m}\Bigl(\tfrac{\eta_\ell}{\eta_{\ell+m}}\Bigr)\,,
\qquad \Sh^{(\ell)}_r=\hat{\mathsf{1}}\,.
\end{aligned}
\end{equation}
The above involves the braid form of the $R$-matrix \eqref{rmat},
 $\Rc_{n+1,n}(\zeta)=(q-q^{-1}\zeta)^{-1}\bm R_{n+1,n}(-\zeta)\,\bm P_{n+1,n}$,
where   $\bm P$ is the permutation operator.
For the $\mathcal Z_r$-invariant inhomogeneities \eqref{kas98jhsd} the arguments $\eta_\ell/\eta_{\ell+j}=\rme^{-\frac{2\pi {\rmi} }{r} j}$
do not depend on $\ell$, so that $\Hh^{(\ell)}=\Kh^{\ell-1}\,\Hh^{(1)}\,\Kh^{1-\ell}$ and $\Hb^{(\ell)}=\Kh^{\ell-1}\,\Hb^{(1)}\,\Kh^{1-\ell}$. Thus
it suffices to compute $\Hh^{(1)}$, a single operator acting on the sites $1,\dots,r+1$.

\medskip 
Expanded in the monomials $\mathcal O=\prod_i\sigma^{{\scriptscriptstyle\! A} _i}_i$, $A_i\in\{0,z,+,-\}$ ($\sigma^0=\hat{\mathsf{1}}$),
$\Hh^{(1)}$ involves, besides the identity and the terms containing from 2 to $(r+1)$ Pauli matrices, the single-site combination
$\frac{\rmi}{2}\, (\sigma^z_{r+1}-\sigma^z_1)=\hat{\Omega}-\Kb{\hat \Omega}\Kb^{-1}$ with $\hat{\Omega}=-\frac{\rmi}{2}\,\sigma^z_1$. Such a
total difference  cancels in the sum in \eqref{eq:A:local}. In this work we use the density
\begin{equation}\label{eq:A:cell}
\hat{\M}^{(1)}=\Hh^{(1)}-\tfrac{\rmi}{2}\bigl(\sigma^z_{r+1}-\sigma^z_1\bigr)\,,\qquad
\Hb^{(1)}=\sum_{m=0}^{\frac{N}{r}-1}\Kb^{m}\,\hat{\M}^{(1)}\,\Kb^{-m}\,,
\end{equation}
which appears  in eqs.\,\eqref{Helldef2}, \eqref{iisusau} and \eqref{sakj32ughfd}. It is uniquely determined by the matrix $\Hb^{(1)}$. 
Any other $\hat{\M}'$ with $\Hb^{(1)}=\sum_m\Kb^m\,\hat{\M}'\,\Kb^{-m}$ differs from $\hat{\M}^{(1)}$ by a total difference $\hat{\Omega}-\Kb{\hat \Omega}\Kb^{-1}$, and
$\hat{\M}^{(1)}$ is recovered by translating every monomial of $\hat{\M}'$ by a multiple of $r$ sites so that its leftmost non-trivial site
lies in the cell $\{1,\dots,r\}$. The total Hamiltonian $\Hb=\sum_\ell\Hb^{(\ell)}$ is in turn
a sum over one-site  translations,
\begin{equation}\label{eq:A:h}
\Hb=\sum_{i=0}^{N-1}\Kh^{i}\, \hat{\mathsf{H}} \,\Kh^{-i}\,,\qquad \hat{\mathsf{H}} =\mathrm{canon}_1\bigl(\hat{\M}^{(1)}\bigr)\,,
\end{equation}
where ``$\mathrm{canon}_1$'' translates every monomial so that its leftmost non-trivial site is site~1. 
The Hamiltonian density $\hat{\mathsf{H}}$ provides the most compact description of $\Hb$. It is used when applying the
diagonalization procedure described in 
Appendix~\ref{app:numerics} to
the Hamiltonian. Replacing  $\hat{\M}^{(1)}$  with $\hat{\mathsf{H}}$  is not permissible 
in formulae written for a single $\Hb^{(\ell)}$ or for the combinations $\Ht a$ \eqref{Helldef3}, since the passage from
$\hat{\M}^{(1)}$ to $\hat{\mathsf{H}}$ redistributes terms among the matrices  $\Hb^{(\ell)}$.

\subsection*{Overview of computation}\label{app:cyclotomic}
All quantities in \eqref{eq:A:Hhat} are matrices whose entries are rational functions of $q=\rme^{\rmi\gamma}$ with
coefficients in the cyclotomic field
\begin{equation}
\mathbb F=\Q(w)\,,\qquad w=\rme^{\frac{2\pi\rmi}{L}}\,,\qquad L=\mathrm{lcm}(2r,4)\,,
\end{equation}
which contains $\rmi\equiv\sqrt{-1}$, $\rme^{\frac{\rmi\pi}{r}}$ and the ratios $\eta_\ell/\eta_{\ell+j}$ ($L=12,8,20,12,28,16$ for $r=3,\dots,8$).
The field is represented as $\Q[w]/\Phi_L(w)$ with $\Phi_L$ being the $L$-th cyclotomic polynomial, i.e.,\ every number is a vector of
$\varphi(L)$ rational numbers, and all arithmetic (including the inversion needed for $\Rc^{-1}$) is exact. The entries of
$\Rc_{n+1,n}(\zeta)$ are Laurent polynomials in $q$ over $\mathbb F$ up to the scalar prefactor $(q-q^{-1}\zeta)^{-1}$; the
inverse $\Rc^{-1}$ and the logarithmic derivative $\Jh=2\rmi\zeta\,\Rc^{-1}\partial_\zeta\Rc$ are computed from the
adjugate, so that every operator is a polynomial matrix divided by a scalar denominator. For the arguments
$\zeta=\eta_\ell/\eta_{\ell+j}$ that occur, all scalar denominators are products of the factors
\begin{equation}
q^2-\zeta_k\,,\qquad \zeta_k=\rme^{\frac{2\pi\rmi }{r} k}=w^{\frac{L}{r}k }\,,\qquad k=0,\dots,r-1\,,
\end{equation}
which are kept as a multiset of exponents rather than multiplied out. The conjugations by the $\Rc$ factors in
$\Sh^{(\ell)}_m$ are performed monomial by monomial through a table of the $16$ conjugates
$\Rc\,\big(\sigma^{\scriptscriptstyle\! A}\otimes\sigma^{\scriptscriptstyle\! B}\big)\,\Rc^{-1}$ of the two-site monomials, so that each of the $r$ terms of
\eqref{eq:A:Hhat} is obtained as a dictionary $\{\mathcal O\mapsto\text{numerator polynomial}\}$ with a common
denominator. The $r$ terms are added, the single-site part \eqref{eq:A:cell} is removed, and common factors
$q^2-\zeta_k$ are cancelled by exact polynomial division.
\medskip

The result is converted to trigonometric form by factoring the numerators: $q^2-1=2\rmi q\sin(\gamma)$, $q^2+1=2q\cos(\gamma)$,
$(q^2-\zeta_k)(q^2-\zeta_{r-k})=q^2 d_k$ with
\begin{equation}
d_k=\kappa-2\cos\big(\tfrac{2\pi k}{r}\big)\,,\qquad
\kappa= 2\cos(2\gamma)\,,
\qquad k=1,\dots,M=\big[\tfrac{r-1}{2}\big] 
\end{equation}
and 
\be
\frac{\sin (r\gamma)}{\sin(\gamma)}=\begin{cases}
\prod_{k=1}^{M} d_k
& r-{\rm odd} 
\\[0.2cm]
2\cos(\gamma)\prod_{k=1}^{M} d_k& r-{\rm even} 
\end{cases}\ .
\ee
What remains
of the numerator after these factors are stripped is a palindromic polynomial in $q^2$, i.e., a polynomial in $\kappa=2\cos(2\gamma)$. Its
coefficients, after removal of the phase $\re^{\frac{\ri\pi}{r} s({\mathcal O})}$ (see below), lie in the real subfield $\mathbb F^+=\Q(w+w^{-1})$,
in which they are expressed in the basis $\big\{f_0=1,\ f_t=2\cos(2\pi t/L),\ t=1,\dots,\varphi(L)/2-1\big\}$ with rational
coordinates \big(for small $r$, $f_t$ reduce to $\sqrt3$ for $r=3,6$; $\sqrt2$ for $r=4$;
 $\sqrt5$ and $\sin(\frac\pi5)=\frac{1}{4}\sqrt{10-2\sqrt{5}}$ for $r=5$\big). Every coefficient of $\hat{\M}^{(1)}$
takes the form
\begin{equation}\label{eq:A:form}
\re^{\frac{\ri\pi}{r} s({\mathcal O})}\;c_{\mathcal O}\;\sin^{a}(\gamma)\,\cos^{b}(\gamma)\,\prod_{k=1}^{M} d_k^{-e_k}\,,
\qquad e_k\in\{0,1,2\}\,,\qquad c_{\mathcal O}\in\mathbb F^+\,,
\end{equation}
with a single number  $c_{\mathcal O}$ -- no polynomial in $\kappa$ -- for every monomial  $\mathcal O=\prod_i\sigma^{\scriptscriptstyle\! A_i}_i$ and every $r$ considered
($3\le r\le8$). The coefficients of $\hat{\mathsf{H} }$ take the same form \eqref{eq:A:form}, however,
$c_{\mathcal O}$  is replaced by a polynomial
$\sum_{k=0}^{M}c_k\kappa^k$ (of degree $0$ for the large majority of $c_{\cal O}$).  
The $\kappa$-dependence arises  from adding translates of monomials sitting at
different positions inside the cell. The integer $s({\mathcal O})$ is given by
\begin{equation}\label{eq:A:disp}
s({\mathcal O})=\sum_{i:\,\sigma^+_i\in\mathcal O} i-\sum_{i:\,\sigma^-_i\in\mathcal O}i\ .
\end{equation}
The phases $\re^{\frac{\ri\pi}{r} s({\mathcal O})}$ are removed by the site-dependent rotation
\eqref{jauaua}, $\hat{\mathsf V}=\prod_m\rme^{-\frac{\rmi\pi}{2r}m\sigma^z_m}$,  $\hat{\mathsf V}\sigma^\pm_m\hat{\mathsf V}^{-1}=\rme^{\mp\frac{\rmi\pi m}{r}}\sigma^\pm_m$,
after which all coefficients become real for real $\gamma$. Note that the rotation keeps the quasi-periodic boundary conditions, however, it shifts the twist parameter, 
$\mathtt k\to\mathtt k+\frac{N}{2r}$ \ mod $1$. The identity contributes $\frac r2\cot (r\gamma)$ per site. The  coefficients possess poles when
$\sin (r\gamma)=0$, i.e., at $\gamma=\frac{ A}{r}\,\pi$ ($A=1,2,\ldots,r-1$), where $q^2$ coincides with one of the ratios $\eta_\ell/\eta_{\ell+j}$ and the density 
$\Hh^{(\ell)}$ \eqref{eq:A:Hhat} is singular (the operators $\lim_{\gamma\to A\pi/r}\sin^2(r\gamma)\,\Hb$ are not diagonalizable and their Jordan decomposition contains non-trivial
Jordan blocks).
\medskip

The density  $\hat{\mathsf{H}}$ is built from  $37$, $98$, $355$, $898$, $3249$, $8172$ monomials,  while $\hat{\M}^{(1)}$ from
$54$, $126$, $537$, $1239$, $4908$, $11388$ monomials for $r=3,\dots,8$. For all $r$, the monomials
with an even (odd) number $n_z({\cal O})$ of $\sigma^z$ factors form Hermitian (anti-Hermitian) combinations, $c_{\mathcal O^{\dag}}=(-1)^{n_z({\cal O})}c_{\mathcal O}$. Also,
  $\hat{\mathsf{\M}}^{(1)}$ is symmetric under the reflection
${\tt P} : i\to r+2-i$ with $i=1,2,\ldots,r+1$, $c_{\mathcal O^{\tt P}}=c_{\mathcal O}$, $s({\mathcal O^{\tt P}})=-s({\mathcal O})$, in agreement with the
$\mathcal{CP}$ invariance \eqref{ask7asdasd832uhj}.

\subsection*{Case $r=5$\label{AppA}}

Here we present the explicit form of the coefficients $x_{\cal O}$ entering into formula \eqref{askj23b}  from the main body of the text  in the case $r=5$,
i.e.,
\begin{equation}\label{mn23bbvfdfasd}
\hat{\mathsf{V}}\, {\hat {\mathsf{M}}}^{(1)}\, \hat{\mathsf{V}}^{-1}=\frac52\cot(5\gamma)\, \hat{\mathsf{1}}+\frac{5\sin(\gamma)}{\sin^2(5\gamma)}\ \sum_{\cal O}x_{\cal O}\,
\bigl({\cal O}+(-1)^{n_z(\cal O)}{\cal O}^{\rm T}\bigr)
\end{equation}
with $\hat{\mathsf{V}} =\prod_{m=1}^N\mathrm \re^{-\frac{\mathrm i\pi}{10}m\sigma^z_m}$. 
The summation is carried out over 537 monomials
built from  $\{\hat{\mathsf{1}},\sigma^z_i,\sigma^\pm_i\}$ with  $i\in \{1,2,\ldots,r+1\}$:
45 two-spin, 120 three-spin, 180 four-spin, 144 five-spin and 48 six-spin terms.
Translating each term so that the leftmost site is $1$ and
adding up gives the density $\hat{\mathsf{H}}$ with 355 monomials. 
The coefficients $x_{\cal O}$ are functions of the anisotropy parameter of the following form:
\begin{equation}
x_{\cal O}(\gamma)=x\;s^{j}\,c^{m}\,d_1^{\,n_1}\,d_2^{\,n_2}\,,
\end{equation}
where
\begin{equation}
s=\sin(\gamma)\,,\qquad c=\cos(\gamma)\,,\qquad d_k=-4\sin\Bigl(\gamma+\frac{k\pi}5\Bigr)\sin\Bigl(\gamma-\frac{k\pi}5\Bigr)
\end{equation}
and $j\in\{0,\dots,6\}$, $m\in\{0,\dots,4\}$, $n_1,n_2\in\{0,1,2\}$, with $j= n_z({\cal O})\bmod 2$ as in \eqref{hsaysat}.
The $\gamma$-independent number $x$ lies in the field $\mathbb Q(\sqrt5)$ for the
Hermitian terms (even $n_z$) and in $\mathbb Q(\sqrt5)\sin(\frac\pi5)=\mathrm{span}_{\mathbb Q}\{\varsigma_1,\varsigma_2\}$  with
\begin{equation}
\varsigma_1=\sin\Bigl(\frac\pi5\Bigr)=\sqrt{\frac{5-\sqrt5}8}\,,\qquad
\varsigma_2=\sin\Bigl(\frac{2\pi}5\Bigr)=\sqrt{\frac{5+\sqrt5}8}
\end{equation}
for the
anti-Hermitian ones (odd $n_z$).
The powers $(n_1,n_2)$ take the values $(0,0)$ for 432 monomials, $(1,0)$ for 72, $(1,1)$ for 24, $(1,2)$ for 6 and $(2,0)$ for 3 (so that
$d_2$ never occurs without $d_1$), and the six-spin monomials all have $j=4$, $(n_1,n_2)=(0,0)$.
The complete density follows from the data presented in Tabs.~\ref{tab:kd02}-\ref{tab:kd30}. The latter are grouped
by the number of $\sigma^+\sigma^-$ pairs and of $\sigma^z$'s. In every table the entry $x_{\cal O}$ is the coefficient
of ${\cal O}+(-1)^{n_z({\cal O})}{\cal O}^{\rm T}$ in  \eqref{mn23bbvfdfasd}.

\bigskip
\begin{table}[h!]\centering
\begin{tabular}{|l|l||l|l|}\hline
$\mathcal O$ & $x_{\mathcal O}$ & $\mathcal O$ & $x_{\mathcal O}$ \\ \hline
$\sigma^z_{1}\sigma^z_{2}$ & $\tfrac{1}{5}\,s^{2}cd_1d_2^{2}$ & $\sigma^z_{2}\sigma^z_{6}$ & $\tfrac{1}{2}(5 + \sqrt{5})\,s^{2}c$ \\
$\sigma^z_{1}\sigma^z_{3}$ & $\tfrac{1}{10}(5 - \sqrt{5})\,s^{2}cd_1d_2$ & $\sigma^z_{3}\sigma^z_{4}$ & $-\tfrac{4}{5}\,s^{4}cd_1^{2}$ \\
$\sigma^z_{1}\sigma^z_{4}$ & $s^{2}cd_1$ & $\sigma^z_{3}\sigma^z_{5}$ & $-\tfrac{2}{5}(5 + \sqrt{5})\,s^{4}cd_1$ \\
$\sigma^z_{1}\sigma^z_{5}$ & $\tfrac{1}{2}(5 + \sqrt{5})\,s^{2}c$ & $\sigma^z_{3}\sigma^z_{6}$ & $s^{2}cd_1$ \\
$\sigma^z_{1}\sigma^z_{6}$ & $-\tfrac{5}{4}\,c$ & $\sigma^z_{4}\sigma^z_{5}$ & $-\tfrac{4}{5}\,s^{4}cd_1d_2$ \\
$\sigma^z_{2}\sigma^z_{3}$ & $-\tfrac{4}{5}\,s^{4}cd_1d_2$ & $\sigma^z_{4}\sigma^z_{6}$ & $\tfrac{1}{10}(5 - \sqrt{5})\,s^{2}cd_1d_2$ \\
$\sigma^z_{2}\sigma^z_{4}$ & $-\tfrac{2}{5}(5 + \sqrt{5})\,s^{4}cd_1$ & $\sigma^z_{5}\sigma^z_{6}$ & $\tfrac{1}{5}\,s^{2}cd_1d_2^{2}$ \\
$\sigma^z_{2}\sigma^z_{5}$ & $-2(3 + \sqrt{5})\,s^{4}c$ &  &  \\
\hline\end{tabular}
\caption{\small Diagonal terms ($\mathcal O^{\rm T}=\mathcal O$); each entry stands for $x_{\mathcal O}(\mathcal O+\mathcal O^{\rm T})=2x_{\mathcal O}\,\mathcal O$.}\label{tab:kd02}
\end{table}

\begin{table}[h!]\centering
\begin{tabular}{|l|l||l|l|}\hline
$\mathcal O$ & $x_{\mathcal O}$ & $\mathcal O$ & $x_{\mathcal O}$ \\ \hline
$\sigma^+_{1}\sigma^-_{2}$ & $\tfrac{1}{5}(1 + \sqrt{5})\,s^{2}d_1d_2^{2}$ & $\sigma^+_{2}\sigma^-_{6}$ & $-(5 + 3\sqrt{5})\,s^{2}c^{3}$ \\
$\sigma^+_{1}\sigma^-_{3}$ & $-\tfrac{1}{5}(5 - 3\sqrt{5})\,s^{2}cd_1d_2$ & $\sigma^+_{3}\sigma^-_{4}$ & $\tfrac{2}{5}(3 - \sqrt{5})\,s^{4}d_1^{2}$ \\
$\sigma^+_{1}\sigma^-_{4}$ & $(1 - \sqrt{5})\,s^{2}c^{2}d_1$ & $\sigma^+_{3}\sigma^-_{5}$ & $\tfrac{2}{5}(5 + \sqrt{5})\,s^{4}cd_1$ \\
$\sigma^+_{1}\sigma^-_{5}$ & $-(5 + 3\sqrt{5})\,s^{2}c^{3}$ & $\sigma^+_{3}\sigma^-_{6}$ & $(1 - \sqrt{5})\,s^{2}c^{2}d_1$ \\
$\sigma^+_{1}\sigma^-_{6}$ & $5\,c^{4}$ & $\sigma^+_{4}\sigma^-_{5}$ & $-\tfrac{4}{5}\,s^{4}d_1d_2$ \\
$\sigma^+_{2}\sigma^-_{3}$ & $-\tfrac{4}{5}\,s^{4}d_1d_2$ & $\sigma^+_{4}\sigma^-_{6}$ & $-\tfrac{1}{5}(5 - 3\sqrt{5})\,s^{2}cd_1d_2$ \\
$\sigma^+_{2}\sigma^-_{4}$ & $\tfrac{2}{5}(5 + \sqrt{5})\,s^{4}cd_1$ & $\sigma^+_{5}\sigma^-_{6}$ & $\tfrac{1}{5}(1 + \sqrt{5})\,s^{2}d_1d_2^{2}$ \\
$\sigma^+_{2}\sigma^-_{5}$ & $2(7 + 3\sqrt{5})\,s^{4}c^{2}$ &  &  \\
\hline\end{tabular}
\caption{\small Terms with one $\sigma^+\sigma^-$ pair and zero $\sigma^z$'s (2-spin interactions); each entry stands for $x_{\mathcal O}\bigl(\mathcal O+\mathcal O^{\rm T}\bigr)$.}\label{tab:kd10}
\end{table}

\begin{table}[h!]\centering
\begin{tabular}{|l|l||l|l|}\hline
$\mathcal O$ & $x_{\mathcal O}$ & $\mathcal O$ & $x_{\mathcal O}$ \\ \hline
$\sigma^+_{1}\sigma^-_{2}\sigma^z_{3}$ & $\tfrac{16}{5}\varsigma_1\,s^{3}cd_1d_2$ & $\sigma^+_{2}\sigma^-_{3}\sigma^z_{4}$ & $-\tfrac{32}{5}(\varsigma_1 + \varsigma_2)\,s^{5}cd_1$ \\
$\sigma^+_{1}\sigma^z_{2}\sigma^-_{3}$ & $-\tfrac{4}{5}\varsigma_1\,s^{3}d_1d_2$ & $\sigma^+_{2}\sigma^z_{3}\sigma^-_{4}$ & $-\tfrac{8}{5}\varsigma_1\,s^{5}d_1$ \\
$\sigma^z_{1}\sigma^+_{2}\sigma^-_{3}$ & $-\tfrac{8}{5}(\varsigma_1 - \varsigma_2)\,s^{3}cd_1d_2$ & $\sigma^z_{2}\sigma^+_{3}\sigma^-_{4}$ & $\tfrac{32}{5}\varsigma_1\,s^{5}cd_1$ \\
$\sigma^+_{1}\sigma^-_{3}\sigma^z_{4}$ & $-\tfrac{16}{5}(\varsigma_1 - 2\varsigma_2)\,s^{3}c^{2}d_1$ & $\sigma^+_{2}\sigma^-_{4}\sigma^z_{5}$ & $-\tfrac{32}{5}(3\varsigma_1 + 4\varsigma_2)\,s^{5}c^{2}$ \\
$\sigma^+_{1}\sigma^z_{3}\sigma^-_{4}$ & $-\tfrac{4}{5}(4\varsigma_1 - 3\varsigma_2)\,s^{3}cd_1$ & $\sigma^+_{2}\sigma^z_{4}\sigma^-_{5}$ & $\tfrac{8}{5}(3\varsigma_1 + 4\varsigma_2)\,s^{5}c$ \\
$\sigma^+_{1}\sigma^-_{2}\sigma^z_{4}$ & $\tfrac{16}{5}(2\varsigma_1 + \varsigma_2)\,s^{3}cd_1$ & $\sigma^+_{2}\sigma^-_{3}\sigma^z_{5}$ & $-\tfrac{32}{5}(3\varsigma_1 + 4\varsigma_2)\,s^{5}c$ \\
$\sigma^+_{1}\sigma^z_{2}\sigma^-_{4}$ & $\tfrac{4}{5}(2\varsigma_1 + \varsigma_2)\,s^{3}cd_1$ & $\sigma^+_{2}\sigma^z_{3}\sigma^-_{5}$ & $-\tfrac{8}{5}(3\varsigma_1 + 4\varsigma_2)\,s^{5}c$ \\
$\sigma^z_{1}\sigma^+_{3}\sigma^-_{4}$ & $-\tfrac{8}{5}(3\varsigma_1 - \varsigma_2)\,s^{3}cd_1$ & $\sigma^z_{2}\sigma^+_{4}\sigma^-_{5}$ & $\tfrac{32}{5}(3\varsigma_1 + 4\varsigma_2)\,s^{5}c$ \\
$\sigma^z_{1}\sigma^+_{2}\sigma^-_{4}$ & $\tfrac{8}{5}(\varsigma_1 - 2\varsigma_2)\,s^{3}c^{2}d_1$ & $\sigma^z_{2}\sigma^+_{3}\sigma^-_{5}$ & $\tfrac{32}{5}(3\varsigma_1 + 4\varsigma_2)\,s^{5}c^{2}$ \\
$\sigma^+_{1}\sigma^-_{4}\sigma^z_{5}$ & $16\varsigma_2\,s^{3}c^{3}$ & $\sigma^+_{2}\sigma^-_{5}\sigma^z_{6}$ & $8(\varsigma_1 + 2\varsigma_2)\,s^{3}c^{3}$ \\
$\sigma^+_{1}\sigma^z_{4}\sigma^-_{5}$ & $-4\varsigma_2\,s^{3}c^{2}$ & $\sigma^+_{2}\sigma^z_{5}\sigma^-_{6}$ & $-4(2\varsigma_1 + 3\varsigma_2)\,s^{3}c^{2}$ \\
$\sigma^+_{1}\sigma^-_{3}\sigma^z_{5}$ & $16\varsigma_2\,s^{3}c^{2}$ & $\sigma^+_{2}\sigma^-_{4}\sigma^z_{6}$ & $8(\varsigma_1 + \varsigma_2)\,s^{3}c^{2}$ \\
$\sigma^+_{1}\sigma^z_{3}\sigma^-_{5}$ & $4\varsigma_2\,s^{3}c^{2}$ & $\sigma^+_{2}\sigma^z_{4}\sigma^-_{6}$ & $-4\varsigma_2\,s^{3}c^{2}$ \\
$\sigma^+_{1}\sigma^-_{2}\sigma^z_{5}$ & $16(\varsigma_1 + \varsigma_2)\,s^{3}c$ & $\sigma^+_{2}\sigma^-_{3}\sigma^z_{6}$ & $8(\varsigma_1 + \varsigma_2)\,s^{3}c$ \\
$\sigma^+_{1}\sigma^z_{2}\sigma^-_{5}$ & $4(2\varsigma_1 + 3\varsigma_2)\,s^{3}c^{2}$ & $\sigma^+_{2}\sigma^z_{3}\sigma^-_{6}$ & $4\varsigma_2\,s^{3}c^{2}$ \\
$\sigma^z_{1}\sigma^+_{4}\sigma^-_{5}$ & $-8(\varsigma_1 + \varsigma_2)\,s^{3}c$ & $\sigma^z_{2}\sigma^+_{5}\sigma^-_{6}$ & $-16(\varsigma_1 + \varsigma_2)\,s^{3}c$ \\
$\sigma^z_{1}\sigma^+_{3}\sigma^-_{5}$ & $-8(\varsigma_1 + \varsigma_2)\,s^{3}c^{2}$ & $\sigma^z_{2}\sigma^+_{4}\sigma^-_{6}$ & $-16\varsigma_2\,s^{3}c^{2}$ \\
$\sigma^z_{1}\sigma^+_{2}\sigma^-_{5}$ & $-8(\varsigma_1 + 2\varsigma_2)\,s^{3}c^{3}$ & $\sigma^z_{2}\sigma^+_{3}\sigma^-_{6}$ & $-16\varsigma_2\,s^{3}c^{3}$ \\
$\sigma^+_{1}\sigma^-_{5}\sigma^z_{6}$ & $-4(2\varsigma_1 + \varsigma_2)\,sc^{4}$ & $\sigma^+_{3}\sigma^-_{4}\sigma^z_{5}$ & $-\tfrac{32}{5}\varsigma_1\,s^{5}cd_1$ \\
$\sigma^+_{1}\sigma^z_{5}\sigma^-_{6}$ & $2(\varsigma_1 + 3\varsigma_2)\,sc^{3}$ & $\sigma^+_{3}\sigma^z_{4}\sigma^-_{5}$ & $\tfrac{8}{5}\varsigma_1\,s^{5}d_1$ \\
$\sigma^+_{1}\sigma^-_{4}\sigma^z_{6}$ & $4(\varsigma_1 - 2\varsigma_2)\,sc^{3}$ & $\sigma^z_{3}\sigma^+_{4}\sigma^-_{5}$ & $\tfrac{32}{5}(\varsigma_1 + \varsigma_2)\,s^{5}cd_1$ \\
$\sigma^+_{1}\sigma^z_{4}\sigma^-_{6}$ & $2(3\varsigma_1 - \varsigma_2)\,sc^{3}$ & $\sigma^+_{3}\sigma^-_{5}\sigma^z_{6}$ & $-\tfrac{8}{5}(\varsigma_1 - 2\varsigma_2)\,s^{3}c^{2}d_1$ \\
$\sigma^+_{1}\sigma^-_{3}\sigma^z_{6}$ & $4(\varsigma_1 - 2\varsigma_2)\,sc^{2}$ & $\sigma^+_{3}\sigma^z_{5}\sigma^-_{6}$ & $-\tfrac{4}{5}(2\varsigma_1 + \varsigma_2)\,s^{3}cd_1$ \\
$\sigma^+_{1}\sigma^z_{3}\sigma^-_{6}$ & $-2(3\varsigma_1 - \varsigma_2)\,sc^{3}$ & $\sigma^+_{3}\sigma^-_{4}\sigma^z_{6}$ & $\tfrac{8}{5}(3\varsigma_1 - \varsigma_2)\,s^{3}cd_1$ \\
$\sigma^+_{1}\sigma^-_{2}\sigma^z_{6}$ & $-4(2\varsigma_1 + \varsigma_2)\,sc$ & $\sigma^+_{3}\sigma^z_{4}\sigma^-_{6}$ & $\tfrac{4}{5}(4\varsigma_1 - 3\varsigma_2)\,s^{3}cd_1$ \\
$\sigma^+_{1}\sigma^z_{2}\sigma^-_{6}$ & $-2(\varsigma_1 + 3\varsigma_2)\,sc^{3}$ & $\sigma^z_{3}\sigma^+_{5}\sigma^-_{6}$ & $-\tfrac{16}{5}(2\varsigma_1 + \varsigma_2)\,s^{3}cd_1$ \\
$\sigma^z_{1}\sigma^+_{5}\sigma^-_{6}$ & $4(2\varsigma_1 + \varsigma_2)\,sc$ & $\sigma^z_{3}\sigma^+_{4}\sigma^-_{6}$ & $\tfrac{16}{5}(\varsigma_1 - 2\varsigma_2)\,s^{3}c^{2}d_1$ \\
$\sigma^z_{1}\sigma^+_{4}\sigma^-_{6}$ & $-4(\varsigma_1 - 2\varsigma_2)\,sc^{2}$ & $\sigma^+_{4}\sigma^-_{5}\sigma^z_{6}$ & $\tfrac{8}{5}(\varsigma_1 - \varsigma_2)\,s^{3}cd_1d_2$ \\
$\sigma^z_{1}\sigma^+_{3}\sigma^-_{6}$ & $-4(\varsigma_1 - 2\varsigma_2)\,sc^{3}$ & $\sigma^+_{4}\sigma^z_{5}\sigma^-_{6}$ & $\tfrac{4}{5}\varsigma_1\,s^{3}d_1d_2$ \\
$\sigma^z_{1}\sigma^+_{2}\sigma^-_{6}$ & $4(2\varsigma_1 + \varsigma_2)\,sc^{4}$ & $\sigma^z_{4}\sigma^+_{5}\sigma^-_{6}$ & $-\tfrac{16}{5}\varsigma_1\,s^{3}cd_1d_2$ \\
\hline\end{tabular}
\caption{\small Terms with one $\sigma^+\sigma^-$ pair and one $\sigma^z$ (3-spin interactions); each entry stands for $x_{\mathcal O}\bigl(\mathcal O-\mathcal O^{\rm T}\bigr)$.}\label{tab:kd11}
\end{table}

\begin{table}[h!]\centering
\begin{tabular}{|l|l||l|l|}\hline
$\mathcal O$ & $x_{\mathcal O}$ & $\mathcal O$ & $x_{\mathcal O}$ \\ \hline
$\sigma^+_{1}\sigma^z_{2}\sigma^-_{3}\sigma^z_{4}$ & $-\tfrac{4}{5}(5 + \sqrt{5})\,s^{4}cd_1$ & $\sigma^z_{1}\sigma^+_{3}\sigma^-_{5}\sigma^z_{6}$ & $-4\sqrt{5}\,s^{2}c^{3}$ \\
$\sigma^+_{1}\sigma^z_{2}\sigma^z_{3}\sigma^-_{4}$ & $-\tfrac{1}{5}(5 - \sqrt{5})\,s^{4}d_1$ & $\sigma^z_{1}\sigma^+_{3}\sigma^z_{5}\sigma^-_{6}$ & $(5 + \sqrt{5})\,s^{2}c^{2}$ \\
$\sigma^z_{1}\sigma^+_{2}\sigma^-_{3}\sigma^z_{4}$ & $\tfrac{16}{5}\sqrt{5}\,s^{4}c^{2}d_1$ & $\sigma^z_{1}\sigma^+_{3}\sigma^-_{4}\sigma^z_{6}$ & $-2(5 - \sqrt{5})\,s^{2}c^{2}$ \\
$\sigma^z_{1}\sigma^+_{2}\sigma^z_{3}\sigma^-_{4}$ & $-\tfrac{2}{5}(5 - 3\sqrt{5})\,s^{4}cd_1$ & $\sigma^z_{1}\sigma^+_{3}\sigma^z_{4}\sigma^-_{6}$ & $-(5 - 3\sqrt{5})\,s^{2}c^{2}$ \\
$\sigma^+_{1}\sigma^z_{3}\sigma^-_{4}\sigma^z_{5}$ & $4(1 - \sqrt{5})\,s^{4}c^{2}$ & $\sigma^z_{1}\sigma^+_{2}\sigma^-_{5}\sigma^z_{6}$ & $-2(5 + \sqrt{5})\,s^{2}c^{4}$ \\
$\sigma^+_{1}\sigma^z_{3}\sigma^z_{4}\sigma^-_{5}$ & $-(1 - \sqrt{5})\,s^{4}c$ & $\sigma^z_{1}\sigma^+_{2}\sigma^z_{5}\sigma^-_{6}$ & $(5 + 3\sqrt{5})\,s^{2}c^{3}$ \\
$\sigma^+_{1}\sigma^z_{2}\sigma^-_{4}\sigma^z_{5}$ & $-4(3 + \sqrt{5})\,s^{4}c^{2}$ & $\sigma^z_{1}\sigma^+_{2}\sigma^-_{4}\sigma^z_{6}$ & $-4\sqrt{5}\,s^{2}c^{3}$ \\
$\sigma^+_{1}\sigma^z_{2}\sigma^z_{4}\sigma^-_{5}$ & $(3 + \sqrt{5})\,s^{4}c$ & $\sigma^z_{1}\sigma^+_{2}\sigma^z_{4}\sigma^-_{6}$ & $(5 - \sqrt{5})\,s^{2}c^{3}$ \\
$\sigma^+_{1}\sigma^z_{2}\sigma^-_{3}\sigma^z_{5}$ & $-4(3 + \sqrt{5})\,s^{4}c$ & $\sigma^z_{1}\sigma^+_{2}\sigma^-_{3}\sigma^z_{6}$ & $-4\sqrt{5}\,s^{2}c^{2}$ \\
$\sigma^+_{1}\sigma^z_{2}\sigma^z_{3}\sigma^-_{5}$ & $-(3 + \sqrt{5})\,s^{4}c$ & $\sigma^z_{1}\sigma^+_{2}\sigma^z_{3}\sigma^-_{6}$ & $-(5 - \sqrt{5})\,s^{2}c^{3}$ \\
$\sigma^z_{1}\sigma^+_{3}\sigma^-_{4}\sigma^z_{5}$ & $16\,s^{4}c^{2}$ & $\sigma^+_{2}\sigma^z_{3}\sigma^-_{4}\sigma^z_{5}$ & $\tfrac{8}{5}(5 + \sqrt{5})\,s^{6}c$ \\
$\sigma^z_{1}\sigma^+_{3}\sigma^z_{4}\sigma^-_{5}$ & $-4\,s^{4}c$ & $\sigma^+_{2}\sigma^z_{3}\sigma^z_{4}\sigma^-_{5}$ & $-\tfrac{2}{5}(5 + \sqrt{5})\,s^{6}$ \\
$\sigma^z_{1}\sigma^+_{2}\sigma^-_{4}\sigma^z_{5}$ & $8(1 + \sqrt{5})\,s^{4}c^{3}$ & $\sigma^z_{2}\sigma^+_{3}\sigma^-_{4}\sigma^z_{5}$ & $-\tfrac{32}{5}(5 + \sqrt{5})\,s^{6}c^{2}$ \\
$\sigma^z_{1}\sigma^+_{2}\sigma^z_{4}\sigma^-_{5}$ & $-2(1 + \sqrt{5})\,s^{4}c^{2}$ & $\sigma^z_{2}\sigma^+_{3}\sigma^z_{4}\sigma^-_{5}$ & $\tfrac{8}{5}(5 + \sqrt{5})\,s^{6}c$ \\
$\sigma^z_{1}\sigma^+_{2}\sigma^-_{3}\sigma^z_{5}$ & $8(1 + \sqrt{5})\,s^{4}c^{2}$ & $\sigma^+_{2}\sigma^z_{4}\sigma^-_{5}\sigma^z_{6}$ & $2(1 + \sqrt{5})\,s^{4}c^{2}$ \\
$\sigma^z_{1}\sigma^+_{2}\sigma^z_{3}\sigma^-_{5}$ & $2(1 + \sqrt{5})\,s^{4}c^{2}$ & $\sigma^+_{2}\sigma^z_{4}\sigma^z_{5}\sigma^-_{6}$ & $-(3 + \sqrt{5})\,s^{4}c$ \\
$\sigma^+_{1}\sigma^z_{4}\sigma^-_{5}\sigma^z_{6}$ & $-(5 - \sqrt{5})\,s^{2}c^{3}$ & $\sigma^+_{2}\sigma^z_{3}\sigma^-_{5}\sigma^z_{6}$ & $-2(1 + \sqrt{5})\,s^{4}c^{2}$ \\
$\sigma^+_{1}\sigma^z_{4}\sigma^z_{5}\sigma^-_{6}$ & $\sqrt{5}\,s^{2}c^{2}$ & $\sigma^+_{2}\sigma^z_{3}\sigma^z_{5}\sigma^-_{6}$ & $(3 + \sqrt{5})\,s^{4}c$ \\
$\sigma^+_{1}\sigma^z_{3}\sigma^-_{5}\sigma^z_{6}$ & $(5 - \sqrt{5})\,s^{2}c^{3}$ & $\sigma^+_{2}\sigma^z_{3}\sigma^-_{4}\sigma^z_{6}$ & $-4\,s^{4}c$ \\
$\sigma^+_{1}\sigma^z_{3}\sigma^z_{5}\sigma^-_{6}$ & $-\sqrt{5}\,s^{2}c^{2}$ & $\sigma^+_{2}\sigma^z_{3}\sigma^z_{4}\sigma^-_{6}$ & $-(1 - \sqrt{5})\,s^{4}c$ \\
$\sigma^+_{1}\sigma^z_{3}\sigma^-_{4}\sigma^z_{6}$ & $-(5 - 3\sqrt{5})\,s^{2}c^{2}$ & $\sigma^z_{2}\sigma^+_{4}\sigma^-_{5}\sigma^z_{6}$ & $8(1 + \sqrt{5})\,s^{4}c^{2}$ \\
$\sigma^+_{1}\sigma^z_{3}\sigma^z_{4}\sigma^-_{6}$ & $-(5 - 2\sqrt{5})\,s^{2}c^{2}$ & $\sigma^z_{2}\sigma^+_{4}\sigma^z_{5}\sigma^-_{6}$ & $-4(3 + \sqrt{5})\,s^{4}c$ \\
$\sigma^+_{1}\sigma^z_{2}\sigma^-_{5}\sigma^z_{6}$ & $(5 + 3\sqrt{5})\,s^{2}c^{3}$ & $\sigma^z_{2}\sigma^+_{3}\sigma^-_{5}\sigma^z_{6}$ & $8(1 + \sqrt{5})\,s^{4}c^{3}$ \\
$\sigma^+_{1}\sigma^z_{2}\sigma^z_{5}\sigma^-_{6}$ & $-(5 + 2\sqrt{5})\,s^{2}c^{2}$ & $\sigma^z_{2}\sigma^+_{3}\sigma^z_{5}\sigma^-_{6}$ & $-4(3 + \sqrt{5})\,s^{4}c^{2}$ \\
$\sigma^+_{1}\sigma^z_{2}\sigma^-_{4}\sigma^z_{6}$ & $(5 + \sqrt{5})\,s^{2}c^{2}$ & $\sigma^z_{2}\sigma^+_{3}\sigma^-_{4}\sigma^z_{6}$ & $16\,s^{4}c^{2}$ \\
$\sigma^+_{1}\sigma^z_{2}\sigma^z_{4}\sigma^-_{6}$ & $-\sqrt{5}\,s^{2}c^{2}$ & $\sigma^z_{2}\sigma^+_{3}\sigma^z_{4}\sigma^-_{6}$ & $4(1 - \sqrt{5})\,s^{4}c^{2}$ \\
$\sigma^+_{1}\sigma^z_{2}\sigma^-_{3}\sigma^z_{6}$ & $(5 + \sqrt{5})\,s^{2}c$ & $\sigma^+_{3}\sigma^z_{4}\sigma^-_{5}\sigma^z_{6}$ & $-\tfrac{2}{5}(5 - 3\sqrt{5})\,s^{4}cd_1$ \\
$\sigma^+_{1}\sigma^z_{2}\sigma^z_{3}\sigma^-_{6}$ & $\sqrt{5}\,s^{2}c^{2}$ & $\sigma^+_{3}\sigma^z_{4}\sigma^z_{5}\sigma^-_{6}$ & $-\tfrac{1}{5}(5 - \sqrt{5})\,s^{4}d_1$ \\
$\sigma^z_{1}\sigma^+_{4}\sigma^-_{5}\sigma^z_{6}$ & $-4\sqrt{5}\,s^{2}c^{2}$ & $\sigma^z_{3}\sigma^+_{4}\sigma^-_{5}\sigma^z_{6}$ & $\tfrac{16}{5}\sqrt{5}\,s^{4}c^{2}d_1$ \\
$\sigma^z_{1}\sigma^+_{4}\sigma^z_{5}\sigma^-_{6}$ & $(5 + \sqrt{5})\,s^{2}c$ & $\sigma^z_{3}\sigma^+_{4}\sigma^z_{5}\sigma^-_{6}$ & $-\tfrac{4}{5}(5 + \sqrt{5})\,s^{4}cd_1$ \\
\hline\end{tabular}
\caption{\small Terms with one $\sigma^+\sigma^-$ pair and two $\sigma^z$'s (4-spin interactions); each entry stands for $x_{\mathcal O}\bigl(\mathcal O+\mathcal O^{\rm T}\bigr)$.}\label{tab:kd12}
\end{table}

\begin{table}[h!]\centering
\begin{tabular}{|l|l||l|l|}\hline
$\mathcal O$ & $x_{\mathcal O}$ & $\mathcal O$ & $x_{\mathcal O}$ \\ \hline
$\sigma^+_{1}\sigma^z_{2}\sigma^z_{3}\sigma^-_{4}\sigma^z_{5}$ & $\tfrac{16}{5}(2\varsigma_1 + \varsigma_2)\,s^{5}c$ & $\sigma^z_{1}\sigma^+_{3}\sigma^z_{4}\sigma^-_{5}\sigma^z_{6}$ & $8(\varsigma_1 - \varsigma_2)\,s^{3}c^{2}$ \\
$\sigma^+_{1}\sigma^z_{2}\sigma^z_{3}\sigma^z_{4}\sigma^-_{5}$ & $-\tfrac{4}{5}(2\varsigma_1 + \varsigma_2)\,s^{5}$ & $\sigma^z_{1}\sigma^+_{3}\sigma^z_{4}\sigma^z_{5}\sigma^-_{6}$ & $4\varsigma_1\,s^{3}c$ \\
$\sigma^z_{1}\sigma^+_{2}\sigma^z_{3}\sigma^-_{4}\sigma^z_{5}$ & $\tfrac{32}{5}(\varsigma_1 - 2\varsigma_2)\,s^{5}c^{2}$ & $\sigma^z_{1}\sigma^+_{2}\sigma^z_{4}\sigma^-_{5}\sigma^z_{6}$ & $-8\varsigma_1\,s^{3}c^{3}$ \\
$\sigma^z_{1}\sigma^+_{2}\sigma^z_{3}\sigma^z_{4}\sigma^-_{5}$ & $-\tfrac{8}{5}(\varsigma_1 - 2\varsigma_2)\,s^{5}c$ & $\sigma^z_{1}\sigma^+_{2}\sigma^z_{4}\sigma^z_{5}\sigma^-_{6}$ & $4\varsigma_2\,s^{3}c^{2}$ \\
$\sigma^+_{1}\sigma^z_{3}\sigma^z_{4}\sigma^-_{5}\sigma^z_{6}$ & $4(2\varsigma_1 - \varsigma_2)\,s^{3}c^{2}$ & $\sigma^z_{1}\sigma^+_{2}\sigma^z_{3}\sigma^-_{5}\sigma^z_{6}$ & $8\varsigma_1\,s^{3}c^{3}$ \\
$\sigma^+_{1}\sigma^z_{3}\sigma^z_{4}\sigma^z_{5}\sigma^-_{6}$ & $2(\varsigma_1 - \varsigma_2)\,s^{3}c$ & $\sigma^z_{1}\sigma^+_{2}\sigma^z_{3}\sigma^z_{5}\sigma^-_{6}$ & $-4\varsigma_2\,s^{3}c^{2}$ \\
$\sigma^+_{1}\sigma^z_{2}\sigma^z_{4}\sigma^-_{5}\sigma^z_{6}$ & $4\varsigma_2\,s^{3}c^{2}$ & $\sigma^z_{1}\sigma^+_{2}\sigma^z_{3}\sigma^-_{4}\sigma^z_{6}$ & $-8(\varsigma_1 - \varsigma_2)\,s^{3}c^{2}$ \\
$\sigma^+_{1}\sigma^z_{2}\sigma^z_{4}\sigma^z_{5}\sigma^-_{6}$ & $-2(\varsigma_1 + \varsigma_2)\,s^{3}c$ & $\sigma^z_{1}\sigma^+_{2}\sigma^z_{3}\sigma^z_{4}\sigma^-_{6}$ & $-4(2\varsigma_1 - \varsigma_2)\,s^{3}c^{2}$ \\
$\sigma^+_{1}\sigma^z_{2}\sigma^z_{3}\sigma^-_{5}\sigma^z_{6}$ & $-4\varsigma_2\,s^{3}c^{2}$ & $\sigma^+_{2}\sigma^z_{3}\sigma^z_{4}\sigma^-_{5}\sigma^z_{6}$ & $\tfrac{8}{5}(\varsigma_1 - 2\varsigma_2)\,s^{5}c$ \\
$\sigma^+_{1}\sigma^z_{2}\sigma^z_{3}\sigma^z_{5}\sigma^-_{6}$ & $2(\varsigma_1 + \varsigma_2)\,s^{3}c$ & $\sigma^+_{2}\sigma^z_{3}\sigma^z_{4}\sigma^z_{5}\sigma^-_{6}$ & $\tfrac{4}{5}(2\varsigma_1 + \varsigma_2)\,s^{5}$ \\
$\sigma^+_{1}\sigma^z_{2}\sigma^z_{3}\sigma^-_{4}\sigma^z_{6}$ & $-4\varsigma_1\,s^{3}c$ & $\sigma^z_{2}\sigma^+_{3}\sigma^z_{4}\sigma^-_{5}\sigma^z_{6}$ & $-\tfrac{32}{5}(\varsigma_1 - 2\varsigma_2)\,s^{5}c^{2}$ \\
$\sigma^+_{1}\sigma^z_{2}\sigma^z_{3}\sigma^z_{4}\sigma^-_{6}$ & $-2(\varsigma_1 - \varsigma_2)\,s^{3}c$ & $\sigma^z_{2}\sigma^+_{3}\sigma^z_{4}\sigma^z_{5}\sigma^-_{6}$ & $-\tfrac{16}{5}(2\varsigma_1 + \varsigma_2)\,s^{5}c$ \\
\hline\end{tabular}
\caption{\small Terms with one $\sigma^+\sigma^-$ pair and three $\sigma^z$'s (5-spin interactions); each entry stands for $x_{\mathcal O}\bigl(\mathcal O-\mathcal O^{\rm T}\bigr)$.}\label{tab:kd13}
\end{table}

\begin{table}[h]\centering
\begin{tabular}{|l|l||l|l|}\hline
$\mathcal O$ & $x_{\mathcal O}$ & $\mathcal O$ & $x_{\mathcal O}$ \\ \hline
$\sigma^+_{1}\sigma^z_{2}\sigma^z_{3}\sigma^z_{4}\sigma^-_{5}\sigma^z_{6}$ & $(1 - \sqrt{5})\,s^{4}c$ & $\sigma^z_{1}\sigma^+_{2}\sigma^z_{3}\sigma^z_{4}\sigma^-_{5}\sigma^z_{6}$ & $2(3 - \sqrt{5})\,s^{4}c^{2}$ \\
$\sigma^+_{1}\sigma^z_{2}\sigma^z_{3}\sigma^z_{4}\sigma^z_{5}\sigma^-_{6}$ & $s^{4}$ & $\sigma^z_{1}\sigma^+_{2}\sigma^z_{3}\sigma^z_{4}\sigma^z_{5}\sigma^-_{6}$ & $(1 - \sqrt{5})\,s^{4}c$ \\
\hline\end{tabular}
\caption{\small Terms with one $\sigma^+\sigma^-$ pair and four $\sigma^z$'s (6-spin interactions); each entry stands for $x_{\mathcal O}\bigl(\mathcal O+\mathcal O^{\rm T}\bigr)$.}\label{tab:kd14}
\end{table}

\begin{table}[h]\centering
\begin{tabular}{|l|l||l|l|}\hline
$\mathcal O$ & $x_{\mathcal O}$ & $\mathcal O$ & $x_{\mathcal O}$ \\ \hline
$\sigma^+_{1}\sigma^-_{2}\sigma^+_{3}\sigma^-_{4}$ & $-\tfrac{8}{5}(5 - \sqrt{5})\,s^{4}cd_1$ & $\sigma^+_{1}\sigma^-_{2}\sigma^-_{5}\sigma^+_{6}$ & $-4(5 + \sqrt{5})\,s^{2}c$ \\
$\sigma^+_{1}\sigma^-_{2}\sigma^-_{3}\sigma^+_{4}$ & $\tfrac{8}{5}(5 - \sqrt{5})\,s^{4}cd_1$ & $\sigma^+_{1}\sigma^-_{2}\sigma^+_{4}\sigma^-_{6}$ & $8\sqrt{5}\,s^{2}c^{2}$ \\
$\sigma^+_{1}\sigma^-_{3}\sigma^+_{4}\sigma^-_{5}$ & $-8(1 + \sqrt{5})\,s^{4}c^{2}$ & $\sigma^+_{1}\sigma^-_{2}\sigma^-_{4}\sigma^+_{6}$ & $-8\sqrt{5}\,s^{2}c^{2}$ \\
$\sigma^+_{1}\sigma^-_{3}\sigma^-_{4}\sigma^+_{5}$ & $8(1 + \sqrt{5})\,s^{4}c^{2}$ & $\sigma^+_{1}\sigma^-_{2}\sigma^+_{3}\sigma^-_{6}$ & $8\sqrt{5}\,s^{2}c^{3}$ \\
$\sigma^+_{1}\sigma^-_{2}\sigma^+_{4}\sigma^-_{5}$ & $-8(3 + \sqrt{5})\,s^{4}c$ & $\sigma^+_{1}\sigma^-_{2}\sigma^-_{3}\sigma^+_{6}$ & $-8\sqrt{5}\,s^{2}c^{3}$ \\
$\sigma^+_{1}\sigma^-_{2}\sigma^-_{4}\sigma^+_{5}$ & $8(3 + \sqrt{5})\,s^{4}c$ & $\sigma^+_{2}\sigma^-_{3}\sigma^+_{4}\sigma^-_{5}$ & $\tfrac{32}{5}(5 + 2\sqrt{5})\,s^{6}c$ \\
$\sigma^+_{1}\sigma^-_{2}\sigma^+_{3}\sigma^-_{5}$ & $-8(3 + \sqrt{5})\,s^{4}c^{2}$ & $\sigma^+_{2}\sigma^-_{3}\sigma^-_{4}\sigma^+_{5}$ & $-\tfrac{32}{5}(5 + 2\sqrt{5})\,s^{6}c$ \\
$\sigma^+_{1}\sigma^-_{2}\sigma^-_{3}\sigma^+_{5}$ & $8(3 + \sqrt{5})\,s^{4}c^{2}$ & $\sigma^+_{2}\sigma^-_{4}\sigma^+_{5}\sigma^-_{6}$ & $-8(3 + \sqrt{5})\,s^{4}c^{2}$ \\
$\sigma^+_{1}\sigma^-_{4}\sigma^+_{5}\sigma^-_{6}$ & $8\sqrt{5}\,s^{2}c^{3}$ & $\sigma^+_{2}\sigma^-_{4}\sigma^-_{5}\sigma^+_{6}$ & $8(3 + \sqrt{5})\,s^{4}c^{2}$ \\
$\sigma^+_{1}\sigma^-_{4}\sigma^-_{5}\sigma^+_{6}$ & $-8\sqrt{5}\,s^{2}c^{3}$ & $\sigma^+_{2}\sigma^-_{3}\sigma^+_{5}\sigma^-_{6}$ & $-8(3 + \sqrt{5})\,s^{4}c$ \\
$\sigma^+_{1}\sigma^-_{3}\sigma^+_{5}\sigma^-_{6}$ & $8\sqrt{5}\,s^{2}c^{2}$ & $\sigma^+_{2}\sigma^-_{3}\sigma^-_{5}\sigma^+_{6}$ & $8(3 + \sqrt{5})\,s^{4}c$ \\
$\sigma^+_{1}\sigma^-_{3}\sigma^-_{5}\sigma^+_{6}$ & $-8\sqrt{5}\,s^{2}c^{2}$ & $\sigma^+_{2}\sigma^-_{3}\sigma^+_{4}\sigma^-_{6}$ & $-8(1 + \sqrt{5})\,s^{4}c^{2}$ \\
$\sigma^+_{1}\sigma^-_{3}\sigma^+_{4}\sigma^-_{6}$ & $4(5 - \sqrt{5})\,s^{2}c^{3}$ & $\sigma^+_{2}\sigma^-_{3}\sigma^-_{4}\sigma^+_{6}$ & $8(1 + \sqrt{5})\,s^{4}c^{2}$ \\
$\sigma^+_{1}\sigma^-_{3}\sigma^-_{4}\sigma^+_{6}$ & $-4(5 - \sqrt{5})\,s^{2}c^{3}$ & $\sigma^+_{3}\sigma^-_{4}\sigma^+_{5}\sigma^-_{6}$ & $-\tfrac{8}{5}(5 - \sqrt{5})\,s^{4}cd_1$ \\
$\sigma^+_{1}\sigma^-_{2}\sigma^+_{5}\sigma^-_{6}$ & $4(5 + \sqrt{5})\,s^{2}c$ & $\sigma^+_{3}\sigma^-_{4}\sigma^-_{5}\sigma^+_{6}$ & $\tfrac{8}{5}(5 - \sqrt{5})\,s^{4}cd_1$ \\
\hline\end{tabular}
\caption{\small Terms with two $\sigma^+\sigma^-$ pairs and zero $\sigma^z$'s (4-spin interactions); each entry stands for $x_{\mathcal O}\bigl(\mathcal O+\mathcal O^{\rm T}\bigr)$.}\label{tab:kd20}
\end{table}

\begin{table}[h!]\centering
\begin{tabular}{|l|l||l|l|}\hline
$\mathcal O$ & $x_{\mathcal O}$ & $\mathcal O$ & $x_{\mathcal O}$ \\ \hline
$\sigma^+_{1}\sigma^-_{2}\sigma^+_{3}\sigma^-_{4}\sigma^z_{5}$ & $\tfrac{128}{5}(2\varsigma_1 + \varsigma_2)\,s^{5}c^{2}$ & $\sigma^+_{1}\sigma^-_{2}\sigma^-_{3}\sigma^+_{4}\sigma^z_{6}$ & $-32\varsigma_1\,s^{3}c^{2}$ \\
$\sigma^+_{1}\sigma^-_{2}\sigma^+_{3}\sigma^z_{4}\sigma^-_{5}$ & $-\tfrac{32}{5}(2\varsigma_1 + \varsigma_2)\,s^{5}c$ & $\sigma^+_{1}\sigma^-_{2}\sigma^-_{3}\sigma^z_{4}\sigma^+_{6}$ & $-16(\varsigma_1 - \varsigma_2)\,s^{3}c^{2}$ \\
$\sigma^+_{1}\sigma^-_{2}\sigma^-_{3}\sigma^+_{4}\sigma^z_{5}$ & $\tfrac{128}{5}(2\varsigma_1 + \varsigma_2)\,s^{5}c^{2}$ & $\sigma^+_{1}\sigma^z_{2}\sigma^-_{4}\sigma^+_{5}\sigma^-_{6}$ & $-16(\varsigma_1 + \varsigma_2)\,s^{3}c^{2}$ \\
$\sigma^+_{1}\sigma^-_{2}\sigma^-_{3}\sigma^z_{4}\sigma^+_{5}$ & $-\tfrac{32}{5}(2\varsigma_1 + \varsigma_2)\,s^{5}c$ & $\sigma^+_{1}\sigma^z_{2}\sigma^-_{4}\sigma^-_{5}\sigma^+_{6}$ & $16(\varsigma_1 + \varsigma_2)\,s^{3}c^{2}$ \\
$\sigma^+_{1}\sigma^z_{2}\sigma^-_{3}\sigma^+_{4}\sigma^-_{5}$ & $\tfrac{32}{5}(3\varsigma_1 + 4\varsigma_2)\,s^{5}c$ & $\sigma^+_{1}\sigma^z_{2}\sigma^-_{3}\sigma^+_{5}\sigma^-_{6}$ & $-16(\varsigma_1 + \varsigma_2)\,s^{3}c$ \\
$\sigma^+_{1}\sigma^z_{2}\sigma^-_{3}\sigma^-_{4}\sigma^+_{5}$ & $-\tfrac{32}{5}(3\varsigma_1 + 4\varsigma_2)\,s^{5}c$ & $\sigma^+_{1}\sigma^z_{2}\sigma^-_{3}\sigma^-_{5}\sigma^+_{6}$ & $16(\varsigma_1 + \varsigma_2)\,s^{3}c$ \\
$\sigma^z_{1}\sigma^+_{2}\sigma^-_{3}\sigma^+_{4}\sigma^-_{5}$ & $-\tfrac{64}{5}(\varsigma_1 + 3\varsigma_2)\,s^{5}c^{2}$ & $\sigma^+_{1}\sigma^z_{2}\sigma^-_{3}\sigma^+_{4}\sigma^-_{6}$ & $-16\varsigma_2\,s^{3}c^{2}$ \\
$\sigma^z_{1}\sigma^+_{2}\sigma^-_{3}\sigma^-_{4}\sigma^+_{5}$ & $\tfrac{64}{5}(\varsigma_1 + 3\varsigma_2)\,s^{5}c^{2}$ & $\sigma^+_{1}\sigma^z_{2}\sigma^-_{3}\sigma^-_{4}\sigma^+_{6}$ & $16\varsigma_2\,s^{3}c^{2}$ \\
$\sigma^+_{1}\sigma^-_{3}\sigma^+_{4}\sigma^-_{5}\sigma^z_{6}$ & $-32\varsigma_1\,s^{3}c^{3}$ & $\sigma^z_{1}\sigma^+_{3}\sigma^-_{4}\sigma^+_{5}\sigma^-_{6}$ & $32\varsigma_1\,s^{3}c^{2}$ \\
$\sigma^+_{1}\sigma^-_{3}\sigma^+_{4}\sigma^z_{5}\sigma^-_{6}$ & $16\varsigma_2\,s^{3}c^{2}$ & $\sigma^z_{1}\sigma^+_{3}\sigma^-_{4}\sigma^-_{5}\sigma^+_{6}$ & $-32\varsigma_1\,s^{3}c^{2}$ \\
$\sigma^+_{1}\sigma^-_{3}\sigma^-_{4}\sigma^+_{5}\sigma^z_{6}$ & $-32\varsigma_1\,s^{3}c^{3}$ & $\sigma^z_{1}\sigma^+_{2}\sigma^-_{4}\sigma^+_{5}\sigma^-_{6}$ & $32\varsigma_2\,s^{3}c^{3}$ \\
$\sigma^+_{1}\sigma^-_{3}\sigma^-_{4}\sigma^z_{5}\sigma^+_{6}$ & $16\varsigma_2\,s^{3}c^{2}$ & $\sigma^z_{1}\sigma^+_{2}\sigma^-_{4}\sigma^-_{5}\sigma^+_{6}$ & $-32\varsigma_2\,s^{3}c^{3}$ \\
$\sigma^+_{1}\sigma^z_{3}\sigma^-_{4}\sigma^+_{5}\sigma^-_{6}$ & $16(\varsigma_1 - \varsigma_2)\,s^{3}c^{2}$ & $\sigma^z_{1}\sigma^+_{2}\sigma^-_{3}\sigma^+_{5}\sigma^-_{6}$ & $32\varsigma_2\,s^{3}c^{2}$ \\
$\sigma^+_{1}\sigma^z_{3}\sigma^-_{4}\sigma^-_{5}\sigma^+_{6}$ & $-16(\varsigma_1 - \varsigma_2)\,s^{3}c^{2}$ & $\sigma^z_{1}\sigma^+_{2}\sigma^-_{3}\sigma^-_{5}\sigma^+_{6}$ & $-32\varsigma_2\,s^{3}c^{2}$ \\
$\sigma^+_{1}\sigma^-_{2}\sigma^+_{4}\sigma^-_{5}\sigma^z_{6}$ & $-32\varsigma_2\,s^{3}c^{2}$ & $\sigma^z_{1}\sigma^+_{2}\sigma^-_{3}\sigma^+_{4}\sigma^-_{6}$ & $32\varsigma_1\,s^{3}c^{3}$ \\
$\sigma^+_{1}\sigma^-_{2}\sigma^+_{4}\sigma^z_{5}\sigma^-_{6}$ & $16(\varsigma_1 + \varsigma_2)\,s^{3}c$ & $\sigma^z_{1}\sigma^+_{2}\sigma^-_{3}\sigma^-_{4}\sigma^+_{6}$ & $-32\varsigma_1\,s^{3}c^{3}$ \\
$\sigma^+_{1}\sigma^-_{2}\sigma^-_{4}\sigma^+_{5}\sigma^z_{6}$ & $-32\varsigma_2\,s^{3}c^{2}$ & $\sigma^+_{2}\sigma^-_{3}\sigma^+_{4}\sigma^-_{5}\sigma^z_{6}$ & $\tfrac{64}{5}(\varsigma_1 + 3\varsigma_2)\,s^{5}c^{2}$ \\
$\sigma^+_{1}\sigma^-_{2}\sigma^-_{4}\sigma^z_{5}\sigma^+_{6}$ & $16(\varsigma_1 + \varsigma_2)\,s^{3}c$ & $\sigma^+_{2}\sigma^-_{3}\sigma^+_{4}\sigma^z_{5}\sigma^-_{6}$ & $-\tfrac{32}{5}(3\varsigma_1 + 4\varsigma_2)\,s^{5}c$ \\
$\sigma^+_{1}\sigma^-_{2}\sigma^+_{3}\sigma^-_{5}\sigma^z_{6}$ & $-32\varsigma_2\,s^{3}c^{3}$ & $\sigma^+_{2}\sigma^-_{3}\sigma^-_{4}\sigma^+_{5}\sigma^z_{6}$ & $\tfrac{64}{5}(\varsigma_1 + 3\varsigma_2)\,s^{5}c^{2}$ \\
$\sigma^+_{1}\sigma^-_{2}\sigma^+_{3}\sigma^z_{5}\sigma^-_{6}$ & $16(\varsigma_1 + \varsigma_2)\,s^{3}c^{2}$ & $\sigma^+_{2}\sigma^-_{3}\sigma^-_{4}\sigma^z_{5}\sigma^+_{6}$ & $-\tfrac{32}{5}(3\varsigma_1 + 4\varsigma_2)\,s^{5}c$ \\
$\sigma^+_{1}\sigma^-_{2}\sigma^+_{3}\sigma^-_{4}\sigma^z_{6}$ & $-32\varsigma_1\,s^{3}c^{2}$ & $\sigma^+_{2}\sigma^z_{3}\sigma^-_{4}\sigma^+_{5}\sigma^-_{6}$ & $\tfrac{32}{5}(2\varsigma_1 + \varsigma_2)\,s^{5}c$ \\
$\sigma^+_{1}\sigma^-_{2}\sigma^+_{3}\sigma^z_{4}\sigma^-_{6}$ & $-16(\varsigma_1 - \varsigma_2)\,s^{3}c^{2}$ & $\sigma^+_{2}\sigma^z_{3}\sigma^-_{4}\sigma^-_{5}\sigma^+_{6}$ & $-\tfrac{32}{5}(2\varsigma_1 + \varsigma_2)\,s^{5}c$ \\
$\sigma^+_{1}\sigma^-_{2}\sigma^-_{3}\sigma^+_{5}\sigma^z_{6}$ & $-32\varsigma_2\,s^{3}c^{3}$ & $\sigma^z_{2}\sigma^+_{3}\sigma^-_{4}\sigma^+_{5}\sigma^-_{6}$ & $-\tfrac{128}{5}(2\varsigma_1 + \varsigma_2)\,s^{5}c^{2}$ \\
$\sigma^+_{1}\sigma^-_{2}\sigma^-_{3}\sigma^z_{5}\sigma^+_{6}$ & $16(\varsigma_1 + \varsigma_2)\,s^{3}c^{2}$ & $\sigma^z_{2}\sigma^+_{3}\sigma^-_{4}\sigma^-_{5}\sigma^+_{6}$ & $\tfrac{128}{5}(2\varsigma_1 + \varsigma_2)\,s^{5}c^{2}$ \\
\hline\end{tabular}
\caption{\small Terms with two $\sigma^+\sigma^-$ pairs and one $\sigma^z$ (5-spin interactions); each entry stands for $x_{\mathcal O}\bigl(\mathcal O-\mathcal O^{\rm T}\bigr)$.}\label{tab:kd21}
\end{table}

\begin{table}[h!]\centering
\begin{tabular}{|l|l||l|l|}\hline
$\mathcal O$ & $x_{\mathcal O}$ & $\mathcal O$ & $x_{\mathcal O}$ \\ \hline
$\sigma^+_{1}\sigma^-_{2}\sigma^+_{3}\sigma^z_{4}\sigma^-_{5}\sigma^z_{6}$ & $8(1 - \sqrt{5})\,s^{4}c^{2}$ & $\sigma^+_{1}\sigma^z_{2}\sigma^z_{3}\sigma^-_{4}\sigma^+_{5}\sigma^-_{6}$ & $8\,s^{4}c$ \\
$\sigma^+_{1}\sigma^-_{2}\sigma^+_{3}\sigma^z_{4}\sigma^z_{5}\sigma^-_{6}$ & $8\,s^{4}c$ & $\sigma^+_{1}\sigma^z_{2}\sigma^z_{3}\sigma^-_{4}\sigma^-_{5}\sigma^+_{6}$ & $-8\,s^{4}c$ \\
$\sigma^+_{1}\sigma^-_{2}\sigma^-_{3}\sigma^z_{4}\sigma^+_{5}\sigma^z_{6}$ & $-8(1 - \sqrt{5})\,s^{4}c^{2}$ & $\sigma^z_{1}\sigma^+_{2}\sigma^-_{3}\sigma^+_{4}\sigma^-_{5}\sigma^z_{6}$ & $-32\,s^{4}c^{3}$ \\
$\sigma^+_{1}\sigma^-_{2}\sigma^-_{3}\sigma^z_{4}\sigma^z_{5}\sigma^+_{6}$ & $-8\,s^{4}c$ & $\sigma^z_{1}\sigma^+_{2}\sigma^-_{3}\sigma^+_{4}\sigma^z_{5}\sigma^-_{6}$ & $8(1 + \sqrt{5})\,s^{4}c^{2}$ \\
$\sigma^+_{1}\sigma^z_{2}\sigma^-_{3}\sigma^+_{4}\sigma^-_{5}\sigma^z_{6}$ & $8(1 + \sqrt{5})\,s^{4}c^{2}$ & $\sigma^z_{1}\sigma^+_{2}\sigma^-_{3}\sigma^-_{4}\sigma^+_{5}\sigma^z_{6}$ & $-32\,s^{4}c^{3}$ \\
$\sigma^+_{1}\sigma^z_{2}\sigma^-_{3}\sigma^+_{4}\sigma^z_{5}\sigma^-_{6}$ & $-4(3 + \sqrt{5})\,s^{4}c$ & $\sigma^z_{1}\sigma^+_{2}\sigma^-_{3}\sigma^-_{4}\sigma^z_{5}\sigma^+_{6}$ & $8(1 + \sqrt{5})\,s^{4}c^{2}$ \\
$\sigma^+_{1}\sigma^z_{2}\sigma^-_{3}\sigma^-_{4}\sigma^+_{5}\sigma^z_{6}$ & $8(1 + \sqrt{5})\,s^{4}c^{2}$ & $\sigma^z_{1}\sigma^+_{2}\sigma^z_{3}\sigma^-_{4}\sigma^+_{5}\sigma^-_{6}$ & $8(1 - \sqrt{5})\,s^{4}c^{2}$ \\
$\sigma^+_{1}\sigma^z_{2}\sigma^-_{3}\sigma^-_{4}\sigma^z_{5}\sigma^+_{6}$ & $-4(3 + \sqrt{5})\,s^{4}c$ & $\sigma^z_{1}\sigma^+_{2}\sigma^z_{3}\sigma^-_{4}\sigma^-_{5}\sigma^+_{6}$ & $-8(1 - \sqrt{5})\,s^{4}c^{2}$ \\
\hline\end{tabular}
\caption{\small Terms with two $\sigma^+\sigma^-$ pairs and two $\sigma^z$'s (6-spin interactions); each entry stands for $x_{\mathcal O}\bigl(\mathcal O+\mathcal O^{\rm T}\bigr)$.}\label{tab:kd22}
\end{table}

\begin{table}[h!]\centering
\begin{tabular}{|l|l||l|l|}\hline
$\mathcal O$ & $x_{\mathcal O}$ & $\mathcal O$ & $x_{\mathcal O}$ \\ \hline
$\sigma^+_{1}\sigma^-_{2}\sigma^+_{3}\sigma^-_{4}\sigma^+_{5}\sigma^-_{6}$ & $64\,s^{4}c^{2}$ & $\sigma^+_{1}\sigma^-_{2}\sigma^-_{3}\sigma^+_{4}\sigma^+_{5}\sigma^-_{6}$ & $64\,s^{4}c^{2}$ \\
$\sigma^+_{1}\sigma^-_{2}\sigma^+_{3}\sigma^-_{4}\sigma^-_{5}\sigma^+_{6}$ & $-64\,s^{4}c^{2}$ & $\sigma^+_{1}\sigma^-_{2}\sigma^-_{3}\sigma^+_{4}\sigma^-_{5}\sigma^+_{6}$ & $-64\,s^{4}c^{2}$ \\
\hline\end{tabular}
\caption{\small Terms with three $\sigma^+\sigma^-$ pairs and zero $\sigma^z$'s (6-spin interactions); each entry stands for $x_{\mathcal O}\bigl(\mathcal O+\mathcal O^{\rm T}\bigr)$.}\label{tab:kd30}
\end{table}
\vfil

\clearpage

\section{Remarks on numerical diagonalization of Hamiltonian}\label{app:numerics}

The analysis of the ${\cal Z}_r$-invariant inhomogeneous XXZ spin-$\frac{1}{2}$ chain presented in this paper is informed by the 
 exact diagonalization of the Hamiltonian 
for system sizes up to $N=30$ sites. 
Since $\mathbb{H}$ is unchanged under the one-site lattice translation, it
acts invariantly in the eigenspaces  of $\Kh$ \eqref{aiosd901221}. The eigenvalues of
the latter operator are given by the $N$-th  roots of unity
in the sector $S^z=0$,
where $\Kh^N={\hat{\mathsf{1}}}$.
 In each eigenspace
the matrix $\Hb$ is assembled in sparse form from its local density $ \hat{\mathsf{H}}$ \eqref{eq:A:h}, and its eigenstates corresponding to the lowest energy level are computed with the
(implicitly restarted) Arnoldi method. Since the Hamiltonian is non-Hermitian, the eigenvalues with the smallest real part are targeted. 
An inspection of the lowest energy levels in the different  eigenspaces of $\Kh$ gives the degeneracy of the
ground state along with the eigenvalue  $\sigma_{\scriptscriptstyle N}$  of the $r$-site translation operator  $\Kb=\Kh^r$  \eqref{n238712hgvblas}.

\medskip
The above diagonalization method  provides a basis in the ground-state sector 
in which the operator $\Kh$ is diagonal. In the case of an $r$-fold  ground-state degeneracy,
the eigenvalues of $\Kh$ always  turned out to be of the form $\lambda\,\re^{\frac{2\pi\ri }{r}m}$ with $m=1,\ldots,r$.
Let   $\bm{\chi}^{(m)}$ be the corresponding basis vectors.
The Bethe states
 $\bm{\psi}_0^{(m)}$  \eqref{n23hgccvzcxas} are particular linear combinations of $\bm{\chi}^{(m)}$.
They can be  obtained  by diagonalizing the operators $\Ht a$ (see eq.\,\eqref{jas78hg23gfgJJJ}). 
It follows from formulae \eqref{Helldef3}
and \eqref{iisusau} that the matrix elements of $\Ht a$ in the basis $\bm{\chi}^{(m)}$ are given by
\be\label{eq:B:matrix}
\big\langle\bm{\chi}^{(m)}\,\big|\,\Ht a\,\big|\,\bm{\chi}^{(j)}\big\rangle=
\begin{cases}
\frac{N}{r}\,\rme^{\frac{2\pi\rmi a}{r}}\,\big\langle\bm{\chi}^{(m)}\,\big|\,\hat{\M}^{(1)}\,\big|\,\bm{\chi}^{(j)}\big\rangle &{\rm for} \ \  m=j-a\ \ {\rm mod}\ r \\[0.2cm]
0 & {\rm otherwise}
\end{cases}\ ,
\ee
where the  local density $\hat{\M}^{(1)}$ is described in Appendix~\ref{app:exact}.
The resulting $r\times r$ matrices
commute and their common eigenvectors are the  states $\bm{\psi}_0^{(m)}$.
Among them, the reference ground state  $\bm{\psi}_0$ is fixed by the $\mathcal{CP}$-invariance condition 
\eqref{jk87932hjjhsd} for odd $r$, or \eqref{k23j54nbfk} for even $r$. 
Having found the eigenvalues  $\Et a$ for the Bethe state $\bm{\psi}_0$ \eqref{9832uy1B}, the  real quantities 
$e_{\scriptscriptstyle N}^{(a)}$ are obtained through the relation \eqref{anh23gvbdj}.

\medskip

Given a Bethe state, the corresponding Bethe roots are determined
by computing the eigenvalue of the
operator $\mathbb{A}_+(\zeta)$, which is defined in formula (3.9) from ref.\cite{Bazhanov:2020new}.  
The original code for carrying out such a  calculation was written by Vladimir Bazhanov and 
its efficiency was  improved  by implementing it in terms of matrix product states.
Further details will be provided in a separate publication. 
This way, we found the Bethe roots  for a variety of  Bethe states  for the ${\cal Z}_r$-invariant spin chain of up to $N = 30$ sites
and different values of $r$.

\clearpage

\pagebreak

\section{Approximate solution of algebraic  system \eqref{kas9872uy3hds}\label{AppBB}}
This appendix concerns the algebraic system
\be\label{asnjbvb4v234}
\big(Z_m\big)^{2J}=-\re^{2\pi\ri\chi}\prod_{j=1}^{J}\big(Z_j^*+Z_m\big)\ \qquad\qquad \big(m=1,2,\ldots,J\big)
\ee
 with arbitrary $\chi\in(-\frac{1}{2},\frac{1}{2}]$.
Such equations occur in the description of the $\gamma\to\frac{\pi}{5},\frac{2\pi}{5}$ behaviour
of the anomalous Bethe roots corresponding to the ground state of the ${\cal Z}_5$-invariant spin chain, as well as the low-energy states \eqref{aksj1ty23ghasd}
with ${\tt M}=0$. In all these cases the parameter $\chi$ is expressed in terms of the twist parameter ${\tt k}$,
the eigenvalue of the $z$-projection of the total spin operator and 
the normal Bethe roots:
\be
\chi=\frac{S^z}{2}-{\tt k}+\frac{J}{2\pi}\times\,\begin{cases}
\arg(A_J)  &  {\rm for}\ \  \gamma\to\frac{\pi}{5}\\[0.2cm]
\arg(\tilde{A}_J)   &  {\rm for}\ \  \gamma\to\frac{2\pi}{5}
\end{cases}\qquad({\rm mod}\ 1 )\ .
\ee
Here  $A_J$ and $\tilde{A}_J$ are defined in equations \eqref{jksa723huhg} and \eqref{kjsasdasdasda8923hjbn} involving the limiting values of the normal roots.\footnote{We observed  from the numerics that
in the case $\gamma\to\frac{\pi}{5}$, the phase factor  in \eqref{asnjbvb4v234}   for the  ground-state Bethe roots   is independent of the system size and is given by
$
\re^{2\pi\ri\chi}=\re^{-5\pi\ri{\tt k}}
$.
For $\gamma\to\frac{2\pi}{5}$, it depends on $J$ and 
$\lim_{J\to\infty} \re^{2\pi\ri\chi}=\re^{-\frac{5\pi\ri}{2}{\tt k}}$.}
 The system \eqref{asnjbvb4v234} also arises more generally in the context of the ${\cal Z}_r$-invariant spin chain.
In what follows we present the WKB-type quantization condition, which allows one to single out a certain solution of \eqref{asnjbvb4v234}, relevant for the
construction of  RG trajectories  described  in Secs. \ref{sec4} and \ref{sec5}.
\medskip

The case $\chi=0$ was treated in the main body of the text, see eqs.\,\eqref{akjsu23hg12AAA}-\eqref{89267ty12}.
Its special feature is that  the set $\{Z_m\}$ remains unchanged under complex conjugation.
The
 roots $Z_m$ with $m=1,2,\ldots,\big[\frac{3J}{8}+\frac{1}{2}\big] $ have $\Im m(Z_m)>0$. For $J\gg 1$
they lie in the vicinity of the arc described as  $Z=\ri R\,\re^{\ri\phi}$, where
  $R$ and $\phi$ are related by
\be\label{nj2376dsghv12}
\log(R)+\frac{1}{2\pi\ri}\Big({\rm Li}_2(R^{-1}\re^{-\ri\phi})-{\rm Li}_2(R^{-1}\re^{+\ri\phi})-{\rm Li}_2(- R^{-1}\re^{-\ri\phi})+{\rm Li}_2(- R^{-1}\re^{+\ri\phi})\Big)=0\,.
\ee
The roots $Z_m$ with $m=\big[\frac{5J}{8}+\frac{1}{2}\big]+1,\ldots, J$  are obtained through the conjugation condition $Z_m=Z_{J+1-m}^*$.
\bigskip

As $\chi\ne 0$,  the complex number $Z_m$, for a given $m$, can be approximated by 
\be\label{sakj3b23}
Z_m\approx\ri R_m\,\re^{\ri\phi_m}\,,
\ee
where the pair $(R_m,\phi_m)$ is specified, together with \eqref{nj2376dsghv12}, by the condition
\be\label{QC1A}
G(R,\phi)=\frac{2\pi}{J}\,
\begin{cases}\big(2m-1- 2\chi\,\big)  & {\rm for} \ \ \ 
m=1,2,\ldots,\big[\frac{3J}{8}+\frac{1}{2}+\chi\big] \\[0.4cm]
\big(2m-2J-1-2\chi\,\big)
 & {\rm for} \ \ \ 
m=\big[\frac{5J}{8}+\frac{1}{2}+\chi\big]+1,\ldots, J
\end{cases}
\ee
with
\be
G(R,\phi)=\pi-2\phi+\frac{1}{\pi}\,
\Big({\rm Li}_2(R^{-1}\re^{-\ri\phi})+{\rm Li}_2(R^{-1}\re^{\ri\phi})
-{\rm Li}_2(-R^{-1}\re^{-\ri\phi})-{\rm Li}_2(-R^{-1}\re^{\ri\phi})\Big)\, .
\ee
The remaining roots are located close to the imaginary $Z$-axis. They are  approximated as
\be\label{ksajbv54bb23}
Z_m\approx-\delta\,|Y_m|+\ri Y_m\,,
\ee
where $\delta$ is an infinitesimal positive number, while $Y_m$ is determined through  the solution to the equation
\be
\frac{2}{\pi}\,\Big({\rm Li}_2(Y)-{\rm Li}_2(-Y)\Big)=\frac{2\pi}{J}\,\big(J+1-2m+2\chi\,\big)\,,
\qquad m=\bigg[\frac{3J}{8}+\frac{1}{2}+\chi\bigg]+1,\ldots,
\bigg[\frac{5J}{8}+\frac{1}{2}+\chi\bigg]\, .
\ee
Note that the  inclusion of the
small negative real part in \eqref{ksajbv54bb23} is necessary for
 using this formula together with \eqref{sakj3b23} as an initial approximation for the numerical solution of the system \eqref{asnjbvb4v234}.

\pagebreak

\FloatBarrier
\section{Supplementary figures\label{SuppFig}}

Here we present the pattern of Bethe roots in the complex $\theta$-plane, with
\be
\theta=-\frac{1}{2}\log(\zeta)\,,
\ee
for several states of
 the spin chain with $N=20$.
These were obtained via exact diagonalization of the Hamiltonian and $Q$-operator
$\mathbb{A}_+(\zeta)$, following the procedure briefly described in Appendix \ref{app:numerics}. Alongside the Bethe roots for $N=20$, we also display the  roots for
the RG trajectories originating from these states for  $N=200$.
The first four figures concern the low-energy
states
\be\label{aksj1ty23asd12gg4}
\arraycolsep=0.1cm
\bm{\Psi}{\Big[\,S^z \,\Big|\,\begin{array}{ccc}  {\scriptstyle {\tt w}} & 
 {\scriptstyle  {\tt L}_{\tt n}} &  {\scriptstyle  \bar{\tt L}_{\tt n}} \\[-0.1cm]
 {\scriptstyle {\tt M}} &    {\scriptstyle  {\tt L}_{\tt a}} &  {\scriptstyle  \bar{\tt L}_{\tt a}}
\end{array}\Big]_N}
\ee
with certain specifications of the quantum numbers. In the last  figure,  the data for 
the trajectories $\bm{\Psi}^{(5)}_N$, $\bm{\Psi}^{(6)}_N$ and $\bm{\Psi}^{(7)}_N$, discussed in
 Sec.\,\ref{sec71},
are displayed. All the figures correspond to the states from  the sector $S^z=0$
with the anisotropy and twist parameters taken to be
\be
\gamma=\frac{\pi}{5}+\frac{10\pi}{133}\,,\qquad\qquad {\tt k}=\frac{1}{20}\, .
\ee
\bigskip
\bigskip
\bigskip
\bigskip
\bigskip
\bigskip

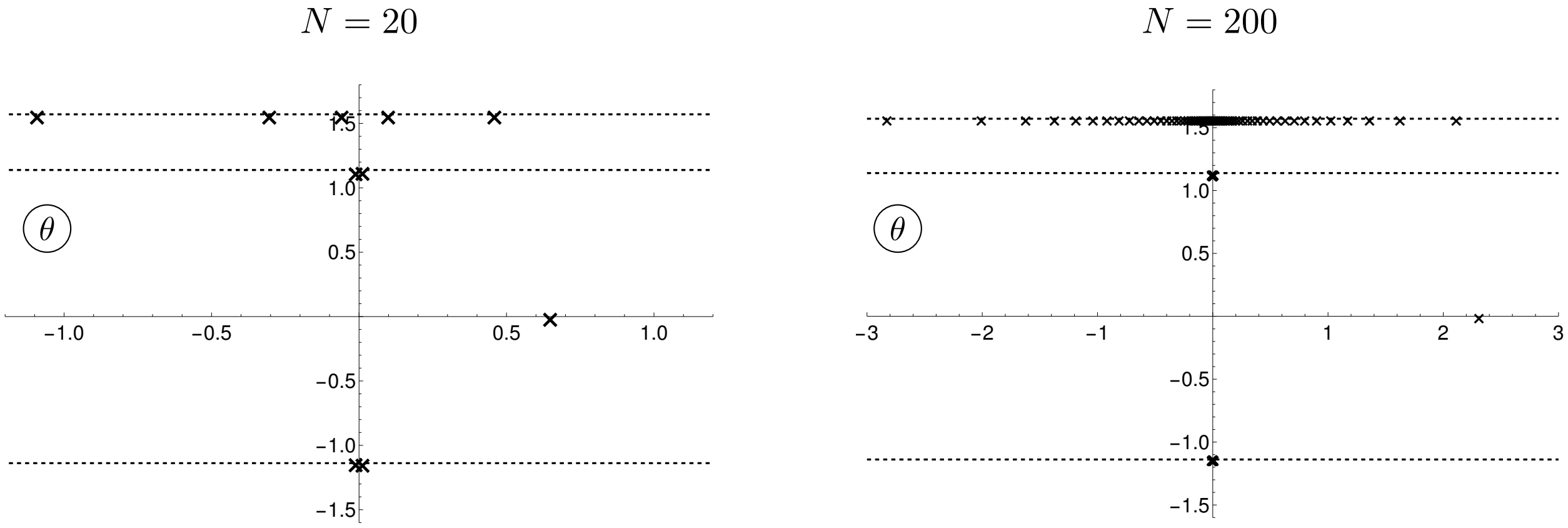
\begin{figure}[h]
\begin{center}
\scalebox{1}{
\begin{tikzpicture}
\node at (0,3) {$N=20$};
\node at (9,3) {$N=200$};
\node at (0,0) {\includegraphics[width=7.5cm]{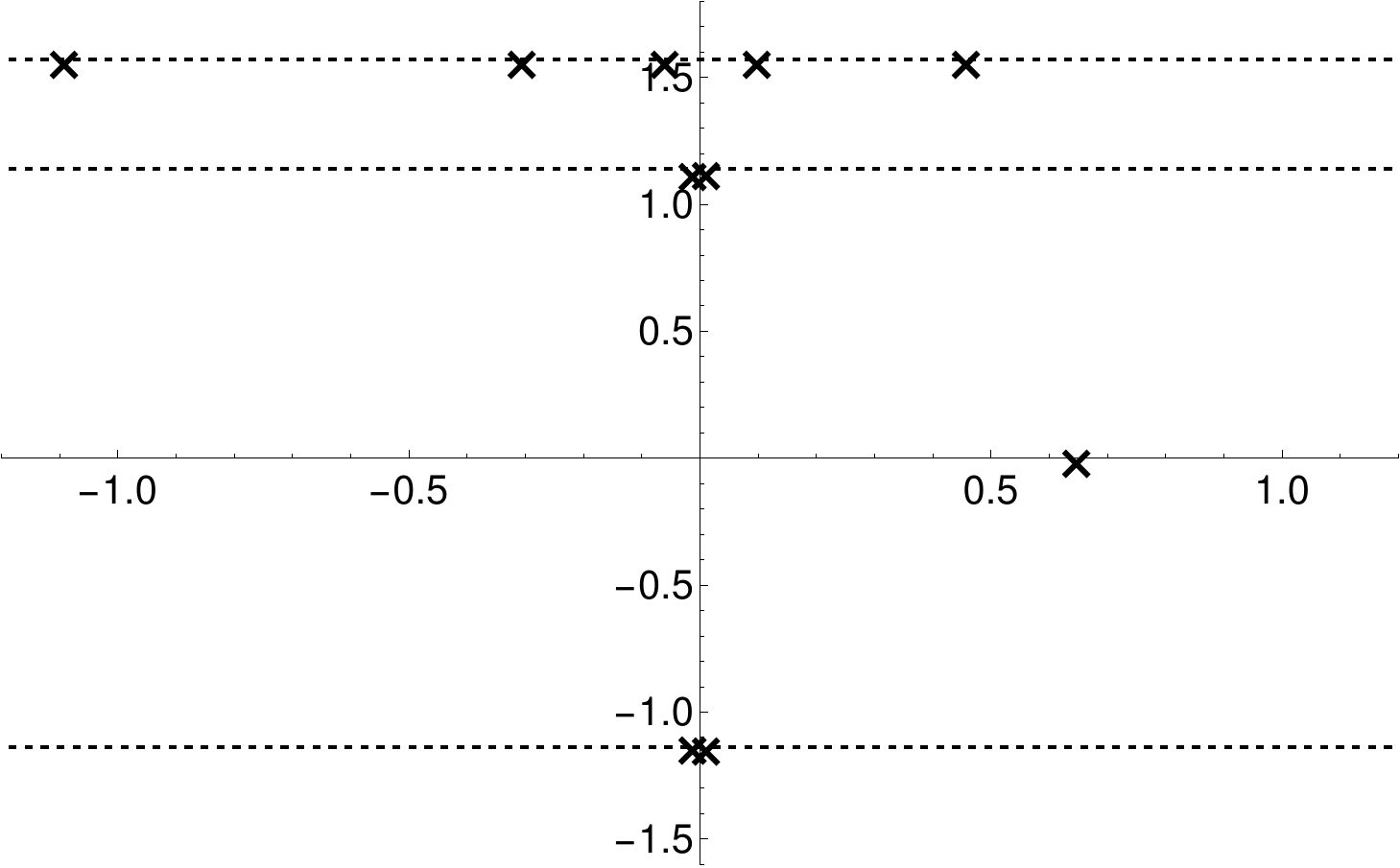}};
\node at (-3.3,0.8) {\small $\theta$};
\draw  (-3.3,0.8) circle (0.25cm);
\node at (9,0) {\includegraphics[width=7.5cm]{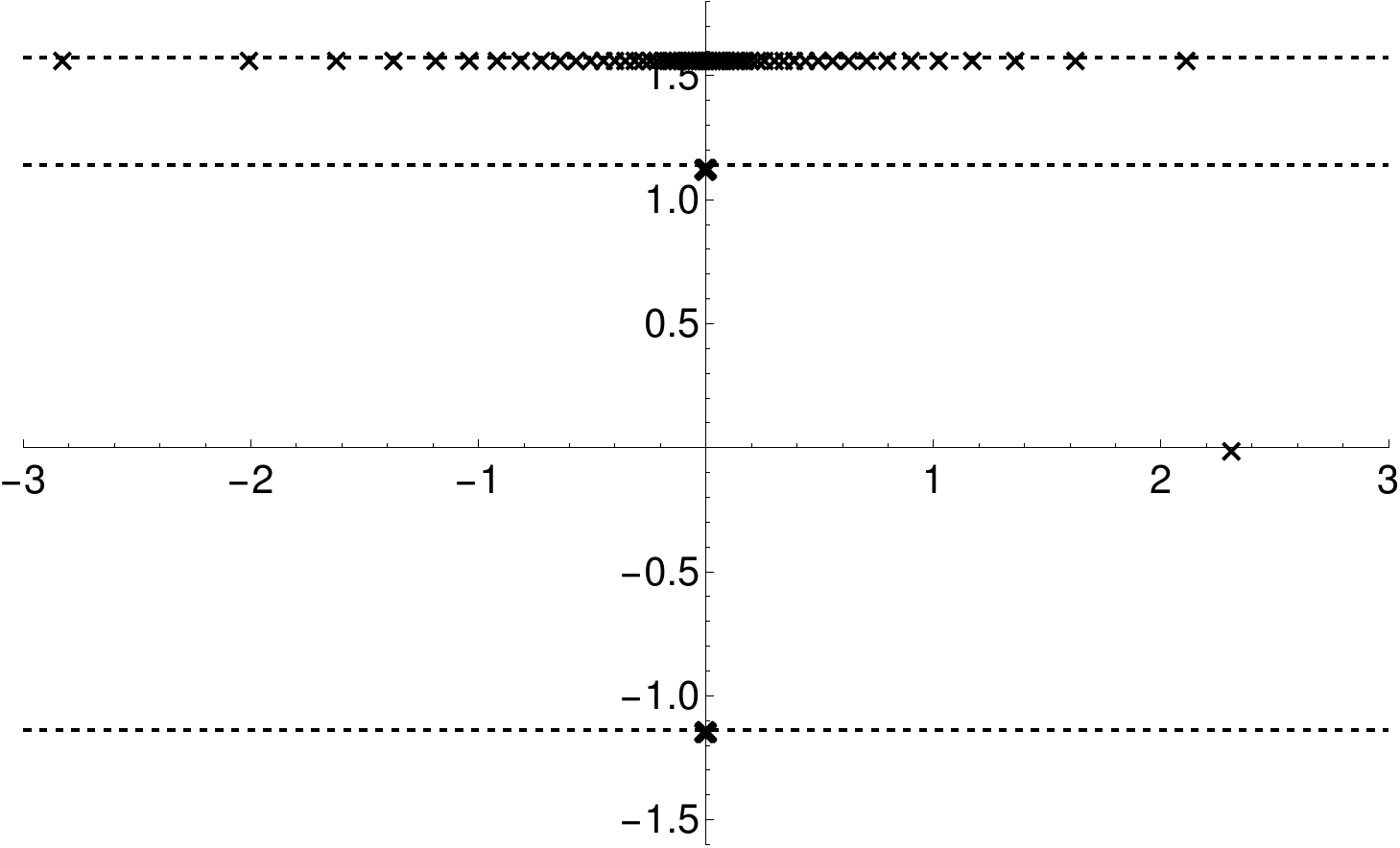}};
\draw  (5.7,0.8) circle (0.25cm);
\node at (5.7,0.8) {\small $\theta$};
\end{tikzpicture}
}
\end{center}
\caption{\small%
Presented is numerical data for the  Bethe roots 
for the RG trajectory \eqref{aksj1ty23asd12gg4} 
with ${{\tt L}}_{\tt n}=1$ and 
$S^z={\tt w}=\bar{{\tt L}}_{\tt n}={\tt M}={\tt L}_{\tt a}=\bar{\tt L}_{\tt a}=0$.
For such a trajectory,  the two sets  $\{{\tt n}^\pm_j\}_{j=1}^{{M}^\pm_{{\tt n}}}$
from formula \eqref{sanbdjhjhg2123AA} each have one element and 
${{\tt n}}^-_1={{\tt n}}^+_1=1$. 
There are no ``left'' particles or holes, i.e.,  $\bar{M}_{\tt n}^\pm=0$, so that the sets  
 $\{\bar{{\tt n}}^\pm_j\}_{j=1}^{\bar{M}^\pm_{{\tt n}}}$  
from \eqref{sanbdjhjhg2123BB} are empty.
The dashed lines represent $\Im m(\theta)=\frac{\pi}{2},\pm\frac{1}{2}(\pi-\gamma)$.
\label{state3fig}}
\end{figure}

\begin{figure}
\begin{center}
\scalebox{1}{
\begin{tikzpicture}
\node at (0,0) {\includegraphics[width=7.5cm]{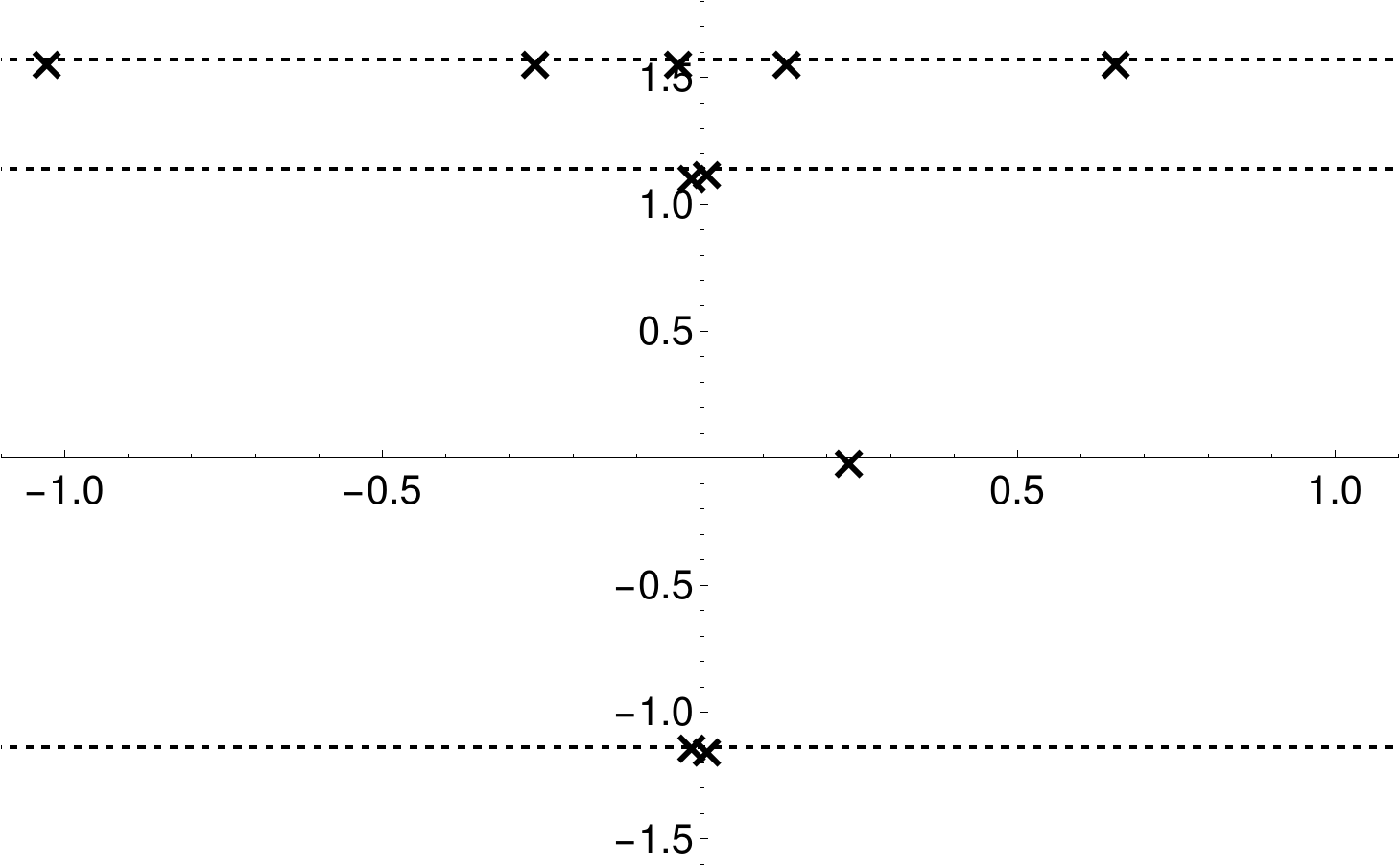}};
\node at (9,0) {\includegraphics[width=7.5cm]{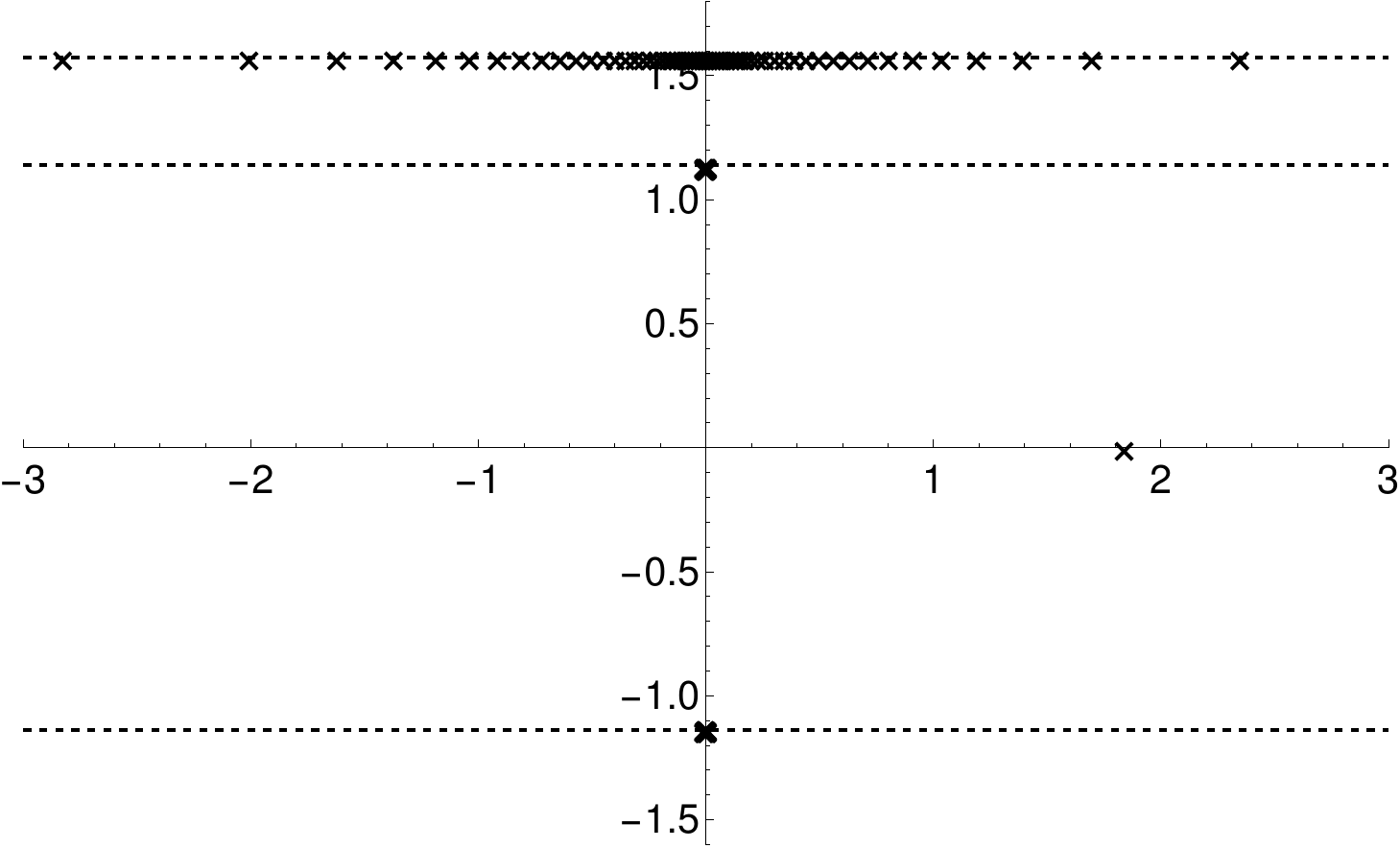}};
\node at (0,3) {$N=20$};
\node at (9,3) {$N=200$};
\node at (-3.3,1) {\small $\theta$};
\draw  (-3.3,1) circle (0.25cm);
\node at (5.7,1) {\small $\theta$};
\draw  (5.7,1) circle (0.25cm);
\end{tikzpicture}
}
\caption{\small%
Depicted is the pattern of Bethe roots
for the RG trajectory \eqref{aksj1ty23asd12gg4}  with ${{\tt L}}_{\tt n}=2$ and 
$S^z={\tt w}=\bar{{{\tt L}}}_{\tt n}={\tt M}={\tt L}_{\tt a}=\bar{\tt L}_{\tt a}=0$.
The corresponding  integer sets  $\{{{\tt n}}_j^\pm\}$ \eqref{sanbdjhjhg2123AA} each have only one element
(${M}^\pm_{{\tt n}}=1$)  given by ${{\tt n}}_1^+=2$ and ${{\tt n}}_1^-=1$.
The dashed  lines represent $\Im m(\theta)=\frac{\pi}{2},\,\pm\frac{1}{2}(\pi - \gamma)$.
\label{state9fig}}
\end{center}
\end{figure}
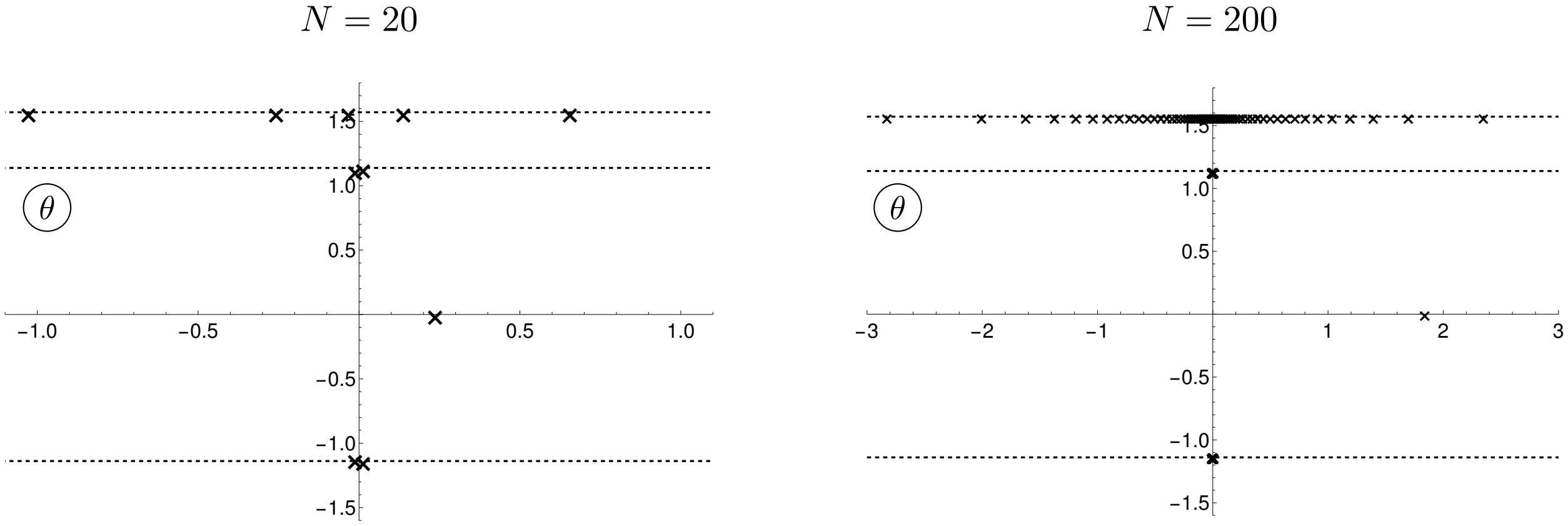
\begin{figure}
\begin{tikzpicture}
\node at (0,3) {$N=20$};
\node at (9,3) {$N=200$};
\node at (0,0) {\includegraphics[width=7.5cm]{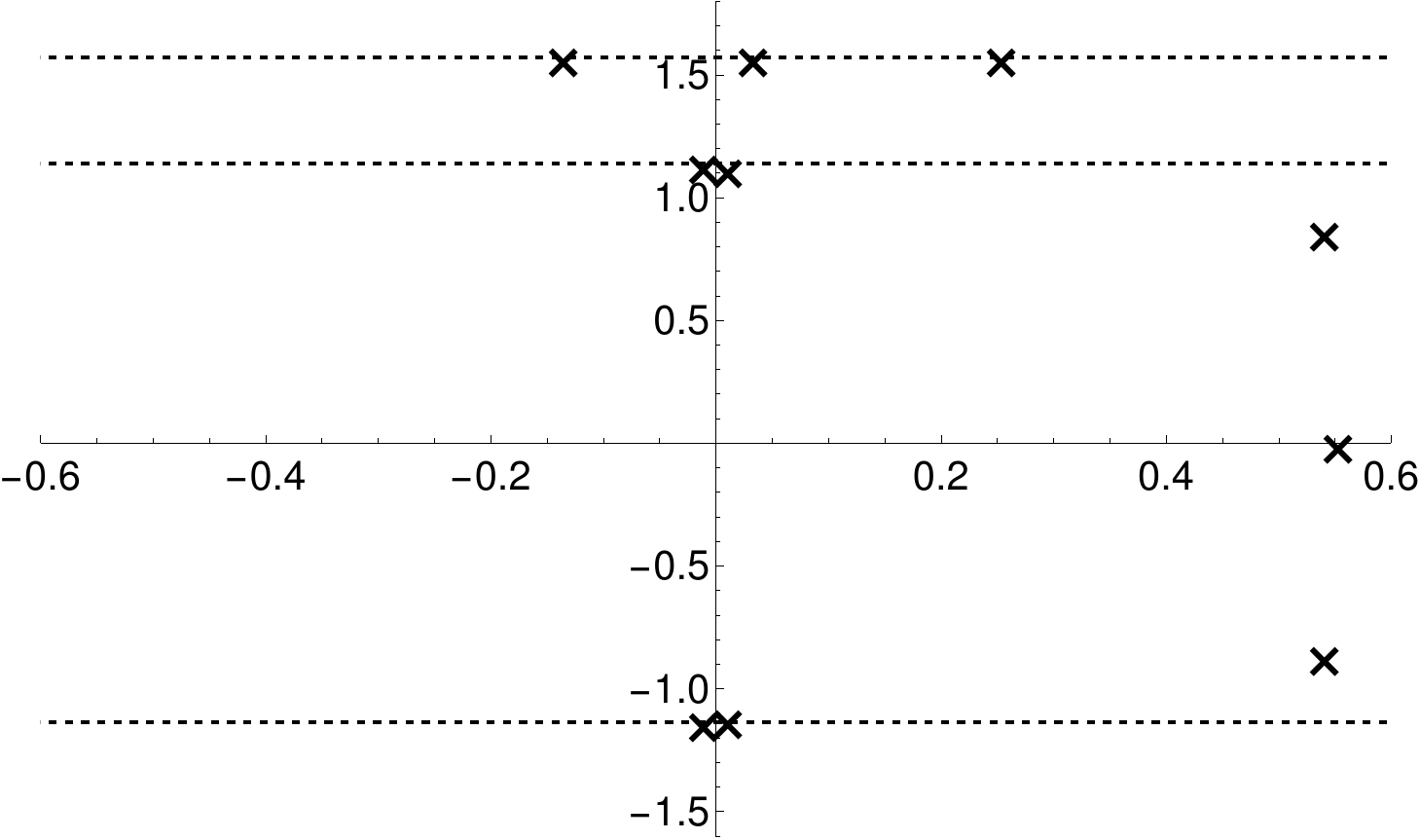}};
\node at (-3.3,0.8) {\small $\theta$};
\draw  (-3.3,0.8) circle (0.25cm);
\node at (9,0) {\includegraphics[width=7.5cm]{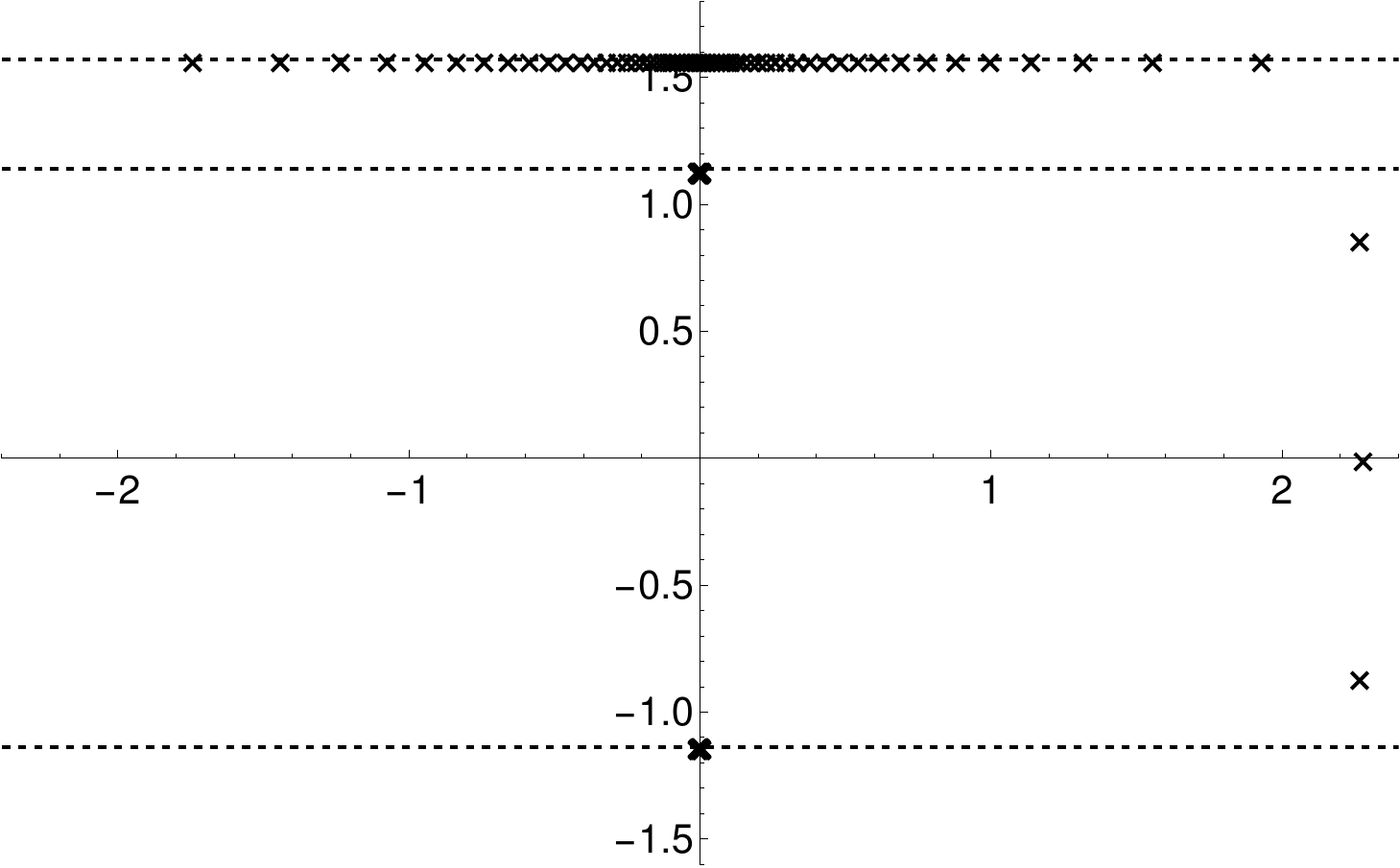}};
\node at (5.7,0.8) {\small $\theta$};
\draw  (5.7,0.8) circle (0.25cm);
\end{tikzpicture}
\caption{\small%
Shown
is the pattern of Bethe roots
for the RG trajectory \eqref{aksj1ty23asd12gg4}   
carrying the winding number ${\tt w}=-1$ and  with all other quantum numbers being zero.
The dashed lines represent $\Im m(\theta)=\frac{\pi}{2},\,\pm\frac{1}{2}(\pi - \gamma)$.
\label{figS8}}
\end{figure}
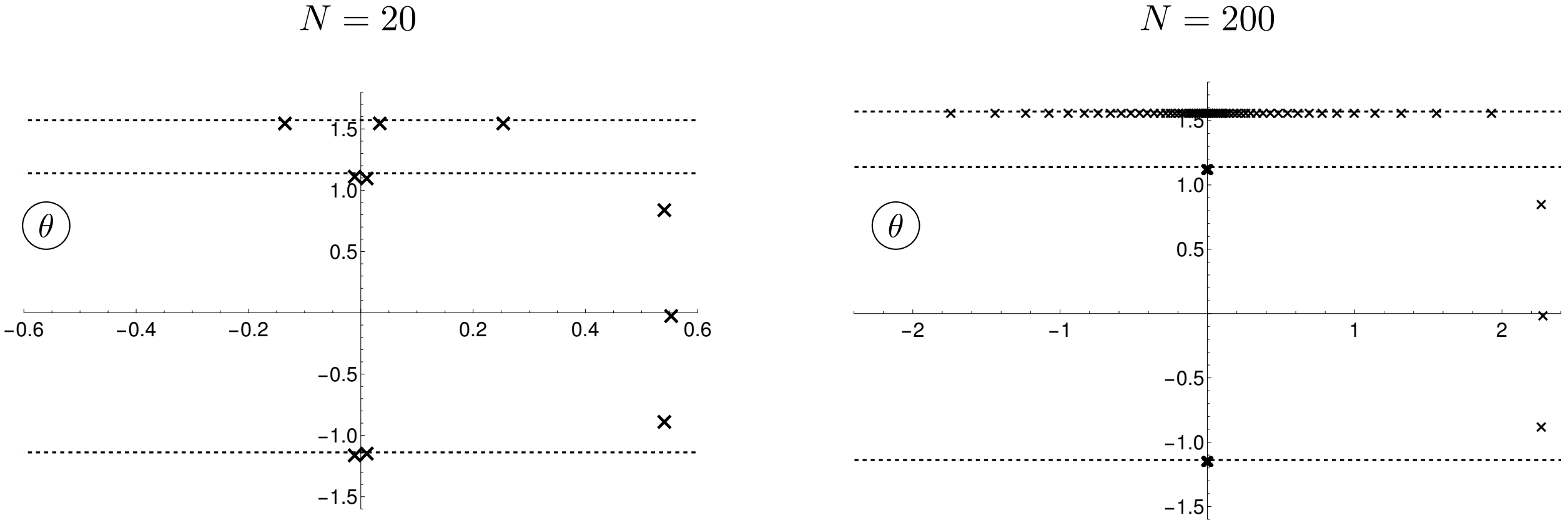

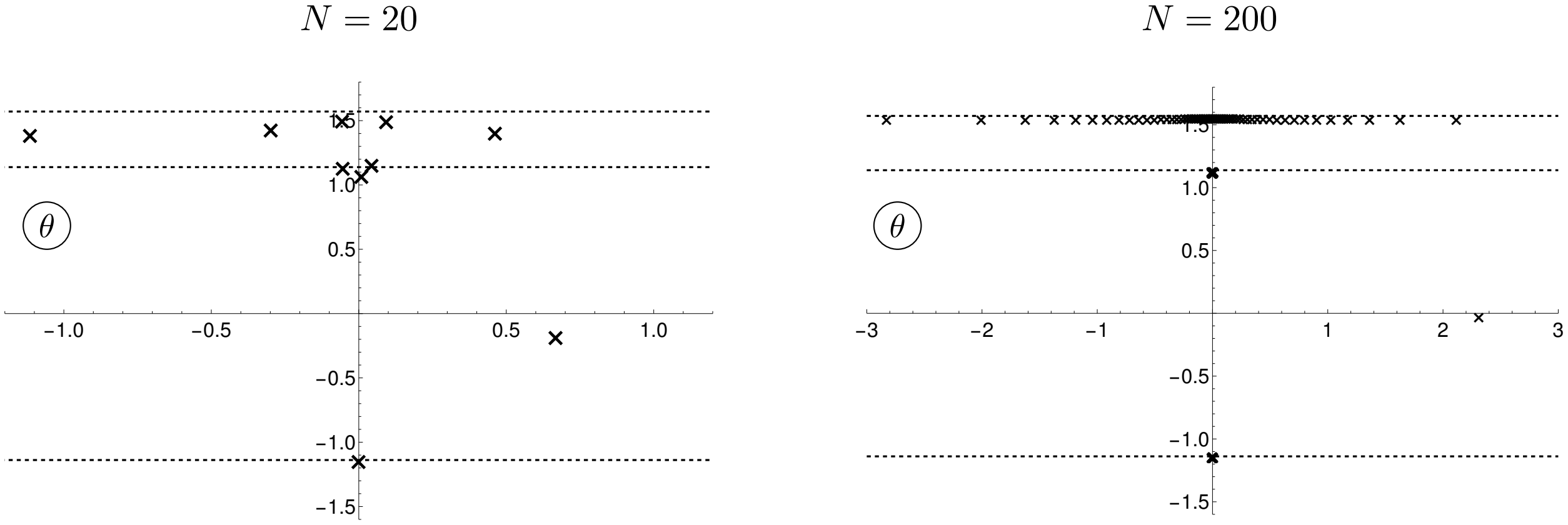
\begin{figure}
\begin{tikzpicture}
\node at (0,3) {$N=20$};
\node at (9,3) {$N=200$};
\node at (0,0) {\includegraphics[width=7.5cm]{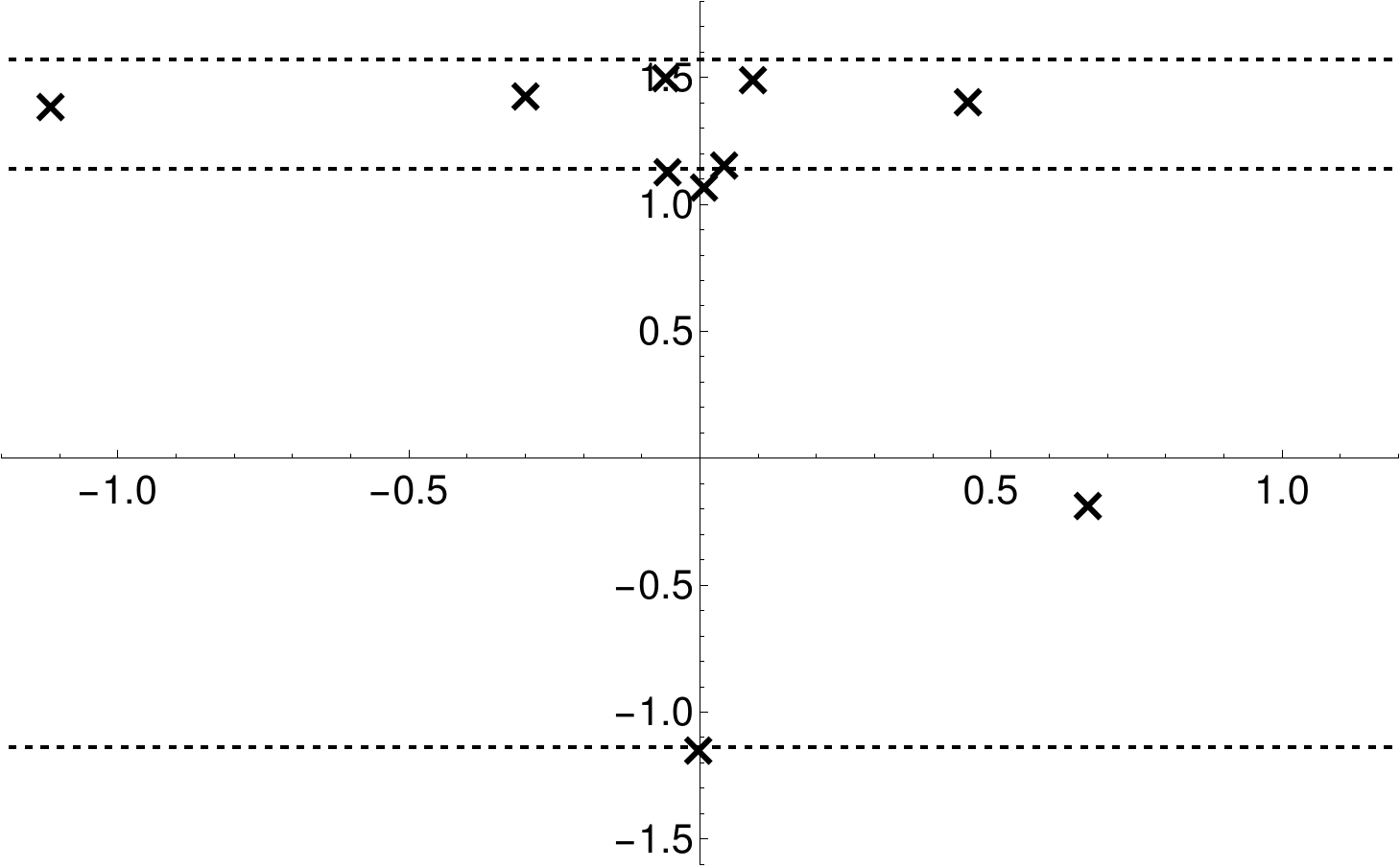}};
\node at (-3.3,0.8) {\small $\theta$};
\draw  (-3.3,0.8) circle (0.25cm);
\node at (9,0) {\includegraphics[width=7.5cm]{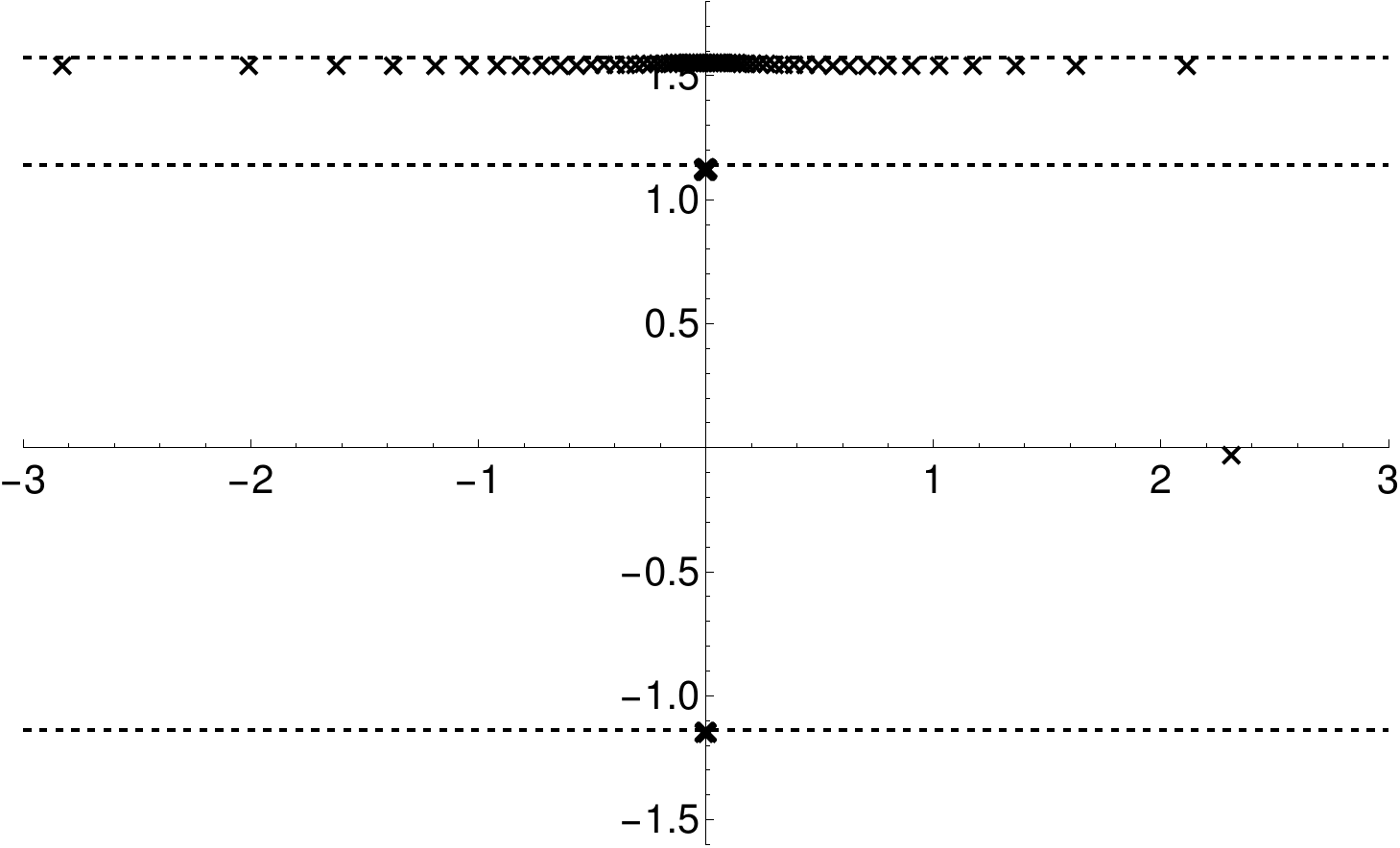}};
\node at (5.7,0.8) {\small $\theta$};
\draw  (5.7,0.8) circle (0.25cm);
\end{tikzpicture}
\caption{\small%
The numerical data corresponds to 
the state  \eqref{aksj1ty23asd12gg4}, 
where all the quantum numbers are zero apart from ${\tt M}=1$ and ${\tt L}_{\tt n}=1$. 
The dashed lines represent $\Im m(\theta)=\frac{\pi}{2},\pm\frac{1}{2}(\pi-\gamma)$.
\label{state7}}
\end{figure}

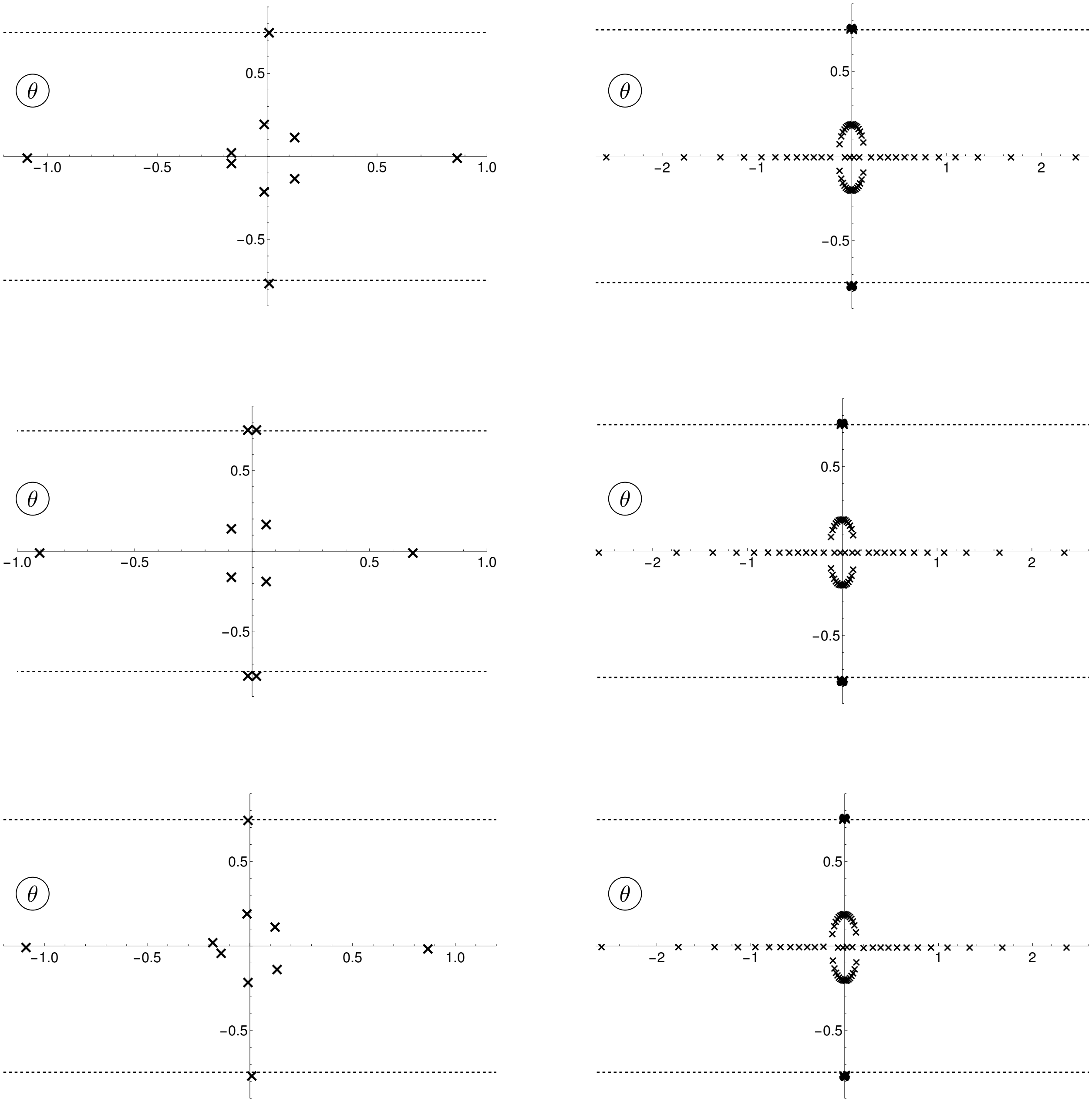
\begin{figure}
\begin{tikzpicture}
\node at (0,3) {$N=20$};
\node at (9,3) {$N=200$};
\node at (0,0) {\includegraphics[width=7.5cm]{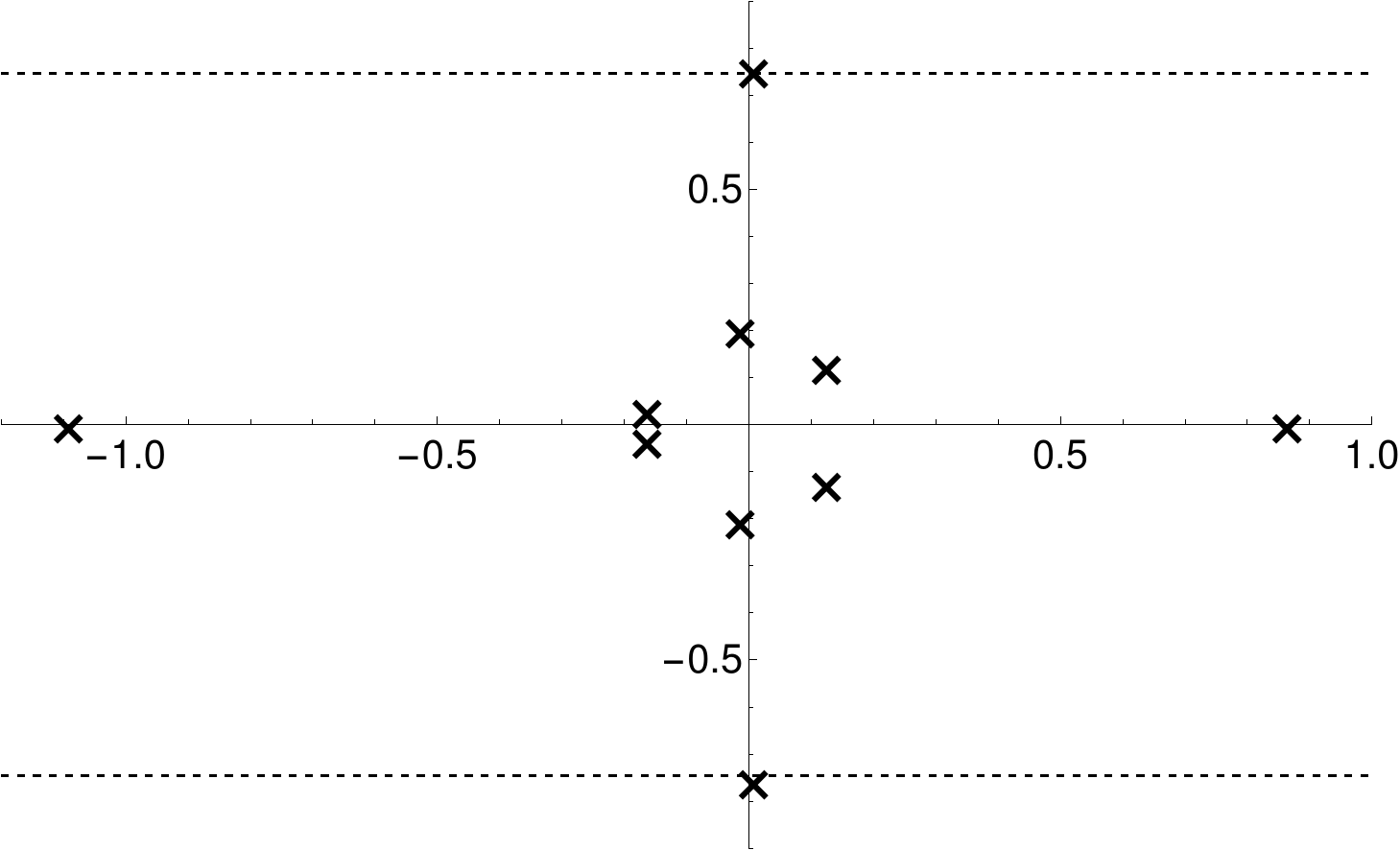}};
\node at (-3.3,1) {\small $\theta$};
\draw  (-3.3,1) circle (0.25cm);
\node at (9,0) {\includegraphics[width=7.5cm]{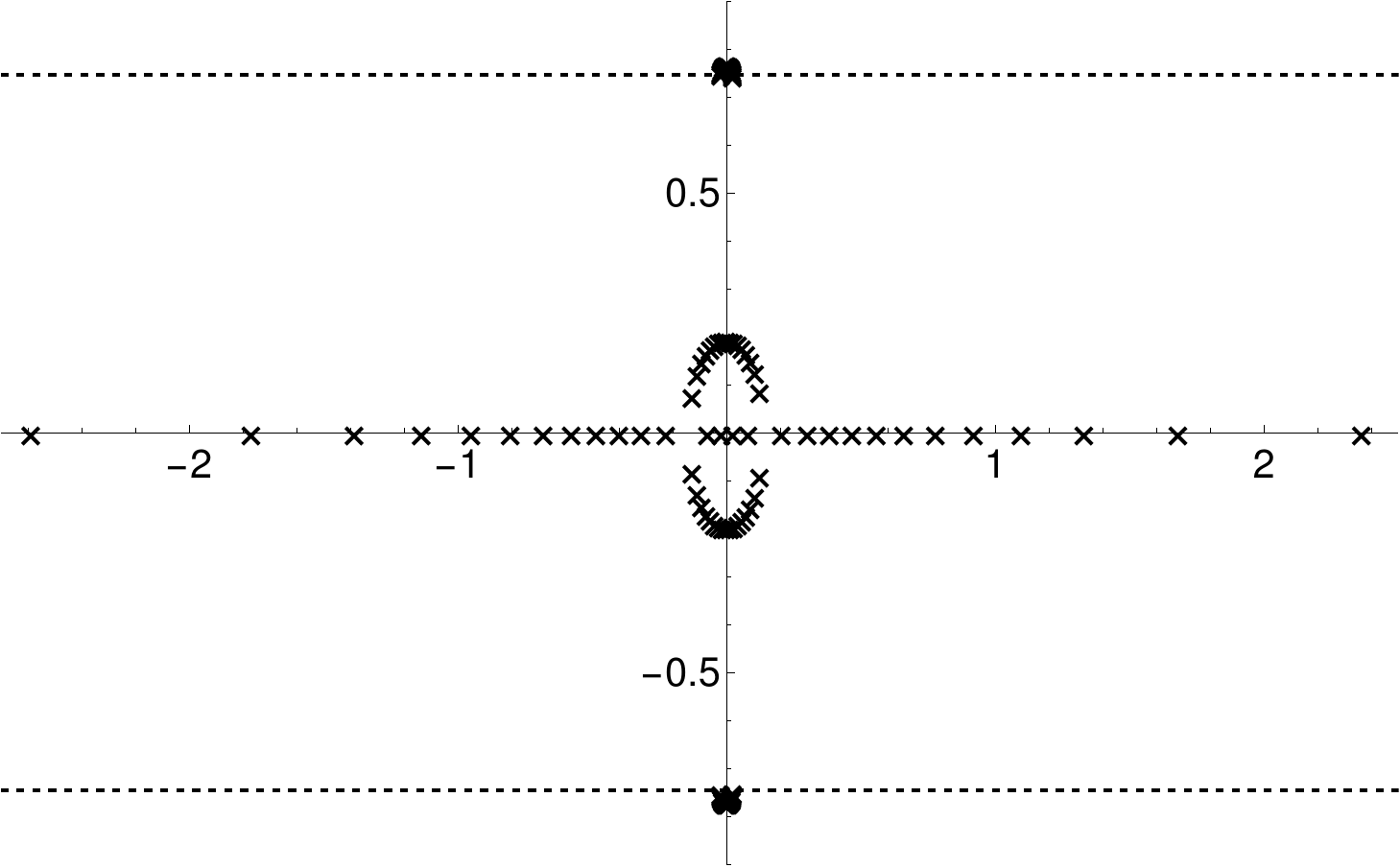}};
\node at (5.7,1) {\small $\theta$};
\draw  (5.7,01) circle (0.25cm);
\node at (0,-6) {\includegraphics[width=7.5cm]{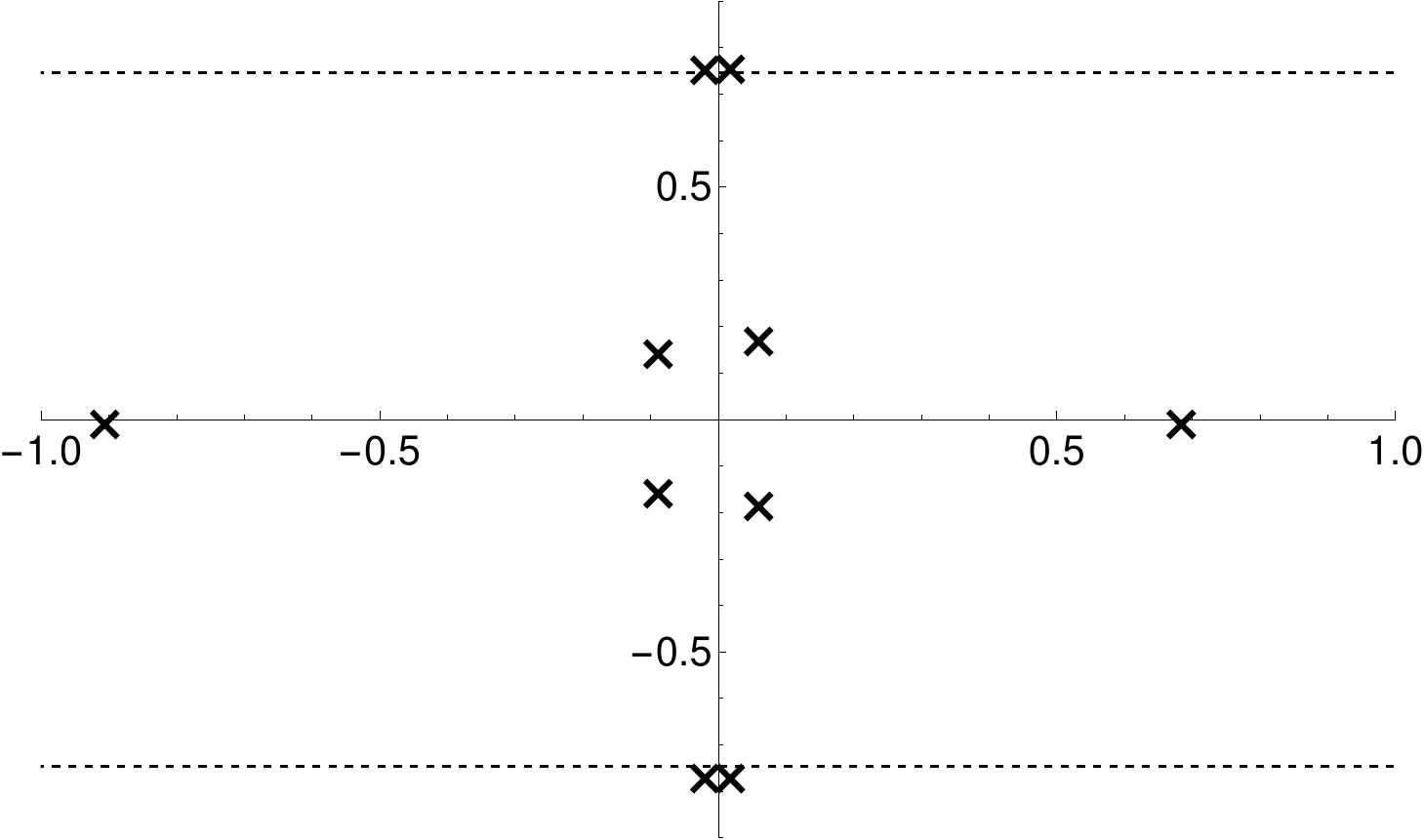}};
\node at (-3.3,-5.2) {\small $\theta$};
\draw  (-3.3,-5.2) circle (0.25cm);
\node at (9,-6) {\includegraphics[width=7.5cm]{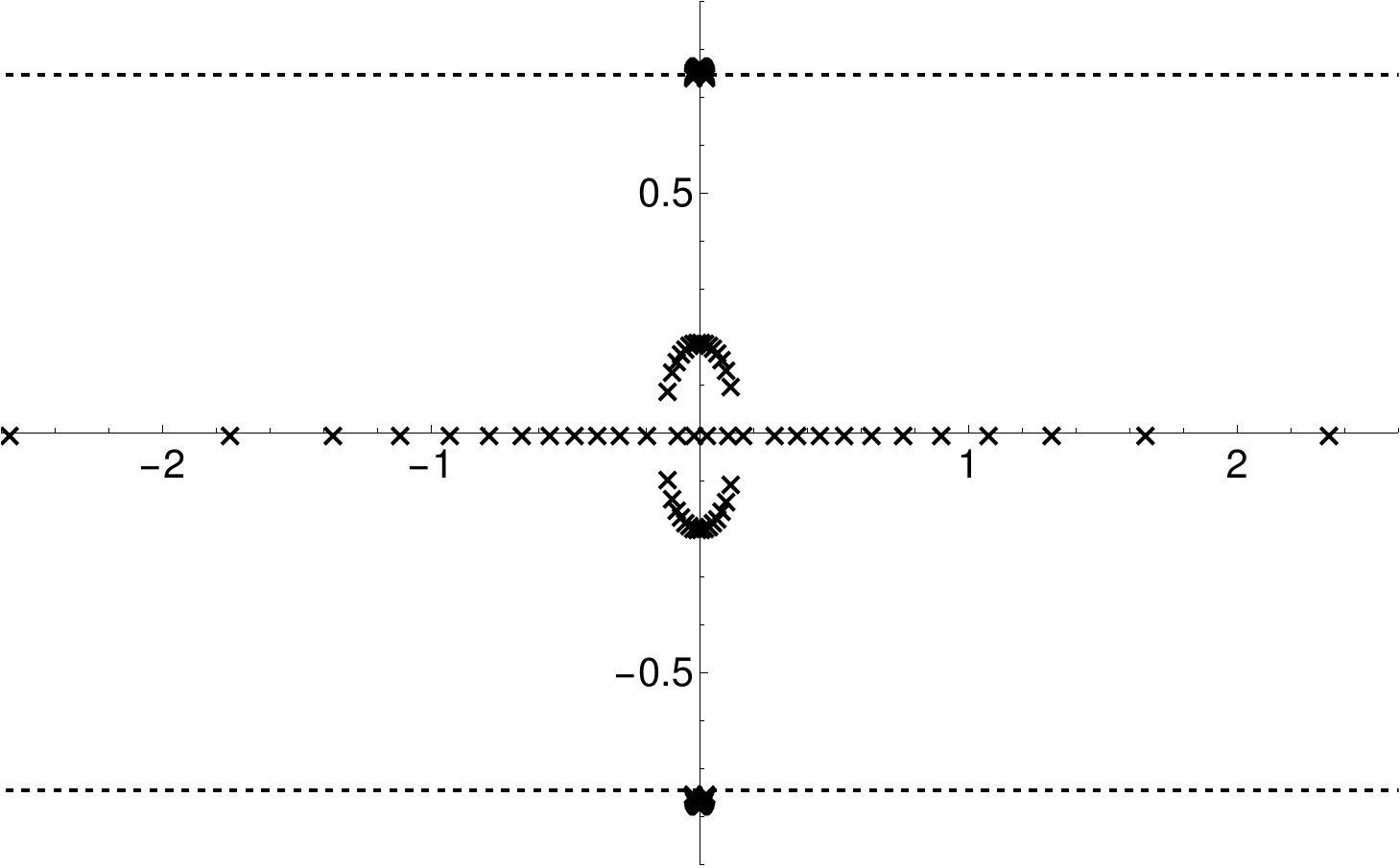}};
\node at (5.7,-5.2) {\small $\theta$};
\draw  (5.7,-5.2) circle (0.25cm);
\node at (0,-12) {\includegraphics[width=7.5cm]{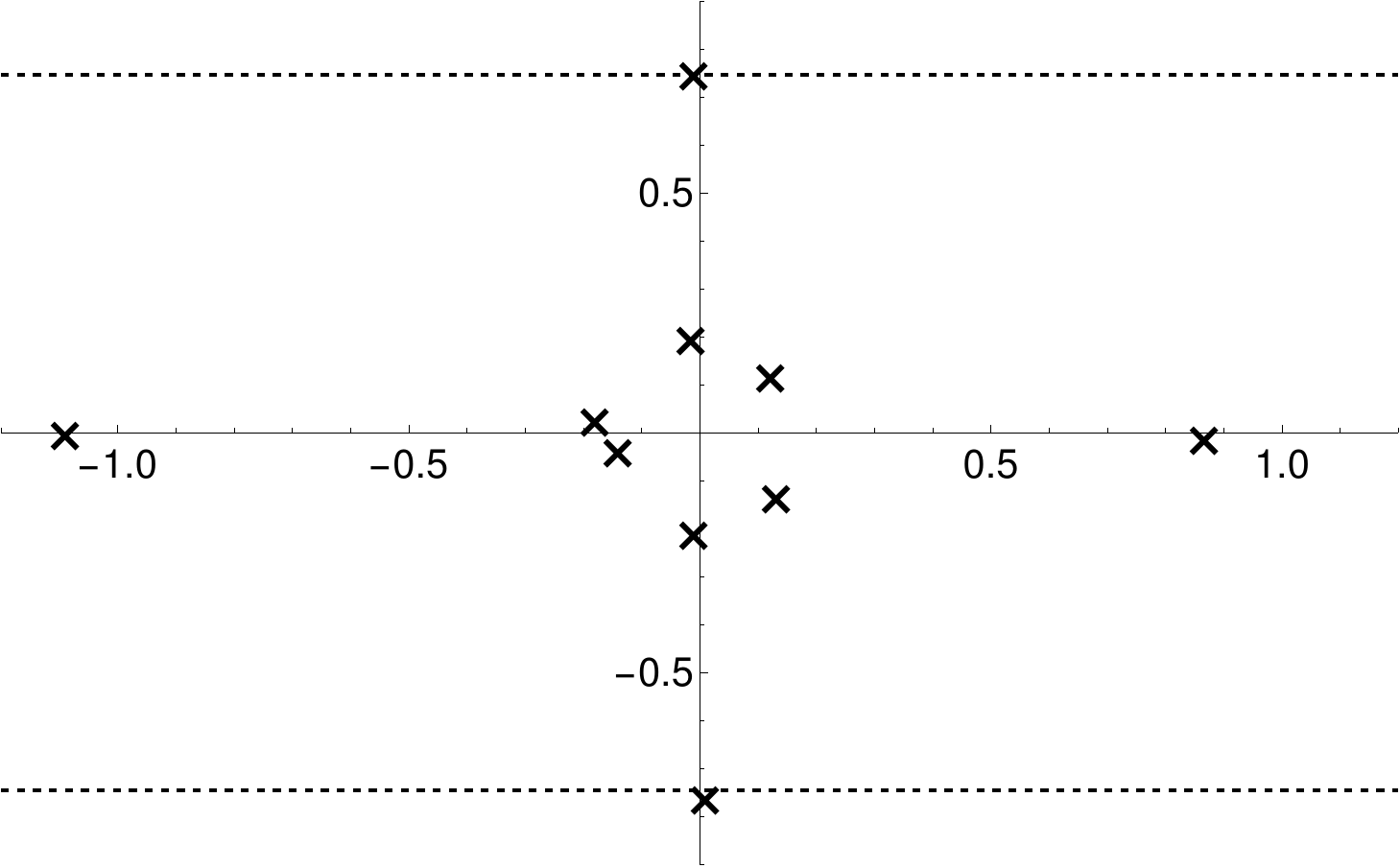}};
\node at (-3.3,-11.2) {\small $\theta$};
\draw  (-3.3,-11.2) circle (0.25cm);
\node at (9,-12) {\includegraphics[width=7.5cm]{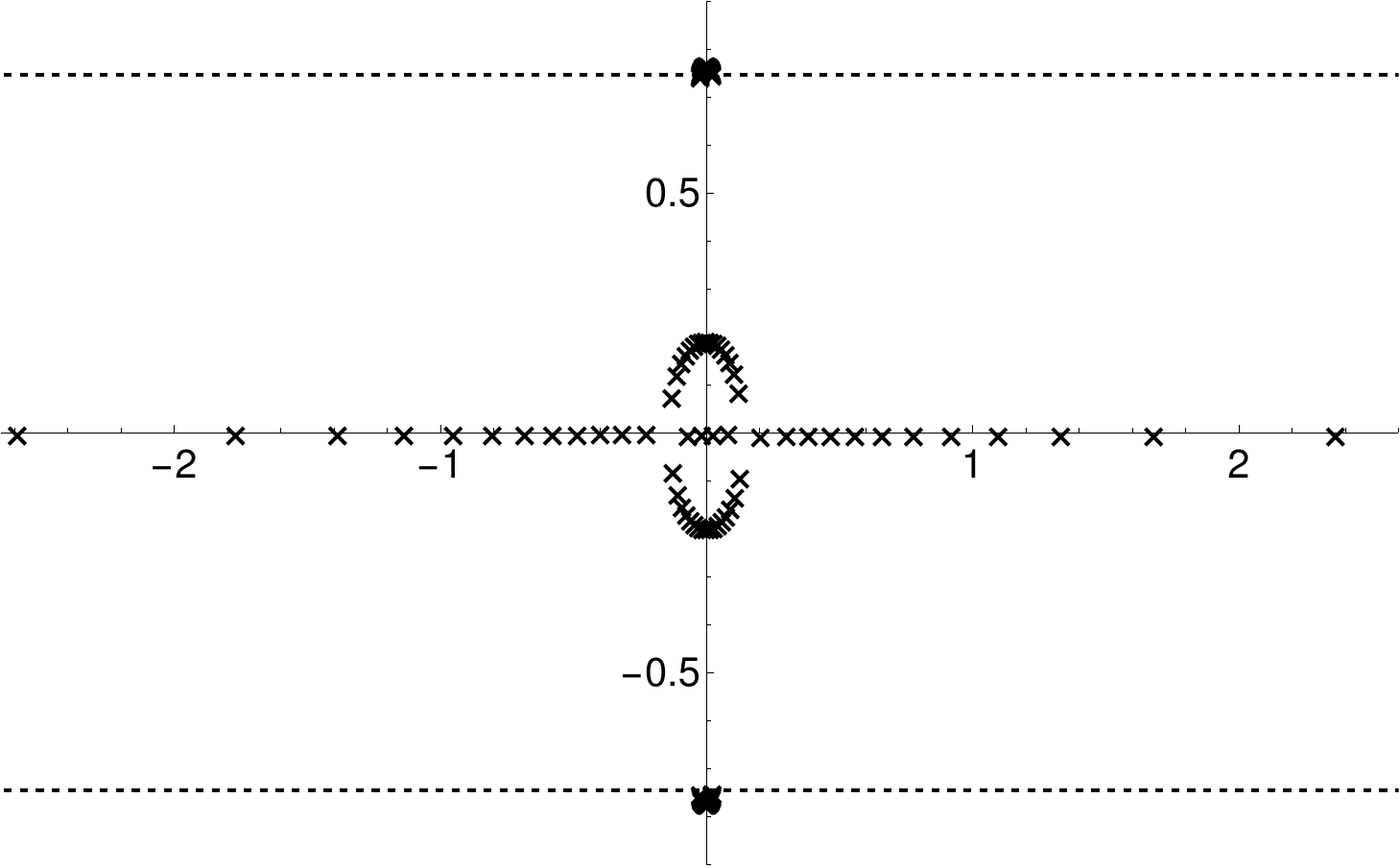}};
\node at (5.7,-11.2) {\small $\theta$};
\draw  (5.7,-11.2) circle (0.25cm);
\end{tikzpicture}
\caption{\small%
Depicted are the patterns of Bethe roots for the states, from top to bottom,
 $\bm{\Psi}^{(5)}_N$,  $\bm{\Psi}^{(6)}_N$ and  $\bm{\Psi}^{(7)}_N$.
Though the patterns  for all three states look similar, the number of anomalous Bethe roots, clustering in the vicinity of
$\theta=\pm\frac{\ri}{2}(\frac{\pi}{5}+\gamma)$, is equal to $\frac{N}{10}$ for 
$\bm{\Psi}^{(6)}_N$ and $\frac{N}{10}-1$ for  $\bm{\Psi}^{(5)}_N$ and  $\bm{\Psi}^{(7)}_N$.
The dashed lines represent
$\Im m(\theta)=\pm \frac{1}{2}(\frac{\pi}{5}+\gamma)$. 
\label{figS5}}
\end{figure}

\FloatBarrier

\end{document}

%% file: ed_sigmaN_r3_k0.tex
\providecommand{\mapwidth}{15cm}
\providecommand{\mapyscale}{1}
\providecommand{\mapfont}{\footnotesize}
\providecommand{\mapleft}{-0.08}
\definecolor{gzero1}{HTML}{d62728}
\definecolor{gzero3}{HTML}{f5c400}
\definecolor{labelgold}{HTML}{8a6d00}
\tikzset{bar1/.style={fill=gzero1}, bar3/.style={fill=gzero3}, barmissing/.style={fill=black!20}}
\providecommand{\mapbar}[4]{\fill[#1] (#2,#4-0.105) rectangle (#3,#4+0.105);}
\providecommand{\maphatch}[5]{\begin{scope}\clip (#3,#5-0.105) rectangle (#4,#5+0.105);
  \pgfmathsetmacro{\hatchw}{(#4-#3)*(\mapwidth)/28.4527}%
  \foreach \t in {-0.3,-0.15,...,\hatchw}{\draw[#1, line width=0.9pt] (#3,#5) ++(\t cm,-0.15cm*#2) -- ++(0.3cm,0.3cm*#2);}\end{scope}}
\begin{tikzpicture}[x=\mapwidth, y=\mapyscale cm, >={Stealth[length=1.6mm, open]}, font=\mapfont]
\useasboundingbox (\mapleft,-1.864) rectangle (1,6.608);
\draw[gray, dotted, line width=0.5pt] (0.333333,-0.914) -- (0.333333,4.877);
\draw[gray, dotted, line width=0.5pt] (0.666667,-0.914) -- (0.666667,4.877);
\draw[black!30, line width=0.4pt] (0.225586,5.790) -- (0.225586,6.416);
\draw[black!30, line width=0.4pt] (0.388709,5.790) -- (0.388709,6.416);
\draw[black!30, line width=0.4pt] (0.611291,5.790) -- (0.611291,6.416);
\draw[black!30, line width=0.4pt] (0.748228,5.790) -- (0.748228,6.416);
\mapbar{bar1}{0.009549}{0.238679}{0.000}
\maphatch{gzero3}{1}{0.238679}{0.427988}{0.000}
\mapbar{bar1}{0.427988}{0.611291}{0.000}
\maphatch{gzero3}{1}{0.611291}{0.787507}{0.000}
\mapbar{bar1}{0.787507}{0.990451}{0.000}
\node[anchor=east] at (-0.008,0.000) {$N=6$};
\draw[gzero1,black, line width=0.4pt] (0.009549,0.229) -- (0.009549,0.330) -- (0.238679,0.330) -- (0.238679,0.229);
\node[anchor=south, text=gzero1,black, fill=white, inner sep=1pt, font=\footnotesize] at (0.124114,0.406) {$\textcolor{black}{\sigma_N{=}+}$};
\draw[labelgold, line width=0.4pt] (0.238679,0.229) -- (0.238679,0.330) -- (0.427988,0.330) -- (0.427988,0.229);
\node[anchor=south, text=labelgold, fill=white, inner sep=1pt, font=\footnotesize] at (0.333333,0.406) {$\textcolor{black}{\sigma_N{=}+}$};
\draw[gzero1,black, line width=0.4pt] (0.427988,0.229) -- (0.427988,0.330) -- (0.611291,0.330) -- (0.611291,0.229);
\node[anchor=south, text=gzero1,black, fill=white, inner sep=1pt, font=\footnotesize] at (0.519640,0.406) {$\textcolor{black}{\sigma_N{=}-}$};
\draw[labelgold, line width=0.4pt] (0.611291,0.229) -- (0.611291,0.330) -- (0.787507,0.330) -- (0.787507,0.229);
\node[anchor=south, text=labelgold, fill=white, inner sep=1pt, font=\footnotesize] at (0.699399,0.406) {$\textcolor{black}{\sigma_N{=}+}$};
\draw[gzero1,black, line width=0.4pt] (0.787507,0.229) -- (0.787507,0.330) -- (0.990451,0.330) -- (0.990451,0.229);
\node[anchor=south, text=gzero1,black, fill=white, inner sep=1pt, font=\footnotesize] at (0.888979,0.406) {$\textcolor{black}{\sigma_N{=}+}$};
\mapbar{bar1}{0.009549}{0.225586}{1.549}
\maphatch{gzero3}{1}{0.225586}{0.401802}{1.549}
\mapbar{bar1}{0.401802}{0.611291}{1.549}
\maphatch{gzero3}{1}{0.611291}{0.761321}{1.549}
\mapbar{bar1}{0.761321}{0.990451}{1.549}
\node[anchor=east] at (-0.008,1.549) {$N=12$};
\draw[gzero1,black, line width=0.4pt] (0.009549,1.778) -- (0.009549,1.880) -- (0.225586,1.880) -- (0.225586,1.778);
\node[anchor=south, text=gzero1,black, fill=white, inner sep=1pt, font=\footnotesize] at (0.117567,1.956) {$\textcolor{black}{\sigma_N{=}+}$};
\draw[labelgold, line width=0.4pt] (0.225586,1.778) -- (0.225586,1.880) -- (0.401802,1.880) -- (0.401802,1.778);
\node[anchor=south, text=labelgold, fill=white, inner sep=1pt, font=\footnotesize] at (0.313694,1.956) {$\textcolor{black}{\sigma_N{=}+}$};
\draw[gzero1,black, line width=0.4pt] (0.401802,1.778) -- (0.401802,1.880) -- (0.611291,1.880) -- (0.611291,1.778);
\node[anchor=south, text=gzero1,black, fill=white, inner sep=1pt, font=\footnotesize] at (0.506547,1.956) {$\textcolor{black}{\sigma_N{=}+}$};
\draw[labelgold, line width=0.4pt] (0.611291,1.778) -- (0.611291,1.880) -- (0.761321,1.880) -- (0.761321,1.778);
\node[anchor=south, text=labelgold, fill=white, inner sep=1pt, font=\footnotesize] at (0.686306,1.956) {$\textcolor{black}{\sigma_N{=}+}$};
\draw[gzero1,black, line width=0.4pt] (0.761321,1.778) -- (0.761321,1.880) -- (0.990451,1.880) -- (0.990451,1.778);
\node[anchor=south, text=gzero1,black, fill=white, inner sep=1pt, font=\footnotesize] at (0.875886,1.956) {$\textcolor{black}{\sigma_N{=}+}$};
\mapbar{bar1}{0.009549}{0.225586}{3.099}
\maphatch{gzero3}{1}{0.225586}{0.388709}{3.099}
\mapbar{bar1}{0.388709}{0.611291}{3.099}
\maphatch{gzero3}{1}{0.611291}{0.748228}{3.099}
\mapbar{bar1}{0.748228}{0.990451}{3.099}
\node[anchor=east] at (-0.008,3.099) {$N=18$};
\draw[gzero1,black, line width=0.4pt] (0.009549,3.327) -- (0.009549,3.429) -- (0.225586,3.429) -- (0.225586,3.327);
\node[anchor=south, text=gzero1,black, fill=white, inner sep=1pt, font=\footnotesize] at (0.117567,3.505) {$\textcolor{black}{\sigma_N{=}+}$};
\draw[labelgold, line width=0.4pt] (0.225586,3.327) -- (0.225586,3.429) -- (0.388709,3.429) -- (0.388709,3.327);
\node[anchor=south, text=labelgold, fill=white, inner sep=1pt, font=\footnotesize] at (0.307147,3.505) {$\textcolor{black}{\sigma_N{=}+}$};
\draw[gzero1,black, line width=0.4pt] (0.388709,3.327) -- (0.388709,3.429) -- (0.611291,3.429) -- (0.611291,3.327);
\node[anchor=south, text=gzero1,black, fill=white, inner sep=1pt, font=\footnotesize] at (0.500000,3.505) {$\textcolor{black}{\sigma_N{=}-}$};
\draw[labelgold, line width=0.4pt] (0.611291,3.327) -- (0.611291,3.429) -- (0.748228,3.429) -- (0.748228,3.327);
\node[anchor=south, text=labelgold, fill=white, inner sep=1pt, font=\footnotesize] at (0.679760,3.505) {$\textcolor{black}{\sigma_N{=}+}$};
\draw[gzero1,black, line width=0.4pt] (0.748228,3.327) -- (0.748228,3.429) -- (0.990451,3.429) -- (0.990451,3.327);
\node[anchor=south, text=gzero1,black, fill=white, inner sep=1pt, font=\footnotesize] at (0.869339,3.505) {$\textcolor{black}{\sigma_N{=}+}$};
\mapbar{bar1}{0.009549}{0.225586}{4.648}
\maphatch{gzero3}{1}{0.225586}{0.388709}{4.648}
\mapbar{bar1}{0.388709}{0.611291}{4.648}
\maphatch{gzero3}{1}{0.611291}{0.748228}{4.648}
\mapbar{bar1}{0.748228}{0.990451}{4.648}
\node[anchor=east] at (-0.008,4.648) {$N=24$};
\draw[gzero1,black, line width=0.4pt] (0.009549,4.877) -- (0.009549,4.978) -- (0.225586,4.978) -- (0.225586,4.877);
\node[anchor=south, text=gzero1,black, fill=white, inner sep=1pt, font=\footnotesize] at (0.117567,5.055) {$\textcolor{black}{\sigma_N{=}+}$};
\draw[labelgold, line width=0.4pt] (0.225586,4.877) -- (0.225586,4.978) -- (0.388709,4.978) -- (0.388709,4.877);
\node[anchor=south, text=labelgold, fill=white, inner sep=1pt, font=\footnotesize] at (0.307147,5.055) {$\textcolor{black}{\sigma_N{=}+}$};
\draw[gzero1,black, line width=0.4pt] (0.388709,4.877) -- (0.388709,4.978) -- (0.611291,4.978) -- (0.611291,4.877);
\node[anchor=south, text=gzero1,black, fill=white, inner sep=1pt, font=\footnotesize] at (0.500000,5.055) {$\textcolor{black}{\sigma_N{=}+}$};
\draw[labelgold, line width=0.4pt] (0.611291,4.877) -- (0.611291,4.978) -- (0.748228,4.978) -- (0.748228,4.877);
\node[anchor=south, text=labelgold, fill=white, inner sep=1pt, font=\footnotesize] at (0.679760,5.055) {$\textcolor{black}{\sigma_N{=}+}$};
\draw[gzero1,black, line width=0.4pt] (0.748228,4.877) -- (0.748228,4.978) -- (0.990451,4.978) -- (0.990451,4.877);
\node[anchor=south, text=gzero1,black, fill=white, inner sep=1pt, font=\footnotesize] at (0.869339,5.055) {$\textcolor{black}{\sigma_N{=}+}$};
\node[anchor=south, fill=white, inner sep=1pt, font=\small] at (0.117567,5.867) {$\Sigma_{1}$};
\node[anchor=south, fill=white, inner sep=1pt, font=\small] at (0.307147,5.867) {$\Sigma_{2}$};
\node[anchor=south, fill=white, inner sep=1pt, font=\small] at (0.500000,5.867) {$\Sigma_{3}$};
\node[anchor=south, fill=white, inner sep=1pt, font=\small] at (0.679760,5.867) {$\Sigma_{4}$};
\node[anchor=south, fill=white, inner sep=1pt, font=\small] at (0.869339,5.867) {$\Sigma_{5}$};
\draw[line width=0.5pt] (0,-0.914) -- (1,-0.914);
\draw[line width=0.5pt] (0,-0.914) -- (0,-0.914);
\draw[line width=0.5pt] (0.000000,-0.914) -- (0.000000,-0.794); \node[anchor=north] at (0.000000,-0.964) {0};
\draw[line width=0.5pt] (0.333333,-0.914) -- (0.333333,-0.794); \node[anchor=north] at (0.333333,-0.964) {1/3};
\draw[line width=0.5pt] (0.666667,-0.914) -- (0.666667,-0.794); \node[anchor=north] at (0.666667,-0.964) {2/3};
\draw[line width=0.5pt] (1.000000,-0.914) -- (1.000000,-0.794); \node[anchor=north] at (1.000000,-0.964) {1};
\ifcsname ifmaplegend\endcsname\else\expandafter\newif\csname ifmaplegend\endcsname\maplegendtrue\fi
\ifmaplegend
\mapbar{bar1}{1.02}{1.06}{3.097} \node[anchor=west] at (1.065,3.097) {1-fold};
\maphatch{gzero3}{1}{1.02}{1.06}{2.497} \node[anchor=west] at (1.065,2.497) {3-fold, $\sigma_N=+1$};
\fi
\end{tikzpicture}

%% file: ed_sigmaN_r4_k0.tex
\providecommand{\mapwidth}{15cm}
\providecommand{\mapyscale}{1}
\providecommand{\mapfont}{\footnotesize}
\providecommand{\mapleft}{-0.08}
\definecolor{gzero1}{HTML}{d62728}
\definecolor{gzero4}{HTML}{f5c400}
\definecolor{labelgold}{HTML}{8a6d00}
\tikzset{bar1/.style={fill=gzero1}, bar4/.style={fill=gzero4}, barmissing/.style={fill=black!20}}
\providecommand{\mapbar}[4]{\fill[#1] (#2,#4-0.105) rectangle (#3,#4+0.105);}
\providecommand{\maphatch}[5]{\begin{scope}\clip (#3,#5-0.105) rectangle (#4,#5+0.105);
  \pgfmathsetmacro{\hatchw}{(#4-#3)*(\mapwidth)/28.4527}%
  \foreach \t in {-0.3,-0.15,...,\hatchw}{\draw[#1, line width=0.9pt] (#3,#5) ++(\t cm,-0.15cm*#2) -- ++(0.3cm,0.3cm*#2);}\end{scope}}
\begin{tikzpicture}[x=\mapwidth, y=\mapyscale cm, >={Stealth[length=1.6mm, open]}, font=\mapfont]
\useasboundingbox (\mapleft,-2.314) rectangle (1,5.059);
\draw[gray, dotted, line width=0.5pt] (0.250000,-0.914) -- (0.250000,3.327);
\draw[gray, dotted, line width=0.5pt] (0.500000,-0.914) -- (0.500000,3.327);
\draw[gray, dotted, line width=0.5pt] (0.750000,-0.914) -- (0.750000,3.327);
\draw[gray, dashed, line width=0.4pt] (0.5,-0.914) -- (0.5,3.327);
\draw[black!30, line width=0.4pt] (0.168294,4.241) -- (0.168294,4.867);
\draw[black!30, line width=0.4pt] (0.408673,4.241) -- (0.408673,4.867);
\draw[black!30, line width=0.4pt] (0.500000,4.241) -- (0.500000,4.867);
\draw[black!30, line width=0.4pt] (0.668294,4.241) -- (0.668294,4.867);
\draw[black!30, line width=0.4pt] (0.831706,4.241) -- (0.831706,4.867);
\mapbar{bar1}{0.009549}{0.168294}{0.000}
\maphatch{gzero4}{1}{0.168294}{0.399052}{0.000}
\mapbar{bar1}{0.399052}{0.500000}{0.000}
\mapbar{bar1}{0.500000}{0.649052}{0.000}
\maphatch{gzero4}{-1}{0.649052}{0.850948}{0.000}
\mapbar{bar1}{0.850948}{0.990451}{0.000}
\node[anchor=east] at (-0.008,0.000) {$N=8$};
\draw[gzero1,black, line width=0.4pt] (0.009549,0.229) -- (0.009549,0.330) -- (0.168294,0.330) -- (0.168294,0.229);
\node[anchor=south, text=gzero1,black, fill=white, inner sep=1pt, font=\footnotesize] at (0.088922,0.406) {$\textcolor{black}{\sigma_N{=}+}$};
\draw[labelgold, line width=0.4pt] (0.168294,0.229) -- (0.168294,0.330) -- (0.399052,0.330) -- (0.399052,0.229);
\node[anchor=south, text=labelgold, fill=white, inner sep=1pt, font=\footnotesize] at (0.283673,0.406) {$\textcolor{black}{\sigma_N{=}+}$};
\draw[gzero1,black, line width=0.4pt] (0.399052,0.229) -- (0.399052,0.330) -- (0.500000,0.330) -- (0.500000,0.229);
\node[anchor=south, text=gzero1,black, fill=white, inner sep=1pt, font=\footnotesize] at (0.449526,0.406) {$\textcolor{black}{\sigma_N{=}+}$};
\draw[gzero1,black, line width=0.4pt] (0.500000,0.229) -- (0.500000,0.330) -- (0.649052,0.330) -- (0.649052,0.229);
\node[anchor=south, text=gzero1,black, fill=white, inner sep=1pt, font=\footnotesize] at (0.574526,0.406) {$\textcolor{black}{\sigma_N{=}+}$};
\draw[labelgold, line width=0.4pt] (0.649052,0.229) -- (0.649052,0.330) -- (0.850948,0.330) -- (0.850948,0.229);
\node[anchor=south, text=labelgold, fill=white, inner sep=1pt, font=\footnotesize] at (0.750000,0.406) {$\textcolor{black}{\sigma_N{=}-}$};
\draw[gzero1,black, line width=0.4pt] (0.850948,0.229) -- (0.850948,0.330) -- (0.990451,0.330) -- (0.990451,0.229);
\node[anchor=south, text=gzero1,black, fill=white, inner sep=1pt, font=\footnotesize] at (0.920699,0.406) {$\textcolor{black}{\sigma_N{=}+}$};
\mapbar{bar1}{0.009549}{0.168294}{1.549}
\maphatch{gzero4}{1}{0.168294}{0.408673}{1.549}
\mapbar{bar1}{0.408673}{0.500000}{1.549}
\mapbar{bar1}{0.500000}{0.668294}{1.549}
\maphatch{gzero4}{1}{0.668294}{0.831706}{1.549}
\mapbar{bar1}{0.831706}{0.990451}{1.549}
\node[anchor=east] at (-0.008,1.549) {$N=16$};
\draw[gzero1,black, line width=0.4pt] (0.009549,1.778) -- (0.009549,1.880) -- (0.168294,1.880) -- (0.168294,1.778);
\node[anchor=south, text=gzero1,black, fill=white, inner sep=1pt, font=\footnotesize] at (0.088922,1.956) {$\textcolor{black}{\sigma_N{=}+}$};
\draw[labelgold, line width=0.4pt] (0.168294,1.778) -- (0.168294,1.880) -- (0.408673,1.880) -- (0.408673,1.778);
\node[anchor=south, text=labelgold, fill=white, inner sep=1pt, font=\footnotesize] at (0.288484,1.956) {$\textcolor{black}{\sigma_N{=}+}$};
\draw[gzero1,black, line width=0.4pt] (0.408673,1.778) -- (0.408673,1.880) -- (0.500000,1.880) -- (0.500000,1.778);
\node[anchor=south, text=gzero1,black, fill=white, inner sep=1pt, font=\footnotesize] at (0.454337,1.956) {$\textcolor{black}{\sigma_N{=}+}$};
\draw[gzero1,black, line width=0.4pt] (0.500000,1.778) -- (0.500000,1.880) -- (0.668294,1.880) -- (0.668294,1.778);
\node[anchor=south, text=gzero1,black, fill=white, inner sep=1pt, font=\footnotesize] at (0.584147,1.956) {$\textcolor{black}{\sigma_N{=}+}$};
\draw[labelgold, line width=0.4pt] (0.668294,1.778) -- (0.668294,1.880) -- (0.831706,1.880) -- (0.831706,1.778);
\node[anchor=south, text=labelgold, fill=white, inner sep=1pt, font=\footnotesize] at (0.750000,1.956) {$\textcolor{black}{\sigma_N{=}+}$};
\draw[gzero1,black, line width=0.4pt] (0.831706,1.778) -- (0.831706,1.880) -- (0.990451,1.880) -- (0.990451,1.778);
\node[anchor=south, text=gzero1,black, fill=white, inner sep=1pt, font=\footnotesize] at (0.911078,1.956) {$\textcolor{black}{\sigma_N{=}+}$};
\mapbar{bar1}{0.009549}{0.158673}{3.099}
\maphatch{gzero4}{1}{0.158673}{0.168294}{3.099}
\maphatch{gzero4}{1}{0.168294}{0.408673}{3.099}
\mapbar{bar1}{0.408673}{0.500000}{3.099}
\mapbar{bar1}{0.500000}{0.668294}{3.099}
\maphatch{gzero4}{-1}{0.668294}{0.831706}{3.099}
\mapbar{bar1}{0.831706}{0.990451}{3.099}
\node[anchor=east] at (-0.008,3.099) {$N=24$};
\draw[gzero1,black, line width=0.4pt] (0.009549,3.327) -- (0.009549,3.429) -- (0.158673,3.429) -- (0.158673,3.327);
\node[anchor=south, text=gzero1,black, fill=white, inner sep=1pt, font=\footnotesize] at (0.084111,3.505) {$\textcolor{black}{\sigma_N{=}+}$};
\draw[labelgold, line width=0.4pt] (0.158673,3.327) -- (0.158673,3.429) -- (0.408673,3.429) -- (0.408673,3.327);
\node[anchor=south, text=labelgold, fill=white, inner sep=1pt, font=\footnotesize] at (0.288484,3.505) {$\textcolor{black}{\sigma_N{=}+}$};
\draw[gzero1,black, line width=0.4pt] (0.408673,3.327) -- (0.408673,3.429) -- (0.500000,3.429) -- (0.500000,3.327);
\node[anchor=south, text=gzero1,black, fill=white, inner sep=1pt, font=\footnotesize] at (0.454337,3.505) {$\textcolor{black}{\sigma_N{=}+}$};
\draw[gzero1,black, line width=0.4pt] (0.500000,3.327) -- (0.500000,3.429) -- (0.668294,3.429) -- (0.668294,3.327);
\node[anchor=south, text=gzero1,black, fill=white, inner sep=1pt, font=\footnotesize] at (0.584147,3.505) {$\textcolor{black}{\sigma_N{=}+}$};
\draw[labelgold, line width=0.4pt] (0.668294,3.327) -- (0.668294,3.429) -- (0.831706,3.429) -- (0.831706,3.327);
\node[anchor=south, text=labelgold, fill=white, inner sep=1pt, font=\footnotesize] at (0.750000,3.505) {$\textcolor{black}{\sigma_N{=}-}$};
\draw[gzero1,black, line width=0.4pt] (0.831706,3.327) -- (0.831706,3.429) -- (0.990451,3.429) -- (0.990451,3.327);
\node[anchor=south, text=gzero1,black, fill=white, inner sep=1pt, font=\footnotesize] at (0.911078,3.505) {$\textcolor{black}{\sigma_N{=}+}$};
\node[anchor=south, fill=white, inner sep=1pt, font=\small] at (0.084111,4.318) {$\Sigma_{1}$};
\node[anchor=south, fill=white, inner sep=1pt, font=\small] at (0.288484,4.318) {$\Sigma_{2}$};
\node[anchor=south, fill=white, inner sep=1pt, font=\small] at (0.454337,4.318) {$\Sigma_{3}^{(<)}$};
\node[anchor=south, fill=white, inner sep=1pt, font=\small] at (0.584147,4.318) {$\Sigma_{3}^{(>)}$};
\node[anchor=south, fill=white, inner sep=1pt, font=\small] at (0.750000,4.318) {$\Sigma_{4}$};
\node[anchor=south, fill=white, inner sep=1pt, font=\small] at (0.911078,4.318) {$\Sigma_{5}$};
\draw[line width=0.5pt] (0,-0.914) -- (1,-0.914);
\draw[line width=0.5pt] (0,-0.914) -- (0,-0.914);
\draw[line width=0.5pt] (0.000000,-0.914) -- (0.000000,-0.794); \node[anchor=north] at (0.000000,-0.964) {0};
\draw[line width=0.5pt] (0.250000,-0.914) -- (0.250000,-0.794); \node[anchor=north] at (0.250000,-0.964) {1/4};
\draw[line width=0.5pt] (0.500000,-0.914) -- (0.500000,-0.794); \node[anchor=north] at (0.500000,-0.964) {2/4};
\draw[line width=0.5pt] (0.750000,-0.914) -- (0.750000,-0.794); \node[anchor=north] at (0.750000,-0.964) {3/4};
\draw[line width=0.5pt] (1.000000,-0.914) -- (1.000000,-0.794); \node[anchor=north] at (1.000000,-0.964) {1};
\ifcsname ifmaplegend\endcsname\else\expandafter\newif\csname ifmaplegend\endcsname\maplegendtrue\fi
\ifmaplegend
\mapbar{bar1}{1.02}{1.06}{2.622} \node[anchor=west] at (1.065,2.622) {1-fold};
\maphatch{gzero4}{1}{1.02}{1.06}{2.022} \node[anchor=west] at (1.065,2.022) {4-fold, $\sigma_N=+1$};
\maphatch{gzero4}{-1}{1.02}{1.06}{1.422} \node[anchor=west] at (1.065,1.422) {4-fold, $\sigma_N=-1$};
\fi
\end{tikzpicture}

%% file: ed_sigmaN_r5_k0.tex
\providecommand{\mapwidth}{15cm}
\providecommand{\mapyscale}{1}
\providecommand{\mapfont}{\footnotesize}
\providecommand{\mapleft}{-0.08}
\definecolor{gzero1}{HTML}{d62728}
\definecolor{gzero5}{HTML}{f5c400}
\definecolor{labelgold}{HTML}{8a6d00}
\tikzset{bar1/.style={fill=gzero1}, bar5/.style={fill=gzero5}, barmissing/.style={fill=black!20}}
\providecommand{\mapbar}[4]{\fill[#1] (#2,#4-0.105) rectangle (#3,#4+0.105);}
\providecommand{\maphatch}[5]{\begin{scope}\clip (#3,#5-0.105) rectangle (#4,#5+0.105);
  \pgfmathsetmacro{\hatchw}{(#4-#3)*(\mapwidth)/28.4527}%
  \foreach \t in {-0.3,-0.15,...,\hatchw}{\draw[#1, line width=0.9pt] (#3,#5) ++(\t cm,-0.15cm*#2) -- ++(0.3cm,0.3cm*#2);}\end{scope}}
\begin{tikzpicture}[x=\mapwidth, y=\mapyscale cm, >={Stealth[length=1.6mm, open]}, font=\mapfont]
\useasboundingbox (\mapleft,-2.314) rectangle (1,4.494);
\draw[gray, dotted, line width=0.5pt] (0.200000,-0.914) -- (0.200000,2.261);
\draw[gray, dotted, line width=0.5pt] (0.400000,-0.914) -- (0.400000,2.261);
\draw[gray, dotted, line width=0.5pt] (0.600000,-0.914) -- (0.600000,2.261);
\draw[gray, dotted, line width=0.5pt] (0.800000,-0.914) -- (0.800000,2.261);
\draw[black!30, line width=0.4pt] (0.126381,3.632) -- (0.126381,4.282);
\draw[black!30, line width=0.4pt] (0.428393,3.632) -- (0.428393,4.282);
\draw[black!30, line width=0.4pt] (0.443468,3.632) -- (0.443468,4.282);
\draw[black!30, line width=0.4pt] (0.564069,3.632) -- (0.564069,4.282);
\draw[black!30, line width=0.4pt] (0.873619,3.632) -- (0.873619,4.282);
\mapbar{bar1}{0.009549}{0.126381}{0.000}
\maphatch{gzero5}{1}{0.126381}{0.443468}{0.000}
\maphatch{gzero5}{-1}{0.443468}{0.451006}{0.000}
\mapbar{bar1}{0.451006}{0.564069}{0.000}
\maphatch{gzero5}{1}{0.564069}{0.881156}{0.000}
\mapbar{bar1}{0.881156}{0.990451}{0.000}
\node[anchor=east] at (-0.008,0.000) {$N=10$};
\node[anchor=south, text=labelgold, fill=white, inner sep=1pt, font=\footnotesize] at (0.432866,0.921) {$\textcolor{black}{\sigma_N{=}-}$};
\draw[->, black!55, line width=0.4pt,black] (0.432866,0.951) -- (0.446931,0.388);
\draw[gzero1,black, line width=0.4pt] (0.009549,0.229) -- (0.009549,0.330) -- (0.126381,0.330) -- (0.126381,0.229);
\node[anchor=south, text=gzero1, fill=white, inner sep=1pt, font=\footnotesize] at (0.067965,0.406) {$\textcolor{black}{\sigma_N{=}+}$};
\draw[labelgold,black, line width=0.4pt] (0.126381,0.229) -- (0.126381,0.330) -- (0.443468,0.330) -- (0.443468,0.229);
\draw[labelgold,black, line width=0.4pt] (0.443468,0.330) -- (0.451006,0.330);
\node[anchor=south, text=labelgold, fill=white, inner sep=1pt, font=\footnotesize] at (0.284925,0.406) {$\textcolor{black}{\sigma_N{=}+}$};
\draw[gzero1,black, line width=0.4pt] (0.451006,0.229) -- (0.451006,0.330) -- (0.564069,0.330) -- (0.564069,0.229);
\node[anchor=south, text=gzero1, fill=white, inner sep=1pt, font=\footnotesize] at (0.507538,0.406) {$\textcolor{black}{\sigma_N{=}+}$};
\draw[labelgold, line width=0.4pt] (0.564069,0.229) -- (0.564069,0.330) -- (0.881156,0.330) -- (0.881156,0.229);
\node[anchor=south, text=labelgold, fill=white, inner sep=1pt, font=\footnotesize] at (0.722613,0.406) {$\textcolor{black}{\sigma_N{=}+}$};
\draw[gzero1,black, line width=0.4pt] (0.881156,0.229) -- (0.881156,0.330) -- (0.990451,0.330) -- (0.990451,0.229);
\node[anchor=south, text=gzero1, fill=white, inner sep=1pt, font=\footnotesize] at (0.935803,0.406) {$\textcolor{black}{\sigma_N{=}+}$};
\mapbar{bar1}{0.009549}{0.126381}{2.032}
\maphatch{gzero5}{1}{0.126381}{0.428393}{2.032}
\maphatch{gzero5}{-1}{0.428393}{0.443468}{2.032}
\mapbar{bar1}{0.443468}{0.564069}{2.032}
\maphatch{gzero5}{1}{0.564069}{0.873619}{2.032}
\mapbar{bar1}{0.873619}{0.990451}{2.032}
\node[anchor=east] at (-0.008,2.032) {$N=20$};
\draw[gzero1, line width=0.4pt,black] (0.009549,2.261) -- (0.009549,2.362) -- (0.126381,2.362) -- (0.126381,2.261);
\node[anchor=south, text=gzero1, fill=white, inner sep=1pt, font=\footnotesize] at (0.067965,2.438) {$\textcolor{black}{\sigma_N{=}+}$};
\draw[labelgold, line width=0.4pt,black] (0.126381,2.261) -- (0.126381,2.362) -- (0.428393,2.362) -- (0.428393,2.261);
\node[anchor=south, text=labelgold, fill=white, inner sep=1pt, font=\footnotesize] at (0.277387,2.438) {$\textcolor{black}{\sigma_N{=}+}$};
\draw[labelgold, line width=0.4pt,black] (0.428393,2.261) -- (0.428393,2.362) -- (0.443468,2.362) -- (0.443468,2.261);
\node[anchor=south, text=labelgold, fill=white, inner sep=1pt, font=\footnotesize] at (0.421866,2.921) {$\textcolor{black}{\sigma_N{=}-}$};
\draw[->, black!55, line width=0.4pt,black] (0.421866,2.951) -- (0.435931,2.388);
\draw[gzero1, line width=0.4pt,black] (0.443468,2.261) -- (0.443468,2.362) -- (0.564069,2.362) -- (0.564069,2.261);
\node[anchor=south, text=gzero1, fill=white, inner sep=1pt, font=\footnotesize] at (0.503769,2.438) {$\textcolor{black}{\sigma_N{=}+}$};
\draw[labelgold, line width=0.4pt,black] (0.564069,2.261) -- (0.564069,2.362) -- (0.873619,2.362) -- (0.873619,2.261);
\node[anchor=south, text=labelgold, fill=white, inner sep=1pt, font=\footnotesize] at (0.718844,2.438) {$\textcolor{black}{\sigma_N{=}+}$};
\draw[gzero1, line width=0.4pt,black] (0.873619,2.261) -- (0.873619,2.362) -- (0.990451,2.362) -- (0.990451,2.261);
\node[anchor=south, text=gzero1, fill=white, inner sep=1pt, font=\footnotesize] at (0.932035,2.438) {$\textcolor{black}{\sigma_N{=}+}$};
\node[anchor=south, fill=white, inner sep=1pt, font=\small] at (0.067965,3.734) {$\Sigma_{1}$};
\node[anchor=south, fill=white, inner sep=1pt, font=\small] at (0.277387,3.734) {$\Sigma_{2}^{(+)}$};
\node[anchor=south, fill=white, inner sep=1pt, font=\small] at (0.427289,4.343) {$\Sigma_{2}^{(-)}$};
\draw[->, ,black, line width=0.4pt] (0.427289,4.373) -- (0.435931,3.693);
\node[anchor=south, fill=white, inner sep=1pt, font=\small] at (0.503769,3.734) {$\Sigma_{3}$};
\node[anchor=south, fill=white, inner sep=1pt, font=\small] at (0.718844,3.734) {$\Sigma_{4}$};
\node[anchor=south, fill=white, inner sep=1pt, font=\small] at (0.932035,3.734) {$\Sigma_{5}$};
\draw[line width=0.5pt] (0,-0.914) -- (1,-0.914);
\draw[line width=0.5pt] (0,-0.914) -- (0,-0.914);
\draw[line width=0.5pt] (0.000000,-0.914) -- (0.000000,-0.794); \node[anchor=north] at (0.000000,-0.964) {0};
\draw[line width=0.5pt] (0.200000,-0.914) -- (0.200000,-0.794); \node[anchor=north] at (0.200000,-0.964) {1/5};
\draw[line width=0.5pt] (0.400000,-0.914) -- (0.400000,-0.794); \node[anchor=north] at (0.400000,-0.964) {2/5};
\draw[line width=0.5pt] (0.600000,-0.914) -- (0.600000,-0.794); \node[anchor=north] at (0.600000,-0.964) {3/5};
\draw[line width=0.5pt] (0.800000,-0.914) -- (0.800000,-0.794); \node[anchor=north] at (0.800000,-0.964) {4/5};
\draw[line width=0.5pt] (1.000000,-0.914) -- (1.000000,-0.794); \node[anchor=north] at (1.000000,-0.964) {1};
\ifcsname ifmaplegend\endcsname\else\expandafter\newif\csname ifmaplegend\endcsname\maplegendtrue\fi
\ifmaplegend
\mapbar{bar1}{1.02}{1.06}{2.640} \node[anchor=west] at (1.065,2.640) {1-fold};
\maphatch{gzero5}{1}{1.02}{1.06}{2.040} \node[anchor=west] at (1.065,2.040) {5-fold, $\sigma_N=+1$};
\maphatch{gzero5}{-1}{1.02}{1.06}{1.440} \node[anchor=west] at (1.065,1.440) {5-fold, $\sigma_N=-1$};
\fi
\end{tikzpicture}

%% file: ed_sigmaN_r6_k0.tex
\providecommand{\mapwidth}{15cm}
\providecommand{\mapyscale}{1}
\providecommand{\mapfont}{\footnotesize}
\providecommand{\mapleft}{-0.08}
\definecolor{gzero1}{HTML}{d62728}
\definecolor{gzero6}{HTML}{f5c400}
\definecolor{labelgold}{HTML}{8a6d00}
\tikzset{bar1/.style={fill=gzero1}, bar6/.style={fill=gzero6}, barmissing/.style={fill=black!20}}
\providecommand{\mapbar}[4]{\fill[#1] (#2,#4-0.105) rectangle (#3,#4+0.105);}
\providecommand{\maphatch}[5]{\begin{scope}\clip (#3,#5-0.105) rectangle (#4,#5+0.105);
  \pgfmathsetmacro{\hatchw}{(#4-#3)*(\mapwidth)/28.4527}%
  \foreach \t in {-0.3,-0.15,...,\hatchw}{\draw[#1, line width=0.9pt] (#3,#5) ++(\t cm,-0.15cm*#2) -- ++(0.3cm,0.3cm*#2);}\end{scope}}
\begin{tikzpicture}[x=\mapwidth, y=\mapyscale cm, >={Stealth[length=1.6mm, open]}, font=\mapfont]
\useasboundingbox (\mapleft,-1.864) rectangle (1,3.509);
\draw[gray, dotted, line width=0.5pt] (0.166667,-0.914) -- (0.166667,1.778);
\draw[gray, dotted, line width=0.5pt] (0.333333,-0.914) -- (0.333333,1.778);
\draw[gray, dotted, line width=0.5pt] (0.500000,-0.914) -- (0.500000,1.778);
\draw[gray, dotted, line width=0.5pt] (0.666667,-0.914) -- (0.666667,1.778);
\draw[gray, dotted, line width=0.5pt] (0.833333,-0.914) -- (0.833333,1.778);
\draw[gray, dashed, line width=0.4pt] (0.5,-0.914) -- (0.5,1.778);
\draw[black!30, line width=0.4pt] (0.098705,2.691) -- (0.098705,3.317);
\draw[black!30, line width=0.4pt] (0.444336,2.691) -- (0.444336,3.317);
\draw[black!30, line width=0.4pt] (0.500000,2.691) -- (0.500000,3.317);
\draw[black!30, line width=0.4pt] (0.586408,2.691) -- (0.586408,3.317);
\draw[black!30, line width=0.4pt] (0.901295,2.691) -- (0.901295,3.317);
\mapbar{bar1}{0.009549}{0.104854}{0.000}
\maphatch{gzero6}{1}{0.104854}{0.438187}{0.000}
\mapbar{bar1}{0.438187}{0.500000}{0.000}
\mapbar{bar1}{0.500000}{0.574110}{0.000}
\maphatch{gzero6}{-1}{0.574110}{0.901295}{0.000}
\mapbar{bar1}{0.901295}{0.990451}{0.000}
\node[anchor=east] at (-0.008,0.000) {$N=12$};
\draw[gzero1,black, line width=0.4pt] (0.009549,0.229) -- (0.009549,0.330) -- (0.104854,0.330) -- (0.104854,0.229);
\node[anchor=south, text=gzero1,black, fill=white, inner sep=1pt, font=\footnotesize] at (0.057201,0.406) {$\textcolor{black}{\sigma_N{=}+}$};
\draw[labelgold, line width=0.4pt] (0.104854,0.229) -- (0.104854,0.330) -- (0.438187,0.330) -- (0.438187,0.229);
\node[anchor=south, text=labelgold, fill=white, inner sep=1pt, font=\footnotesize] at (0.271520,0.406) {$\textcolor{black}{\sigma_N{=}+}$};
\draw[gzero1,black, line width=0.4pt] (0.438187,0.229) -- (0.438187,0.330) -- (0.500000,0.330) -- (0.500000,0.229);
\node[anchor=south, text=gzero1,black, fill=white, inner sep=1pt, font=\footnotesize] at (0.469094,0.406) {$\textcolor{black}{\sigma_N{=}+}$};
\draw[gzero1,black, line width=0.4pt] (0.500000,0.229) -- (0.500000,0.330) -- (0.574110,0.330) -- (0.574110,0.229);
\node[anchor=south, text=gzero1,black, fill=white, inner sep=1pt, font=\footnotesize] at (0.537055,0.406) {$\textcolor{black}{\sigma_N{=}+}$};
\draw[labelgold, line width=0.4pt] (0.574110,0.229) -- (0.574110,0.330) -- (0.901295,0.330) -- (0.901295,0.229);
\node[anchor=south, text=labelgold, fill=white, inner sep=1pt, font=\footnotesize] at (0.737703,0.406) {$\textcolor{black}{\sigma_N{=}-}$};
\draw[gzero1,black, line width=0.4pt] (0.901295,0.229) -- (0.901295,0.330) -- (0.990451,0.330) -- (0.990451,0.229);
\node[anchor=south, text=gzero1,black, fill=white, inner sep=1pt, font=\footnotesize] at (0.945873,0.406) {$\textcolor{black}{\sigma_N{=}+}$};
\mapbar{bar1}{0.015698}{0.098705}{1.549}
\maphatch{gzero6}{1}{0.098705}{0.444336}{1.549}
\mapbar{bar1}{0.444336}{0.500000}{1.549}
\mapbar{bar1}{0.500000}{0.586408}{1.549}
\maphatch{gzero6}{1}{0.586408}{0.901295}{1.549}
\mapbar{bar1}{0.901295}{0.990451}{1.549}
\node[anchor=east] at (-0.008,1.549) {$N=24$};
\draw[gzero1,black, line width=0.4pt] (0.015698,1.778) -- (0.015698,1.880) -- (0.098705,1.880) -- (0.098705,1.778);
\node[anchor=south, text=gzero1,black, fill=white, inner sep=1pt, font=\footnotesize] at (0.057201,1.956) {$\textcolor{black}{\sigma_N{=}+}$};
\draw[labelgold, line width=0.4pt] (0.098705,1.778) -- (0.098705,1.880) -- (0.444336,1.880) -- (0.444336,1.778);
\node[anchor=south, text=labelgold, fill=white, inner sep=1pt, font=\footnotesize] at (0.271520,1.956) {$\textcolor{black}{\sigma_N{=}+}$};
\draw[gzero1,black, line width=0.4pt] (0.444336,1.778) -- (0.444336,1.880) -- (0.500000,1.880) -- (0.500000,1.778);
\node[anchor=south, text=gzero1,black, fill=white, inner sep=1pt, font=\footnotesize] at (0.472168,1.956) {$\textcolor{black}{\sigma_N{=}+}$};
\draw[gzero1,black, line width=0.4pt] (0.500000,1.778) -- (0.500000,1.880) -- (0.586408,1.880) -- (0.586408,1.778);
\node[anchor=south, text=gzero1,black, fill=white, inner sep=1pt, font=\footnotesize] at (0.543204,1.956) {$\textcolor{black}{\sigma_N{=}+}$};
\draw[labelgold, line width=0.4pt] (0.586408,1.778) -- (0.586408,1.880) -- (0.901295,1.880) -- (0.901295,1.778);
\node[anchor=south, text=labelgold, fill=white, inner sep=1pt, font=\footnotesize] at (0.743851,1.956) {$\textcolor{black}{\sigma_N{=}+}$};
\draw[gzero1,black, line width=0.4pt] (0.901295,1.778) -- (0.901295,1.880) -- (0.990451,1.880) -- (0.990451,1.778);
\node[anchor=south, text=gzero1,black, fill=white, inner sep=1pt, font=\footnotesize] at (0.945873,1.956) {$\textcolor{black}{\sigma_N{=}+}$};
\node[anchor=south, fill=white, inner sep=1pt, font=\small] at (0.057201,2.769) {$\Sigma_{1}$};
\node[anchor=south, fill=white, inner sep=1pt, font=\small] at (0.271520,2.769) {$\Sigma_{2}$};
\node[anchor=south, fill=white, inner sep=1pt, font=\small] at (0.472168,2.769) {$\Sigma_{3}^{(<)}$};
\node[anchor=south, fill=white, inner sep=1pt, font=\small] at (0.543204,2.769) {$\Sigma_{3}^{(>)}$};
\node[anchor=south, fill=white, inner sep=1pt, font=\small] at (0.743851,2.769) {$\Sigma_{4}$};
\node[anchor=south, fill=white, inner sep=1pt, font=\small] at (0.945873,2.769) {$\Sigma_{5}$};
\draw[line width=0.5pt] (0,-0.914) -- (1,-0.914);
\draw[line width=0.5pt] (0,-0.914) -- (0,-0.914);
\draw[line width=0.5pt] (0.000000,-0.914) -- (0.000000,-0.794); \node[anchor=north] at (0.000000,-0.964) {0};
\draw[line width=0.5pt] (0.166667,-0.914) -- (0.166667,-0.794); \node[anchor=north] at (0.166667,-0.964) {1/6};
\draw[line width=0.5pt] (0.333333,-0.914) -- (0.333333,-0.794); \node[anchor=north] at (0.333333,-0.964) {2/6};
\draw[line width=0.5pt] (0.500000,-0.914) -- (0.500000,-0.794); \node[anchor=north] at (0.500000,-0.964) {3/6};
\draw[line width=0.5pt] (0.666667,-0.914) -- (0.666667,-0.794); \node[anchor=north] at (0.666667,-0.964) {4/6};
\draw[line width=0.5pt] (0.833333,-0.914) -- (0.833333,-0.794); \node[anchor=north] at (0.833333,-0.964) {5/6};
\draw[line width=0.5pt] (1.000000,-0.914) -- (1.000000,-0.794); \node[anchor=north] at (1.000000,-0.964) {1};
\node[anchor=north] at (0.5,-1.6) {$\gamma/\pi$};
\ifcsname ifmaplegend\endcsname\else\expandafter\newif\csname ifmaplegend\endcsname\maplegendtrue\fi
\ifmaplegend
\mapbar{bar1}{1.02}{1.06}{1.847} \node[anchor=west] at (1.065,1.847) {1-fold};
\maphatch{gzero6}{1}{1.02}{1.06}{1.247} \node[anchor=west] at (1.065,1.247) {6-fold, $\sigma_N=+1$};
\maphatch{gzero6}{-1}{1.02}{1.06}{0.647} \node[anchor=west] at (1.065,0.647) {6-fold, $\sigma_N=-1$};
\fi
\end{tikzpicture}

%% file: ed_g0map_r3_k0.1.tex
\providecommand{\mapwidth}{15cm}
\providecommand{\mapyscale}{1}
\providecommand{\mapfont}{\footnotesize}
\providecommand{\mapleft}{-0.08}
\providecommand{\mapright}{1.3}
\definecolor{gzero1}{HTML}{d62728}
\definecolor{gzero3}{HTML}{f5c400}
\definecolor{labelgold}{HTML}{8a6d00}
\tikzset{bar1/.style={fill=gzero1}, bar3/.style={fill=gzero3}, barmissing/.style={fill=black!20}}
\providecommand{\mapbar}[4]{\fill[#1] (#2,#4-0.105) rectangle (#3,#4+0.105);}
\providecommand{\maphatch}[5]{\begin{scope}\clip (#3,#5-0.105) rectangle (#4,#5+0.105);
  \pgfmathsetmacro{\hatchw}{(#4-#3)*(\mapwidth)/28.4527}%
  \foreach \t in {-0.3,-0.15,...,\hatchw}{\draw[#1, line width=0.9pt] (#3,#5) ++(\t cm,-0.15cm*#2) -- ++(0.3cm,0.3cm*#2);}\end{scope}}
\providecommand{\mapcross}[4]{\maphatch{#1}{1}{#2}{#3}{#4}\maphatch{#1}{-1}{#2}{#3}{#4}}
\begin{tikzpicture}[x=\mapwidth, y=\mapyscale cm, >={Stealth[length=1.6mm, open]}, font=\mapfont]
\useasboundingbox (\mapleft,-1.864) rectangle (\mapright,6.938);
\draw[gray, dotted, line width=0.5pt] (0.333333,-0.914) -- (0.333333,6.325);
\draw[gray, dotted, line width=0.5pt] (0.666667,-0.914) -- (0.666667,6.325);
\mapcross{gzero3}{0.009549}{0.042282}{0.000}
\mapbar{bar1}{0.042282}{0.238679}{0.000}
\maphatch{gzero3}{1}{0.238679}{0.427988}{0.000}
\mapbar{bar1}{0.427988}{0.611291}{0.000}
\maphatch{gzero3}{1}{0.611291}{0.787507}{0.000}
\mapbar{bar1}{0.787507}{0.990451}{0.000}
\node[anchor=east] at (-0.008,0.000) {$N=6$};
\draw[labelgold, line width=0.4pt] (0.009549,0.229) -- (0.009549,0.330) -- (0.042282,0.330) -- (0.042282,0.229);
\node[anchor=south, fill=white, inner sep=1pt] at (0.036571,0.889) {$\sigma_N{=}+$};
\draw[->, black!55, line width=0.4pt] (0.036571,0.919) -- (0.025916,0.356);
\draw[gzero1,black, line width=0.4pt] (0.042282,0.229) -- (0.042282,0.330) -- (0.238679,0.330) -- (0.238679,0.229);
\node[anchor=south, fill=white, inner sep=1pt] at (0.140480,0.406) {$\sigma_N{=}+$};
\draw[labelgold, line width=0.4pt] (0.238679,0.229) -- (0.238679,0.330) -- (0.427988,0.330) -- (0.427988,0.229);
\node[anchor=south, fill=white, inner sep=1pt] at (0.333333,0.406) {$\sigma_N{=}+$};
\draw[gzero1,black, line width=0.4pt] (0.427988,0.229) -- (0.427988,0.330) -- (0.611291,0.330) -- (0.611291,0.229);
\node[anchor=south, fill=white, inner sep=1pt] at (0.519640,0.406) {$\sigma_N{=}-$};
\draw[labelgold, line width=0.4pt] (0.611291,0.229) -- (0.611291,0.330) -- (0.787507,0.330) -- (0.787507,0.229);
\node[anchor=south, fill=white, inner sep=1pt] at (0.699399,0.406) {$\sigma_N{=}+$};
\draw[gzero1,black, line width=0.4pt] (0.787507,0.229) -- (0.787507,0.330) -- (0.990451,0.330) -- (0.990451,0.229);
\node[anchor=south, fill=white, inner sep=1pt] at (0.888979,0.406) {$\sigma_N{=}+$};
\mapcross{gzero3}{0.009549}{0.042282}{2.032}
\mapbar{bar1}{0.042282}{0.225586}{2.032}
\maphatch{gzero3}{1}{0.225586}{0.401802}{2.032}
\mapbar{bar1}{0.401802}{0.611291}{2.032}
\maphatch{gzero3}{1}{0.611291}{0.761321}{2.032}
\mapbar{bar1}{0.761321}{0.990451}{2.032}
\node[anchor=east] at (-0.008,2.032) {$N=12$};
\draw[labelgold, line width=0.4pt] (0.009549,2.261) -- (0.009549,2.362) -- (0.042282,2.362) -- (0.042282,2.261);
\node[anchor=south, fill=white, inner sep=1pt] at (0.036571,2.921) {$\sigma_N{=}+$};
\draw[->, black!55, line width=0.4pt] (0.036571,2.951) -- (0.025916,2.388);
\draw[gzero1,black, line width=0.4pt] (0.042282,2.261) -- (0.042282,2.362) -- (0.225586,2.362) -- (0.225586,2.261);
\node[anchor=south, fill=white, inner sep=1pt] at (0.133934,2.438) {$\sigma_N{=}+$};
\draw[labelgold, line width=0.4pt] (0.225586,2.261) -- (0.225586,2.362) -- (0.401802,2.362) -- (0.401802,2.261);
\node[anchor=south, fill=white, inner sep=1pt] at (0.313694,2.438) {$\sigma_N{=}+$};
\draw[gzero1,black, line width=0.4pt] (0.401802,2.261) -- (0.401802,2.362) -- (0.611291,2.362) -- (0.611291,2.261);
\node[anchor=south, fill=white, inner sep=1pt] at (0.506547,2.438) {$\sigma_N{=}+$};
\draw[labelgold, line width=0.4pt] (0.611291,2.261) -- (0.611291,2.362) -- (0.761321,2.362) -- (0.761321,2.261);
\node[anchor=south, fill=white, inner sep=1pt] at (0.686306,2.438) {$\sigma_N{=}+$};
\draw[gzero1,black, line width=0.4pt] (0.761321,2.261) -- (0.761321,2.362) -- (0.990451,2.362) -- (0.990451,2.261);
\node[anchor=south, fill=white, inner sep=1pt] at (0.875886,2.438) {$\sigma_N{=}+$};
\mapcross{gzero3}{0.009549}{0.042282}{4.064}
\mapbar{bar1}{0.042282}{0.225586}{4.064}
\maphatch{gzero3}{1}{0.225586}{0.388709}{4.064}
\mapbar{bar1}{0.388709}{0.611291}{4.064}
\maphatch{gzero3}{1}{0.611291}{0.748228}{4.064}
\mapbar{bar1}{0.748228}{0.990451}{4.064}
\node[anchor=east] at (-0.008,4.064) {$N=18$};
\draw[labelgold, line width=0.4pt] (0.009549,4.293) -- (0.009549,4.394) -- (0.042282,4.394) -- (0.042282,4.293);
\node[anchor=south, fill=white, inner sep=1pt] at (0.036571,4.953) {$\sigma_N{=}+$};
\draw[->, black!55, line width=0.4pt] (0.036571,4.983) -- (0.025916,4.420);
\draw[gzero1,black, line width=0.4pt] (0.042282,4.293) -- (0.042282,4.394) -- (0.225586,4.394) -- (0.225586,4.293);
\node[anchor=south, fill=white, inner sep=1pt] at (0.133934,4.470) {$\sigma_N{=}+$};
\draw[labelgold, line width=0.4pt] (0.225586,4.293) -- (0.225586,4.394) -- (0.388709,4.394) -- (0.388709,4.293);
\node[anchor=south, fill=white, inner sep=1pt] at (0.307147,4.470) {$\sigma_N{=}+$};
\draw[gzero1,black, line width=0.4pt] (0.388709,4.293) -- (0.388709,4.394) -- (0.611291,4.394) -- (0.611291,4.293);
\node[anchor=south, fill=white, inner sep=1pt] at (0.500000,4.470) {$\sigma_N{=}-$};
\draw[labelgold, line width=0.4pt] (0.611291,4.293) -- (0.611291,4.394) -- (0.748228,4.394) -- (0.748228,4.293);
\node[anchor=south, fill=white, inner sep=1pt] at (0.679760,4.470) {$\sigma_N{=}+$};
\draw[gzero1,black, line width=0.4pt] (0.748228,4.293) -- (0.748228,4.394) -- (0.990451,4.394) -- (0.990451,4.293);
\node[anchor=south, fill=white, inner sep=1pt] at (0.869339,4.470) {$\sigma_N{=}+$};
\mapcross{gzero3}{0.009549}{0.042282}{6.096}
\mapbar{bar1}{0.042282}{0.225586}{6.096}
\maphatch{gzero3}{1}{0.225586}{0.388709}{6.096}
\mapbar{bar1}{0.388709}{0.611291}{6.096}
\maphatch{gzero3}{1}{0.611291}{0.748228}{6.096}
\mapbar{bar1}{0.748228}{0.990451}{6.096}
\node[anchor=east] at (-0.008,6.096) {$N=24$};
\draw[labelgold, line width=0.4pt] (0.009549,6.325) -- (0.009549,6.426) -- (0.042282,6.426) -- (0.042282,6.325);
\node[anchor=south, fill=white, inner sep=1pt] at (0.036571,6.985) {$\sigma_N{=}+$};
\draw[->, black!55, line width=0.4pt] (0.036571,7.015) -- (0.025916,6.452);
\draw[gzero1,black, line width=0.4pt] (0.042282,6.325) -- (0.042282,6.426) -- (0.225586,6.426) -- (0.225586,6.325);
\node[anchor=south, fill=white, inner sep=1pt] at (0.133934,6.502) {$\sigma_N{=}+$};
\draw[labelgold, line width=0.4pt] (0.225586,6.325) -- (0.225586,6.426) -- (0.388709,6.426) -- (0.388709,6.325);
\node[anchor=south, fill=white, inner sep=1pt] at (0.307147,6.502) {$\sigma_N{=}+$};
\draw[gzero1,black, line width=0.4pt] (0.388709,6.325) -- (0.388709,6.426) -- (0.611291,6.426) -- (0.611291,6.325);
\node[anchor=south, fill=white, inner sep=1pt] at (0.500000,6.502) {$\sigma_N{=}+$};
\draw[labelgold, line width=0.4pt] (0.611291,6.325) -- (0.611291,6.426) -- (0.748228,6.426) -- (0.748228,6.325);
\node[anchor=south, fill=white, inner sep=1pt] at (0.679760,6.502) {$\sigma_N{=}+$};
\draw[gzero1,black, line width=0.4pt] (0.748228,6.325) -- (0.748228,6.426) -- (0.990451,6.426) -- (0.990451,6.325);
\node[anchor=south, fill=white, inner sep=1pt] at (0.869339,6.502) {$\sigma_N{=}+$};
\draw[line width=0.5pt] (0,-0.914) -- (1,-0.914);
\draw[line width=0.5pt] (0,-0.914) -- (0,-0.914);
\draw[line width=0.5pt] (0.000000,-0.914) -- (0.000000,-0.794); \node[anchor=north] at (0.000000,-0.964) {0};
\draw[line width=0.5pt] (0.333333,-0.914) -- (0.333333,-0.794); \node[anchor=north] at (0.333333,-0.964) {1/3};
\draw[line width=0.5pt] (0.666667,-0.914) -- (0.666667,-0.794); \node[anchor=north] at (0.666667,-0.964) {2/3};
\draw[line width=0.5pt] (1.000000,-0.914) -- (1.000000,-0.794); \node[anchor=north] at (1.000000,-0.964) {1};
\ifcsname ifmaplegend\endcsname\else\expandafter\newif\csname ifmaplegend\endcsname\maplegendtrue\fi
\ifmaplegend
\mapbar{bar1}{1.02}{1.06}{4.062} \node[anchor=west] at (1.065,4.062) {1-fold};
\mapcross{gzero3}{1.02}{1.06}{3.462} \node[anchor=west] at (1.065,3.462) {Pair of $3$-fold, $\sigma_{\scriptstyle N}=+1$};
\maphatch{gzero3}{1}{1.02}{1.06}{2.862} \node[anchor=west] at (1.065,2.862) {3-fold, $\sigma_N=+1$};
\fi
\end{tikzpicture}

%% file: ed_g0map_r4_k0.1.tex
\providecommand{\mapwidth}{15cm}
\providecommand{\mapyscale}{1}
\providecommand{\mapfont}{\footnotesize}
\providecommand{\mapleft}{-0.08}
\providecommand{\mapright}{1.3}
\definecolor{gzero1}{HTML}{d62728}
\definecolor{gzero2}{HTML}{f5c400}
\definecolor{gzero4}{HTML}{f5c400}
\definecolor{labelgold}{HTML}{8a6d00}
\tikzset{bar1/.style={fill=gzero1}, bar2/.style={fill=gzero2}, bar4/.style={fill=gzero4}, barmissing/.style={fill=black!20}}
\providecommand{\mapbar}[4]{\fill[#1] (#2,#4-0.105) rectangle (#3,#4+0.105);}
\providecommand{\maphatch}[5]{\begin{scope}\clip (#3,#5-0.105) rectangle (#4,#5+0.105);
  \pgfmathsetmacro{\hatchw}{(#4-#3)*(\mapwidth)/28.4527}%
  \foreach \t in {-0.3,-0.15,...,\hatchw}{\draw[#1, line width=0.9pt] (#3,#5) ++(\t cm,-0.15cm*#2) -- ++(0.3cm,0.3cm*#2);}\end{scope}}
\providecommand{\mapcross}[4]{\maphatch{#1}{1}{#2}{#3}{#4}\maphatch{#1}{-1}{#2}{#3}{#4}}
\begin{tikzpicture}[x=\mapwidth, y=\mapyscale cm, >={Stealth[length=1.6mm, open]}, font=\mapfont]
\useasboundingbox (\mapleft,-1.864) rectangle (\mapright,5.6);
\draw[gray, dotted, line width=0.5pt] (0.250000,-0.914) -- (0.250000,4.293);
\draw[gray, dotted, line width=0.5pt] (0.500000,-0.914) -- (0.500000,4.293);
\draw[gray, dotted, line width=0.5pt] (0.750000,-0.914) -- (0.750000,4.293);
\draw[gray, dashed, line width=0.4pt] (0.5,-0.914) -- (0.5,4.293);
\mapcross{gzero2}{0.009549}{0.033602}{0.000}
\mapbar{bar1}{0.033602}{0.168294}{0.000}
\maphatch{gzero4}{1}{0.168294}{0.408673}{0.000}
\mapbar{bar1}{0.408673}{0.500000}{0.000}
\mapcross{gzero2}{0.500000}{0.533602}{0.000}
\mapbar{bar1}{0.533602}{0.649052}{0.000}
\maphatch{gzero4}{-1}{0.649052}{0.850948}{0.000}
\mapbar{bar1}{0.850948}{0.990451}{0.000}
\node[anchor=east] at (-0.008,0.000) {$N=8$};
\draw[labelgold, line width=0.4pt] (0.009549,0.229) -- (0.009549,0.330) -- (0.033602,0.330) -- (0.033602,0.229);
\node[anchor=south, fill=white, inner sep=1pt] at (0.036571,0.889) {$\sigma_N{=}+$};
\draw[->, black!55, line width=0.4pt] (0.036571,0.919) -- (0.021575,0.356);
\draw[gzero1,black, line width=0.4pt] (0.033602,0.229) -- (0.033602,0.330) -- (0.168294,0.330) -- (0.168294,0.229);
\node[anchor=south, fill=white, inner sep=1pt] at (0.100948,0.406) {$\sigma_N{=}+$};
\draw[labelgold, line width=0.4pt] (0.168294,0.229) -- (0.168294,0.330) -- (0.408673,0.330) -- (0.408673,0.229);
\node[anchor=south, fill=white, inner sep=1pt] at (0.288484,0.406) {$\sigma_N{=}+$};
\draw[gzero1,black, line width=0.4pt] (0.408673,0.229) -- (0.408673,0.330) -- (0.500000,0.330) -- (0.500000,0.229);
\node[anchor=south, fill=white, inner sep=1pt] at (0.454337,0.406) {$\sigma_N{=}+$};
\draw[labelgold, line width=0.4pt] (0.500000,0.229) -- (0.500000,0.330) -- (0.533602,0.330) -- (0.533602,0.229);
\node[anchor=south, fill=white, inner sep=1pt] at (0.486801,0.889) {$\sigma_N{=}+$};
\draw[->, black!55, line width=0.4pt] (0.486801,0.919) -- (0.516801,0.356);
\draw[gzero1,black, line width=0.4pt] (0.533602,0.229) -- (0.533602,0.330) -- (0.649052,0.330) -- (0.649052,0.229);
\node[anchor=south, fill=white, inner sep=1pt] at (0.591327,0.406) {$\sigma_N{=}+$};
\draw[labelgold, line width=0.4pt] (0.649052,0.229) -- (0.649052,0.330) -- (0.850948,0.330) -- (0.850948,0.229);
\node[anchor=south, fill=white, inner sep=1pt] at (0.750000,0.406) {$\sigma_N{=}-$};
\draw[gzero1,black, line width=0.4pt] (0.850948,0.229) -- (0.850948,0.330) -- (0.990451,0.330) -- (0.990451,0.229);
\node[anchor=south, fill=white, inner sep=1pt] at (0.920699,0.406) {$\sigma_N{=}+$};
\mapcross{gzero2}{0.009549}{0.033602}{2.032}
\mapbar{bar1}{0.033602}{0.168294}{2.032}
\maphatch{gzero4}{1}{0.168294}{0.408673}{2.032}
\mapbar{bar1}{0.408673}{0.500000}{2.032}
\mapcross{gzero2}{0.500000}{0.533602}{2.032}
\mapbar{bar1}{0.533602}{0.668294}{2.032}
\maphatch{gzero4}{1}{0.668294}{0.831706}{2.032}
\mapbar{bar1}{0.831706}{0.990451}{2.032}
\node[anchor=east] at (-0.008,2.032) {$N=16$};
\draw[labelgold, line width=0.4pt] (0.009549,2.261) -- (0.009549,2.362) -- (0.033602,2.362) -- (0.033602,2.261);
\node[anchor=south, fill=white, inner sep=1pt] at (0.036571,2.921) {$\sigma_N{=}+$};
\draw[->, black!55, line width=0.4pt] (0.036571,2.951) -- (0.021575,2.388);
\draw[gzero1,black, line width=0.4pt] (0.033602,2.261) -- (0.033602,2.362) -- (0.168294,2.362) -- (0.168294,2.261);
\node[anchor=south, fill=white, inner sep=1pt] at (0.100948,2.438) {$\sigma_N{=}+$};
\draw[labelgold, line width=0.4pt] (0.168294,2.261) -- (0.168294,2.362) -- (0.408673,2.362) -- (0.408673,2.261);
\node[anchor=south, fill=white, inner sep=1pt] at (0.288484,2.438) {$\sigma_N{=}+$};
\draw[gzero1,black, line width=0.4pt] (0.408673,2.261) -- (0.408673,2.362) -- (0.500000,2.362) -- (0.500000,2.261);
\node[anchor=south, fill=white, inner sep=1pt] at (0.454337,2.438) {$\sigma_N{=}+$};
\draw[labelgold, line width=0.4pt] (0.500000,2.261) -- (0.500000,2.362) -- (0.533602,2.362) -- (0.533602,2.261);
\node[anchor=south, fill=white, inner sep=1pt] at (0.486801,2.921) {$\sigma_N{=}+$};
\draw[->, black!55, line width=0.4pt] (0.486801,2.951) -- (0.516801,2.388);
\draw[gzero1,black, line width=0.4pt] (0.533602,2.261) -- (0.533602,2.362) -- (0.668294,2.362) -- (0.668294,2.261);
\node[anchor=south, fill=white, inner sep=1pt] at (0.600948,2.438) {$\sigma_N{=}+$};
\draw[labelgold, line width=0.4pt] (0.668294,2.261) -- (0.668294,2.362) -- (0.831706,2.362) -- (0.831706,2.261);
\node[anchor=south, fill=white, inner sep=1pt] at (0.750000,2.438) {$\sigma_N{=}+$};
\draw[gzero1,black, line width=0.4pt] (0.831706,2.261) -- (0.831706,2.362) -- (0.990451,2.362) -- (0.990451,2.261);
\node[anchor=south, fill=white, inner sep=1pt] at (0.911078,2.438) {$\sigma_N{=}+$};
\mapcross{gzero2}{0.009549}{0.043222}{4.064}
\mapbar{bar1}{0.043222}{0.158673}{4.064}
\maphatch{gzero4}{1}{0.158673}{0.408673}{4.064}
\mapbar{bar1}{0.408673}{0.500000}{4.064}
\mapcross{gzero2}{0.500000}{0.543222}{4.064}
\mapbar{bar1}{0.543222}{0.668294}{4.064}
\maphatch{gzero4}{-1}{0.668294}{0.831706}{4.064}
\mapbar{bar1}{0.831706}{0.990451}{4.064}
\node[anchor=east] at (-0.008,4.064) {$N=24$};
\draw[labelgold, line width=0.4pt] (0.009549,4.293) -- (0.009549,4.394) -- (0.043222,4.394) -- (0.043222,4.293);
\node[anchor=south, fill=white, inner sep=1pt] at (0.036571,4.953) {$\sigma_N{=}+$};
\draw[->, black!55, line width=0.4pt] (0.036571,4.983) -- (0.026386,4.420);
\draw[gzero1,black, line width=0.4pt] (0.043222,4.293) -- (0.043222,4.394) -- (0.158673,4.394) -- (0.158673,4.293);
\node[anchor=south, fill=white, inner sep=1pt] at (0.100948,4.470) {$\sigma_N{=}+$};
\draw[labelgold, line width=0.4pt] (0.158673,4.293) -- (0.158673,4.394) -- (0.408673,4.394) -- (0.408673,4.293);
\node[anchor=south, fill=white, inner sep=1pt] at (0.283673,4.470) {$\sigma_N{=}+$};
\draw[gzero1,black, line width=0.4pt] (0.408673,4.293) -- (0.408673,4.394) -- (0.500000,4.394) -- (0.500000,4.293);
\node[anchor=south, fill=white, inner sep=1pt] at (0.454337,4.470) {$\sigma_N{=}+$};
\draw[labelgold, line width=0.4pt] (0.500000,4.293) -- (0.500000,4.394) -- (0.543222,4.394) -- (0.543222,4.293);
\node[anchor=south, fill=white, inner sep=1pt] at (0.491611,4.953) {$\sigma_N{=}+$};
\draw[->, black!55, line width=0.4pt] (0.491611,4.983) -- (0.521611,4.420);
\draw[gzero1,black, line width=0.4pt] (0.543222,4.293) -- (0.543222,4.394) -- (0.668294,4.394) -- (0.668294,4.293);
\node[anchor=south, fill=white, inner sep=1pt] at (0.605758,4.470) {$\sigma_N{=}+$};
\draw[labelgold, line width=0.4pt] (0.668294,4.293) -- (0.668294,4.394) -- (0.831706,4.394) -- (0.831706,4.293);
\node[anchor=south, fill=white, inner sep=1pt] at (0.750000,4.470) {$\sigma_N{=}-$};
\draw[gzero1,black, line width=0.4pt] (0.831706,4.293) -- (0.831706,4.394) -- (0.990451,4.394) -- (0.990451,4.293);
\node[anchor=south, fill=white, inner sep=1pt] at (0.911078,4.470) {$\sigma_N{=}+$};
\draw[line width=0.5pt] (0,-0.914) -- (1,-0.914);
\draw[line width=0.5pt] (0,-0.914) -- (0,.-0.914);
\draw[line width=0.5pt] (0.000000,-0.914) -- (0.000000,-0.794); \node[anchor=north] at (0.000000,-0.964) {0};
\draw[line width=0.5pt] (0.250000,-0.914) -- (0.250000,-0.794); \node[anchor=north] at (0.250000,-0.964) {1/4};
\draw[line width=0.5pt] (0.500000,-0.914) -- (0.500000,-0.794); \node[anchor=north] at (0.500000,-0.964) {2/4};
\draw[line width=0.5pt] (0.750000,-0.914) -- (0.750000,-0.794); \node[anchor=north] at (0.750000,-0.964) {3/4};
\draw[line width=0.5pt] (1.000000,-0.914) -- (1.000000,-0.794); \node[anchor=north] at (1.000000,-0.964) {1};
\node[anchor=north] at (0.5,-1.414) {$\gamma/\pi$};
\ifcsname ifmaplegend\endcsname\else\expandafter\newif\csname ifmaplegend\endcsname\maplegendtrue\fi
\ifmaplegend
\mapbar{bar1}{1.02}{1.06}{3.346} \node[anchor=west] at (1.065,3.346) {1-fold};
\mapcross{gzero2}{1.02}{1.06}{2.746} \node[anchor=west] at (1.065,2.746) {2-fold};
\maphatch{gzero4}{1}{1.02}{1.06}{2.146} \node[anchor=west] at (1.065,2.146) {4-fold, $\sigma_N=+1$};
\maphatch{gzero4}{-1}{1.02}{1.06}{1.546} \node[anchor=west] at (1.065,1.546) {4-fold, $\sigma_N=-1$};
\fi
\end{tikzpicture}

%% file: arXivV1.bbl
\begin{thebibliography}{100}
	
	
\bibitem{Baxter:1982zz} 
  R.~J.~Baxter,
  \emph{Exactly solved models in statistical mechanics}, 
\href{https://physics.anu.edu.au/research/ftp/mpg/baxter_book.php}{Academic Press, London (1982)}.\hfil

	
	


\bibitem{Sachdev}
S.~Sachdev, \emph{Quantum phase transitions},
\href{https://web.phy.ntnu.edu.tw/~hongyi/notes/Books/Sachdev_Quantum Phase Transitions_1998_SM.pdf}{Cambridge University Press (1998)}.


\bibitem{Majumdar}
C.~K.~Majumdar and D.~K.~Ghosh, \emph{On next-nearest-neighbor interaction in linear chain. II},
 \href{https://pubs.aip.org/aip/jmp/article/10/8/1399/836432/On-Next-Nearest-Neighbor-Interaction-in-Linear}{J. Math. Phys. {\bf 10} (1969) 1399-1402}.


\bibitem{Haldane}
F.~D.~M.~Haldane, \emph{Spontaneous dimerization in the $S=\frac{1}{2}$ Heisenberg antiferromagnetic chain with competing interactions},
\href{https://journals.aps.org/prb/pdf/10.1103/PhysRevB.25.4925}{Phys. Rev. {\bf B} {\bf 25}, \textnumero~7 (1982) 4925-4928}.


\bibitem{Affleck}
I.~Affleck, T.~Kennedy, E.~H.~Lieb and H.~Tasaki,
\emph{Valence bond ground states in isotropic quantum antiferromagnets},
\href{https://link.springer.com/article/10.1007/BF01218021}{Commun. Math. Phys. 115 (1988)  477-528}.

\bibitem{Okamoto}
K.~Okamoto and K.~Nomura,
\emph{Fluid-dimer critical point in  $S=\frac{1}{2}$  antiferromagnetic
Heisenberg chain with next nearest neighbor interactions},
\href{https://www.sciencedirect.com/science/article/pii/0375960192908235}{Phys. Lett. {\bf A}  {\bf 169}, Issue 6 (1992),  433-437}.



\bibitem{Baxter:1971} 
R.~J.~Baxter,
\emph{Generalized ferroelectric model on a square  lattice}, \href{https://doi.org/10.1002/sapm197150151}{Stud. Appl. Math. {\bf 50} (1971) 51-69}.\hfil


\bibitem{Jacobsen:2005xz} 
  J.~L.~Jacobsen and H.~Saleur,
  \emph{The antiferromagnetic transition for the square-lattice Potts model},
 \href{https://doi.org/10.1016/j.nuclphysb.2006.02.041}{Nucl.\ Phys.\ {\bf B} {\bf 743} (2006) 207-248}
 \href{https://arxiv.org/abs/cond-mat/0512058}{\ttfamily [arXiv:cond-mat/0512058]}.\hfil

\bibitem{Ikhlef:2008zz} 
  Y.~Ikhlef, J.~Jacobsen and H.~Saleur,
  \emph{A staggered six-vertex model with non-compact continuum limit},
 \href{https://doi.org/10.1016/j.nuclphysb.2007.07.004}{Nucl.\ Phys.\ {\bf B} {\bf 789} (2008) 483-524}
 \href{https://arxiv.org/abs/cond-mat/0612037}{\ttfamily [arXiv:cond-mat/0612037]}.


\bibitem{IJS2}
Y.~Ikhlef, J.~L.~Jacobsen and H.~Saleur,
\emph{The $\mathbb{Z}_2$ staggered vertex model and its
applications}, \href{https://iopscience.iop.org/article/10.1088/1751-8113/43/22/225201}{J. Phys. {\bf A 43} (2010) 225201}
\href{https://arxiv.org/abs/0911.3003}{{\ttfamily [arXiv:math-ph/0911.3003]}}.\hfil



\bibitem{Ikhlef:2011ay} 
  Y.~Ikhlef, J.~L.~Jacobsen and H.~Saleur,
  \emph{Integrable spin chain for the SL(2,R)/U(1) black hole sigma model}, \href{https://doi.org/10.1103/PhysRevLett.108.081601}{Phys. Rev. Lett.  {\bf 108} (2012) 081601}
  \href{https://arxiv.org/abs/1109.1119}{{\ttfamily [arXiv:hep-th/1109.1119]}}.\hfil

  
  
  
  


\bibitem{Candu:2013fva} 
  C.~Candu and Y.~Ikhlef,
 \emph{Nonlinear integral equations for the SL(2,R)/U(1) black hole sigma model}, \href{https://doi.org/10.1088/1751-8113/46/41/415401}{J.\ Phys.\ {\bf A} {\bf 46} (2013) 415401}
 \href{https://arxiv.org/abs/1306.2646}{{\ttfamily [arXiv:hep-th/1306.2646]}}.\hfil
  
  
\bibitem{Frahm:2013cma} 
  H.~Frahm and A.~Seel,
  \emph{The staggered six-vertex model: conformal invariance and corrections to scaling}, \href{https://doi.org/10.1016/j.nuclphysb.2013.12.015}{Nucl.\ Phys.\ {\bf B} {\bf 879} (2014) 382-406}
  \href{https://arxiv.org/abs/1311.6911}{{\ttfamily [arXiv:cond-mat/1311.6911]}}.\hfil


\bibitem{Bazhanov:2019xvy} 
  V.~V.~Bazhanov, G.~A.~Kotousov, S.~M.~Koval and S.~L.~Lukyanov,
\emph{On the scaling behaviour of the alternating spin chain}, \href{https://doi.org/10.1007/JHEP08(2019)087}{JHEP {\bf 08} (2019) 087}
\href{https://arxiv.org/abs/1903.05033}{{\ttfamily[arXiv:hep-th/1903.05033]}}.\hfil

  
 

\bibitem{Bazhanov:2019xvyA} 
V.~V.~Bazhanov, G.~A.~Kotousov, S.~M.~Koval and S.~L.~Lukyanov,
\emph{Scaling limit   of the ${\cal Z}_2$ invariant inhomogeneous
  six-vertex model}, \href{https://www.sciencedirect.com/science/article/pii/S0550321321000341?via\%3Dihub}{Nucl.\ Phys.\ {\bf B} {\bf 965} (2021) 115337}\hfil\\
\href{https://arxiv.org/abs/2010.10613}{{\ttfamily [arXiv:math-ph/2010.10613]}}.\hfil
  


\bibitem{Robertson:2020imc}
N.~F.~Robertson, J.~L.~Jacobsen and H.~Saleur,
\emph{Lattice regularisation of a non-compact boundary conformal field theory}, \href{https://doi.org/10.1007/JHEP02(2021)180}{JHEP \textbf{02} (2021) 180}
\href{https://arxiv.org/abs/2012.07757}{\ttfamily [arXiv:hep-th/2012.07757]}.\hfil



%
\bibitem{Frahm:2021ohj}
H.~Frahm and S.~Gehrmann,
\emph{Finite size spectrum of the staggered six-vertex model with U$_{q}$($ {\mathfrak sl} $(2))-invariant boundary conditions},
\href{https://doi.org/10.1007/JHEP01(2022)070}{JHEP \textbf{01} (2022) 070}
\href{https://arxiv.org/abs/2111.00850}{\ttfamily [arXiv:cond-mat/2111.00850]}.\hfil

\bibitem{Frahm:2023ery}
H.~Frahm, S.~Gehrmann and G.~A. Kotousov, \emph{Scaling limit of the staggered six-vertex
model\\ with
 $U_q\big(\mathfrak{sl}(2)\big)$ invariant boundary conditions},
\href{https://doi.org/10.21468/SciPostPhys.16.6.149}{SciPost Phys. \textbf{16} (2024) 149}\hfil\\
\href{https://arxiv.org/abs/2312.11238}{\ttfamily [arXiv:hep-th/2312.11238]}.\hfil


\bibitem{Kluemper}
M.~Azhari and A.~Kl\"{u}mper, \emph{Managing singular kernels and logarithmic corrections 
in the staggered six-vertex model}, \href{https://doi.org/10.1007/JHEP12(2024)040}{JHEP \textbf{12} (2024) 040}
\href{https://arxiv.org/abs/2406.09889}{\ttfamily [arXiv:cond-mat/2406.09889]}.\hfil	
	
	

\bibitem{Kotousov:2021vih}
G.~A.~Kotousov and S.~L.~Lukyanov,
\emph{ODE/IQFT correspondence for the generalized affine $ \mathfrak{sl} $(2) Gaudin model},
\href{https://doi.org/10.1007/JHEP09(2021)201}{JHEP \textbf{09} (2021) 201} \href{http://arxiv.org/abs/2106.01238}{\tt [arXiv:hep-th/2106.01238]}.\hfil


\bibitem{Kotousov:2023zps}
G.~A.~Kotousov and S.~L.~Lukyanov,
\emph{On the scaling behaviour of an integrable spin chain with ${\cal Z}_r$ symmetry}, \href{https://doi.org/10.1016/j.nuclphysb.2023.116269}{Nucl. Phys. {\bf B} \textbf{993} (2023) 116269}
\href{https://arxiv.org/abs/2305.03620}{\tt [arXiv:hep-th/2305.03620]}.\hfil




\bibitem{Kotousov:2025stk}
G.~A.~Kotousov, S.~L.~Lukyanov and D.~A.~Shabetnik,
  \emph{Scaling limit of $Q$-functions for the ${\cal Z}_r$-invariant inhomogeneous XXZ spin-$\frac{1}{2}$ chain near free fermion point},
\href{https://www.sciencedirect.com/science/article/pii/S0550321326000234}{Nucl. Phys. B \textbf{1024} (2026) 117315}
\href{http://arxiv.org/abs/2511.20530}{{\ttfamily[arXiv:hep-th/2511.20530]}}.\hfil


\bibitem{Bazhanov:2020new} 
  V.~V.~Bazhanov, G.~A.~Kotousov, S.~M.~Koval and S.~L.~Lukyanov,
  \emph{Some algebraic aspects of the inhomogeneous six-vertex model},
\href{https://doi.org/10.3842/SIGMA.2021.025}{SIGMA \textbf{17} (2021) 025}
\href{http://arxiv.org/abs/2010.10615}{{\ttfamily [arXiv:math-ph/2010.10615]}}.\hfil

\bibitem{Takahashi}
 M.~Takahashi and M.~Suzuki,
 \emph{One-dimensional anisotropic Heisenberg model at finite temperatures},
 \href{https://academic.oup.com/ptp/article/48/6/2187/1857406}{Prog.  Theor. Phys. \textbf{ 48}, Issue 6  (1972),  2187-2209}.\hfil

\bibitem{Takahashibook} 
M.~Takahashi,
  \emph{Thermodynamics of one-dimensional solvable models}, 
\href{https://doi.org/10.1017/CBO9780511524332}{Cambridge University Press (1999)}.


\bibitem{Barber}
F.~C.~Alcaraz, M.~N.~Barber and M.~T.~Batchelor,
\emph{Conformal invariance, the XXZ chain and the operator content of two-dimensional critical systems},
\href{https://doi.org/10.1016/0003-4916(88)90015-2}{Ann. of Phys. {\bf 182} (1988) 280-343}.


\bibitem{paper2}
G.~A.~Kotousov, S.~L.~Lukyanov and A.~Roy,  \emph{Investigation of the phase diagram of the
${\cal Z}_r$-invariant inhomogeneous six-vertex model using artificial intelligence}, in preparation.

\bibitem{Stroganov}
Yu.~G.~Stroganov,  \emph{A new calculation method for partition functions in some lattice models},
\href{https://www.sciencedirect.com/science/article/pii/0375960179906017?via\%3Dihub}
{Phys. Lett.  {\textbf A} {\textbf {74}} (1979) 116-118}.\hfil

\bibitem{Hatano}
N.~Hatano and D.~R.~Nelson,
\emph{Localization transitions in non-Hermitian quantum mechanics},
\href{https://journals.aps.org/prl/abstract/10.1103/PhysRevLett.77.570}{Phys. Rev. Lett.  {\textbf{77}} (1996) 570-573}
\href{https://arxiv.org/abs/cond-mat/9603165}{{\ttfamily [arXiv:cond-mat/9603165]}}.\hfil


\bibitem{Ryu}
K.~Kawabata, K.~Shiozaki and S.~Ryu,
\emph{Many-body topology of non-Hermitian systems},
\href{https://journals.aps.org/prb/abstract/10.1103/PhysRevB.105.165137}{Phys. Rev.  {\textbf B} {\textbf {105}} (2022) 165137}
\href{https://arxiv.org/abs/2202.02548}{{\ttfamily [arXiv:cond-mat/2202.02548]}}.\hfil

\bibitem{Voros:1994}
A.~Voros, 
\emph{Exact quantization condition for anharmonic oscillators (in one
dimension)},
\href{https://iopscience.iop.org/article/10.1088/0305-4470/27/13/038/meta}{J. Phys. {\bf A}
 {\textbf{27}} (1994) 4653-4661}.\hfil




  

\bibitem{Dorey:1998pt} 
  P.~Dorey and R.~Tateo,
  \emph{Anharmonic oscillators, the thermodynamic Bethe Ansatz, and nonlinear integral equations,}
\href{https://doi.org/10.1088/0305-4470/32/38/102}{J. Phys. {\textbf A} {\textbf {32}} (1999) L419-L425}
\href{https://arxiv.org/abs/hep-th/9812211}{{\ttfamily [arXiv:hep-th/9812211]}}.






\bibitem{Bazhanov:1998wj} 
  V.~V.~Bazhanov, S.~L.~Lukyanov and A.~B.~Zamolodchikov,
  \emph{Spectral determinants for\hfill \\  Schroedinger equation and Q operators of conformal field theory,}
\href{https://doi.org/10.1023/A:1004838616921}{J.\ Stat.\ Phys.\  {\textbf 1}{\textbf 0}{\textbf 2} (2001) 567-576}
 \href{https://arxiv.org/abs/hep-th/9812247}{{\ttfamily [arXiv:hep-th/9812247]}}.



                                                         
\bibitem{Bazhanov:2003ni} 
  V.~V.~Bazhanov, S.~L.~Lukyanov and A.~B.~Zamolodchikov,
 \emph{Higher level eigenvalues of Q operators and Schroedinger equation},
\href{https://doi.org/10.4310/ATMP.2003.v7.n4.a4}{Adv.\ Theor.\ Math.\ Phys.\  {\bf 7} (2003) 711-725}
   \href{https://arxiv.org/abs/hep-th/0307108}{{\ttfamily[arXiv:hep-th/0307108]}}.

\bibitem{Klumper}
A.~Kl\"{u}mper, M.~T.~Batchelor and P.~A.~Pearce, \emph{Central charges of the 6\,- and 19\,-\,vertex models with
twisted boundary conditions}, 
\href{https://doi.org/10.1088/0305-4470/24/13/025}{J. Phys. {\bf A 24} (1991) 3111}.


\bibitem{Kotousov:2019ygw} 
  G.~A.~Kotousov and S.~L.~Lukyanov,
  \emph{Bethe state norms for the Heisenberg spin chain in the scaling limit},
 \href{https://doi.org/10.1016/j.nuclphysb.2019.114748}{Nucl.\ Phys.\ {\bf B} {\bf 947} (2019) 114748}
 \href{https://arxiv.org/abs/1906.07081}{{\ttfamily [arXiv:hep-th/1906.07081]}}.


\bibitem{Gehrmann:2024tue}
S.~Gehrmann, G.~A.~Kotousov and S.~L.~Lukyanov,
\emph{Scaling limit of the ground state Bethe roots for the inhomogeneous XXZ spin-$\frac{1}{2}$ chain},
\href{https://doi.org/10.1016/j.nuclphysb.2024.11662}{Nucl. Phys. {\bf B} \textbf{1006} (2024) 116624}
\href{https://arxiv.org/abs/2406.12102}{\tt [arXiv:math-ph/2406.12102]}.\hfil

\bibitem{spinA}
A.~G.~Izergin, V.~E.~Korepin and N.~Yu.~Reshetikhin, \emph{Conformal dimensions in Bethe ansatz solvable models},
\href{https://doi.org/10.1088/0305-4470/22/13/052}{J. Phys.  {\bf A 22} (1989) 2615}.

\bibitem{spinB}
H.~Frahm and ~N.-C. Yu, \emph{Finite-size effects in the integrable XXZ Heisenberg model with arbitrary spin},
\href{https://doi.org/10.1088/0305-4470/23/11/032}{J. Phys.  {\bf A 23} (1990) 2115}.


\bibitem{HubA}
F.~Woynarovich, \emph{Finite-size effects in a non-half-filled Hubbard chain},  
\href{https://doi.org/10.1088/0305-4470/22/19/017}{J. Phys. {\bf A 22} (1989) 4243}.


\bibitem{HubB}
H.~Frahm and V.~E.~Korepin, \emph{Critical exponents for the one-dimensional Hubbard model},
\href{https://doi.org/10.1103/PhysRevB.42.10553}{Phys. Rev. {\bf B 42} (1990) 10553}.


\bibitem{Tsvelik}
A.~M.~Tsvelik, \emph{Incommensurate
phases of quantum one-dimensional
magnetics},
\href{https://journals.aps.org/prb/abstract/10.1103/PhysRevB.42.779}{Phys. Rev. \textbf{B 42} (1990)  779-785}.\hfil


\bibitem{Frahm}
H.~Frahm, \emph{Integrable spin-$\frac{1}{2}$ XXZ Heisenberg chain with
competing interactions},
\href{https://iopscience.iop.org/article/10.1088/0305-4470/25/6/005}{J. Phys.  \textbf{A 25}  (1992)  1417-1427}.\hfil




\end{thebibliography}
